\documentclass[acmsmall,screen,nonacm]{acmart}

\AtBeginDocument{%
	}

\setcopyright{none}
\copyrightyear{2027}
\acmYear{2027}

\newif\ifwithappendix
\newif\ifbuildmodedeclared

\newcommand{\buildsubmission}{\withappendixfalse\buildmodedeclaredtrue}
\newcommand{\buildsupplement}{\withappendixtrue\buildmodedeclaredtrue}

\AtBeginDocument{%
	\ifbuildmodedeclared\else
		\errmessage{Build mode not declared: the root document must call
			\string\buildsubmission\space or \string\buildsupplement\space
			before \string\begin{document}}%
	\fi
}

\InputIfFileExists{src/supplement_numbers.tex}{}{}

\newcommand{\supplementref}[2]{%
	\ifcsname suppref@#1\endcsname\csname suppref@#1\endcsname\else#2\fi%
}

\NewDocumentCommand{\appref}{om}{%
	\IfValueTF{#1}%
		{\ifwithappendix\cref{#2}\else\supplementref{#2}{the supplementary material (#1)}\fi}%
		{\ifwithappendix\cref{#2}\else\supplementref{#2}{the supplementary material}\fi}%
}
\NewDocumentCommand{\Appref}{om}{%
	\IfValueTF{#1}%
		{\ifwithappendix\Cref{#2}\else\supplementref{#2}{The supplementary material (#1)}\fi}%
		{\ifwithappendix\Cref{#2}\else\supplementref{#2}{The supplementary material}\fi}%
}

\newcommand{\papertitle}{A Compiler for Position-independent KV Cache Reuse}

\newcommand{\SpanLM}{\textsc{SpanLM}\xspace}      %
\newcommand{\TheSystem}{\textsc{SpanCompiler}\xspace}  %
\newcommand{\IR}{\textsc{SpanIR}}                 %
\newcommand{\src}{\textsc{SpanPy}}                %
\newcommand{\IRref}{\ensuremath{\mathsf{IR_{ref}}}}%

\newcommand{\refines}{\ensuremath{\sqsubseteq}}              %
\newcommand{\Programs}{\ensuremath{\mathcal{P}}}             %
\newcommand{\gem}[1]{\ensuremath{[\![#1]\!]}}                %
\newcommand{\realized}[1]{\ensuremath{\mathsf{realized}(#1)}}%

\newcommand{\trace}{\ensuremath{T}}                          %
\newcommand{\Generation}{\textsc{Generation}}                %
\newcommand{\FFIResult}{\textsc{FFIResult}}                  %
\newcommand{\RootConstruct}{\textsc{Root}}          %
\newcommand{\CopySite}{\textsc{Copy}}                        %
\newcommand{\Emititem}{\textsc{Emit}}                        %
\newcommand{\Directiveitem}{\textsc{Directive}}                %
\newcommand{\Armsitem}{\textsc{Arms}}                        %
\newcommand{\Loopitem}{\textsc{Loop}}                        %
\newcommand{\Blockitem}{\textsc{Block}}                      %
\newcommand{\Gatheritem}{\textsc{Gather}}                    %
\newcommand{\lguard}{\ensuremath{\gamma}}                     %

\newcommand{\hastype}[3]{\ensuremath{#1 \vdash #2 : #3}}      %
\newcommand{\progok}[1]{\ensuremath{\vdash #1\ \mathsf{ok}}}%
\newcommand{\stmttr}[4]{\ensuremath{#1 \mid #2 \vdash #3 \dashv #4}}
\newcommand{\agreeon}[3]{\ensuremath{#1 \sim_{#3} #2}}
\newcommand{\lowers}[2]{\ensuremath{\vdash #1 \leadsto #2}}    %
\newcommand{\lowersbreak}[2]{\ensuremath{\begin{array}[t]{@{}l@{}}
  \vdash #1 \\[2pt] \quad\leadsto\ #2
\end{array}}}

\newcommand{\rname}[1]{\textsc{#1}}

\newcommand{\conf}[1]{\ensuremath{\langle #1 \rangle}}
\newcommand{\spanv}[2]{\ensuremath{\mathsf{span}(#1,\, #2)}}

\newcommand{\kw}[1]{\ensuremath{\mathsf{#1}}}
\newcommand{\genop}{\kw{gen}}                       %
\newcommand{\gensem}{\mathcal{G}}                   %
\newcommand{\freeop}{\kw{free}}                     %
\newcommand{\detachop}{\kw{detach}}
\newcommand{\rootkw}{\kw{root}}                     %
\newcommand{\scopekw}{\kw{scope}}                   %
\newcommand{\collectkw}{\kw{collect}}
\newcommand{\gatherkw}{\kw{gather}}
\newcommand{\blockkw}{\kw{block}}
\newcommand{\obskw}{\kw{observe}}                   %
\newcommand{\copykw}{\kw{copy}}                     %
\newcommand{\stopkw}{\kw{stop}}
\newcommand{\skipkw}{\kw{skip}}
\newcommand{\lenkw}{\kw{len}}
\newcommand{\rangekw}{\kw{range}}
\newcommand{\allkw}{\kw{all}}
\newcommand{\anykw}{\kw{any}}
\newcommand{\notkw}{\kw{not}}
\newcommand{\andkw}{\kw{and}}
\newcommand{\orkw}{\kw{or}}
\newcommand{\truekw}{\kw{True}}
\newcommand{\falsekw}{\kw{False}}
\newcommand{\Model}{\kw{Model}}                     %
\newcommand{\AsyncModel}{\kw{AsyncModel}}               %
\newcommand{\genfn}{\kw{generate}}                  %

\newcommand{\tyint}{\kw{int}}
\newcommand{\tybool}{\kw{bool}}
\newcommand{\tyspan}{\kw{Span}}
\newcommand{\tyhost}{\kw{host}}              %
\newcommand{\tytuple}[1]{\ensuremath{\mathsf{tuple}[#1]}}

\newcommand{\kvf}{\ensuremath{\mathit{kv}}}
\newcommand{\cachef}{\ensuremath{\mathit{cache}}}
\newcommand{\contentf}{\ensuremath{\mathsf{content}}} %
\newcommand{\prefillf}{\ensuremath{\mathit{prefill}}} %
\newcommand{\sizekv}{\ensuremath{\mathsf{size}_{\kvf}}} %
\newcommand{\erase}[1]{\ensuremath{\lfloor #1 \rfloor}} %
\newcommand{\Rset}{\ensuremath{\mathcal{R}}}          %
\newcommand{\Loc}{\ensuremath{\mathit{Loc}}}          %
\newcommand{\Seed}{\ensuremath{\mathsf{Seed}}}   %
\newcommand{\normkv}[1]{\ensuremath{\lVert #1 \rVert}}      %
\newcommand{\prefillcharge}{\ensuremath{\mathsf{prefill}}}  %
\newcommand{\decodecharge}{\ensuremath{\mathsf{decode}}}    %

\newcommand{\Tok}{\ensuremath{\Sigma}}   %
\newcommand{\Val}{\ensuremath{\mathsf{Val}}}   %
\newcommand{\RVal}{\ensuremath{\mathsf{RVal}}} %
\newcommand{\Span}{\tyspan}                    %
\newcommand{\Scope}{\kw{Scope}}                %
\newcommand{\carried}{X}                       %
\newcommand{\Var}{\ensuremath{\mathit{Var}}}   %
\newcommand{\Stmt}{\ensuremath{\mathit{Stmt}}}  %
\newcommand{\Env}{\ensuremath{\mathit{Env}}}    %
\newcommand{\Out}{\ensuremath{\mathit{Out}}}    %
\newcommand{\Obs}{\ensuremath{\mathit{Obs}}}    %

\newcommand{\bigstep}{\ensuremath{\Downarrow}}        %
\newcommand{\stepto}{\ensuremath{\rightarrow}}        %
\newcommand{\pmap}{\ensuremath{\rightharpoonup}}      %
\newcommand{\dmap}{\ensuremath{\mapsto}}              %
\newcommand{\concat}{\ensuremath{\cdot}}              %

\newcommand{\accof}[2]{\ensuremath{\mathsf{acc}(#1, #2)}}      %
\newcommand{\contribof}[2]{\ensuremath{\mathsf{contrib}(#1, #2)}} %
\newcommand{\traceof}[2]{\ensuremath{\mathsf{summary}(#1, #2)}}  %
\newcommand{\carryof}[2]{\ensuremath{\mathsf{carry}(#1, #2)}}  %
\newcommand{\eps}{\ensuremath{\varepsilon}}           %
\newcommand{\dom}{\operatorname{dom}}                 %

\newcommand{\peakkv}{\ensuremath{\mathsf{peak}}}
\newcommand{\firstprefill}{\ensuremath{\mathsf{prefill}_{\mathrm{first}}}}
\newcommand{\redprefill}{\ensuremath{\mathsf{prefill}_{\mathrm{redundant}}}}
\newcommand{\gendecodes}{\ensuremath{\mathsf{decodes}_{\mathrm{gen}}}}
\newcommand{\workm}{\ensuremath{\mathsf{work}}}
\newcommand{\latency}{\ensuremath{\mathsf{latency}}}
\newcommand{\chaindecodes}{\ensuremath{\mathsf{decodes}_{\mathrm{chain}}}}
\newcommand{\promptrounds}{\ensuremath{\mathsf{rounds}}}
\newcommand{\roundratio}{\ensuremath{\rho_{\mathrm{round}}}}
\newcommand{\prefillratio}{\ensuremath{\rho_{\mathrm{prefill}}}}

\newcommand{\peakkvhat}{\ensuremath{\overline{\mathsf{peak}}}}
\newcommand{\firstprefillhat}{\ensuremath{\overline{\mathsf{prefill}}_{\mathrm{first}}}}
\newcommand{\redprefillhat}{\ensuremath{\overline{\mathsf{prefill}}_{\mathrm{redundant}}}}
\newcommand{\gendecodeshat}{\ensuremath{\overline{\mathsf{decodes}}_{\mathrm{gen}}}}
\newcommand{\workmhat}{\ensuremath{\overline{\mathsf{work}}}}
\newcommand{\latencyhat}{\ensuremath{\overline{\mathsf{latency}}}}
\newcommand{\chaindecodeshat}{\ensuremath{\overline{\mathsf{decodes}}_{\mathrm{chain}}}}
\newcommand{\promptroundshat}{\ensuremath{\overline{\mathsf{rounds}}}}
\newcommand{\objective}{\ensuremath{\mathsf{obj}}}

\newcommand{\IRrefof}[1]{\ensuremath{\IRref(#1)}}
\newcommand{\behof}[1]{\ensuremath{\mathsf{Beh}(#1)}}
\newcommand{\sem}[1]{\ensuremath{[\![#1]\!]}}

\newcommand{\defterm}[1]{\emph{#1}}

\usepackage{mathpartir}

\usepackage{array}
\usepackage{tabularx}

\usepackage{xspace}

\usepackage[inline]{enumitem}

\usepackage{cleveref}

\crefname{theorem}{Theorem}{Theorems}
\Crefname{theorem}{Theorem}{Theorems}
\crefname{definition}{Definition}{Definitions}
\Crefname{definition}{Definition}{Definitions}
\crefname{lemma}{Lemma}{Lemmas}
\Crefname{lemma}{Lemma}{Lemmas}
\crefname{corollary}{Corollary}{Corollaries}
\Crefname{corollary}{Corollary}{Corollaries}
\crefname{conjecture}{Conjecture}{Conjectures}
\Crefname{conjecture}{Conjecture}{Conjectures}
\AtEndPreamble{%
  \theoremstyle{acmplain}%
  \newtheorem{axiom}[theorem]{Axiom}%
}
\crefname{axiom}{Axiom}{Axioms}
\Crefname{axiom}{Axiom}{Axioms}

\usepackage{tikz}
\usetikzlibrary{arrows.meta, fit, backgrounds, calc}

\definecolor{reprgreen}{HTML}{2A8247}
\definecolor{anablue}{HTML}{0000FF}
\definecolor{optpink}{HTML}{FF00FF}

\usepackage{listings}

\lstdefinelanguage{spanpython}{
	morekeywords={and,as,assert,async,await,break,class,continue,def,del,elif,
		else,except,False,finally,for,from,global,if,import,in,is,lambda,None,
		nonlocal,not,or,pass,raise,return,True,try,while,with,yield,Model},
	morekeywords=[2]{abs,all,any,bin,bool,bytearray,bytes,callable,chr,
		classmethod,compile,complex,delattr,dict,dir,divmod,enumerate,eval,
		filter,float,format,frozenset,getattr,globals,hasattr,hash,help,hex,id,
		input,int,isinstance,issubclass,iter,len,list,locals,map,max,memoryview,
		min,next,object,oct,open,ord,pow,print,property,range,repr,reversed,
		round,set,setattr,slice,sorted,staticmethod,str,sum,super,tuple,type,
		vars,zip},
	sensitive=true,
	morecomment=[l]\#,
	moredelim=**[s][\color{reprgreen}]{"}{"},
	moredelim=**[s][\color{black}]{\{}{\}},
}
\lstdefinelanguage{spanir}{
	morekeywords={def,for,in,if,not,else},
	morekeywords=[2]{range,len,tuple},
	sensitive=true,
	morecomment=[l]\#,
	moredelim=**[s][\color{reprgreen}]{"}{"},
	moredelim=**[s][\color{black}]{\{}{\}},
}

\lstdefinestyle{spanpy}{
	language=spanpython,
	basicstyle=\ttfamily\footnotesize,
	keywordstyle=\bfseries,
	commentstyle=\color{gray},
	showstringspaces=false,
	columns=fullflexible,
	keepspaces=true,
	breaklines=true,
	breakatwhitespace=true,
	tabsize=4,
	aboveskip=0.6em,
	belowskip=0.2em,
	literate={∪}{{$\cup$}}1,
}
\usepackage{subcaption}

\newcommand{\ExternalPrograms}{forty-six}
\newcommand{\ExternalProgramsCap}{Forty-six}
\newcommand{\ExternalProgramsNum}{46}
\newcommand{\ExternalLowering}{forty-six}
\newcommand{\ExternalLoweringCap}{Forty-six}
\newcommand{\ExternalLoweringNum}{46}
\newcommand{\ExternalRecognized}{thirty-five}
\newcommand{\ExternalRecognizedCap}{Thirty-five}
\newcommand{\ExternalRecognizedNum}{35}
\newcommand{\ExternalRunMeasured}{forty-six}
\newcommand{\ExternalRunMeasuredCap}{Forty-six}
\newcommand{\ExternalRunMeasuredNum}{46}
\newcommand{\ExternalBoundSymbolic}{thirteen}
\newcommand{\ExternalBoundSymbolicCap}{Thirteen}
\newcommand{\ExternalBoundSymbolicNum}{13}
\newcommand{\ExternalRestructured}{forty-one}
\newcommand{\ExternalRestructuredCap}{Forty-one}
\newcommand{\ExternalRestructuredNum}{41}
\newcommand{\HeldOut}{five}
\newcommand{\HeldOutCap}{Five}
\newcommand{\HeldOutNum}{5}
\newcommand{\SubstrateRows}{one hundred eleven}
\newcommand{\SubstrateRowsCap}{One hundred eleven}
\newcommand{\SubstrateRowsNum}{111}
\newcommand{\SubstratePositive}{one hundred nine}
\newcommand{\SubstratePositiveCap}{One hundred nine}
\newcommand{\SubstratePositiveNum}{109}
\newcommand{\SubstrateNone}{zero}
\newcommand{\SubstrateNoneCap}{Zero}
\newcommand{\SubstrateNoneNum}{0}
\newcommand{\SubstrateHigher}{two}
\newcommand{\SubstrateHigherCap}{Two}
\newcommand{\SubstrateHigherNum}{2}
\newcommand{\SubstrateTimeRows}{one hundred eleven}
\newcommand{\SubstrateTimeRowsCap}{One hundred eleven}
\newcommand{\SubstrateTimeRowsNum}{111}
\newcommand{\SubstrateTimeLower}{twenty-nine}
\newcommand{\SubstrateTimeLowerCap}{Twenty-nine}
\newcommand{\SubstrateTimeLowerNum}{29}
\newcommand{\SubstrateTimeHigher}{eighty-two}
\newcommand{\SubstrateTimeHigherCap}{Eighty-two}
\newcommand{\SubstrateTimeHigherNum}{82}
\newcommand{\SuitePeakReduced}{fifty-seven}
\newcommand{\SuitePeakReducedCap}{Fifty-seven}
\newcommand{\SuitePeakReducedNum}{57}
\newcommand{\SuiteWorkReduced}{sixteen}
\newcommand{\SuiteWorkReducedCap}{Sixteen}
\newcommand{\SuiteWorkReducedNum}{16}
\newcommand{\SuiteReducingPercent}{sixty}
\newcommand{\SuiteReducingPercentCap}{Sixty}
\newcommand{\SuiteReducingPercentNum}{60}
\newcommand{\SuitePeakMedianReduction}{thirty-six}
\newcommand{\SuitePeakMedianReductionCap}{Thirty-six}
\newcommand{\SuitePeakMedianReductionNum}{36}
\newcommand{\SuiteWorkMedianReduction}{fourteen}
\newcommand{\SuiteWorkMedianReductionCap}{Fourteen}
\newcommand{\SuiteWorkMedianReductionNum}{14}
\newcommand{\SuitePeakReductionQOne}{thirteen}
\newcommand{\SuitePeakReductionQOneCap}{Thirteen}
\newcommand{\SuitePeakReductionQOneNum}{13}
\newcommand{\SuitePeakReductionQThree}{sixty-four}
\newcommand{\SuitePeakReductionQThreeCap}{Sixty-four}
\newcommand{\SuitePeakReductionQThreeNum}{64}
\newcommand{\SuiteWorkReductionQOne}{eight}
\newcommand{\SuiteWorkReductionQOneCap}{Eight}
\newcommand{\SuiteWorkReductionQOneNum}{8}
\newcommand{\SuiteWorkReductionQThree}{twenty-six}
\newcommand{\SuiteWorkReductionQThreeCap}{Twenty-six}
\newcommand{\SuiteWorkReductionQThreeNum}{26}
\newcommand{\ExternalPeakLower}{twenty-one}
\newcommand{\ExternalPeakLowerCap}{Twenty-one}
\newcommand{\ExternalPeakLowerNum}{21}
\newcommand{\ExternalPeakEqual}{five}
\newcommand{\ExternalPeakEqualCap}{Five}
\newcommand{\ExternalPeakEqualNum}{5}
\newcommand{\ExternalPeakHigher}{twenty}
\newcommand{\ExternalPeakHigherCap}{Twenty}
\newcommand{\ExternalPeakHigherNum}{20}
\newcommand{\ExternalWorkLower}{seven}
\newcommand{\ExternalWorkLowerCap}{Seven}
\newcommand{\ExternalWorkLowerNum}{7}
\newcommand{\ExternalWorkEqual}{five}
\newcommand{\ExternalWorkEqualCap}{Five}
\newcommand{\ExternalWorkEqualNum}{5}
\newcommand{\ExternalWorkHigher}{thirty-four}
\newcommand{\ExternalWorkHigherCap}{Thirty-four}
\newcommand{\ExternalWorkHigherNum}{34}
\newcommand{\OriginDspyPrograms}{seven}
\newcommand{\OriginDspyProgramsCap}{Seven}
\newcommand{\OriginDspyProgramsNum}{7}
\newcommand{\OriginFastchatPrograms}{eight}
\newcommand{\OriginFastchatProgramsCap}{Eight}
\newcommand{\OriginFastchatProgramsNum}{8}
\newcommand{\OriginLibraryPrograms}{eighteen}
\newcommand{\OriginLibraryProgramsCap}{Eighteen}
\newcommand{\OriginLibraryProgramsNum}{18}
\newcommand{\OriginMelleaPrograms}{thirty-nine}
\newcommand{\OriginMelleaProgramsCap}{Thirty-nine}
\newcommand{\OriginMelleaProgramsNum}{39}
\newcommand{\OriginParrotPrograms}{ten}
\newcommand{\OriginParrotProgramsCap}{Ten}
\newcommand{\OriginParrotProgramsNum}{10}
\newcommand{\OriginSglangPrograms}{twenty-nine}
\newcommand{\OriginSglangProgramsCap}{Twenty-nine}
\newcommand{\OriginSglangProgramsNum}{29}
\newcommand{\OriginDspyProgramsDrawn}{seven}
\newcommand{\OriginDspyProgramsDrawnCap}{Seven}
\newcommand{\OriginDspyProgramsDrawnNum}{7}
\newcommand{\OriginFastchatProgramsDrawn}{eight}
\newcommand{\OriginFastchatProgramsDrawnCap}{Eight}
\newcommand{\OriginFastchatProgramsDrawnNum}{8}
\newcommand{\OriginLibraryProgramsDrawn}{eighteen}
\newcommand{\OriginLibraryProgramsDrawnCap}{Eighteen}
\newcommand{\OriginLibraryProgramsDrawnNum}{18}
\newcommand{\OriginMelleaProgramsDrawn}{thirty-nine}
\newcommand{\OriginMelleaProgramsDrawnCap}{Thirty-nine}
\newcommand{\OriginMelleaProgramsDrawnNum}{39}
\newcommand{\OriginParrotProgramsDrawn}{ten}
\newcommand{\OriginParrotProgramsDrawnCap}{Ten}
\newcommand{\OriginParrotProgramsDrawnNum}{10}
\newcommand{\OriginSglangProgramsDrawn}{twenty-nine}
\newcommand{\OriginSglangProgramsDrawnCap}{Twenty-nine}
\newcommand{\OriginSglangProgramsDrawnNum}{29}
\newcommand{\CorpusPrograms}{one hundred eleven}
\newcommand{\CorpusProgramsCap}{One hundred eleven}
\newcommand{\CorpusProgramsNum}{111}
\newcommand{\DrawnPrograms}{one hundred eleven}
\newcommand{\DrawnProgramsCap}{One hundred eleven}
\newcommand{\DrawnProgramsNum}{111}
\newcommand{\UndrawnPrograms}{zero}
\newcommand{\UndrawnProgramsCap}{Zero}
\newcommand{\UndrawnProgramsNum}{0}
\newcommand{\UndrawnReason}[1]{\csname UndrawnReason #1\endcsname}
\newcommand{\UndrawnProgramList}{}
\newcommand{\SoundnessAboveBound}{zero}
\newcommand{\SoundnessAboveBoundCap}{Zero}
\newcommand{\SoundnessAboveBoundNum}{0}
\newcommand{\SoundnessDefinitePrograms}{seventy-three}
\newcommand{\SoundnessDefiniteProgramsCap}{Seventy-three}
\newcommand{\SoundnessDefiniteProgramsNum}{73}
\newcommand{\SoundnessSymbolicPrograms}{forty-six}
\newcommand{\SoundnessSymbolicProgramsCap}{Forty-six}
\newcommand{\SoundnessSymbolicProgramsNum}{46}
\newcommand{\LibraryReprefilling}{zero}
\newcommand{\LibraryReprefillingCap}{Zero}
\newcommand{\LibraryReprefillingNum}{0}
\newcommand{\SoundnessRunsNum}{328}
\newcommand{\UnreadSymbols}[1]{\csname UnreadSymbols #1\endcsname}
\expandafter\newcommand\csname UnreadSymbols abinary@vote3\endcsname{1}
\expandafter\newcommand\csname UnreadSymbols acluster@default-small\endcsname{3}
\expandafter\newcommand\csname UnreadSymbols aeq@vote3\endcsname{1}
\expandafter\newcommand\csname UnreadSymbols afilter@n4-vote3\endcsname{1}
\expandafter\newcommand\csname UnreadSymbols afind@default-small\endcsname{1}
\expandafter\newcommand\csname UnreadSymbols age@vote3\endcsname{1}
\expandafter\newcommand\csname UnreadSymbols agt@vote3\endcsname{1}
\expandafter\newcommand\csname UnreadSymbols amap@default-small\endcsname{1}
\expandafter\newcommand\csname UnreadSymbols amax@default-small\endcsname{2}
\expandafter\newcommand\csname UnreadSymbols amedian@default-small\endcsname{2}
\expandafter\newcommand\csname UnreadSymbols amerge@default-small\endcsname{2}
\expandafter\newcommand\csname UnreadSymbols apareto@default-small\endcsname{3}
\expandafter\newcommand\csname UnreadSymbols asort@default-small\endcsname{1}
\expandafter\newcommand\csname UnreadSymbols aternary@vote3\endcsname{1}
\expandafter\newcommand\csname UnreadSymbols atriplet@default-small\endcsname{1}
\expandafter\newcommand\csname UnreadSymbols baleen\endcsname{1}
\expandafter\newcommand\csname UnreadSymbols chain_summarization\endcsname{1}
\expandafter\newcommand\csname UnreadSymbols hop\endcsname{1}
\expandafter\newcommand\csname UnreadSymbols line_retrieval\endcsname{1}
\expandafter\newcommand\csname UnreadSymbols llm_judge\endcsname{3}
\expandafter\newcommand\csname UnreadSymbols mellea_context_contexts_with_sampling\endcsname{1}
\expandafter\newcommand\csname UnreadSymbols mellea_generative_stubs_generate_with_context\endcsname{1}
\expandafter\newcommand\csname UnreadSymbols mellea_generative_stubs_generative_gsm8k\endcsname{1}
\expandafter\newcommand\csname UnreadSymbols mellea_generative_stubs_generative_stubs_with_requirements\endcsname{4}
\expandafter\newcommand\csname UnreadSymbols mellea_generative_stubs_investment_advice\endcsname{1}
\expandafter\newcommand\csname UnreadSymbols mellea_instruct_validate_repair_101_email_with_validate\endcsname{1}
\expandafter\newcommand\csname UnreadSymbols mellea_instruct_validate_repair_multiturn_strategy_example\endcsname{1}
\expandafter\newcommand\csname UnreadSymbols mellea_instruct_validate_repair_qiskit_code_validation_qiskit_code_validation\endcsname{1}
\expandafter\newcommand\csname UnreadSymbols mellea_m_decompose_m_decomp_result\endcsname{6}
\expandafter\newcommand\csname UnreadSymbols mellea_mini_researcher_researcher\endcsname{1}
\expandafter\newcommand\csname UnreadSymbols mellea_rag_simple_rag_with_filter\endcsname{1}
\expandafter\newcommand\csname UnreadSymbols mellea_requirements_code_generation_and_execution\endcsname{1}
\expandafter\newcommand\csname UnreadSymbols mellea_requirements_code_generation_and_execution_bash\endcsname{3}
\expandafter\newcommand\csname UnreadSymbols mellea_sampling_python_code_generation_preset\endcsname{3}
\expandafter\newcommand\csname UnreadSymbols mellea_sampling_python_plotting_preset\endcsname{5}
\expandafter\newcommand\csname UnreadSymbols mellea_sofai_sofai_graph_coloring\endcsname{1}
\expandafter\newcommand\csname UnreadSymbols mellea_structured_output_minimal\endcsname{1}
\expandafter\newcommand\csname UnreadSymbols mellea_tutorial_instruct_validate_repair\endcsname{1}
\expandafter\newcommand\csname UnreadSymbols multi_chain_reasoning\endcsname{2}
\expandafter\newcommand\csname UnreadSymbols multi_document_qa\endcsname{1}
\expandafter\newcommand\csname UnreadSymbols multi_turn_chat\endcsname{1}
\expandafter\newcommand\csname UnreadSymbols researchhop\endcsname{1}
\expandafter\newcommand\csname UnreadSymbols summarization_map_reduce\endcsname{1}
\expandafter\newcommand\csname UnreadSymbols tip_suggestion_benchmark\endcsname{1}
\expandafter\newcommand\csname UnreadSymbols tree_of_thought\endcsname{4}
\expandafter\newcommand\csname UnreadSymbols tree_of_thought_deep\endcsname{4}
\newcommand{\BatchN}[1]{\csname BatchN #1\endcsname}
\newcommand{\BatchScope}[1]{\csname BatchScope #1\endcsname}
\expandafter\newcommand\csname BatchN boolq\endcsname{5}
\expandafter\newcommand\csname BatchScope boolq\endcsname{one from each of five strata of its 3\,270}
\expandafter\newcommand\csname BatchN ceval\endcsname{5}
\expandafter\newcommand\csname BatchScope ceval\endcsname{one from each of five strata of its 1\,346}
\expandafter\newcommand\csname BatchN gsm8k\endcsname{5}
\expandafter\newcommand\csname BatchScope gsm8k\endcsname{one from each of five strata of its 1\,319}
\expandafter\newcommand\csname BatchN hellaswag\endcsname{5}
\expandafter\newcommand\csname BatchScope hellaswag\endcsname{one from each of five strata of its 10\,042}
\expandafter\newcommand\csname BatchN mmlu\endcsname{5}
\expandafter\newcommand\csname BatchScope mmlu\endcsname{one from each of five strata of its 14\,042}
\newcommand{\HeadlinePeakMedian}{0.99}
\newcommand{\HeadlinePeakQOne}{0.64}
\newcommand{\HeadlinePeakQThree}{1.01}
\newcommand{\HeadlinePrefillMedian}{1.51}
\newcommand{\HeadlinePrefillQOne}{1.02}
\newcommand{\HeadlinePrefillQThree}{2.47}
\newcommand{\HeadlinePrefillTokensMedian}{0.93}
\newcommand{\HeadlinePrefillTokensQOne}{0.68}
\newcommand{\HeadlinePrefillTokensQThree}{0.97}
\newcommand{\HeadlineWallMedian}{1.11}
\newcommand{\HeadlineWallQOne}{1.00}
\newcommand{\HeadlineWallQThree}{1.74}
\newcommand{\JudgeHits}[1]{\csname JudgeHits #1\endcsname}
\newcommand{\JudgePairs}[1]{\csname JudgePairs #1\endcsname}
\newcommand{\JudgeHitRate}[1]{\csname JudgeHitRate #1\endcsname}
\expandafter\newcommand\csname JudgeHits all\endcsname{761}
\expandafter\newcommand\csname JudgePairs all\endcsname{776}
\expandafter\newcommand\csname JudgeHitRate all\endcsname{0.981}
\expandafter\newcommand\csname JudgeHits block_attention\endcsname{253}
\expandafter\newcommand\csname JudgePairs block_attention\endcsname{259}
\expandafter\newcommand\csname JudgeHitRate block_attention\endcsname{0.977}
\expandafter\newcommand\csname JudgeHits epic\endcsname{256}
\expandafter\newcommand\csname JudgePairs epic\endcsname{259}
\expandafter\newcommand\csname JudgeHitRate epic\endcsname{0.988}
\expandafter\newcommand\csname JudgeHits kvlink\endcsname{252}
\expandafter\newcommand\csname JudgePairs kvlink\endcsname{258}
\expandafter\newcommand\csname JudgeHitRate kvlink\endcsname{0.977}
\newcommand{\JudgeGateThreshold}{0.95}
\newcommand{\JudgeGateMinWords}{3}
\newcommand{\RaisedRepeatRows}{six}
\newcommand{\RaisedRepeatRowsCap}{Six}
\newcommand{\RaisedRepeatRowsNum}{6}

\newcommand{\VerbAlgPrograms}{\OriginLibraryPrograms}
\newcommand{\PortingInsertedMedian}{fourteen}
\newcommand{\PortingInsertedMedianCap}{Fourteen}
\newcommand{\PortingInsertedMedianNum}{14}
\newcommand{\PortingInsertedCodeMedian}{twelve}
\newcommand{\PortingInsertedCodeMedianCap}{Twelve}
\newcommand{\PortingInsertedCodeMedianNum}{12}
\newcommand{\PortingDroppedMedian}{eleven}
\newcommand{\PortingDroppedMedianCap}{Eleven}
\newcommand{\PortingDroppedMedianNum}{11}
\newcommand{\PortingUpstreamMedian}{eighteen}
\newcommand{\PortingUpstreamMedianCap}{Eighteen}
\newcommand{\PortingUpstreamMedianNum}{18}
\newcommand{\PortingInsertedPercentMedian}{seventy}
\newcommand{\PortingInsertedPercentMedianCap}{Seventy}
\newcommand{\PortingInsertedPercentMedianNum}{70}

\newcommand{\PortingAnnotationProgramsNum}{46}
\newcommand{\PortingAnnotationMeanNum}{2.6}
\newcommand{\PortingAnnotationQuartileLowNum}{2}
\newcommand{\PortingAnnotationQuartileHighNum}{3}
\newcommand{\PortingAnnotationUpstreamMeanNum}{25.5}

\newcommand{\FigureMemoryPrograms}{one hundred eleven}
\newcommand{\FigureMemoryProgramsCap}{One hundred eleven}
\newcommand{\FigureMemoryProgramsNum}{111}
\newcommand{\FigureMemoryLower}{sixty}
\newcommand{\FigureMemoryLowerCap}{Sixty}
\newcommand{\FigureMemoryLowerNum}{60}
\newcommand{\FigureWallPrograms}{one hundred eleven}
\newcommand{\FigureWallProgramsCap}{One hundred eleven}
\newcommand{\FigureWallProgramsNum}{111}
\newcommand{\FigureWallLower}{thirty-seven}
\newcommand{\FigureWallLowerCap}{Thirty-seven}
\newcommand{\FigureWallLowerNum}{37}
\newcommand{\FigureAnyPrograms}{one hundred eleven}
\newcommand{\FigureAnyProgramsCap}{One hundred eleven}
\newcommand{\FigureAnyProgramsNum}{111}
\newcommand{\FigureAnyLower}{seventy-nine}
\newcommand{\FigureAnyLowerCap}{Seventy-nine}
\newcommand{\FigureAnyLowerNum}{79}
\newcommand{\FigureMemoryLowerPercentNum}{54}
\newcommand{\FigureMemoryMeanReductionNum}{37}
\newcommand{\FigureWallLowerPercentNum}{33}
\newcommand{\FigureWallMeanReductionNum}{19}
\newcommand{\FigureAnyLowerPercentNum}{71}
\newcommand{\FigureMemoryMaxFactor}{12.6}
\newcommand{\FigureWallMaxFactor}{5.2}
\newcommand{\FigureMemoryExceedPercentNum}{42}
\newcommand{\FigureMemoryMedianReductionNum}{37}
\newcommand{\FigureMemoryReductionQOneNum}{11}
\newcommand{\FigureMemoryReductionQThreeNum}{57}
\newcommand{\FigureWallMedianReductionNum}{10}
\newcommand{\FigureWallReductionQOneNum}{1}
\newcommand{\FigureWallReductionQThreeNum}{29}
\newcommand{\FigureMemoryMedianExcessNum}{1}
\newcommand{\FigureMemoryExcessQOneNum}{0}
\newcommand{\FigureMemoryExcessQThreeNum}{6}
\newcommand{\FigureWallMedianExcessNum}{13}
\newcommand{\FigureWallExcessQOneNum}{4}
\newcommand{\FigureWallExcessQThreeNum}{29}
\newcommand{\FigureSingleCall}{twenty-seven}
\newcommand{\FigureSingleCallCap}{Twenty-seven}
\newcommand{\FigureSingleCallNum}{27}
\newcommand{\FigureSingleCallMemoryLow}{0.86}
\newcommand{\FigureSingleCallMemoryHigh}{1.00}
\newcommand{\FigureSingleCallTimeLow}{0.96}
\newcommand{\FigureSingleCallTimeHigh}{1.00}

\newcommand{\IdealMemoryPrograms}{one hundred eleven}
\newcommand{\IdealMemoryProgramsCap}{One hundred eleven}
\newcommand{\IdealMemoryProgramsNum}{111}
\newcommand{\IdealMemoryLower}{seventy-five}
\newcommand{\IdealMemoryLowerCap}{Seventy-five}
\newcommand{\IdealMemoryLowerNum}{75}
\newcommand{\IdealTimePrograms}{one hundred eleven}
\newcommand{\IdealTimeProgramsCap}{One hundred eleven}
\newcommand{\IdealTimeProgramsNum}{111}
\newcommand{\IdealTimeLower}{one hundred eleven}
\newcommand{\IdealTimeLowerCap}{One hundred eleven}
\newcommand{\IdealTimeLowerNum}{111}
\newcommand{\IdealAnyPrograms}{one hundred eleven}
\newcommand{\IdealAnyProgramsCap}{One hundred eleven}
\newcommand{\IdealAnyProgramsNum}{111}
\newcommand{\IdealAnyLower}{one hundred eleven}
\newcommand{\IdealAnyLowerCap}{One hundred eleven}
\newcommand{\IdealAnyLowerNum}{111}
\newcommand{\IdealMemoryAboveOne}{thirty-two}
\newcommand{\IdealMemoryAboveOneCap}{Thirty-two}
\newcommand{\IdealMemoryAboveOneNum}{32}
\newcommand{\IdealTimeAboveOne}{zero}
\newcommand{\IdealTimeAboveOneCap}{Zero}
\newcommand{\IdealTimeAboveOneNum}{0}
\newcommand{\IdealMemoryLowerPercentNum}{68}
\newcommand{\IdealMemoryMeanReductionNum}{29}
\newcommand{\IdealTimeLowerPercentNum}{100}
\newcommand{\IdealTimeMeanReductionNum}{13}
\newcommand{\IdealAnyLowerPercentNum}{100}
\newcommand{\IdealMemoryMaxFactor}{12.0}
\newcommand{\IdealTimeMaxFactor}{3.6}

\newcommand{\FigureMemoryNoRewritesCorpusReductionNum}{27}
\newcommand{\FigureMemoryNoRewritesLowerPercentNum}{50}
\newcommand{\FigureMemoryNoRewritesLoweredReductionNum}{48}
\newcommand{\FigureMemoryCorpusReductionNum}{26}
\newcommand{\FigureMemoryLoweredReductionNum}{45}
\newcommand{\IdealMemoryNoRewritesCorpusReductionNum}{20}
\newcommand{\IdealMemoryNoRewritesLowerPercentNum}{42}
\newcommand{\IdealMemoryNoRewritesLoweredReductionNum}{42}
\newcommand{\IdealMemoryCorpusReductionNum}{29}
\newcommand{\IdealMemoryLoweredReductionNum}{39}
\newcommand{\IdealTimeNoRewritesCorpusReductionNum}{6}
\newcommand{\IdealTimeNoRewritesLowerPercentNum}{12}
\newcommand{\IdealTimeNoRewritesLoweredReductionNum}{42}
\newcommand{\IdealTimeCorpusReductionNum}{10}
\newcommand{\IdealTimeLoweredReductionNum}{22}
\newcommand{\FigureSingleCallPercentNum}{24}
\newcommand{\FigureWallNoRewritesCorpusRatio}{0.96}
\newcommand{\FigureWallMemoryObjectiveNoRewritesCorpusRatio}{1.25}
\newcommand{\FigureWallCorpusRatio}{1.08}
\newcommand{\FigureWallExceedPercentNum}{67}
\newcommand{\FigureWallExceededOverheadNum}{29}
\newcommand{\SpanLMVerbosityRatio}{1.01}
\newcommand{\SpanLMVerbosityRatioFastChat}{2.12}
\newcommand{\maxIncreasedGenerationLength}{209}
\newcommand{\SpanLMVerbosityRatioFastChatFixed}{0.99}
\newcommand{\JudgeBackbone}{Qwen3-32B}
\newcommand{\JudgeComparisonsNum}{1936}
\newcommand{\JudgePreservedPercentNum}{98}
\newcommand{\JudgeModelAskedNum}{567}
\newcommand{\JudgeModelPreservedPercentNum}{94}
\newcommand{\RuntimeBlockAttentionMemoryNoRewritesRatio}{0.72}
\newcommand{\RuntimeEpicMemoryNoRewritesRatio}{0.73}
\newcommand{\RuntimeKvlinkMemoryNoRewritesRatio}{0.69}
\newcommand{\RuntimeBlockAttentionWallMemoryObjectiveNoRewritesRatio}{1.22}
\newcommand{\RuntimeEpicWallMemoryObjectiveNoRewritesRatio}{1.30}
\newcommand{\RuntimeKvlinkWallMemoryObjectiveNoRewritesRatio}{1.17}
\newcommand{\RuntimeBlockAttentionWallNoRewritesRatio}{0.95}
\newcommand{\RuntimeEpicWallNoRewritesRatio}{0.94}
\newcommand{\RuntimeKvlinkWallNoRewritesRatio}{0.97}
\newcommand{\RuntimeBlockAttentionMemoryRatio}{0.74}
\newcommand{\RuntimeEpicMemoryRatio}{0.73}
\newcommand{\RuntimeKvlinkMemoryRatio}{0.73}
\newcommand{\RuntimeBlockAttentionWallRatio}{1.07}
\newcommand{\RuntimeEpicWallRatio}{1.01}
\newcommand{\RuntimeKvlinkWallRatio}{1.16}
\newcommand{\RuntimeBlockAttentionProgramsNum}{111}
\newcommand{\RuntimeEpicProgramsNum}{111}
\newcommand{\RuntimeKvlinkProgramsNum}{110}
\newcommand{\CompileMedianSecondsNum}{100}
\newcommand{\CompilePercentileSecondsNum}{591}
\newcommand{\CompilePercentileNum}{95}
\newcommand{\CompilePoolProcessesNum}{256}

\newcommand{\LibraryEntries}{eighteen}
\newcommand{\LibraryEntriesCap}{Eighteen}
\newcommand{\LibraryEntriesNum}{18}
\newcommand{\LibraryMeasured}{eighteen}
\newcommand{\LibraryMeasuredCap}{Eighteen}
\newcommand{\LibraryMeasuredNum}{18}
\newcommand{\LibraryUnmeasured}{zero}
\newcommand{\LibraryUnmeasuredCap}{Zero}
\newcommand{\LibraryUnmeasuredNum}{0}
\newcommand{\LibraryReduces}{eighteen}
\newcommand{\LibraryReducesCap}{Eighteen}
\newcommand{\LibraryReducesNum}{18}
\newcommand{\LibraryReducesTrade}{eighteen}
\newcommand{\LibraryReducesTradeCap}{Eighteen}
\newcommand{\LibraryReducesTradeNum}{18}
\newcommand{\LibraryMatches}{zero}
\newcommand{\LibraryMatchesCap}{Zero}
\newcommand{\LibraryMatchesNum}{0}
\newcommand{\LibraryRegresses}{zero}
\newcommand{\LibraryRegressesCap}{Zero}
\newcommand{\LibraryRegressesNum}{0}
\newcommand{\LibraryPreserved}{seventeen}
\newcommand{\LibraryPreservedCap}{Seventeen}
\newcommand{\LibraryPreservedNum}{17}
\newcommand{\LibraryIsolationFalls}{eighteen}
\newcommand{\LibraryIsolationFallsCap}{Eighteen}
\newcommand{\LibraryIsolationFallsNum}{18}
\newcommand{\LibraryIsolationRises}{zero}
\newcommand{\LibraryIsolationRisesCap}{Zero}
\newcommand{\LibraryIsolationRisesNum}{0}
\newcommand{\LibraryIsolationEqual}{zero}
\newcommand{\LibraryIsolationEqualCap}{Zero}
\newcommand{\LibraryIsolationEqualNum}{0}
\newcommand{\LibraryUnread}{fifteen}
\newcommand{\LibraryUnreadCap}{Fifteen}
\newcommand{\LibraryUnreadNum}{15}
\newcommand{\LibraryUnreadReduces}{fifteen}
\newcommand{\LibraryUnreadReducesCap}{Fifteen}
\newcommand{\LibraryUnreadReducesNum}{15}
\newcommand{\LibrarySeriesTiers}{three}
\newcommand{\LibrarySeriesTiersCap}{Three}
\newcommand{\LibrarySeriesTiersNum}{3}
\newcommand{\LibrarySeriesPatches}{forty-three}
\newcommand{\LibrarySeriesPatchesCap}{Forty-three}
\newcommand{\LibrarySeriesPatchesNum}{43}
\newcommand{\LibraryFixesPatches}{seventeen}
\newcommand{\LibraryFixesPatchesCap}{Seventeen}
\newcommand{\LibraryFixesPatchesNum}{17}
\newcommand{\LibraryTypeAnnotations}{nineteen}
\newcommand{\LibraryTypeAnnotationsCap}{Nineteen}
\newcommand{\LibraryTypeAnnotationsNum}{19}
\newcommand{\LibraryShapeDeclarations}{seven}
\newcommand{\LibraryShapeDeclarationsCap}{Seven}
\newcommand{\LibraryShapeDeclarationsNum}{7}
\newcommand{\LibraryFixesWitnessed}{seventeen}
\newcommand{\LibraryFixesWitnessedCap}{Seventeen}
\newcommand{\LibraryFixesWitnessedNum}{17}
\newcommand{\LibraryIsolationMaxFactor}{3.3}

\newcommand{\DepthPrograms}{fourteen}
\newcommand{\DepthProgramsCap}{Fourteen}
\newcommand{\DepthProgramsNum}{14}
\newcommand{\DepthTwoEnded}{eight}
\newcommand{\DepthTwoEndedCap}{Eight}
\newcommand{\DepthTwoEndedNum}{8}
\newcommand{\DepthAnalysisBoundedLowerPeak}{eleven}
\newcommand{\DepthAnalysisBoundedLowerPeakCap}{Eleven}
\newcommand{\DepthAnalysisBoundedLowerPeakNum}{11}
\newcommand{\DepthAnalysisBoundedPaysReprefill}{nine}
\newcommand{\DepthAnalysisBoundedPaysReprefillCap}{Nine}
\newcommand{\DepthAnalysisBoundedPaysReprefillNum}{9}
\newcommand{\DepthAnalysisUnboundedLowerPeak}{eight}
\newcommand{\DepthAnalysisUnboundedLowerPeakCap}{Eight}
\newcommand{\DepthAnalysisUnboundedLowerPeakNum}{8}
\newcommand{\DepthAnalysisUnboundedPaysReprefill}{four}
\newcommand{\DepthAnalysisUnboundedPaysReprefillCap}{Four}
\newcommand{\DepthAnalysisUnboundedPaysReprefillNum}{4}
\newcommand{\DepthAnalysisUnboundedUnchanged}{two}
\newcommand{\DepthAnalysisUnboundedUnchangedCap}{Two}
\newcommand{\DepthAnalysisUnboundedUnchangedNum}{2}
\newcommand{\DepthMeasured}{four}
\newcommand{\DepthMeasuredCap}{Four}
\newcommand{\DepthMeasuredNum}{4}
\newcommand{\DepthBoundedLowerPeak}{four}
\newcommand{\DepthBoundedLowerPeakCap}{Four}
\newcommand{\DepthBoundedLowerPeakNum}{4}
\newcommand{\DepthBoundedPaysReprefill}{four}
\newcommand{\DepthBoundedPaysReprefillCap}{Four}
\newcommand{\DepthBoundedPaysReprefillNum}{4}
\newcommand{\DepthUnboundedLowerPeak}{four}
\newcommand{\DepthUnboundedLowerPeakCap}{Four}
\newcommand{\DepthUnboundedLowerPeakNum}{4}
\newcommand{\DepthUnboundedPaysReprefill}{zero}
\newcommand{\DepthUnboundedPaysReprefillCap}{Zero}
\newcommand{\DepthUnboundedPaysReprefillNum}{0}
\newcommand{\DepthUnboundedUnchanged}{zero}
\newcommand{\DepthUnboundedUnchangedCap}{Zero}
\newcommand{\DepthUnboundedUnchangedNum}{0}
\newcommand{\DepthEnds}{eight}
\newcommand{\DepthEndsCap}{Eight}
\newcommand{\DepthEndsNum}{8}
\newcommand{\DepthOutputsIdentical}{zero}
\newcommand{\DepthOutputsIdenticalCap}{Zero}
\newcommand{\DepthOutputsIdenticalNum}{0}
\newcommand{\DepthAnalysisMaxPeakRatio}{4.5}
\newcommand{\DepthMaxPeakRatio}{20.6}

\newcommand{\RankWrittenMeasuredPeak}{1641}
\newcommand{\RankLeastPrefillMeasuredPeak}{398}
\newcommand{\RankLeastPeakMeasuredPeak}{337}
\newcommand{\RankLeastPeakMeasuredReprefill}{1516}
\newcommand{\RankLeastPrefillPercentNum}{76}
\newcommand{\RankLeastPeakPercentNum}{79}

\newcommand{\ResultsLegendSwatch}[2]{%
	\hspace{0.7em}\textcolor{#1}{\rule[0.18ex]{1.1em}{0.5ex}}\hspace{0.4em}#2%
}
\newcommand{\ResultsLegendMark}[1]{%
	\hspace{0.7em}\rule[0.42ex]{1.1em}{0.1ex}\hspace{0.4em}#1%
}
\definecolor{suiteDSPy}{HTML}{2A78D6}
\newcommand{\SuiteDSPy}{DSPy}
\definecolor{suiteParrot}{HTML}{EB6834}
\newcommand{\SuiteParrot}{Parrot}
\definecolor{suiteSGLang}{HTML}{1BAF7A}
\newcommand{\SuiteSGLang}{SGLang}
\definecolor{suiteVerbAlg}{HTML}{EDA100}
\newcommand{\SuiteVerbAlg}{VerbAlg}
\definecolor{suiteFastChat}{HTML}{E87BA4}
\newcommand{\SuiteFastChat}{FastChat}
\definecolor{suiteMelleaexamples}{HTML}{008300}
\newcommand{\SuiteMelleaexamples}{Mellea examples}
\newcommand{\ResultsMarkLabel}{No rewrites}
\newcommand{\ResultsLegendRow}{%
  \ResultsLegendSwatch{suiteDSPy}{\SuiteDSPy}%
  \ResultsLegendSwatch{suiteParrot}{\SuiteParrot}%
  \ResultsLegendSwatch{suiteSGLang}{\SuiteSGLang}%
  \ResultsLegendSwatch{suiteVerbAlg}{\SuiteVerbAlg}%
  \ResultsLegendSwatch{suiteFastChat}{\SuiteFastChat}%
  \ResultsLegendSwatch{suiteMelleaexamples}{\SuiteMelleaexamples}%
  \ResultsLegendMark{\ResultsMarkLabel}%
}

\buildsupplement

\begin{document}
\title{\papertitle}

\author{Leonardo Hernandez Cano}
\email{leohc@mit.edu}
\affiliation{%
  \institution{Massachusetts Institute of Technology}
  \city{Cambridge}
  \country{USA}
}

\author{Jacob LoRocco}
\email{Jake.LoRocco@ibm.com}
\affiliation{%
  \institution{IBM}
  \country{USA}
}

\author{Hendrik Strobelt}
\email{hendrik.strobelt@ibm.com}
\affiliation{%
  \institution{IBM Research}
  \country{USA}
}

\author{Armando Solar-Lezama}
\email{asolar@csail.mit.edu}
\affiliation{%
  \institution{Massachusetts Institute of Technology}
  \city{Cambridge}
  \country{USA}
}

\author{Nathan Fulton}
\email{nathan@ibm.com}
\affiliation{%
  \institution{MIT-IBM Watson AI Lab}
  \country{USA}
}
\affiliation{%
  \institution{IBM Research}
  \country{USA}
}

\renewcommand{\shortauthors}{Hernandez Cano et al.}

\begin{abstract}
We provide a programming languages foundation for writing and mechanically optimizing programs that call Language Models (\emph{LMs}) capable of position-independent caching.
The conventional mechanism to improve efficiency in programs that call LMs is the prefix KV cache.
This was particularly effective and easy to exploit in early programs that use LMs, because they often followed the `chatbot' pattern, where a user and a LM take turns extending a growing prefix.
However, prefix KV caching is fundamentally limited in modern LM workloads, which exhibit more complex data dependencies.
As a response, there is increasing research into generalizing prefix KV caching, building towards LMs that allow position-independent caching.
This calls for a programming model expressive enough to capture the program optimization opportunities enabled by this incoming generation of models.
To this end, we present a formal language for writing programs that call models of that kind, a theory for symbolically reasoning about the executions of these programs, and an analysis to symbolically derive bounds on the computational resources incurred in executing them.
We leverage these foundations and develop a just-in-time optimizing compiler, \TheSystem, for programs that call LMs capable of position-independent caching.
We measure the execution costs of compiled programs on \CorpusPrograms\ programs ported from existing suites and libraries, running the compiled programs with existing models that approximate position-independent caching as the substrate.
We show that, compared to running the programs as written, without optimizing rewrites, on the same models, the compiler lowers peak device memory by \FigureMemoryNoRewritesCorpusReductionNum\% (geometric mean across the corpus) when optimizing for memory, at \FigureWallMemoryObjectiveNoRewritesCorpusRatio\ times the latency. When optimizing for latency, its effect is neutral, at \FigureWallNoRewritesCorpusRatio\ times the latency of the programs as written.
\end{abstract}

\ccsdesc[500]{Software and its engineering~Compilers}
\ccsdesc[300]{Software and its engineering~Domain specific languages}
\ccsdesc[300]{Theory of computation~Operational semantics}

\keywords{large language models, domain-specific languages, operational
  semantics, compiler optimization, key-value cache, refinement}

\maketitle

\section{Introduction}
\begin{figure}[t]
    \centering
    \resizebox{\linewidth}{!}{\def\archgloss#1{}%
\def\archref#1{\\{\scriptsize\itshape\textcolor{black!55}{#1}}}%
\def\archcolw{36mm}%
\def\archtextw{32mm}%
\def\archdx{4.9}%
\def\archrowy{1.02}%
\def\archtallheight{8mm}%
\def\archsframesep{3mm}%
\def\archlaney{2.32}%
\def\archbandx{-2.1}%
\def\archbandy{-2.17}%
\def\archbandh{10.2mm}%
\def\archbandw{140mm}%
\def\archbandtextw{132mm}%
\def\archemittedy{-2.68}%
\def\archband{\textbf{\textcolor{black!70}{\SpanLM}}
	{\small (\S\ref{sec:semantic-model})}: a span's KV cache depends on its content and
	scope, not its position in a prompt.}%

\begin{tikzpicture}[
	font=\normalsize,
	>={Stealth[round]},
	box/.style={rounded corners=2pt, draw, line width=0.6pt, inner sep=4pt,
		align=center, minimum height=8mm},
	green/.style={box, draw=reprgreen!75!black, fill=reprgreen!7},
	blue/.style={box, draw=anablue!70!black, fill=anablue!5},
	hub/.style={box, draw=black!45, fill=black!4},
	sframe/.style={rounded corners=3pt, draw=black!45, line width=0.8pt, densely dashed},
	oframe/.style={rounded corners=3pt, draw=optpink!55!black, line width=0.8pt,
		densely dashed},
	stitle/.style={font=\small\bfseries, text=black!60, fill=white, inner sep=2pt},
	flow/.style={->, line width=1pt, draw=black!75},
	feed/.style={->, line width=0.7pt, draw=black!55, densely dashed},
	slbl/.style={font=\small\itshape, text=black!65, inner sep=1.5pt, fill=white},
	blbl/.style={font=\small\itshape, text=anablue!70!black, inner sep=1.5pt, fill=white},
	gloss/.style={font=\small},
	col/.style={minimum width=\archcolw, text width=\archtextw},
	every node/.append style={execute at begin node={%
		\hyphenpenalty=10000\exhyphenpenalty=10000}},
]

	\node[green, col] (source) at (0,-\archrowy)
		{\textbf{\textcolor{reprgreen!60!black}{source program}}%
		 \archref{\S\ref{sec:programming-model}}%
		 \archgloss{what the user writes, a subset of Python}};
	\node[green, col, minimum height=\archtallheight] (src) at (0,\archrowy)
		{\textbf{\textcolor{reprgreen!60!black}{$P$}}: \IR\ program%
		 \archref{\S\ref{sec:pm-grammar}, meaning \S\ref{sec:pm-dynamic-semantics}}%
		 \archgloss{spans, the scopes they are built over, and which stay in memory}};

	\node[blue, col, minimum height=\archtallheight] (trace) at (\archdx,\archrowy)
		{\textbf{\textcolor{anablue!70!black}{execution summary}}%
		 \archref{\S\ref{sec:se-semantics}}%
		 \archgloss{summarizes every execution, without the model}};
	\node[blue, col] (classes) at (\archdx,-\archrowy)
		{\textbf{\textcolor{anablue!70!black}{which statements are modeled?}}%
		 \archref{\S\ref{sec:classification}}%
		 \archgloss{each statement modeled, bounded or copied}};

	\node[blue, col] (rdm) at ({2*\archdx},-\archrowy)
		{\textbf{\textcolor{anablue!70!black}{residency data structure}}%
		 \archref{\S\ref{sec:cm-residency-model}}%
		 \archgloss{when each span's cache is resident}};
	\node[blue, col, minimum height=\archtallheight] (cost) at ({2*\archdx},\archrowy)
		{\textbf{\textcolor{anablue!70!black}{cost}}%
		 \archref{\S\ref{sec:cost-model}}%
		 \archgloss{upper bounds peak KV memory, work and latency}};

	\node[green, col, minimum height=\archtallheight] (propose) at ({3*\archdx},\archrowy)
		{\textbf{\textcolor{reprgreen!60!black}{candidates}}%
		 \archref{\S\ref{sec:opt-graph}}%
		 \archgloss{the nodes of the graph, each a rewrite of $P$}};
	\node[green, col] (place) at ({3*\archdx},-\archrowy)
		{\textbf{\textcolor{reprgreen!60!black}{candidates with cache evictions}}%
		 \archref{\S\ref{sec:opt-residency}}%
		 \archgloss{where each span's cache is evicted, at one node}};

	\node[green, col] (emitted) at ({3*\archdx},\archemittedy)
		{\textbf{\textcolor{reprgreen!60!black}{optimized $P'$}}%
		 \archref{\S\ref{sec:emission}}%
		 \archgloss{the program the compiler emits}};

	\begin{scope}[on background layer]
		\node[sframe, fit=(source)(src), inner sep=\archsframesep] (f3) {};
		\node[stitle, anchor=center] at (f3.north)
			{Programming model (\S\ref{sec:programming-model})};
		\node[sframe, fit=(trace)(classes), inner sep=\archsframesep] (f4) {};
		\node[sframe, fit=(rdm)(cost), inner sep=\archsframesep] (f5) {};
		\node[stitle, anchor=center] at (f5.north)
			{Approximation of costs (\S\ref{sec:cost})};
		\node[oframe, fit=(propose)(place), inner sep=\archsframesep] (f6) {};
	\end{scope}

	\draw[flow] (source) -- node[slbl, right, align=left]
		{lower (\S\ref{sec:pm-lowering}),\\ type (\S\ref{sec:pm-typing})} (src);
	\draw[flow] (src) -- node[slbl, above]{execute} (trace);
	\draw[flow] (trace) -- node[slbl, right]{classify} (classes);
	\draw[flow] (classes) -- node[slbl, above]{count} (rdm);
	\draw[flow] (rdm) -- node[slbl, right]{bound} (cost);

	\draw[feed] (cost.east) -- node[slbl, above]{score} (propose.west);
	\draw[feed] (rdm.east) -- node[slbl, above, align=center]
		{construct\\(\S\ref{sec:opt-residency})} (place.west);

	\node[stitle, anchor=center] (f4title) at (f4.north)
		{Symbolic execution (\S\ref{sec:symbolic-execution})};
	\node[stitle, anchor=center, text=optpink!55!black] (f6title)
		at (f6.north) {The optimizer (\S\ref{sec:optimizers})};

	\draw[feed] (f6title.north) -- ({3*\archdx},\archlaney)
		-- node[slbl, above] (lanelabel) {candidates, re-analyse} (\archdx,\archlaney)
		-- (f4title.north);

	\draw[flow] (propose) -- node[slbl, right]{decide} (place);
	\draw[flow] (place) -- node[slbl, left, xshift=-1mm]
		{least cost (\S\ref{sec:opt-search})} (emitted);

	\coordinate (lanehi) at ({3*\archdx},\archlaney);

	\begin{scope}[on background layer]
		\node[box, draw=black!45, fill=black!4, anchor=north west, align=center,
			minimum width=\archbandw, minimum height=\archbandh, text width=\archbandtextw] (band)
			at (\archbandx,\archbandy)
			{\archband};

		\node[fit=(f3)(f4)(f5)(f6)(emitted)(band)(lanehi)(lanelabel), inner sep=0pt] (inner) {};

		\node[fit=(inner), inner sep=2mm, rounded corners=3pt,
			draw=black!50, line width=0.9pt] (frame) {};
		\node[stitle, anchor=north west, text=black!70]
			at ([xshift=3mm,yshift=-1mm]frame.north west)
			{\TheSystem\ (\S\ref{sec:compiler})};
	\end{scope}
\end{tikzpicture}}
	\caption{\TheSystem.
	Each block is a stage of the pipeline, its boxes color-coded according to what they hold: a program (\textcolor{reprgreen!60!black}{green}) or a fact the analysis derives (\textcolor{anablue!70!black}{blue}), with the substrate \SpanLM\ along the bottom in grey.
	A program $P$ gets symbolically executed into its \emph{execution summary}. The \emph{residency data structure}, built from that summary, yields formulas that bound the execution cost.
	The optimizer (\textcolor{optpink!55!black}{pink}) proposes the optimized program $P'$ that has the least predicted execution cost among the candidates it considers.
Every proposed program refines the input program: each outcome it can have is one the input program can have.}
    \label{fig:overview}
    \Description{A data-flow diagram of the SpanCompiler compiler, drawn as framed blocks, one per section of the paper, running left to right.
    A green source program is lowered and typed into a green program P, which is symbolically executed into a blue execution summary.
    The analysis classifies each statement of the program as modeled, bounded or copied, and builds a blue residency data structure. A blue cost box derives from the data structure the cost bounds on peak KV memory, work and latency.
    The data structure and the cost are both read by a pink optimizer block, the first to construct the candidates with cache evictions and the second to score the candidates.
    A dashed arrow above every block carries each candidate back to the execution summary to be re-analyzed.
    Within the optimizer the candidates reach a green box of candidates with cache evictions, which records where spans' KV caches are evicted, and one last arrow leaves the optimizer for the green optimized program P prime.
    A neutral grey band along the bottom, to the left of the optimized program, labeled SpanLM, states that a span's cache is a function of its content and scope, not its position.}
\end{figure}
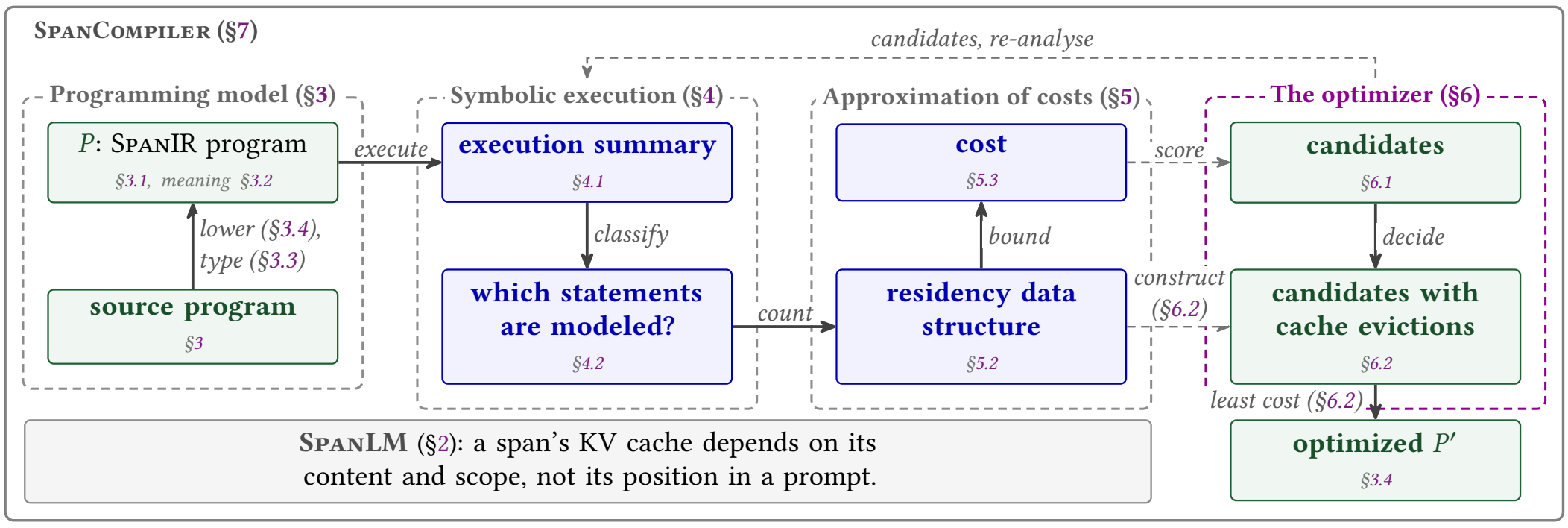

Over the past two years, applications of Language Models (\defterm{LMs}) have moved from simple chatbots to more sophisticated programs. These programs, \defterm{LM programs}, orchestrate calls to language models, interleave them with external tools and process their outputs. In these programs, model calls tend to dominate cost, and several programming frameworks have been proposed to optimize various properties of their execution (e.g., LMQL~\citep{beurer-kellner_prompting_2023}, SGLang~\citep{zheng_sglang_2024}, Parrot~\citep{lin_parrot_2024} and SPNL~\citep{castro_using_2025}).

An important consideration in improving the performance of LM-programs is caching, and specifically the caching of key--value matrices. In traditional language models, the model predicts a distribution over the space of possible next tokens from an input sequence of tokens. This is done by computing a series of K, Q and V matrices~\citep{vaswani_attention_2017}. The K and V matrices for a given sequence prefix can be cached, forming its \defterm{KV cache}. If the model is later fed a new sequence that shares the same prefix, all the work associated with the shared prefix can then be reused, which is called \defterm{prefix caching}. Caching thus leverages extra memory to avoid redundant computation.

This type of caching worked well for chatbots. In a chatbot, messages from a user and the LM get appended as suffixes to a growing context window, so each input is a prefix of the next input. But modern LM programs tend to have more complex invocation patterns that may not benefit as much from prefix caching.

The machine-learning community has recognized the limitations of prefix caching for these modern workloads and recent work has focused on enabling richer forms of KV reuse.
This includes techniques such as KVLink~\citep{yang_kvlink_2025}, CacheBlend~\citep{yao_cacheblend_2025}, Block-Attention~\citep{ma_block-attention_2024}, EPIC~\citep{hu_epic_2025}, APE~\citep{yang_ape_2024}, and MiniPIC~\citep{ordonez_minipic_2026}.
We build on recent work~\citep{castro_using_2025, ordonez_minipic_2026} and refer to a unit of content whose KV cache can be reused as a \emph{span}, and to these models as \emph{span LMs}.
These approaches relax the prefix requirement: they reuse a fragment's cached KV whatever text precedes it, a property known as \defterm{position-independent caching}~\citep{hu_epic_2025, ordonez_minipic_2026}.
For instance, when many prompts include the same passage at different positions, the passage's KV cache can be computed once and reused in all of them.

The problem we tackle is thus minimizing the computational resources used to run an LM program that calls a span LM.
This requires deciding which spans to compute, which to reuse, and how long to keep each in memory.
These decisions depend on the rest of the program, and we therefore make them in an optimizing compiler.
We thus work at the level of the program rather than the inference engine, which sees only the calls already made.
None of the programming frameworks above optimizes the program itself to exploit position-independent caching.
Doing so calls for a new programming model.

In this paper, we introduce a new programming model for LM programs built on top of span LMs. The new model allows programs to explicitly identify spans and specify the dependencies between them, enabling improved reuse. An additional benefit of the new programming model is that by making spans and dependencies explicit, it enables the compiler to reason more precisely about the cache performance of an LM program and the performance impact of program transformations.

Our paper makes the following contributions.
\begin{enumerate*}[label=(\arabic*)]
	\item \SpanLM, a model for a generic language model based on spans that captures the semantics of generation and position-independent cache reuse;
	\item a programming model that makes a program's span dependencies explicit and analyzable;
	\item a cost semantics for these programs and analysis machinery that statically bounds a program's peak memory, work and latency;
	\item an optimizer that rewrites a program without introducing any behavior the original program could not have; and
	\item \TheSystem, an optimizing compiler that realizes these components.
\end{enumerate*}

\paragraph{\SpanLM, a semantic model of span-based inference (\cref{sec:semantic-model})}
\SpanLM\ is a formal description of the idealized principles of position-independent KV reuse.
Taking the term from prior work \cite{castro_using_2025}, it defines a \emph{span} as a unit of content whose KV cache can be reused in any position of a prompt, which a prefix cache fundamentally cannot express.
This description is not specific to a particular realization of position-independent caching.
This model admittedly does not capture the nuanced ways in which existing models deviate from the ideal. However, it is nevertheless a useful model: it allowed us to develop a theory about the execution cost of programs that call span LMs, and about the intended semantics of those programs.

\paragraph{\IR, a programming model for \SpanLM-using programs (\cref{sec:programming-model})}
The programming model is a language in which a program composes spans into the scopes that form the input to \SpanLM, and controls which spans stay in memory. This makes data dependencies explicit and analyzable.

\paragraph{Analysis machinery and cost semantics for \IR\ (\cref{sec:symbolic-execution,sec:cost})}
Our goal is to optimize programs, so we first design mechanisms to derive facts about a program that are later used by the optimizer.
These mechanisms are specific to \SpanLM: because reuse is position-independent, a program's memory and work are determined by the order it builds spans, which spans it reuses, and which spans it keeps in memory.

\paragraph{The optimizer (\cref{sec:optimizers})}
Our optimizer lowers a program's execution cost by rewriting it to change the order it builds spans, which spans it reuses and how, and which spans it keeps in memory.
The rewrites it considers are provably semantics-preserving against the semantics of \SpanLM and \IR.
The optimization is done through a graph search, where programs are nodes and each edge represents the application of a rewrite to a program resulting in a rewritten program.

A limitation of the analysis and the optimizer is that they are done against the idealized semantic model.
A real implementation only approximates the idealized semantics and might have overhead costs specific to the implementation beyond what is captured by the model.

\paragraph{\TheSystem (\cref{sec:compiler})}
\TheSystem\ is an optimizing compiler that realizes these components (see \cref{fig:overview}). It lowers a program from a subset of Python to \IR\ and symbolically executes it. It then reads the resulting execution summary to bound the program's cost, and rewrites the program into one whose predicted cost is no higher and that has no behavior the original could not have.
Because the best rewrites for a program can depend on the shape of its input (for instance, the number of items in a list it receives), the compiler runs just in time, when the program is called and that shape is known.
Our development focuses largely on minimizing peak memory, although we also model latency.
We assume that execution cost is dominated by LM calls to a \SpanLM.

\paragraph{Validation (\cref{sec:experiments})}
We validate \TheSystem\ by compiling programs that call LMs from external program suites.
We find that, compared to running the programs as written, without optimizing rewrites, the compiler lowers peak device memory by a geometric mean of \FigureMemoryNoRewritesCorpusReductionNum\% across the programs in the corpus when optimizing for memory, at \FigureWallMemoryObjectiveNoRewritesCorpusRatio\ times the latency.
When optimizing for latency, its effect is neutral, at \FigureWallNoRewritesCorpusRatio\ times the latency of the programs as written.
We verified our metatheory results in Lean 4 (\appref{app:mechanization}).

\section{Background and \SpanLM}
\label{sec:semantic-model}

\SpanLM\ is our abstraction of a language model capable of position-independent caching.

Recall that the \emph{KV cache} of an $n$-token sequence is the key and value each position $i$ contributes at each of a transformer's $L$ layers, $\bigl(k^{l}_{i},\, v^{l}_{i}\bigr)_{l \le L,\; i \le n}$~\citep{vaswani_attention_2017, pope_efficiently_2023}. One position's keys and values form one \emph{KV entry}. The attention mechanism reads these keys and values at later positions.
In a standard transformer those vectors depend on every earlier token and on $i$ itself, so two pieces of identical content share a cache only when they are preceded by identical prefixes~\citep{kwon_efficient_2023, zheng_sglang_2024}.

Consider the following application which calls a LM.
On the first query, the application presents a document $D_1$ and asks a question $Q_1$ about it; the prompt is \texttt{f"\{D1\} \{Q1\}"}.
On a second, independent, query, the application presents a document $D_2$ and asks a question $Q_2$; \texttt{f"\{D2\} \{Q2\}"}.
The last query presents both documents and asks a question $Q_{12}$ about their relationship; \texttt{f"\{D1\} \{D2\} \{Q12\}"}.
In generating the third response, the LM can at most reuse the computation done while processing $D_1$, because $D_1$ is a prefix of both the third query and the first.
But, even though it has already processed $D_2$, the LM cannot reuse computation done while processing $D_2$ because it appears in a non-prefix position of the third query.
This is the limitation position-independent caching addresses~\citep{ma_block-attention_2024, yang_ape_2024, yao_cacheblend_2025, hu_epic_2025, yang_kvlink_2025, ordonez_minipic_2026}.

To exploit the semantic properties of models capable of position-independent KV reuse, we need to capture these principles in a mathematically precise way.
Our formalization will ask that the models be capable of generating from previously-computed KV caches and that the resources they use do not ``hide'' computational costs.
The formalization does this over simple definitions that describe the \emph{structure} of data and models and the conditions we put on them.

We take the term \emph{span} from SPNL~\citep{castro_using_2025} and define a span as the unit of information whose KV cache depends only on its \emph{content} and the \emph{scope} under which it was generated. This allows a span's KV cache to be reused in any prompt position. Scopes are the input from which the LM generates the content. This generation is a function of the KV cache computed from the scope. A span is the data structure that keeps track of the dependency of the content on the scope. In the rest of this section we make this precise.

\begin{definition}[Content, span, scope]\label[definition]{def:span}
Fix an alphabet $\Tok$.
A \emph{content} is a string $c \in \Tok^{*}$.
\emph{Spans}, $s$, and \emph{scopes}, $C$, are defined inductively:
\[
  s \;::=\; \spanv{c}{C},
  \qquad
  C \;::=\; [\, s_1, \dots, s_n \,] \quad (n \ge 0).
\]
The brackets denote a sequence, so a scope's members are attended in the order written.
Two spans are equal iff their contents and their scopes are equal.
A span $\spanv{c}{[\,]}$, which attends no other span, is a \emph{root}.
We write $\Span$ for the set of spans and $\Scope$ for the set of scopes.
\end{definition}

As an example, consider a tournament ranking program (see \cref{fig:rank-original}), which compares $n$ items by generating a judging rubric and then a critique $s_i$ of each item $i$.
For items $i$ and $j$, a verdict $c_{ij}$ is a string the LM generated, comparing $s_i$ and $s_j$ under a rubric $r$, so the prompt for the verdict is a scope holding an instruction, $r$, $s_i$ and $s_j$.
The formalism represents these dependencies explicitly with the span
\[
	\spanv{c_{ij}}{[\, \spanv{\text{``stronger? ''}}{[\,]},\ r,\ s_i,\ s_j \,]}.
\]
The span captures how the output $c_{ij}$ was built from a scope which includes an instruction and the data referenced by the prompt.
We will later develop a programming model where an equivalent program (\cref{fig:rank-lowered}) explicitly encodes these dependencies so that they become analyzable.

Our idealized model of inference with position-independent KV cache has two core operations.

\begin{definition}[\SpanLM core]\label[definition]{def:spanlm}
A \SpanLM\ is a pair $\langle f_{\kvf},\, f_{\text{LM}}\rangle$ with
\[
  f_{\kvf} \colon \Tok^{*} \times \kvf^{*} \to \kvf,
  \qquad
  f_{\text{LM}} \colon \Seed \times \kvf^{*} \to \Tok^{*},
\]
where $\kvf$ is the set of \emph{KV caches} and $\Seed$ is the set of \emph{seeds}. A seed is a sampling seed, here a tuple of integers so that each loop iteration can have its own, such as $(i, j)$ in \cref{fig:rank}, or, for a call that passes \texttt{seed=None}, a \defterm{fresh seed} that differs at each loop iteration and equals no tuple of integers.
$f_{\kvf}(c, K)$ is the cache computed for a content $c$ attended against the caches $K$, and $f_{\text{LM}}(q, K)$ is the sequence of tokens emitted from a seed $q$ against those same caches.
The same seed and the same caches therefore always produce the same tokens.
\end{definition}

The main consequence of this definition is that a cache does not depend on where its content sits in a prompt, since $f_{\kvf}$ takes no position as input; this is the reuse that prefix caching cannot express.
In the example above, $D_2$ is attended against no other cache, so its cache $f_{\kvf}(D_2, [\,])$ is the same in the second query and in the third, where $D_1$ precedes it, and the third query reuses it.

This definition alone is incomplete, because it does not constrain the amount of computation the model is allowed to perform.
E.g., a model that represents a ``cache'' with plain tokens and rebuilds all its real KVs on each request satisfies the definition while reusing nothing.
The two axioms below rule that model out.
They are stated over three other measures as follows. The first is a cache's size $\normkv{\cdot} \colon \kvf \to \mathbb{N}$ in KV entries.
The other two are the costs of the operations, measured in tokens rather than seconds, so that they do not depend on the hardware or the serving system: $\prefillcharge \colon \Tok^{*} \times \kvf^{*} \to \mathbb{N}$ for the cost of $f_{\kvf}$ and $\decodecharge \colon \Seed \times \kvf^{*} \times \Tok^{*} \to \mathbb{N}$ for the cost of $f_{\text{LM}}$ generating a prefix of its output.

\begin{axiom}[Cache size]\label[axiom]{ax:cache-size}
For every content $c \in \Tok^{*}$ and every $K \in \kvf^{*}$ the size of the content's KV is at most the size of the content,
\(
  \normkv{f_{\kvf}(c, K)} \;\le\; |c|.
\)
\end{axiom}

\begin{axiom}[Tokens spent]\label[axiom]{ax:tokens-spent}
For every content $c \in \Tok^{*}$, every seed $q \in \Seed$, every $K \in \kvf^{*}$ and every prefix $t$ of $f_{\text{LM}}(q, K)$, the cost of prefilling equals the size of the content and the cost of generation equals the length of the generated sequence $t$,
\(
  \prefillcharge(c, K) \;=\; |c|,
\) and
\(
  \decodecharge(q, K, t) \;=\; |t| .
\)
\end{axiom}

We say that an LM is a \SpanLM\ when it can be used to implement $f_{\kvf}$ and $f_{\text{LM}}$ within \cref{ax:cache-size,ax:tokens-spent}.
The focus of this paper is \emph{not} the techniques that may realize these properties; rather, we assume that the user provides a model that implements them.

To our knowledge, no model both satisfies these definitions perfectly and matches the inference quality of standard models. We nevertheless find empirically that state-of-the-art models that target position-independent KV cache reuse can already be used within our programming framework (\cref{sec:rq-existing}).

We additionally define some auxiliary functions based on these definitions, which we will refer to later.

\begin{definition}[Cache]\label[definition]{def:kv}
Fix a \SpanLM.
Each span has a cache, given by structural recursion:
\[
  \operatorname{KV} \colon \Span \to \kvf,
  \qquad
  \operatorname{KV}(\spanv{c}{C}) \;=\; f_{\kvf}\bigl(c,\; \operatorname{map}(\operatorname{KV}, C)\bigr),
\]
\end{definition}

Sharing a scope therefore does not make its members attend one another: each member's cache was computed against that member's own scope, and a span built on the scope attends all of them.
Some approaches to position-independent caching, such as Block-Attention~\citep{ma_block-attention_2024}, build this restriction directly into the model's attention pattern.

\begin{definition}[Generation]\label[definition]{def:gen}
Generating a sequence of tokens from a seed $q \in \Seed$ and a scope $C \in \Scope$ is done by $\gensem \colon \Seed \times \Scope \to \Tok^{*}$, \quad defined as $\gensem(q, C) = f_{\text{LM}}\bigl(q,\, \operatorname{map}(\operatorname{KV}, C)\bigr)$.
\end{definition}

\section{Programming model}
\label{sec:programming-model}
We now describe \IR, a programming model in which a program declares \emph{what} units of content may have their KV cache reused, allowing \emph{when} and \emph{where} that reuse happens to be inferred.

\IR's main concern is building the structured prompts \SpanLM\ takes as input, and specifying which KV caches stay in memory and which are freed.
Our approach is to start with a simple imperative core, with loops, if statements, simple arithmetic and tuples.
On top of this core, we add constructs that manage spans and their KV cache; for instance, \genop\ takes a scope and a seed and produces a new span.
A program does not construct KV cache explicitly; each generation builds it as it runs, so that later generations can reuse it.

We will now describe the \IR's grammar (\cref{sec:pm-grammar}), its dynamic semantics (\cref{sec:pm-dynamic-semantics}), its type system (\cref{sec:pm-typing}) and the \defterm{front end} that interfaces with Python (\cref{sec:pm-lowering}), whose \defterm{lowering} translates a Python program into \IR.

\begin{figure*}[tbp]
\centering
\begin{minipage}[t]{0.46\linewidth}
\begin{lstlisting}[language=spanpython,basicstyle=\ttfamily\tiny]
import logging

def record_pair(i: int, j: int) -> None:
    logging.info("compared %d to %d", i, j)

def rank(items: tuple[str, ...],
         model: Model) -> tuple[str, ...]:
  rubric = model.generate("criteria", seed=(0,))
  verdicts: tuple[str, ...] = ()
  for i in range(len(items)):
    for j in range(len(items)):
      ca = model.generate(f"critique {items[i]}",
                          seed=(i,))
      cb = model.generate(f"critique {items[j]}",
                          seed=(j,))
      v = model.generate(
          f"stronger? {rubric}{ca}{cb}", seed=(i, j))
      verdicts = verdicts + (v,)
      record_pair(i, j)
  return verdicts
\end{lstlisting}
\centerline{\footnotesize (a) the source program}

\vspace{1.5ex}
\begin{lstlisting}[language=spanir,basicstyle=\ttfamily\tiny]
def rank(items: tuple[Span]):
  rubric = gen((0,), scope(root("criteria")))
  verdicts = tuple[Span]()
  for i in range(len(items)):
    for j in range(len(items)):
      ca = gen((i,), scope(root("critique "), items[i]))
      cb = gen((j,), scope(root("critique "), items[j]))
      v = gen((i, j),
          scope(root("stronger? "), rubric, ca, cb))
      verdicts = verdicts + (v,)
      copy "record_pair(i, j)"
  xs = verdicts
  for k in range(len(xs)):
    observe(xs[k])
  stop  # return verdicts
\end{lstlisting}
\centerline{\footnotesize (b) lowered to \IR}
\end{minipage}\hfill
\begin{minipage}[t]{0.5\linewidth}
\begin{lstlisting}[language=spanir,basicstyle=\ttfamily\tiny,
	moredelim={[il][\color{reprgreen!55!black}\bfseries]{@}}]
def rank(items: tuple[Span]):
  rubric = gen((0,), scope(root("criteria")))
  verdicts = tuple[Span]()
@  crit = tuple[Span]()
  p = root("critique ")
@  for k in range(len(items)):
@    c = gen((k,), scope(p, items[k]))
    if not k < len(items) - 1:
      free(p)
    else: skip
    free(items[k])
@    crit = crit + (c,)
  q = root("stronger? ")
  for i in range(len(items)):
    for j in range(len(items)):
@      ca = crit[i]
@      cb = crit[j]
      v = gen((i, j), scope(q, rubric, ca, cb))
      free(v)
      if not i < len(items) - 1 and not j < len(items) - 1:
        free(q) ; free(rubric)
      else: skip
      verdicts = verdicts + (v,)
      copy "record_pair(i, j)"
      free(cb) ; free(ca)
  xs = verdicts
  for k in range(len(xs)):
    observe(xs[k])
  stop  # return verdicts
\end{lstlisting}
\centerline{\footnotesize (c) optimized}

\caption{Tournament ranking.
(a) The source program.
(b) What lowering produces.
(c) What the optimizer produces.
\textcolor{reprgreen!55!black}{\textbf{Bold green}} is the algorithm change: each critique is now generated once, before the pair loop.
A freed span keeps its content; only its KV cache is released.
On the span runtimes (\cref{sec:experiments}), peak resident KV memory is \RankLeastPeakPercentNum\% lower for (c) than for (b), at the cost of \RankLeastPeakMeasuredReprefill{} re-prefilled tokens.
Source code was edited for display.
For brevity a copied statement only shows its text.
}
\label{fig:rank}
\refstepcounter{subfigure}\label{fig:rank-original}%
\refstepcounter{subfigure}\label{fig:rank-lowered}%
\refstepcounter{subfigure}\label{fig:rank-optimized}%
\end{minipage}
\Description{Three program listings. At the top left, the source program in Python: a rank function taking a tuple of items and a model, generating a rubric, then for every ordered pair of items generating a critique of each item and a verdict from the rubric and the two critiques, each prompt written as an f-string, appending each verdict to a tuple it returns, and calling an audit helper the compiler does not model. Below it, the same program lowered to SpanIR, where each prompt is a composition of spans, every comparison regenerates both critiques, the audit call appears as a copied statement, and the return appears as an observation of each verdict followed by a stop that carries the original return statement as a comment. On the right, the optimized SpanIR, which generates each critique once in its own loop, reads them at every comparison, builds each prompt's roots once, and inserts free directives, leaving the copied statement untouched.}
\end{figure*}

As an example, consider the tournament ranking algorithm of \cref{fig:rank} run over $n$ items.
Lowered, it still generates $2n^2$ critiques, of which only $n$ are distinct: every critique of item $i$ has the same seed $(i,)$ and the same scope, so it is the same span.
A program reuses a span's cache only by placing a span it has already built into another scope, and a second $\genop$ computes the span again, so the lowered program reuses no critique across pairs.
The optimized program generates only those $n$ critiques.

\subsection{Grammar}
\begin{figure}[t]
\centering
\footnotesize
\[
\begin{array}{r@{\;\;}c@{\;\;}l@{\qquad}l}
P & ::= & D^{*}\ \kw{def}\ f(x : \tau, \ldots, x : \tau)\colon \pi & \text{program} \\
D & ::= & \kw{uninterpreted}\ f(\tau, \ldots, \tau) \to \tau\ [\,\kw{max\_size} = N\,]\ [\,\kw{total}\,] & \text{foreign declaration} \\
\tau & ::= & \tyint \mid \tybool \mid \tytuple{\tau} \mid \tyspan \mid \Scope \mid \tyhost & \text{types} \\[3pt]
e & ::= & x \mid n \mid \truekw \mid \falsekw \mid e \oplus e \mid \notkw\ e \mid (e, \ldots, e) \mid \tytuple{\tau}() \mid e[e] \mid \lenkw(e) & \text{arithmetic and tuples} \\
  & \mid & \rootkw(c) \mid \genop(q, C\,[, N\,]) \mid \detachop(C) \mid \scopekw(C, \ldots, C) & \text{spans and scopes} \\
  & \mid & s.\kw{content} \mathrel{==} s.\kw{content} & \\
q, s, C & ::= & e & \\
u & ::= & x \mid x[e] & \text{reference} \\[3pt]
\pi & ::= & \skipkw \mid x = e \mid \pi \;;\; \pi \mid \kw{if}\ e\colon \pi\ \kw{else}\colon \pi \mid \kw{for}\ x\ \kw{in}\ \rangekw(e)\colon \pi & \text{imperative core} \\
  & \mid & x = \gatherkw\ x'\ \kw{in}\ \rangekw(e)\colon \pi \;;\; \collectkw\ e \mid \blockkw_{O}[\pi, \ldots, \pi] & \text{concurrency} \\
  & \mid & \obskw(e, \ldots, e) \mid \stopkw & \text{output} \\
  & \mid & \freeop(u) & \text{cache} \\
  & \mid & x = \kw{FFI}(f, (e, \ldots, e)) \mid \copykw(\mathit{src}, \theta) & \text{foreign code}
\end{array}
\]
\caption{\IR's core grammar.
The metavariables $q$, $s$ and $C$ also denote expressions, named for the positions they fill: $q$ is a generation's seed, $C$ is a generation's prompt or an operand of $\detachop$ or $\scopekw$, and $s$ is an operand of a content comparison.
The terminals are summarized: $x$ a variable and $f$ a function, $n$ a numeral and $N$ a positive cap on a length (a generation's, or with $\kw{max\_size}$ the total length of the spans a foreign function returns), $c$ a string, the content of a root, $\mathit{src}$ a copied statement's source text, and $\theta$ a summary of its effects.
$\oplus$ ranges over the arithmetic and comparison operators, the boolean connectives and tuple concatenation.
The full grammar is in \appref{app:syntax}.}
\label{fig:core-grammar}
\Description{An abridged BNF grammar for SpanIR: program, foreign declaration and types, then expressions in two groups (arithmetic and tuples, and spans and scopes), the references a free may name, then statements in five labeled groups: imperative core, concurrency, output, cache and foreign code.}
\end{figure}

\label{sec:pm-grammar}

\Cref{fig:core-grammar} gives an abridged grammar of \IR: a program is a typed function (optionally preceded by declarations of uninterpreted functions), whose statements build spans, generate from them, control which stay in memory, and emit results.

\IR's core is a standard imperative language with loops over integer ranges, if statements, simple arithmetic and tuples.
To this core we add two \emph{concurrency} constructs.
A $\gatherkw$ is a parallel map that collects one value per iteration.
A \defterm{concurrent block} $\blockkw_O[\pi_1, \ldots, \pi_n]$ runs its statements concurrently, except that each pair $(i, j)$ in its \defterm{execution ordering} $O$ makes $\pi_j$ wait until $\pi_i$ completes.
Every pair $(i, j)$ in $O$ has $i < j$, so running the statements in the order they are listed respects $O$.
The optimizer introduces concurrent blocks so that the program runs independent statements, such as two generations, at once, with only the execution ordering their dependences require.
A program streams its \emph{output} with an \defterm{observation} $\obskw(e_1, \ldots, e_n)$, which appends values to the output stream.
It stands in for values the source program returns.
$\stopkw$ simply halts the program.

Beyond the imperative core, \IR\ defines constructs to manage the \emph{spans} and \emph{scopes} from \cref{sec:semantic-model}, and also constructs to deal with external code.

A \emph{generation} is the span expression $\genop(q, C)$ or $\genop(q, C, N)$: it takes a seed $q$, a scope $C$ and, in the second form, an \defterm{output cap} $N$. It evaluates to the span whose scope is the sequence $C$ denotes and whose content is $\gensem(q, C)$ (\cref{def:gen}) halted at $N$ tokens if the generation has an output cap.
For simplicity, we assume that every generation in a program uses the same model.
A span's content is fixed when it is built, and a program can compare the contents of two spans with $s.\kw{content} \mathrel{==} s.\kw{content}$.

A \emph{composition} $\scopekw(C_0, \dots, C_n)$ takes spans or scopes $C_0$ through $C_n$ and denotes the scope listing their spans in that order, a span contributing itself.
The expression $\rootkw(c)$ builds the root span $\spanv{c}{[\,]}$ from the string $c$, which is not itself a value of \IR.

To \defterm{detach} a scope, $\detachop(C)$, is to re-root it: $\detachop(C)$ evaluates to a single span whose content is the contents of $C$'s spans in order and whose scope is empty.
This allows a program to make the model compute the KV cache over its whole text at once, as an ordinary LM would, instead of reusing the caches of the spans it was built from.

When a span's cache is in memory we say it is \defterm{resident}.
The construct $\freeop(u)$ specifies that the cache of the span the reference $u$ denotes is evicted from memory, so a later generation whose scope contains that span must recompute that cache.

\IR\ has two mechanisms to interface with real code.

The first mechanism is \emph{foreign calls}, which let a program use functionality outside the IR.
A foreign call $x = \kw{FFI}(f, (e, \ldots))$ invokes a function $f$ declared by an $\kw{uninterpreted}$ header. The analysis treats $f$ as a black box and assumes that each declared function terminates and is deterministic, side-effect-free, well-sorted, and within its declared size bound, and that it raises no exception if its declaration is marked $\kw{total}$.
The type $\tyhost$ is that of an opaque datum that is never compared or indexed, and that holds no span.

The second mechanism to interface with real code are \defterm{copied statements} which allows programs in \IR\ to contain code that the compiler does not model explicitly.
Specifically, a copied statement $\copykw(\mathit{src}, \theta)$ is source text $\mathit{src}$ that the compiler reproduces as written, paired with $\theta$.
We call $\theta$ its \defterm{effect summary}, and it names the variables the statement may assign and, among them, the \defterm{kept} ones (those typing treats as assigned after the statement), whether its text holds a $\mathtt{return}$ or $\mathtt{raise}$ statement that ends the program, and the variables whose values on entry its effects may depend on.
The compiler's analyses, described later, do not read raw Python; instead, they rely on $\theta$ for source whose semantics they do not model explicitly.

We assume four properties of a copied statement. First, it terminates. Second, it leaves each kept variable holding a value of that variable's type. Third, every span it attends or releases is one it builds itself or one held by a variable its effect summary names. And fourth, every span in a value it assigns to a variable its effect summary names is a root it builds itself.
We also assume \defterm{copied-text determinism}: if two executions of a copied statement agree on the names the effect summary marks as read, then they write equal values, allocate equal spans, materialize and release equal caches, run the same generations, and transfer control alike.

To keep a copied statement's effects outside the program in the program's meaning, we distinguish the copied statements that have them.
A copied statement is \defterm{visible} when it may interact with the world outside the program, for example by writing to a terminal, a file or a network; its effect summary records whether it is.
An execution of a visible copied statement appends its interactions to the output stream.
We also assume that a visible copied statement performs the same interactions whenever it reads the same values.

\subsection{Dynamic semantics}
\label{sec:pm-dynamic-semantics}

We describe a program's meaning with an operational semantics, the \defterm{reference semantics}.
This semantics is concerned only with the values computed during the execution of a program, and does not model memory.
In \cref{sec:cost}, we extend it to also model which KV caches are resident during the execution.

The semantics steps a \defterm{configuration} $\conf{\pi, \rho, \omega} \in \Stmt \times \Env \times \Out$: the statement $\pi$ to run, an environment $\rho \in \Env = \Var \rightharpoonup \Val$ mapping program variables to values, and an output stream $\omega \in \Out$.
The output stream lists, in order, the values the execution's $\obskw$ statements have emitted so far and the interactions of its visible copied statements.
A value is a span, a scope, an integer, a boolean, a host datum, or a tuple of values.

We define the semantics through two judgments, following the standard split between expressions and statements.
\emph{Evaluation} is the pure big-step judgment $\conf{e, \rho} \bigstep v$, which reads: in the environment $\rho$, the expression $e$ evaluates to the value $v$.
\emph{Reduction} is the small-step relation $\conf{\pi, \rho, \omega} \stepto \conf{\pi', \rho', \omega'}$, which reads: a step of the statement $\pi$ in the environment $\rho$ with the output stream $\omega$ results in the statement $\pi'$, the environment $\rho'$ and the stream $\omega'$.
Expressions have no side effects and always terminate, so we evaluate each one in a single big step.

As an example, consider rule \rname{E-Gen}, where the \SpanLM\ enters the semantics:
\begin{mathpar}
\inferrule*[right=\rname{E-Gen}]{
  \conf{q, \rho} \bigstep k \\ k \in \tytuple{\tyint} \\
  \conf{C, \rho} \bigstep V \\ V \in \Scope \\
  \gensem(k, V) = c
}{
  \conf{\genop(q, C, N), \rho} \bigstep \spanv{\mathsf{take}_N(c)}{V}
}
\end{mathpar}
Here $\mathsf{take}_N(c)$ is the first $N$ tokens of $c$.
The rule evaluates the seed to $k$ and the prompt to the scope $V$, and builds the span whose scope is $V$ and whose content is $\gensem(k, V)$ halted at $N$ tokens.

We use small step semantics for statements because they are convenient to describe the semantics of concurrent statements, which interleave.
For instance, the statements of a concurrent block that may run at once take steps in any interleaving.

Concurrent code cannot interfere through variables.
Each iteration of a $\gatherkw$ has its own variables, and a concurrent block runs two statements at once only when neither reads or assigns a variable the other assigns, and at most one of them emits output or can end the program.

An observation appends the observed values to the stream, recording each span by its content.

The full set of rules is in \appref[the reference semantics]{app:dynamic}.
For example, $\freeop$ leaves the environment and the output stream unchanged.

We now formally state the meaning of a program. Fix a \SpanLM\ and an input $\iota$, which fixes the initial environment $\rho_\iota$.
An \defterm{execution} of $P$ on $\iota$ is a maximal sequence of steps from $\conf{\pi, \rho_\iota, \eps}$, where $\pi$ is $P$'s body.
An execution ends in one of three ways: it completes (it reaches $\skipkw$), it stops (it reaches $\stopkw$), or it raises an exception (\texttt{IndexError} from a read out of range, an exception a copied statement raises, or the exception of a foreign function).
Its \defterm{outcome} is its output stream $\omega$ paired with how it ended, $e \in \{\mathsf{done}, \mathsf{stop}, \mathsf{raise}\}$.
The meaning of the program is
\[
	\IRrefof{P} \;=\; \{\, (\omega, e) \mid \text{some execution of } P \text{ on } \iota
	\text{ has outcome } (\omega, e) \,\}.
\]

Every execution is finite, since \IR\ has no unbounded loop form and generation, foreign calls and copied statements are assumed to terminate (\appref{thm:termination}).
An execution of a well-typed program never gets stuck (\appref{thm:type-soundness}), so it has an outcome.

Because of non-deterministic concurrency, a program may have any outcome of this set.
An optimizer of \IR\ programs is \defterm{sound} when its output $P'$ \emph{refines} its input $P$, written $P' \refines P$: on every input, $P'$ may have only outcomes $P$ may have, $\IRrefof{P'} \subseteq \IRrefof{P}$.
This is an established correctness notion for compiling non-deterministic programs~\citep{leroy_formal_2009}.
It lets $P'$ have only some of $P$'s outcomes, for example by running the iterations of a $\gatherkw$ sequentially instead of in parallel.

\subsection{Typing}
\label{sec:pm-typing}

\IR\ is statically typed: a program is type-checked before it runs, and only well-typed programs compile.
The analysis and optimizers described later assume the input program is well-typed.

The type system is standard, so we defer its rules to \appref{app:typing}.
An expression's type is one of the six of \cref{fig:core-grammar} ($\tyint$, $\tybool$, $\tyspan$, $\Scope$, $\tyhost$, $\tytuple{\tau}$), where $\tytuple{\tau}$ is a tuple of any length whose elements all have type $\tau$.
Typing also checks that every variable is assigned before it is read. It guarantees the standard property that a well-typed program never gets stuck.

\subsection{Lowering and emission}
\label{sec:pm-lowering}

In order to allow users to write and optimize ordinary Python functions that call a \SpanLM, we provide a front end that translates such a function into \IR.
It is this \IR\ program that the optimizer's output must refine.

\paragraph{Lowering}
Each string literal $c$ becomes $\rootkw(c)$, and an f-string becomes the composition of its parts: \texttt{f"Q: \{d\}"} lowers to $\scopekw(\rootkw(\texttt{"Q: "}), d)$, so $d$ keeps its own cache.
A span used as a generation's prompt becomes the one-member composition $\scopekw(s)$, since a prompt is a scope.
Returning a span or a boolean, or a list of them, makes each value an input to an $\kw{observe}$ call, followed by a $\stopkw$.
The $\stopkw$ carries a \texttt{return} statement, which the compiler writes when it emits the program; listings show it as a comment (\cref{fig:rank-lowered}).

A \defterm{foreign function} is a top-level \texttt{def} decorated with \texttt{@uninterpreted}, which states a cap on the total size of the spans it may return and, with \texttt{total=True}, that it never raises an exception.
Lowering turns it into an $\kw{uninterpreted}$ declaration (\cref{sec:pm-grammar}).

Other constructs map directly to their \IR\ counterparts, and a statement with no counterpart becomes a copied statement (\cref{sec:pm-grammar}).
The compiler computes each copied statement's effect summary $\theta$ from the program's Python syntax tree and typing information.
Lowering rules are in \appref{app:lowering}.

\label{sec:emission}

\defterm{Emission} returns the optimized \IR\ program to Python.
A generation becomes a call to the \SpanLM\ that builds its span, a $\freeop$ becomes a release of its cache, and a copied statement becomes text that the emitted Python program runs as written.

\section{Symbolic execution}
\label{sec:symbolic-execution}

The optimizer searches among candidate program rewrites without actually executing the program, because executing it would run the generations whose cost the optimizer is trying to reduce.
Choosing which rewrites to apply without profiling the program is the core challenge the compiler faces.
We tackle this challenge with a symbolic execution of the program, in the style of \citet{king_symbolic_1976} and \citet{de_boer_symbolic_2021}.
Our goal is to construct an \defterm{execution summary}, a single representation of every execution of the program that records the spans it builds and the spans each one attends.
This summary feeds later analyses that the compiler uses to decide which rewrites to apply.

The execution summary must encode the relationships between spans, inputs and model calls that determine which caches are resident at each point of an execution.
The first set of relationships is which spans each generation attends, since their caches must be resident when it runs.
The second is the order in which spans are built and read, which determines how long each cache must stay resident.
The third is the condition under which each span is built and how many spans each statement builds, which determines how many caches can be resident together.

To represent all executions of the program in the summary and capture the aforementioned relationships, the symbolic execution runs the program on a symbolic input (an input whose values are symbols rather than data).
The summary then expresses how many spans are built as formulas in the input's \defterm{shape}, which consists of its integer parameters, the lengths of its collections and the token lengths of its input spans.

The symbolic execution relies on two techniques to handle control flow: state merging, which fuses the paths through a branch into one, and loop summarization, which represents iterations of a loop symbolically~\citep{baldoni_survey_2018}.
In symbolic execution, a function or loop summary usually relates the program state before the code runs to the state after~\citep{baldoni_survey_2018}.
Such a summary is not enough here, because the set of resident caches changes while the function or loop runs, not only at its end.
Our execution summary therefore records the order in which the program builds and reads spans.

\subsection{The execution summary}
\label{sec:se-semantics}

This section describes the symbolic semantics of \IR.
The key challenge in building a symbolic semantics is that one execution summary must stand for the program's execution on every input at once and be built without calling the model.

We follow the standard approach of executing the program on a symbolic input.
This leaves three things symbolic.
First, each variable's value becomes a symbolic expression whose leaves are the program's inputs.
Second, each \defterm{event} the symbolic execution records (a span construction, observation, copied statement or $\freeop$) carries a predicate that holds exactly when an execution reaches it.
Third, how many times an event occurs is bounded by a term in the shape, since an input may decide a loop's bound.

Formally, the symbolic semantics carries a \defterm{symbolic state} $(\hat\rho, g, h)$ through the program.
The state has three parts: an environment $\hat\rho$ binding every name in scope to a term, a \defterm{path condition} $g$, the standard notion of symbolic execution~\citep{de_boer_symbolic_2021}, holding when the branches taken reach the statement, and a \defterm{halt guard} $h$ holding when the execution has already ended, either by a $\stopkw$ or by raising.
The \defterm{live guard} $\lguard = g \wedge \neg h$ holds where control reaches the statement and the execution has not ended.
Ending the execution grows $h$ and leaves $g$ untouched, so $g$ records only which branches were taken.

\Cref{fig:trace} shows the grammar of the execution summary the symbolic semantics produces.
It is an ordered, tree-structured list of items recording the spans the program builds, the values it emits, the sites of its copied statements, and the frees it runs.

\begin{figure}[t]
\centering
\footnotesize
\[
\begin{array}{r@{\;}c@{\;}l@{\quad}l}
	\mathsf{Summary} & ::= & [\,\mathsf{Item}, \ldots, \mathsf{Item}\,] & \text{ordered} \\[2pt]
	\mathsf{Item}  & ::= & \Generation(\lguard, s) \mid \FFIResult(\lguard, s) \mid \RootConstruct(\lguard, s)
		& \text{a span built under } \lguard \\
	               & \mid & \Emititem(\lguard, \mathit{observed}) & \text{an observation} \\
	               & \mid & \CopySite(\lguard, \theta) & \text{a copied statement's site} \\
	               & \mid & \Directiveitem(\lguard, \freeop(u)) & \text{a } \freeop \text{ where it runs} \\
	               & \mid & \Armsitem(S_{\mathsf{then}}, S_{\mathsf{else}})
		& \text{which span-producing items each arm built} \\
	               & \mid & \Loopitem(k, [0, b), \mathsf{Summary}) \mid \Gatheritem(k, [0, b), \mathsf{Summary})
		& \text{summarized over } [0, b) \\
	               & \mid & \Blockitem(O, [\mathsf{Summary}, \ldots, \mathsf{Summary}])
		& \begin{tabular}[t]{@{}l@{}}a concurrent block's statements,\\ with its execution ordering $O$\end{tabular}
\end{array}
\]
\caption{The execution summary, the ordered list of items that represents every execution of a program. Here $s$ is a span's term, $\mathit{observed}$ the terms an observation reads, $k$ a loop or gather index and $b$ its bound; $\theta$, $u$ and $O$ are as in \cref{fig:core-grammar}.}
\label{fig:trace}
\Description{A BNF grammar for the execution summary: an ordered list of items, where an item is a generated span, a foreign-call result, or a constructed root, each under a live guard; an observation; the site of a copied statement, carrying its effect summary; a free directive at the point it runs; or a loop or gather summarized over a half-open interval whose body is itself an execution summary; or a concurrent block, holding the summary of each of its statements and its execution ordering.}
\end{figure}

\begin{figure}[t]
\centering
\footnotesize
\renewcommand{\arraystretch}{1.25}
\begin{mathpar}
	\inferrule*[right=\rname{S-Build}]{
		b \text{ symbolic} \quad k \text{ the loop's symbolic index} \quad \mathsf{summarizable}(\mathit{body}) \\
		\carried = \text{the loop's carried names} \\
		\hat\rho_{\carried} = \hat\rho[\, k \dmap k,\ c \dmap \underline{c}\ \text{for } c \in \carried \,],\ \text{each } \underline{c} \text{ a fresh symbol} \\
		\conf{\mathit{body},\ \hat\rho_{\carried},\ g,\ h_k} \bigstep \conf{\hat\rho_k,\ g,\ h_{k+1},\ \traceof{\mathit{body}}{k}}
	}{
		{\begin{array}[t]{@{}l@{}}
			\conf{\kw{for}\ k\ \kw{in}\ \rangekw(b) : \mathit{body},\ \hat\rho,\ g,\ h_0} \bigstep {} \\
			\quad \conf{\hat\rho\big[\, c \dmap \carryof{c}{b},\ \text{for } c \in \carried \,\big],\ g,\ h_b,\ [\, \Loopitem(k, [0, b), \traceof{\mathit{body}}{k}) \,]}
		\end{array}}
	}
\end{mathpar}
\[
	\begin{array}{r@{\;}c@{\;}l}
		\carryof{c}{0} &=& \hat\rho(c) \\
		\carryof{c}{n{+}1} &=& \hat\rho_n(c)\big[\, \underline{c'} \dmap \carryof{c'}{n} \;\big|\; c' \in \carried \,\big]
	\end{array}
\]
\caption[An example rule for symbolic execution]{
Symbolic execution for loops.
The body's $\traceof{\mathit{body}}{k}$ is constructed with the index $k$ and the bound $b$ symbolic.
$\carried$ is the loop's \defterm{carried names}, and the body and the code after the loop fix which they are: a name is carried when $\mathit{body}$ writes it and either $\mathit{body}$ reads it, on some path, with no write to it before the read, or the code after the loop may read it before writing it.
The body's symbolic execution leaves the environment $\hat\rho_k$, and $\hat\rho_n$ is that environment at some index $n$.
$\carryof{c}{n}$ is the value $c$ holds after $n$ iterations: the value from $\hat\rho_n$, but with values from earlier iterations substituted in.
$h_n$ is the halt guard after $n$ iterations, with $h_0$ the initial value.
$\Loopitem(k, [0, b), \traceof{\mathit{body}}{k})$ is the item the loop contributes to the execution summary.
In the item and in $h_{k+1}$, $\underline{c}$ stands for $\carryof{c}{k}$, the value $c$ holds when iteration $k$ starts.
}
\label{fig:trace-rules}
\Description{One inference rule. S-Build runs a loop body once at a symbolic index, at the halt guard the iterations before it left, and contributes one loop item. Every name the body writes and either reads, on some path, with no write to it before the read, or the code after the loop may read before writing it, is left as a symbol while the body runs, and the conclusion rebinds each to the value a recurrence gives it after the loop's symbolic number of iterations, the recurrence reading that name out of the body's output environment with the earlier iterations' values substituted in.}
\end{figure}

Below we describe at a high-level the symbolic semantics and refer to \appref{app:symbolic} for the full rule set.
Symbolic execution is the judgment $\conf{\pi,\ \hat\rho,\ g,\ h} \bigstep \conf{\hat\rho',\ g',\ h',\ \trace}$, which reads: executing statement $\pi$ in symbolic state $(\hat\rho, g, h)$ yields the updated symbolic state $(\hat\rho', g', h')$ and an execution summary $\trace$.
Sequencing concatenates $\trace$ with the summaries of the statements around it.

The summary holds the generation as a symbolic term $\genop(q, C)$ or $\genop(q, C, N)$ with seed $q$, prompt $C$ and, in the second, output cap $N$.
$\genop$ is uninterpreted: the analysis assumes only that equal arguments give equal outputs.
It therefore treats two generation terms as equal only when it can prove their arguments equal.
Not everything in \IR\ can be summarized, so the loop rule of \cref{fig:trace-rules} requires the predicate $\mathsf{summarizable}(\mathit{body})$. It holds only when each carried name that a copied statement writes is either carried only because the code after the loop may read it before writing it, or written and read in the body only inside copied statements and statements the symbolic semantics does not summarize.

\paragraph{Program paths}
In the execution summary, each event is paired with the conditions under which it occurs.
Specifically, each item that records an event is tagged by its live guard $\lguard$, so the item stands for that event on exactly the executions that satisfy $\lguard$.
A conditional therefore works as follows.
It runs each branch under the split path condition and records which spans each arm built.
It then merges the two environments~\citep{kuznetsov_efficient_2012}, keeping the shared term where they agree and selecting by the guard where they do not.

Loops need care, because execution costs depend on whether one iteration builds the same span as another and on which spans are resident at once.
The summary must therefore tell the spans of one index from another's.
Unrolling is not an option when the loop bound is itself symbolic.
We thus summarize such loops (\cref{fig:trace-rules}) instead.
Our summary of such a loop keeps the execution summary of the loop body, parametric in the loop index, because the spans each iteration builds and attends determine the cost.

\paragraph{Loop and gather summarization}
A loop has no fixed number of events. The summary of the events therefore has a term for the number of iterations of each loop.

One of the restrictions we put on loops is that every loop and gather that the symbolic execution summarizes has an \defterm{affine} bound (a sum of shape parameters and loop indices with integer coefficients plus a constant).
An item nested inside loops or gathers therefore stands for one event per combination of its enclosing indices, and those combinations form a \defterm{parametric polytope}: the integer tuples $(k_1, \dots, k_d)$ with $0 \le k_i < b_i$, where each bound $b_i$ is affine.
The inequalities thus have the program input shape as constants, which the summary leaves symbolic, so the polytope is parametric.
For example, a generation under $\kw{for}\ i\ \kw{in}\ \rangekw(n)$, $\kw{for}\ j\ \kw{in}\ \rangekw(i)$ builds one span per point of the triangle $0 \le j < i < n$, which holds $n(n-1)/2$ tuples for each value of $n$.

The summary has one item per site, and each span the item stands for is identified by the index tuple of the iteration that built it.
The spans a site has built by a given moment of the execution of a program are among the points of the site's polytope whose iterations have run by then.
Counting the spans resident at once, the quantity the bounds of \cref{sec:cost} are built from, therefore reduces to counting index tuples.
The \defterm{count} of a parametric polytope, or of a finite union of them, is its number of index tuples, as a function of the shape.
The count ignores the conditionals inside the loops, except that it may skip index tuples at which comparisons of affine expressions make a site's live guard false.
A conditional in an LM program usually tests generated text, which no static count can decide.
In every case, the count is an upper bound on the spans built.

A $\gatherkw$ summarizes similarly to how a loop does, except that its iterations are concurrent, so spans one nested item builds may be resident at once.

\subsection{Classification}
\label{sec:classification}

Each statement in the program will be treated as precisely as possible so that it can be associated with a symbolic bound on the resources it uses.
The program's resources are then bounded by combining them (\cref{sec:cost}).
In this section we describe how the analysis handles statements that cannot be fully summarized and classify statements by how precise the summary is.

\begin{definition}[Classification]\label[definition]{def:analysis}
A \defterm{classification} of a program assigns each statement of its body a class:
	{\centering
	\footnotesize
	\begin{tabularx}{\linewidth}{@{}l X X@{}}
	\toprule
	class & admissible when & contribution \\
	\midrule
	\emph{modeled} & the symbolic semantics summarizes the statement & its summary \\
	\emph{bounded} & the generations it performs and the tokens of the roots it builds and attends are each at most a term in the shape, and every span it may attend is one it builds itself or one held by a name it reads
		& those terms and, for every generation it performs, one rebuild of each span it may attend and of every span each of those spans attends, transitively \\
	\emph{copied} & always & one symbol per resource, each standing for the most of that resource any one execution of the statement spends.\\
	\bottomrule
	\end{tabularx}\par}
\end{definition}
A statement that is not modeled contributes one $\CopySite$ item to the summary, as a copied statement does. That item carries an effect summary $\theta$, which the compiler computes from the statement.

Many classifications may be admissible.
For example, the analysis could classify every statement as \emph{copied}, which would make the analysis trivial and non-informative.
To avoid this, the compiler computes the classification iteratively.
It starts by classifying every statement as modeled.
Where a rule of \cref{sec:se-semantics} refuses a statement, it demotes the smallest statement containing that refusal to the next class and runs again, until no statement is refused.

To instantiate an execution summary at an input against the model means to iterate its items in order, with the input's values for its symbols.
Output is emitted at two kinds of item.
Each $\Emititem$ emits the value observed there.
Each $\CopySite$ emits what running its statement against the model emits, with that statement run at the values held by the names $\theta$ declares it reads.
The outputs of a $\Gatheritem$'s iterations may interleave in any way that keeps each iteration's own order.
The outputs of a $\Blockitem$'s statements come in the order the statements are listed.
We can now formally state the adequacy of our symbolic execution.

\begin{theorem}[Adequacy]\label{thm:adequacy}
	Let $P$ be a \IR\ program, and $\iota$ an input.
	The outcomes that can result from instantiating $P$'s execution summary at $\iota$ against the model are exactly $\IRrefof{P}$, the outcomes of $P$ on $\iota$.
\end{theorem}

\section{Approximation of execution costs}
\label{sec:cost}
This section describes how the compiler derives \defterm{cost bounds}, upper bounds on the main quantities that contribute to the execution cost of a program.
A cost bound is a formula that no execution's cost exceeds. Its variables are the quantities of the input shape, the most tokens the model can emit at a call ($L_{\max}$) and symbols for each statement that has its own $\CopySite$ item.
The bounds are later used to optimize a program.
Our main focus is minimizing peak KV memory.
We also bound latency so that the optimizer can weigh it against peak memory.
These bounds are computed in a JIT fashion, from the program's text, the shape of its input and the model's $L_{\max}$.
They are upper bounds rather than exact costs because of the presence of branches (if statements) and because the number of tokens generated by each call is unknown.
These bounds are specific to programs that call a \SpanLM, because the counting procedure exploits the position-independence of its KV caches (\cref{def:kv}).

\Cref{sec:cm-residency} defines the three costs the analysis approximates, \cref{sec:cm-residency-model} describes the data structure constructed from the execution summary, and \cref{sec:cost-model} describes how upper bounds are built.

\subsection{The runtime and execution cost}
\label{sec:cm-residency}

This section gives a precise meaning to the execution costs we consider in this paper. To this end, we describe the \defterm{runtime}, a cost semantics that links every span with the memory its cache uses.
The runtime is a \emph{refinement} of the reference semantics: every execution in the runtime has an outcome the reference admits.

In the runtime a span is a \emph{location} $\ell$, and an immutable \emph{store} $\mu$ holds each constructed span's cell $\mu(\ell) = (c, C)$, its content $c$ and scope $C$.
A \defterm{resident set} $\Rset$ records which caches are materialized in device memory.
The cache at $\ell$ is counted at $\sizekv(\mu, \ell)$, its content's length at one KV entry per token.

In the runtime's semantics, a \defterm{prefill} materializes a cache and \defterm{decode} is the generation $\gensem$.
A model call takes two steps: its start prefills the caches it attends, and its end stores the generated span.
The call is \defterm{in flight} between the two.

A \defterm{thread} is one sequential part of an execution: the program body, one iteration of a $\gatherkw$, or one statement of a concurrent block.
Threads step in any order, so several calls can be in flight at once.
Building a span does not materialize its cache; the cache becomes resident only when the first generation that needs it prefills it.
The runtime evicts only at a $\freeop$.
Prefilling a cache needs the caches of its scope's members, so it first prefills any of them that are not resident.

The runtime counts with the three measures of \cref{sec:semantic-model}, in tokens. By \cref{ax:cache-size,ax:tokens-spent}, a cell's cache holds at most $|c|$ KV entries, prefilling it costs $|c|$, and a decode costs the number of tokens it generates.
We use the runtime semantics to define the following three quantities, each a function of an execution:
{\small
\begin{align*}
  \peakkv &\;=\; \max_{p\ \text{in the execution}}\ \Bigl[\
    \underbrace{\textstyle\sum_{\ell \in \Rset_p \cup \mathsf{att}_p} \sizekv(\mu_p, \ell)}_{\text{caches held at } p}
    \;+\; \underbrace{\mathsf{inflight}(p)}_{\text{KV of the calls in flight at } p}
  \ \Bigr] \\
  \workm &\;=\; \firstprefill \;+\; \gendecodes \;+\; \redprefill \\
  \latency &\;=\; \chaindecodes \;+\; \roundratio \cdot \promptrounds \\
  &\qquad \;+\; \prefillratio \cdot (\firstprefill + \redprefill)
\end{align*}
}

The formulas above summarize these costs. Please refer to \appref{app:runtime-cost} for the full definition over the runtime's rules.

An execution's \defterm{peak KV} is the most KV it requires resident after any one of its steps, the quantity a memory budget must accommodate.
The maximum runs over the steps $p$ of an execution, with $\Rset_p$ and $\mu_p$ the resident set and the store after $p$, and $\mathsf{att}_p$ the caches the calls in flight at $p$ attend, which stay on the device until each call ends even if another thread frees them.
The second term, $\mathsf{inflight}(p)$, is the KV held by the model calls in flight at $p$.
It consists of the tokens each call decodes, held from the call's start, together with its \defterm{framing}.
The framing is the chat template a backend wraps a prompt in and holds while the call runs.
A cache's size per token is architecture dependent~\citep{ainslie_gqa_2023} but it is constant for every token, so in the analysis we count memory in tokens.

An execution's \defterm{work} is the number of tokens it prefills or decodes.
\defterm{First prefills} are the tokens cached for the first time, including the framing of every model call.
The \defterm{generation decodes} are the tokens the model generated.
The \defterm{redundant prefills} are the tokens prefilled again, as when a generation attends a location whose cache was freed.

An execution's \defterm{latency} is the time it takes, under the assumption that concurrent generations decode as one batch.
Our experiments measure it as \defterm{wall time}, the elapsed time of an execution, but the compiler models it in decode steps, as the formula above does.
A \defterm{forward pass} is one pass of the model over the tokens it holds.
A \defterm{chain of generations} links generations the program orders, each beginning only after the one before it completes.

Generations that are left unordered by the program lie on different chains and share their decode steps.
Here, \defterm{chain decodes} are the decode steps on the execution's longest chain, the chain that maximizes the sum of its decode steps and $\roundratio$ times its number of generations.
The \defterm{prompt rounds} are forward passes (also along the longest chain) that decode nothing, one before each generation's decode steps.
Prefilled tokens count over the whole execution rather than along the chain.

Two runtime-specific ratios convert prompt rounds and prefilled tokens into decode steps: $\roundratio$ is the number of decode steps one prompt round counts as, and $\prefillratio$ is the number of decode steps one prefilled token adds to the forward pass that holds it.
Both depend on the runtime and on the framing it wraps each call in, so they are measured by profiling that runtime with that framing.

Each term of the latency counts computation the model actually does: forward passes and the tokens they process.
Real runtimes may have implementation-specific overheads not considered by this model.

\subsection{A data structure to encode residency}
\label{sec:cm-residency-model}

The execution costs depend on \defterm{residency}: which caches are resident after each step of an execution.
In this section we describe a data structure that records, for every execution the summary represents, which spans the summary's generations, foreign calls and root constructions may build and how large they can be.

The \defterm{residency data structure} represents residency symbolically.
It is a quadruple $\langle \mathcal{F}, E, \mathsf{gaps}, \mathsf{arms} \rangle$, constructed from the execution summary and later used to put bounds on a program's execution costs.
We summarize the construction of this data structure (see \appref{app:cost-residency} for details).

Each span-producing site of the summary, a generation, a foreign-call result, or a root construction (a literal, an input or a $\detachop$), becomes a \defterm{family}, which stands for every span that site builds.
Here, $\mathcal{F}$ is the finite set of those families.
Each family $F \in \mathcal{F}$ carries its \emph{domain} $\dom(F) \subseteq \mathbb{Z}^{d}$, the parametric polytope of \cref{sec:se-semantics} in the $d$ indices its enclosing items range over, less some index tuples at which comparisons of affine expressions make its site's live guard false.
It gives each member $F_k$, the span built at the index tuple $k \in \dom(F)$, a size $\mathsf{size}(F, k)$ in tokens. The size is a term in the input shape, $L_{\max}$ and the symbols of the statements that have their own $\CopySite$ item, rather than a number.

The set $E$ holds an edge $F \to G$ wherever a member of $F$ attends a member of $G$.

A \defterm{timestamp} is a tuple of integers naming one instance of an item of the execution summary.
From the outermost level inward, it interleaves, at each nesting level, the position of the item in its list with the iteration index of the enclosing loop.
Ordered lexicographically, timestamps list the item instances of an execution in the order a sequential execution reaches them, as in the polyhedral model~\citep{feautrier_dataflow_1991}.

The function $\mathsf{gaps}$ maps each family to a finite set of pairs of timestamps.
The pairs encode the intervals of each member's \defterm{lifetime}.
Every member's lifetime runs from when it first occupies memory to the program's end.
A generated member's tokens occupy memory at its construction, because the model holds them while decoding them.
A root or a foreign result occupies memory only from its first attend.

A \emph{read} of a member is an instance of a $\Generation$ item that may attend it, directly or by first prefilling a span whose scope holds it, or of a $\CopySite$ item whose statement may attend it, directly or through a span whose scope holds it. A \defterm{gap} is a maximal interval of the lifetime with no read inside it.
Freeing a member across a gap can lower peak KV memory.
The member must then be prefilled again before its next read, if any.

The finite sequence $\mathsf{arms}$ holds one record per $\kw{if}$ of the summary, naming the families each of its arms built.

\begin{figure}[t]
\centering
\begin{subfigure}[t]{0.23\linewidth}
\vspace{0pt}
\begin{lstlisting}[language=spanpython,basicstyle=\ttfamily\tiny]
def triage(items, key, model):
  notes = ()
  for i in range(len(items)):
    if items[i] == key:
      n = model.generate(
        f"full {items[i]}",
        seed=(i,))
    else:
      n = model.generate(
        f"skim {items[i]}",
        seed=(i,))
    notes = notes + (n,)
  return notes
\end{lstlisting}
\caption{the program}
\label{fig:trace-example-program}
\end{subfigure}\hfill
\begin{subfigure}[t]{0.30\linewidth}
\vspace{0pt}
\begin{lstlisting}[basicstyle=\ttfamily\tiny]
Loop(e, [0, N), ...)
  RootConstruct(true, F0 = items[e])
RootConstruct(true, F1 = key)
Loop(i, [0, N), ...)
  RootConstruct(items[i] == key,
    F2 = root("full "))
  Generation(items[i] == key,
    F3 = gen((i,),
      scope(root("full "), items[i])))
  RootConstruct(not items[i] == key,
    F4 = root("skim "))
  Generation(not items[i] == key,
    F5 = gen((i,),
      scope(root("skim "), items[i])))
  Arms({F2, F3}, {F4, F5})
Loop(k, [0, N), ...)
  Emit(true,
    content(ite(items[k] == key,
      F3[k], F5[k])))
\end{lstlisting}
\caption{its execution summary}
\label{fig:trace-example-trace}
\end{subfigure}\hfill
\begin{subfigure}[t]{0.44\linewidth}
\vspace{0pt}
\centering
\scriptsize
\setlength{\tabcolsep}{4pt}
\begin{tabular}{@{}l l l l@{}}
\toprule
family & size & domain & gaps \\
\midrule
$F_0$ & $\ell_{\mathit{items}}$ & $0 \le e < N$ & $[i.1 \to i.3]$, $[i.3 \to \textsc{end}]$ \\
$F_1$ & $\ell_{\mathit{key}}$ & $\{()\}$ & none \\
$F_2$ & its text & $0 \le i < N$ & $[i.1 \to \textsc{end}]$ \\
$F_3$ & $L_{\max}$ & $0 \le i < N$ & $[i.1 \to \textsc{end}]$ \\
$F_4$ & its text & $0 \le i < N$ & $[i.3 \to \textsc{end}]$ \\
$F_5$ & $L_{\max}$ & $0 \le i < N$ & $[i.3 \to \textsc{end}]$ \\
\bottomrule
\end{tabular}

\vspace{1ex}
\begin{tabular}{@{}l@{\quad}l@{}}
edges $F \to G$ & $F_3 \to F_2$, \; $F_3 \to F_0$, \; $F_5 \to F_4$, \; $F_5 \to F_0$ \\
arms & $\mathsf{then}\ \{F_2, F_3\}$, \; $\mathsf{else}\ \{F_4, F_5\}$ \\
\end{tabular}
\caption{its residency data structure}
\label{fig:rdm}
\end{subfigure}
\caption{A program, its execution summary, and the residency data structure at $N$ elements of $\mathit{items}$. Items in the loop stand for all $N$ iterations. The first loop has no counterpart in the program: it records that $\mathit{items}$ holds $N$ root spans, one per element, so each element is accounted for once. The last loop corresponds to emitting each returned note. $\ell_{\mathit{items}}$ is the token length of the longest element of $\mathit{items}$, which sizes every element. $\ell_{\mathit{key}}$ is the token length of $\mathit{key}$. Abbreviated for display.}
\label{fig:trace-example}
\Description{A thirteen-line Python program that loops over items and, under a branch on whether the item's content equals the key's, generates either a full summary or a skim. Beside it, its execution summary, showing a root for the key, then one root and one generation item per arm, each carrying the branch condition as its guard, an arms record naming the families each arm built, and a closing loop that observes whichever arm ran. Beside that, a table of six span families. Each row gives the family's index, its size in tokens, its domain, and its gaps. Below the table, the dependency edges between families, and the arms record naming which families the then-arm and the else-arm each built.}
\end{figure}

A generation is sized at the smaller of its output cap and $L_{\max}$, or at $L_{\max}$ if it has none.
A foreign result is sized at the $\kw{max\_size}$ stated in its function's declaration.

The residency data structure is constructed by iterating over the execution summary.

As an example of how the construction works, consider the execution summary of \cref{fig:trace-example}.
The construction enters the summary's loop item with its index and bound, so each generation and root inside it create one family whose domain is that box, since their guards compare content rather than affine expressions. The span families $F_2$ through $F_5$ each stand for up to $N$ members, at most one per iteration, as bounded by their domain.
The single edge $F_3 \to F_0$ therefore stands for up to $N$ dependences.
The reads of a member split its lifetime in the same index, which is why $F_0$, read in both arms, carries the gaps $[i.1 \to i.3]$ and $[i.3 \to \textsc{end}]$.

\subsection{The cost bounds}
\label{sec:cost-model}

Here we summarize the construction of the cost bounds.
They are built from the execution summary and the residency data structure (\cref{sec:cm-residency-model}) and are later used by the compiler to optimize the input program.

We write each bound with a bar over the symbol of the cost it bounds:
\begin{align*}
  \peakkv(\xi) &\;\le\; \peakkvhat \;=\; \max\Bigl(\max_{p}\ \mathsf{held}(p),\ \max_{o}\ A_o,\ \max_{c}\ A_c\Bigr) \\
  \workm(\xi) &\;\le\; \workmhat \;=\; \firstprefillhat + \gendecodeshat + \redprefillhat \\
  \latency(\xi) &\;\le\; \latencyhat \;=\; \chaindecodeshat + \roundratio \cdot \promptroundshat + \prefillratio \cdot (\firstprefillhat + \redprefillhat)
\end{align*}

The formulas above summarize the bounds.
\Appref{app:cost} states each formula in full, including how conditional arms, output caps and $\freeop$ decisions are modeled.

Here, $\xi$ is an execution in the runtime, and $p$ ranges over timestamps.
Each step of $\xi$ that an item of the summary records has the timestamp of that item's instance, and no other step changes the store or the resident set.
The tokens held at $p$, $\mathsf{held}(p)$, are the sum of three terms.
The first is the summed size of the members whose lifetime has begun by $p$ and that may be resident at $p$ under the program's $\freeop$ decisions.
The second is one $\mathsf{framing}$ for each of the summary's generations in flight at $p$.
The third is the tokens allocated by each statement that has its own $\CopySite$ item and is reached by $p$, its own calls' framing included.

The sum at one timestamp evaluates all of a $\gatherkw$'s iterations at the same point of the body, but the iterations run unordered, so each can reach its own maximum at a different point.
The outer maximum therefore also takes, for each instance $o$ of a $\gatherkw$, a bound $A_o$ that accounts for each iteration at its own maximum.
Each instance of a concurrent block runs its statements in \defterm{phases} that run one after another, and a phase ends exactly where every later statement must wait for every earlier one.
The statements of a phase may interleave, so the outer maximum also takes, for each phase $c$ that holds two or more statements and in which $\mathsf{held}$ may rise, a bound $A_c$ that counts every span resident at some point of $c$ as resident throughout $c$.
Each of $A_o$ and $A_c$ also charges the tokens allocated by the statements with their own $\CopySite$ item reached by the end of $o$ or $c$, their own calls' framing included, and $\mathsf{framing}$ times a bound on how many of the summary's generations the threads of $o$ or $c$ can have in flight at once.

The work and latency bounds are sums.
The first prefill bound adds each attended member's size once, and the framing of each model call.
The generation decode bound adds each generated member's size.
The redundant prefill bound adds a member's size again where the program frees it and a later read rebuilds it.
The latency's two bounds of its own, $\chaindecodeshat$ and $\promptroundshat$, bound the decode steps and the generations of every chain of generations, rather than of the whole execution.

The compiler constructs each bound by counting index tuples for the input shape at JIT time.
Because a bounded statement contributes one $\CopySite$ item to the execution summary, as a copied statement does, the summary holds none of its generations' output caps, so each of those generations is sized at $L_{\max}$.
A bound combines the counts of index tuples at the observed shape with terms for each statement $r$ that has its own $\CopySite$ item.
The terms include the tokens $\mathsf{alloc}_r$ that $r$ allocates, the length $\mathsf{assigned}_r$ of the longest span in a value $r$ assigns to a name, and the tokens $\mathsf{refill}_r$ that $r$ prefills again inside itself.

Each bound is also a function of the program's $\freeop$ decisions: one $\{0,1\}$ variable per family $F$ and pair in $\mathsf{gaps}(F)$, which is $0$ where the program frees $F$'s members across the gaps that pair encodes.
This structure lets the compiler optimize (\cref{sec:opt-residency}) placement of $\freeop$ by mixed integer linear programming (MILP).
As an example, consider \redprefillhat.
A re-prefill rebuilds the freed span together with any freed span its scope reaches.
A gap's term in the redundant prefill bound therefore also depends on the variables of the gaps of every span its member's scope reaches, which makes the bound multilinear in those variables.

We now formally state the soundness of this analysis.

\begin{theorem}[Soundness of the cost analysis]\label{thm:cost-soundness}
	Let $P$ be a \IR\ program, $\iota$ an input to $P$, and $\sigma$ the shape of $\iota$.
Let the model satisfy \cref{ax:cache-size,ax:tokens-spent} and emit at most $L_{\max}$ tokens at every call: $\lvert f_{\text{LM}}(q, K) \rvert \le L_{\max}$ for every $q \in \Seed$ and every $K \in \kvf^{*}$.
	No execution $\xi$ of $P$ on $\iota$ spends more than the bounds predict:
	\[
	  \begin{gathered}
	  \peakkv(\xi) \;\le\; \peakkvhat(P, \sigma, L_{\max})
	  \quad
	  \workm(\xi) \;\le\; \workmhat(P, \sigma, L_{\max})
	  \quad\text{and} \\
	  \latency(\xi) \;\le\; \latencyhat(P, \sigma, L_{\max}).
	  \end{gathered}
	\]
	At every step of every execution $\xi$ of $P$ on $\iota$, the caches held have sizes $\normkv{\cdot}$ that sum to at most $\peakkvhat(P, \sigma, L_{\max})$.
\end{theorem}

\Cref{thm:cost-soundness} applies to every \IR\ program, including those with Python statements. This is because, unless a copied statement lies inside a statement that is not modeled, its resources enter the bounds as new symbols, called \defterm{unknowns}, each standing for the most of that resource any one execution of the statement spends. The theorem therefore covers the costs that can be modeled, but leaves each such statement's costs as those symbols.

\section{The optimizer}
\label{sec:optimizers}

Here we describe the program optimizer used by our compiler. An optimizer turns a program $P$ into a program $P'$ that \emph{refines} it (\cref{sec:pm-dynamic-semantics}). The optimizer may change how $P$ holds spans in memory and how often $P$ recomputes them, but it may not change the values emitted, their order, or how the program ends. That is, every outcome $P'$ may have is one that $P$ may have.

Our optimizer minimizes a weighted sum of two of the cost bounds of \cref{sec:cost-model}, those on the peak KV memory, $\peakkvhat$, and the latency, $\latencyhat$.
Their weights $w_{\mathrm{peak}}$ and $w_{\mathrm{lat}}$ are nonnegative and configured as hyperparameters, and the optimization problem is
\begin{equation}
\label{eq:objective}
  \min_{P' \in \Programs}\; w_{\mathrm{lat}}\,\latencyhat(P', \sigma, L_{\max}) \;+\; w_{\mathrm{peak}}\,\peakkvhat(P', \sigma, L_{\max})
  \quad \text{subject to} \quad P' \;\refines\; P.
\end{equation}
Here $\Programs$ is the set of well-typed \IR\ programs, and $\sigma$ is the shape of the input the compiler was called on.

The optimizer approximately solves the optimization problem through a graph search described below.
It structures the optimization problem into two levels: a search in a graph of programs and an optimization of a program's residency directives.
The optimizer's output refines its input, as stated below.

\begin{theorem}[Semantic preservation]\label{thm:constructive-sound}
	Let $P$ be a well-typed \IR\ program, $\iota$ an input, and $P'$ the program the optimizer emits from $P$.
	Then $P'$ is well-typed, and it has on $\iota$ only outcomes $P$ has there:
	\(
	  \IRrefof{P'} \;\subseteq\; \IRrefof{P}.
	\)
\end{theorem}

\subsection{The graph of programs}
\label{sec:opt-graph}

The outer loop of the optimizer formulates the program optimization problem as a graph search.

Each node of the graph is a program.
An edge from program $P_1$ to $P_2$ exists when $P_2 \in \mathsf{rewrites}(P_1)$, where $\mathsf{rewrites}(P_1)$ is the set of well-typed programs that one application of a rewrite turns $P_1$ into.
The cost associated with a node is the objective in \cref{eq:objective} with weights given by the user.

The system implements six rewrites, and it also reorders statements and parallelizes them (below).
Each rewrite has preconditions that must hold for it to be applicable.
\Appref{app:metatheory} states them in full.
The optimization is structured as a search because the rewrites have tradeoffs which change program to program.

\defterm{Serialization} turns a $\gatherkw$ into a $\kw{for}$ that builds the collected values one at a time, in index order.
It can lower the number of spans resident at once and raise the number of chain decodes.
\defterm{Common-subexpression elimination} applies where several statements build a span identically: it builds that span once and redirects their reads to it.
It can lower the number of generation decodes.

\defterm{Loop-invariant code motion} moves a composition or a generation whose operands do not vary across a loop's iterations out of the loop.
For a composition it can lower the number of first prefills.
For a generation it can lower the numbers of generation decodes and of chain decodes together.

\defterm{Loop parallelization} turns a $\kw{for}$ that collects one value per iteration, no iteration reading what another wrote, into a $\gatherkw$.
It can lower the number of chain decodes, reversing serialization's tradeoff.
\defterm{Loop fission} splits a loop into one $\gatherkw$ per generation in the loop body, followed by the loop reading the gathered values.
It can lower the number of chain decodes too.

\defterm{Strip mining} sets a \defterm{group size} $w$ on a $\gatherkw$.
The $\gatherkw$ then runs its iterations in groups of $w$, one group after another, so at most $w$ run at once.
It can lower the number of spans resident at once and raise the number of chain decodes.

\defterm{Statement reordering} swaps two adjacent statements when neither reads or assigns a variable the other assigns, neither can stop the program, and at most one of them emits output or can end the program.
It changes which spans are resident at the same time, which can lower the peak.
\defterm{Statement-level parallelization} turns consecutive statements into a concurrent block that waits only where their dependences require.
It can lower the number of chain decodes.

\subsection{The search}
\label{sec:opt-search}

The optimizer explores the graph with a standard best-first search.

\paragraph{Graph search}
Initially the graph contains the input program.
A queue orders non-expanded nodes by cost.
In each iteration the least-cost node is popped and the nodes its rewrites generate are added, until a declared number of nodes has been added or none is left.
When the search stops, a program with the lowest cost in the graph is returned.

\paragraph{Residency placement}
\label{sec:opt-residency}
The residency optimization problem (\textit{when should spans be evicted from the GPU?}) is solved by mixed integer linear programming over the $\freeop$ decision variables of the cost bounds.
This yields a \defterm{Pareto frontier} of programs (\appref{app:code-frontier}): those whose placement no other placement improves on, that is, no other placement has peak KV memory and redundant prefill both at most as high and one of them lower.
Within one node, a placement affects latency only through redundant prefill, since the decode steps, prompt rounds and first prefills are the same whichever spans are freed.
For any weights, some placement that minimizes the objective of \cref{eq:objective} at that node therefore lies on the frontier.
The optimizer traces the frontier by solving repeatedly with the CBC solver~\citep{johnjforrest_coin-orcbc_2019}, each time with a memory budget just below the peak of the previous solution.
The user-given weights are then used to select a program from that frontier.

\section{\TheSystem}
\label{sec:compiler}

\TheSystem\ is the optimizing compiler that assembles the components of the previous sections into one pipeline.
Given a Python program source and an objective, it lowers the source to \IR, type-checks it, analyzes it, optimizes it, and emits the resulting program (\appref[the pseudocode]{app:code-compile}).

The unit of compilation is a function of \src, the subset of Python the compiler recognizes: a Python function decorated with \texttt{@compile}, along with the functions it calls.
The function receives the model as a parameter, and we assume this model implements the runtime (\cref{sec:cm-residency}).

Lowering first applies passes on the Python source, such as conversion to A-normal form, each of which leaves code it cannot rewrite unchanged.
Some of these passes specialize the program to its input, for instance by replacing an \texttt{if} statement whose test depends only on the input with the branch it takes on that input, and the program they produce asserts each fact about the input they relied on.

Write $\behof{X}$ for the outcomes $X$ has on a given input, where $X$ is a \src\ function, a \IR\ program or an emitted program. For a \IR\ program, $\behof{X}$ is $\IRrefof{X}$. A \src\ function and an emitted program are Python code, and we assume Python's semantics gives their outcomes in the same form, an output stream paired with how the execution ends. The \emph{encoding} of an input of a \src\ function is the \IR\ input it denotes.

\begin{definition}[Preserving translations]\label[definition]{def:preserving-translations}
	Lowering is \emph{preserving} when, on every input on which a \src\ function terminates, the \IR\ program it produces for that input has on the encoded input only outcomes the function has.
	Emission is \emph{preserving} when every execution of the target program it produces on an input $\iota$ is matched by an execution of the \IR\ program on the encoding of $\iota$. The matching \IR\ execution must have the same outcome, and its peak KV, work, and latency must each be at least the emitted execution's.
\end{definition}

We now formally state the main guarantee that the compiler provides.

\begin{theorem}[Pipeline preservation]\label{thm:pipeline}
	Let lowering and emission be preserving (\cref{def:preserving-translations}), $f$ be a \src\ function, $\iota$ an input on which $f$ terminates and for which $f$ lowers to a well-typed \IR\ program, and $Q$ the program \TheSystem\ emits for $f$ and $\iota$.
	Then $Q$ has on $\iota$ only outcomes $f$ has there:
	\(
	  \behof{Q} \;\subseteq\; \behof{f}.
	\)
\end{theorem}

We assert, without proof, that our implementations of lowering and emission are preserving, because a formal proof requires formalization of Python semantics.

\section{Validation}
\label{sec:experiments}

Our experiments are designed to answer the following research questions.
\begin{enumerate*}[series=researchquestions, label=\textit{RQ\arabic*}:, ref=RQ\arabic*]
	\item\label{rq:existing} \emph{Under existing realizations of position-independent caching, does \TheSystem obtain performance benefits over the original program, run either on the same realization or on an inference engine with automatic prefix caching?}
\end{enumerate*}
\begin{enumerate*}[resume*=researchquestions]
	\item\label{rq:approximation} \emph{Does the approximate nature of existing realizations impact our measurements, and if so, how?}
\end{enumerate*}
\begin{enumerate*}[resume*=researchquestions]
	\item\label{rq:idealized} \emph{What are the optimization limits achieved by our compiler under a simulation of an \emph{idealized} realization of a position-independent caching model?}
\end{enumerate*}

\paragraph{Realizations of \SpanLM}
\SpanLM\ is a semantics which models position-independent caching.
As discussed, several published methods \emph{approximately} realize these semantics.
We run each program in our corpus over three of these realizations:
\begin{enumerate*}
\item EPIC~\citep{hu_epic_2025},
\item Block-Attention~\citep{ma_block-attention_2024}, and
\item KVLink~\citep{yang_kvlink_2025}.
Block-Attention and KVLink each run on a checkpoint that the method's own authors fine-tuned for it.
\end{enumerate*}
None of these methods are our contribution and we refer to them as \defterm{span runtimes}.
We follow MiniPIC's~\citep{ordonez_minipic_2026} design for the inference engine.

Our comparisons use two baselines, which differ in the engine the original program runs on.

\paragraph{Baseline (APC)}
As a baseline, we run the original program on an inference engine with automatic prefix caching (APC) rather than a span runtime. We run it once for each model backbone the span runtimes use.
This baseline is the standard caching mechanism in production inference engines.

\paragraph{Baseline (No rewrites)}
For each of the span runtimes, we also run the original program but with the span runtime.
This controls for the compiler, separating improvements due to the runtime from those due to the compiler. This baseline can reuse a cache the execution has already computed for a span with the same content, and it keeps the caches of spans the program no longer holds.

For simplicity and uniformity, all the systems are implemented as a layer on top of HuggingFace Transformers.
\Appref[the experimental setup]{app:experimental-material} describes the models, the stack, the tokenizer sizing and the hardware.
We aggregate each program's measurements with one median over every combination of a program input and a runtime, where each value is itself the median over three repeated runs, each with its own generation seed.
We compile each program under two objectives.
The memory objective sets $w_{\mathrm{peak}} = 1$ and $w_{\mathrm{lat}} = 10^{-6}$, and the time objective sets $w_{\mathrm{lat}} = 1$ and $w_{\mathrm{peak}} = 0$.
We report peak memory under the memory objective and latency under the time objective.
Programs are compiled before they are measured, so wall time excludes compilation.

\paragraph{The corpus}
\label{sec:corpus}
We use external program suites of prior systems for LM programs, for a total of \CorpusPrograms\ programs.
We draw the programs from SGLang~\citep{zheng_sglang_2024} (\OriginSglangPrograms), Parrot~\citep{lin_parrot_2024} (\OriginParrotPrograms) and DSPy~\citep{khattab_dspy_2023} (\OriginDspyPrograms).
We also use VerbAlg (\VerbAlgPrograms), a library of classic algorithms with a component replaced by a model call.
We obtained VerbAlg from its author and use it with permission.
In addition, we take \OriginMelleaPrograms\ examples from the \texttt{mellea} library~\citep{mellea_contributors_generative-computingmellea_2026} and \OriginFastchatPrograms\ programs from FastChat~\citep{zheng_judging_2023} that use a model to judge answers.
Most programs run on inputs from the upstream sources; the VerbAlg programs run on synthesized inputs.

\HeldOutCap\ programs are held out; each either has a feature we do not support or raises an error in its own code on a model we measure on. The features we do not support include a loop over interactive input, a model call returning the most likely next tokens over the whole vocabulary, and a separate reasoning channel.
One corpus program, hop, raises on KVLink in every repeat and is measured on the other two runtimes.

\paragraph{Annotations}
To prepare the corpus we made local changes bringing the source into the form our programming model requires.
The rubric allows eight edits (\appref{app:porting-rubric}).
Four change how the program calls the model: pass the model as a parameter, write out the prompt the system assembled, turn concurrent calls into a gather, and remove per-call generation settings, such as a temperature, which our model interface cannot express (\appref{app:porting-rubric}).
Four change the program's boundary: wrap a non-model step as an uninterpreted function, pass in the data the program reads, return the value its driver records, and make the batch driver the entry point.
Every variant we measure, the APC baseline included, runs the same ported program.
Nine programs also carry a patch that splits a prompt the compiler sees as one piece into the parts it is built from, so the compiler can reuse a part that repeats across calls; the prompts' text is unchanged (\appref{app:rubric-tiers}).

Some edits only make explicit what the original framework did implicitly, such as assembling a prompt, so they do not change the program's behavior. Excluding them, preparing a program changes a mean of \PortingAnnotationMeanNum\ lines (interquartile range \PortingAnnotationQuartileLowNum\ to \PortingAnnotationQuartileHighNum) against a mean upstream length of \PortingAnnotationUpstreamMeanNum\ lines.
The rubric was applied by an LM agent (Claude Opus 5.5).

\subsection{RQ1: performance on real programs with real runtimes}
\label{sec:rq-existing}

\begin{figure}[tbp]
    \centering
    \input{src/media/figures/compiler_effect/panel_titles}
    {\footnotesize\ResultsLegendRow}\par\smallskip
    \begin{subfigure}[b]{0.495\linewidth}
        \includegraphics[width=\linewidth]{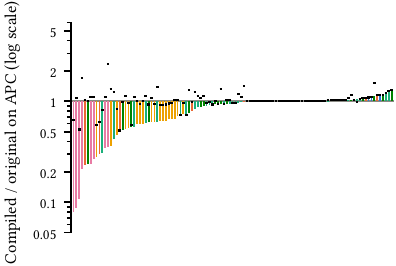}
        \caption{\CompilerEffectPanelATitle}
        \label{fig:compiler-effect-memory}
    \end{subfigure}\hfill
    \begin{subfigure}[b]{0.495\linewidth}
        \includegraphics[width=\linewidth]{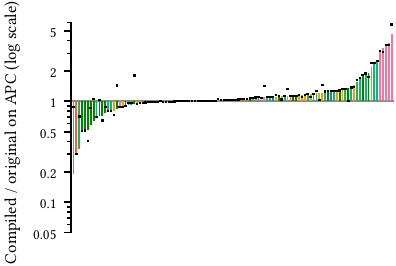}
        \caption{\CompilerEffectPanelBTitle}
        \label{fig:compiler-effect-time}
    \end{subfigure}
    \caption{
    Compilation results (lower is better), program by program: peak on-device GPU memory (excluding model weights) and end-to-end wall time; each program compiled under each corresponding objective.
    The plots show the cost of the compiled program on the span runtimes divided by the cost of the original program on APC. Each bar is drawn from the line at $y=1$.
    E.g., a bar at $0.5$ means half the cost, a bar at $2$ means twice the cost.
    A bar's color is the suite the program was taken from.
    Each panel sorts the programs in the order of its ratio.
    The ticks represent the baseline of the program \emph{without rewrites}.
    A program that makes a single model call leaves the compiler little to optimize, so its bar sits at or near its tick.
    }
    \label{fig:compiler-effect}
    \Description{Two bar charts side by side, peak GPU memory on the left and wall time on the right, each with a logarithmic vertical axis of ratios.
    Each program has one vertical bar in each chart, drawn from a solid horizontal reference line at a ratio of one.
    A bar hanging below the line means the quantity fell and a bar rising above it means it rose.
    The bar is colored by the suite the program came from.
    Each chart orders its columns by its own ratio, so each reads from the largest saving on the left to the largest increase on the right.
    The columns carry no program names here; the appendix draws the same measurements with each program named.
    }
\end{figure}

In what follows we aggregate measurements with the geometric mean of every program's ratio to the indicated baseline.
To see why, assume as an example that the compiler halved the cost of one program and doubled the cost of another. The aggregate should then reflect that there is no overall improvement, and the geometric mean achieves this.

\paragraph{\TheSystem\ reduces peak GPU memory.}
We first compare against the program as written (no optimizing rewrites), run on the same span runtime. Against it, the compiled program lowers peak GPU memory (\cref{fig:compiler-effect-memory}) by \FigureMemoryNoRewritesCorpusReductionNum\% across the corpus.
It lowers peak memory on \FigureMemoryNoRewritesLowerPercentNum\% of the programs, and on those by \FigureMemoryNoRewritesLoweredReductionNum\%.
Against the original program on the baseline APC runtime, it lowers peak GPU memory by \FigureMemoryCorpusReductionNum\% across the corpus, on \FigureMemoryLowerPercentNum\% of the programs, and on those by \FigureMemoryLoweredReductionNum\%.

\paragraph{Latency depends on the objective}
Again comparing to no-rewrites, under the time objective we find the effect of the compiler to be neutral when aggregated across the corpus. In aggregate, the compiled program's wall time is \FigureWallNoRewritesCorpusRatio\ times that of the program as written on the same span runtime.
Under the memory objective, the compiled program's wall time is \FigureWallMemoryObjectiveNoRewritesCorpusRatio\ times that of the program as written, the price of its lower peak memory.
However, compared to the APC baselines, the compiled program run on the span runtimes takes \FigureWallCorpusRatio\ times as long across the corpus, and exceeds APC on \FigureWallExceedPercentNum\% of the programs.
\Cref{sec:rq-approximation} traces one cause on the FastChat programs.

\subsection{RQ2: impact of imperfect runtimes}
\label{sec:rq-approximation}

\begin{figure}[tbp]
    \centering
    \captionsetup[subfigure]{font=footnotesize}
    {\footnotesize\ResultsLegendRow}\par\smallskip
    \begin{minipage}[t]{0.485\linewidth}
        \centering
        \input{src/media/figures/fastchat_detach/panel_titles}
        \begin{subfigure}[b]{0.47\linewidth}
            \includegraphics[width=\linewidth]{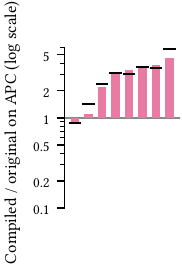}
            \caption{\FastchatDetachPanelATitle}
            \label{fig:fastchat-detach-original}
        \end{subfigure}\hfill
        \begin{subfigure}[b]{0.47\linewidth}
            \includegraphics[width=\linewidth]{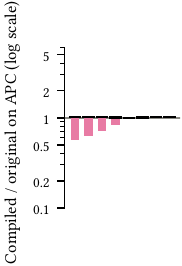}
            \caption{\FastchatDetachPanelBTitle}
            \label{fig:fastchat-detach-fixed}
        \end{subfigure}
        \caption{
        Case study: wall time, program by program, of the FastChat judge suite as written and with the problematic prompt of each program manually detached.
        Each panel is read as in \cref{fig:compiler-effect}.
        }
        \label{fig:fastchat-detach}
        \Description{Two bar charts side by side for the FastChat judge programs, each with a
        logarithmic vertical axis of ratios drawn from a reference line at one.}
    \end{minipage}\hfill
    \begin{minipage}[t]{0.485\linewidth}
        \centering
        \input{src/media/figures/ideal_span_model/panel_titles}
        \begin{subfigure}[b]{0.47\linewidth}
            \includegraphics[width=\linewidth]{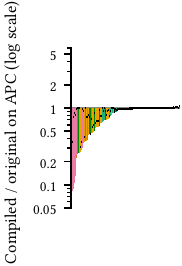}
            \caption{\IdealSpanModelPanelATitle}
            \label{fig:ideal-span-model-memory}
        \end{subfigure}\hfill
        \begin{subfigure}[b]{0.47\linewidth}
            \includegraphics[width=\linewidth]{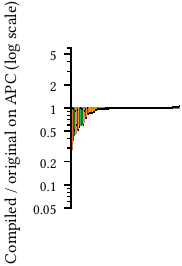}
            \caption{\IdealSpanModelPanelBTitle}
            \label{fig:ideal-span-model-time}
        \end{subfigure}
        \caption{
        Simulating the compiler's effect under an idealized span model, program by program: peak cache and latency, both in tokens, each program compiled under the corresponding objective.
        Each panel is read as in \cref{fig:compiler-effect}.
        }
        \label{fig:ideal-span-model}
        \Description{Two bar charts side by side, peak cache on the left and latency on the right,
        both in tokens, each with a logarithmic vertical axis of ratios drawn from a
        reference line at one. Each program has one vertical bar in each chart, colored by the suite
        it came from, and each chart orders its columns by its own ratio.}
    \end{minipage}
\end{figure}

We analyzed the data to investigate why running programs under the position-independent caching runtimes sometimes \emph{increased} wall time (\cref{fig:compiler-effect-time}).
As an initial observation, these runtimes are \emph{imperfect}, research-grade realizations of the idealized \SpanLM assumed by the compiler.

\paragraph{In some cases real runtimes exhibit increased verbosity.}
As a case study we focus on the \OriginFastchatProgramsDrawn\ FastChat programs.
In these programs, the output generation length on the span runtimes is \SpanLMVerbosityRatioFastChat$\times$ APC's. Across the entire corpus, by contrast, it is \SpanLMVerbosityRatio$\times$ APC's.
We isolated the cause to prompts assembled from many fragmented spans.
We manually inserted, in each program of the case study, a single $\kw{detach}$ on such prompts (so that the model computes a single cache over the whole prompt, as an ordinary LM would). This brought the verbosity back to \SpanLMVerbosityRatioFastChatFixed$\times$ and fixed the observed degradation (\cref{fig:fastchat-detach}).

\paragraph{Output quality is largely preserved.}
We additionally conducted an evaluation with a LM judge (\JudgeBackbone) comparing the outputs of the compiled programs with those of the no-rewrites version.
We found that output quality (\emph{is program output at least as correct as the no-rewrites reference?}) was preserved in \JudgePreservedPercentNum\% of comparisons (\appref{app:experimental-setup}).
This is more an observation about the runtimes being robust to the rewrites than a fact about the compiler, which does not account for the possibility of quality degradation.

\subsection{RQ3: performance of the compiler under an idealized oracle}
\label{sec:rq-idealized}

Given our previous observations, we can conclude that real savings are already attainable by our compiler with existing runtimes. We can also conclude that the overhead of these runtimes can bias the measurement of the effect of the compiler alone.
To address this, we design an experiment to test the limits of \TheSystem\ under an idealized model capable of perfect position-independent caching as described by \SpanLM.

To conduct this experiment, we run each program on an ``oracle'' runtime.
Before each generation, the oracle recomputes the cache of the whole prompt as an ordinary LM would, so each generation's output is exactly an ordinary LM's.
This recomputation is hidden, so the costs we count do not include it.
The runtime is thus an oracle, giving the outputs of exact attention at the cost of an ideal model, which needs no recomputation.
We count the cost in tokens.
A model call prefills, of each span it attends and of its framing, the tokens past the longest leading part whose cache the run has already prefilled.
Peak cache is the largest number of tokens held at once, and latency is the run's duration when each call takes one time unit per token it prefills or decodes, with concurrent calls overlapping.
We count the APC baseline in the same units, under its own reuse rule and without eviction.

\paragraph{The added latency appears to come from the runtimes' approximation, not from the compiler}
Under the simulated oracle, the runtime-induced overhead largely disappears (\cref{fig:ideal-span-model-time}), suggesting the increased latency is an artifact caused by the approximate nature of the span runtimes and not by the compiler.
Under the time objective, the compiled program is never worse in latency than the program as written on the same ideal substrate, and at most 6\% worse than the original program on the baseline APC runtime.
Across the corpus it lowers latency by \IdealTimeNoRewritesCorpusReductionNum\% against the former and by \IdealTimeCorpusReductionNum\% against the latter.
Under the memory objective, it lowers peak cache by \IdealMemoryCorpusReductionNum\% against the original program on APC, and by \IdealMemoryNoRewritesCorpusReductionNum\% against the program as written (\cref{fig:ideal-span-model-memory}).

\section{Related work}
\label{sec:related}

\paragraph{Languages and systems for LM programs.}
Dedicated programming models optimize around the model, in the calls a program makes \citep{beurer-kellner_prompting_2023}, the order a server runs them in \citep{lin_parrot_2024}, and the quality or the cost of the results \citep{khattab_dspy_2023}.
SGLang \citep{zheng_sglang_2024} pairs a structured front end with token-level prefix caching.
LLMCompiler~\citep{kim_llm_2024} runs independent calls in parallel.
None of them takes the peak memory a program's caches hold as an objective.
Three recent systems approach parts of the problem we pose.
SPNL~\citep{castro_using_2025}, the closest work, introduces the \emph{span query}, a declarative expression tree rewritten for cache and attention locality, but it gives spans only an informal, prose-level semantics and defers language design.
SPNL rewrites these queries, not the program that builds them.
It optimizes locality rather than peak memory.
Helium~\citep{wadlom_efficient_2026} performs KV-aware compile-time rewriting of agent workflows, and targets latency rather than peak memory.
$\lambda_A$~\citep{liu_lambda_a_2026} types agent composition over generation as an uninterpreted oracle.
None of these describe static cost bounds to drive optimization.

\paragraph{KV cache management.}
Inference engines manage KV memory at run time.
vLLM~\citep{kwon_efficient_2023} allocates the caches of the requests in flight in pages.
H2O~\citep{zhang_h2o_2023} evicts the cached tokens that contribute least to attention, an approximation that can change the model's outputs.
CachedAttention~\citep{gao_cost-efficient_2024} saves the caches of earlier conversation turns in host memory and on disk, and prefetches and evicts them by looking ahead in the server's queue of waiting requests.
Prompt Cache~\citep{gim_prompt_2024} declares reusable prompt modules in a schema that assigns each module its positions, and reuses a module's cache in every prompt built from the schema.
A schema describes the structure of prompts, not a program that issues them.
Our compiler decides, before the program runs, which caches to free and when, from the calls the program will make.
Its placement of frees follows rematerialization in training, where Checkmate~\citep{jain_checkmate_2020} trades recomputation for memory with integer linear programming before training runs, and DTR~\citep{kirisame_dynamic_2020} makes the same trade online with a greedy eviction policy.
We apply that trade to span caches, using the cost bounds of \cref{sec:cost-model}.

\paragraph{Proved resource bounds.}
Automatic amortized resource analysis infers a bound and proves it sound against a cost semantics that charges each evaluation step~\citep{hoffmann_towards_2017}.
Our work bounds peak KV memory and work within our programming model.

\paragraph{Semantics-preserving optimization.}
Equality saturation searches the programs a set of rewrites reaches, and its result is correct when each rewrite, as applied, preserves meaning~\citep{willsey_egg_2021, koehler_guided_2024, yang_equality_2021}.
Our optimizer is rewrite-driven in the same way, and its correctness likewise rests on each rewrite, as applied, being sound.

\section{Conclusion}
\label{sec:conclusion}

We described \SpanLM, an abstraction of LMs with position-independent caching, a programming model (\IR) for programs that call them, and a compiler (\TheSystem) that rewrites those programs to minimize bounds on their peak KV memory and latency.
Our experiments show that, when optimizing for memory, \TheSystem\ lowers peak device memory on existing runtimes that support position-independent caching, at the price of higher latency.

\paragraph{Limitations}
We believe that the most important limitation of this work is that our compiler assumes that the user-given model satisfies the idealized semantics of position-independent caching.
As we showed, our compiler is capable of reducing the memory cost of programs run on existing runtimes.
However, we also showed that real runtimes have overheads and sometimes exhibit increased verbosity with very fragmented prompts.
Future work could therefore investigate mechanisms to adapt to limitations of specific realizations of the idealized position-independent caching semantics.
Another limitation is that optimization is based on cost bounds, which may be looser than the cost of any execution.

\paragraph{AI use}
The authors take full responsibility for all content in this paper.
We used AI to aid or polish writing and assist in retrieval and discovery (e.g., finding related work) and research ideation and execution (code and Lean proofs).

\bibliographystyle{ACM-Reference-Format}
\bibliography{src/references_zotero}

\ifwithappendix
	\clearpage
	\appendix
	Authors note: we used Claude Code while constructing this Appendix to summarize our notes and for typesetting.

\section{IR syntax}
\label{app:syntax}
This section transcribes the abstract syntax of \IR: its metavariables, type grammar, expression grammar, statement grammar, and program form, together with the hand-writing conveniences \IR\ admits.
The meaning of each form is given in \appref{app:typing} and \appref{app:dynamic}.

\subsection{Metavariables}

Each syntactic category is ranged over by the metavariable(s) below, used consistently throughout the appendix.
The runtime metavariables belong to the dynamic semantics, not to IR syntax: the reference semantics (\cref{app:dynamic}) evaluates expressions to values $v$, while the runtime (\cref{app:runtime}) adds a span location $\ell$, an immutable store $\mu$, and a resident set $R$.

\begin{center}
\begin{tabular}{@{}l >{\raggedright\arraybackslash}p{0.28\linewidth} >{\raggedright\arraybackslash}p{0.44\linewidth}@{}}
\toprule
Metavar & Category & Notes \\
\midrule
$x$ & variables & $x \in \Var$ \\
$n$ & numeric literals & $n \in \mathit{Num}$ \\
$c$ & span content & a string of tokens, $c \in \Tok^{*}$; the content of a span, total (every span carries one) \\
$s$ & expressions in a span position & an operand of a content comparison \\
$C$ & expressions in a prompt position & a generation's prompt or an operand of $\detachop$ or $\scopekw$; the scope it denotes is what a generation attends, in attend order \\
$e$ & any expression & \\
$\varphi$ & condition & the test of a conditional \\
$\kappa$ & gather body & \\
$\pi$ & statements & $\pi \in \Stmt$ \\
$\tau$ & types & \\
$q,k$ & seed / seed value & $q$ an expression or a fresh seed in a seed position, $k \in \Seed$; the per-call seed with $k = \sem{q}$ \\
$f$ & foreign function name & $f \in \mathit{Name}$ \\
$v$ & value & reference semantics (\cref{app:dynamic}) \\
$\ell,\mu,R$ & span location, store, resident set & runtime only (\cref{app:runtime}); $\ell \in \Loc$, $\mu \colon \Loc \rightharpoonup \Span$ immutable, $R \subseteq \Loc$ \\
\bottomrule
\end{tabular}
\end{center}

\subsection{Types}

The IR is monomorphically typed over integers, booleans, spans, scopes, host values and homogeneous tuples:
\[
  \tau \;::=\; \tyint \mid \tybool \mid \tytuple{\tau} \mid \tyspan \mid \Scope \mid \tyhost
\]
$\tyspan$ is the type of a span and $\Scope$ the type of a scope, the sequence a generation attends (\cref{sec:semantic-model}). A composition has type $\Scope$, and the one-member composition $\scopekw(C)$ of a span $C$ is the only conversion from a span to a scope.
There is no subtyping and no $\kw{str}$ type (span content is a schematic parameter, not a typed sub-term).

\subsection{Expressions}

Expressions form one category $e$, and the typing judgment, not the grammar, assigns each its type (\cref{app:typing}).
As in \cref{fig:core-grammar}, the metavariables $q$, $s$, $C$ and $\varphi$ also denote expressions, named for the positions they fill: $q$ is a generation's seed, $C$ is a generation's prompt or an operand of $\detachop$ or $\scopekw$, $s$ is an operand of a content comparison, and $\varphi$ is the test of a conditional.
A span is built by one of three complete, content-bearing forms, a literal, a generation or a re-root, and a scope by composing spans and scopes already built, so there is no placeholder literal and no cache-state annotation.

\[
\begin{array}{r@{\;}c@{\;}l@{\quad}l}
	e & ::= & x \mid n \mid \truekw \mid \falsekw & \text{variables and literals} \\
	  & \mid & e + e \mid e - e \mid e * e \mid e < e & \text{arithmetic and comparison} \\
	  & \mid & \notkw\ e \mid e\ \andkw\ e \mid e\ \orkw\ e & \text{boolean connectives} \\
	  & \mid & (e, \dots, e) \mid \tytuple{\tau}() \mid e[e] \mid \lenkw(e) & \text{tuples} \\
	  & \mid & \rootkw(c) & \text{root: the span $\spanv{c}{[\,]}$, from the string $c$} \\
	  & \mid & \genop(q, C) & \text{generation} \\
	  & \mid & \genop(q, C, N) & \text{generation at cap } N \\
	  & \mid & \genop_{\psi}(q, C) \mid \genop_{\psi}(q, C, N) & \text{generation under output schema } \psi \\
	  & \mid & \detachop(C) & \text{re-root, the span $\spanv{\contentf(C)}{[\,]}$} \\
	  & \mid & \scopekw(C_0, \dots, C_n) & \text{composition, $n \ge 0$} \\
	  & \mid & s.\kw{content} \mathrel{==} s.\kw{content} & \text{content comparison} \\[4pt]
	q & ::= & e \mid \mathsf{fresh}_{\mathit{site}}(e, \dots, e) & \text{seed: an expression, or a fresh seed} \\
	s, C, \varphi & ::= & e & \\[2pt]
	u & ::= & x \mid x[e] & \text{reference to a span or a scope already built,} \\
	  &      &              & \text{its index $e$ holding no span expression}
\end{array}
\]

\noindent One well-formedness restriction cuts across the grammar: a $\genop$ occurs only as the entire right-hand side of an assignment, never nested inside a larger expression.
\IR\ is therefore in administrative normal form for generations, so a program that writes $x = (\genop(q, C, N),)$ is not a \IR\ program.
The frontend admits a generation in assignment position only and rejects it anywhere else ($\rname{L-GenAssign}$, \appref{app:lowering}), so no lowered program contains one.

Composition is $+$ on spans and scopes, a total function into $\Scope$ that appends the sequence its right operand denotes to the sequence its left operand denotes.
Here an operand of type $\tyspan$ denotes the one-element sequence holding the span it evaluates to, and an operand of type $\Scope$ the sequence of spans it evaluates to.
So composition is associative and flattens, $(s_1 + s_2) + s_3$ and $s_1 + (s_2 + s_3)$ denoting the same three spans in that order, and it is neither commutative nor idempotent: $\genop(q, C_1 + C_2, N)$ and $\genop(q, C_2 + C_1, N)$ are generations against different scopes.

The composition literal $\scopekw(C_0, \dots, C_n)$ is the $n$-ary form the frontend builds from a list literal ($\rname{L-Compose}$, \appref{app:lowering}) or a set literal, holding its members in the written order and with multiplicity, while a chain of $+$ lowers as a chain ($\rname{L-BinOp}$) and denotes the same sequence.
An execution of the uncompiled Python source sends a prompt written as a set literal with its members sorted by content, so a compiled program's model calls are compared with its source's with each such prompt's members taken up to order.
A member that is a span contributes itself, and a member that is a scope contributes its spans in order, which is what flattening means.
So $C_1 + C_2$ is the two-member literal $\scopekw(C_1, C_2)$, and the rules of \cref{app:typing}, \cref{app:dynamic} and \cref{app:runtime} are stated on the literal alone.

Composing two spans never joins their content into one span: the one form that does is $\detachop$, which re-roots the content its argument denotes, so a program that wants one cache over a joined text writes that.
A composition's spans each keep their own cache and it has none of its own.
A generation attends the members of the sequence its prompt denotes, in that order, which is what the generation reads.

The empty tuple is the typed $\tytuple{\tau}()$; a one-tuple keeps Python's trailing comma, $(e_0,)$, so $(a)$ is grouping.
The operator $+$ is three-way (integer addition, tuple concatenation, and composition of its span or scope operands), resolved by typing.

\subsection{Statements}

Statements $\pi$ are sequenced by a right-associative $\mathord{;}$, so a declaration $x = e$ always heads its block.
A gather body $\kappa$ ends in exactly one $\collectkw$ at its tail, making a gather a total map, one value per iteration.

\[
\begin{array}{r@{\;}c@{\;}l@{\quad}l}
	\kappa & ::= & \collectkw\ e \mid \pi \mathbin{;} \kappa & \text{gather body} \\[4pt]

	\pi & ::= & x = e & \text{bind} \\
	    & \mid & \freeop(u) & \text{residency directive} \\
	    & \mid & x = \kw{FFI}(f, (e, \dots, e)) & \text{foreign call} \\
	    & \mid & \kw{for}\ x\ \kw{in}\ \rangekw(e) : \pi & \text{loop} \\
	    & \mid & x = \gatherkw\ x'\ \kw{in}\ \rangekw(e) : \kappa & \text{parallel map} \\
	    & \mid & x = \gatherkw_w\ x'\ \kw{in}\ \rangekw(e) : \kappa & \text{parallel map in groups} \\
	    & \mid & \pi_1 \mathbin{;} \pi_2 \mid \blockkw_O[\pi_1, \ldots, \pi_n] & \text{sequence / concurrent block} \\
	    & \mid & \kw{if}\ \varphi : \pi_1\ \kw{else} : \pi_2 & \text{conditional} \\
	    & \mid & \copykw(\mathit{src}, \theta) & \text{copied text} \\
	    & \mid & \obskw(e, \ldots, e) \mid \stopkw \mid \skipkw & \text{output}
\end{array}
\]

\noindent \Cref{fig:core-grammar} writes a gather body as $\pi \;;\; \collectkw\ e$, the same bodies, since $;$ is right-associative.

A $\gatherkw_w$ carries a group size $w$, a positive numeral.
Its groups are the runs of $w$ consecutive indices from $0$, so iteration $j$ is in group $\lfloor j / w \rfloor$.
No source program has a group size; strip mining introduces it (\cref{sec:opt-graph}).

A concurrent block $\blockkw_O[\pi_1, \ldots, \pi_n]$ has $n \ge 1$ statements and an execution ordering $O \subseteq \{(i, j) \mid 1 \le i < j \le n\}$.
Statement $\pi_j$ is \defterm{ordered after} $\pi_i$ when a sequence of pairs in $O$ leads from $i$ to $j$.
The block's \defterm{sequential form} is the sequence $\pi_1 \mathbin{;} \cdots \mathbin{;} \pi_n$ of its statements in written order.
Every pair in $O$ points forward, so running the sequential form respects the execution ordering.

A generation, a span expression above, constrains a seed expression $q$ to $\tytuple{\tyint}$ by typing; it is the explicit per-call seed of \cref{sec:semantic-model}.
Its third argument, where present, is the \emph{output cap} the site declares (\cref{sec:pm-grammar}), a positive numeral, and $\mathsf{take}_N(c)$ is the first $N$ tokens of $c$: a decode ends at the model's own end-of-sequence or at the cap, whichever comes first.
A rule or formula below written for $\genop(q, C, N)$, other than \rname{L-GenAssign}, also covers $\genop(q, C)$, with $N$ dropped from each $\genop$ term, $\mathsf{take}_N(c)$ read as $c$ and $\min(N, L_{\max})$ read as $L_{\max}$ (\cref{sec:cost}).
A generation $\genop_{\psi}(q, C)$ or $\genop_{\psi}(q, C, N)$ carries an \defterm{output schema} $\psi$, a JSON schema, read as the set of contents that satisfy it.
Its content is $\gensem_{\psi}(q, C) = f^{\psi}_{\text{LM}}(q, \operatorname{map}(\operatorname{KV}, C))$, where $f^{\psi}_{\text{LM}} \colon \Seed \times \kvf^{*} \to \psi$ is the model's decode restricted to $\psi$.
Under a cap $N$ the schema is read as its contents of at most $N$ tokens, so $\mathsf{take}_N$ leaves the content unchanged.
Each hypothesis that a result places on $f_{\text{LM}}$ also applies to every $f^{\psi}_{\text{LM}}$, and a rule, formula or result other than \rname{L-GenAssign} that covers $\genop(q, C)$ or $\genop(q, C, N)$ also covers the same form under $\psi$, with $\gensem$ read as $\gensem_{\psi}$.
Where a generation's schema holds no content within its cap, if it has one, no decode $f^{\psi}_{\text{LM}}$ exists, so every result holds of a program that contains it only vacuously (\cref{app:metatheory}).
\TheSystem\ aborts at such a generation before it decodes.
A fresh seed $\mathsf{fresh}_{\mathit{site}}(i_1, \dots, i_m)$ is the seed lowering writes for a call that passes \texttt{seed=None} (\rname{L-GenAssign}).
Its $\mathit{site}$ is a label that lowering gives each generation it writes, and no two of them share one.
Its $i_1, \dots, i_m$ are the counters of the loops and the indices of the gathers that enclose the generation, outermost first.

The one residency directive $\freeop$ acts only on the runtime's resident set (\cref{app:runtime}) and is inert in the reference semantics (\cref{app:dynamic}).
The foreign call $x = \kw{FFI}(f, (e, \dots, e))$ takes a sequence of arguments (each typed against the called function's declared argument sort) and no seed.

\subsection{Programs}

A program is a declaration header $\mathit{DECL}^{*}$ (one $\kw{uninterpreted}$ line per foreign function, giving its name, argument sorts, return sort, and, iff the return sort is $\tyspan$ or $\tytuple{\tyspan}$, a positive size bound), followed by a single typed function definition whose body is a statement.

\[
\begin{array}{r@{\;}c@{\;}l@{\quad}l}
	\mathit{Name} & ::= & \text{any valid Python function name} & \\
	\Var  & ::= & \text{any valid Python variable name} & \\[4pt]

	\mathit{Num} & ::= & 0 \mid 1 \mid 2 \mid \dots & \\
	N            & ::= & 1 \mid 2 \mid 3 \mid \dots & \\[4pt]

	\tau_{\mathrm{b}} & ::= & \tyint \mid \tybool \mid \tyspan \mid \tyhost & \text{foreign base sorts} \\
	\tau_{\mathrm{arg}} & ::= & \tau_{\mathrm{b}} \mid \Scope \mid \tytuple{\tau_{\mathrm{b}}} & \text{foreign argument sorts} \\
	\tau_{\mathrm{ret}}     & ::= & \tau_{\mathrm{b}} \mid \tytuple{\tyspan} & \text{foreign return sorts} \\[4pt]

	\mathit{DECL} & ::= & \kw{uninterpreted}\ f\, ( \tau_{\mathrm{arg}}, \dots, \tau_{\mathrm{arg}} )
	                      \rightarrow \tau_{\mathrm{ret}} & \\
	              &     & \qquad [\, \kw{max\_size} = N \,]\ [\,\kw{total}\,] & \\[4pt]

	\mathit{PROG} & ::= & \mathit{DECL}^{*}\ \kw{def}\ f( x_0 : \tau_0, \dots, x_n : \tau_n ) : \pi &
\end{array}
\]

\subsection{Surface sugar}

\IR\ admits a few conveniences for writing \IR\ programs by hand (e.g. in examples); each desugars into the core above.

\begin{itemize}
	\item $\kw{for}\ \kw{elem}$: iteration over elements rather than a $\rangekw$ index.
	\item $\allkw$ / $\anykw$: the usual quantifier combinators over booleans.
	\item Bare strings as roots: a string $\text{``foo''}$ written where a span is expected is $\rootkw(\text{``foo''})$, the root span $\spanv{\text{``foo''}}{[\,]}$, never a bare string.
	\item $.\kw{append}$: tuple extension.
	\item $\kw{if}$ without $\kw{else}$.
	\item $\kw{return}$ / $\kw{yield}$: desugar to $\obskw$ and a halt (the core has neither).
\end{itemize}

\section{Lowering rules}
\label{app:lowering}
The lowering judgment maps Python \texttt{ast} nodes to \IR{} terms in two forms, $\lowers{e}{\Theta}$ on expressions and $\lowers{S}{\pi}$ on statements.
A statement that no \rname{L-} rule derives becomes a copied statement $\copykw(\mathit{src}, \theta)$, whose effect summary $\theta$ over-approximates what the text reads and writes, as \cref{sec:pm-grammar} requires. Lowering rejects only the forms this appendix names, each at its rule.
Source \texttt{ast} constructors are set in typewriter and \IR{} keywords in sans-serif.

\subsection{Strings}
\label{app:lowering:strings}

A \texttt{str} literal $c$ lowers to the root $\rootkw(c)$ (\cref{app:syntax}); there is no \IR{} string type.
Strings appear as a member of a \texttt{generate} argument's list literal (\rname{L-Compose}, \rname{L-GenAssign}) or a \contentf{} comparison operand; a multi-part prompt is a list literal of such members, or a chain of $+$ over them, and either lowers to the composition the generation attends.

\begin{mathpar}
  \inferrule*[right=\rname{L-Str}]{
    c\ \text{a \texttt{str} literal}
  }{
    \lowers{\mathtt{Constant}(c)}{\rootkw(c)}
  }
\end{mathpar}

An f-string lowers to the same composition as the equivalent chain of $+$: \rname{L-FString} folds its parts left, a literal run $c$ as $\rootkw(c)$ and an interpolation as its own expression, so \mbox{\texttt{f"Q: \{d\}"}} and \mbox{\texttt{"Q: " + d}} lower to the same chain.
At least one part must be a non-empty \texttt{str} literal, since $+$ is overloaded and no other part fixes which operator it is.
A part carrying a conversion or a format spec has no \IR{} form, so an f-string containing one is rejected.

\begin{mathpar}
  \inferrule*[right=\rname{L-FString}]{
    \lowers{v_i}{\Theta_i}\ \text{(each } i,\ n \geq 1\text{)} \\
    \text{some } v_i\ \text{a non-empty \texttt{str} literal} \\
    \text{no } v_i\ \text{carries a conversion or a format spec}
  }{
    \lowers{\mathtt{JoinedStr}([v_0, \dots, v_n])}{\Theta_0 + \dots + \Theta_n}
  }
  \and
  \inferrule*[right=\rname{L-Field}]{
    \lowers{e}{\Theta}
  }{
    \lowers{\mathtt{FormattedValue}(e)}{\Theta}
  }
\end{mathpar}

A call $t.\mathtt{format}(a_1, \dots, a_m,\allowbreak k_1{=}b_1, \dots, k_n{=}b_n)$ on a \texttt{str} literal $t$ lowers as the f-string $\mathsf{fstr}(t,\allowbreak a_1, \dots, a_m,\allowbreak k_1{=}b_1, \dots, k_n{=}b_n)$ it denotes (\rname{L-Format}).
That f-string keeps the literal runs of $t$ and replaces each field of $t$, a \texttt{\{\dots\}} in $t$, by the argument the field names by position or by keyword.
The rule requires that \texttt{str.format} parses $t$, that every field is a name or a position with no conversion, format spec, attribute or index, that $t$ does not mix automatic (\texttt{\{\}}) and manual (\texttt{\{0\}}) numbering, that every field names an argument, and that every argument is a name or a constant that some field reads.
A call failing any of these has no rule.

\begin{mathpar}
  \inferrule*[right=\rname{L-Format}]{
    t\ \text{a \texttt{str} literal that \texttt{str.format} parses} \\
    \text{every field of } t\ \text{a name or a position} \\
    \text{no field of } t\ \text{with a conversion, format spec, attribute or index} \\
    t\ \text{does not mix automatic and manual numbering} \\
    \text{each field of } t\ \text{names one of } a_1, \dots, a_m\ \text{by position or one of } k_1, \dots, k_n\ \text{by keyword} \\
    \text{each } a_i \text{ and } b_j\ \text{a name or a constant that some field of } t\ \text{reads} \\
    \lowers{\mathsf{fstr}(t, a_1, \dots, a_m, k_1{=}b_1, \dots, k_n{=}b_n)}{\Theta}
  }{
    \lowers{\mathtt{Call}(\mathtt{Attribute}(\mathtt{Constant}(t), \mathtt{format}), [a_1, \dots, a_m], k_1{=}b_1, \dots, k_n{=}b_n)}{\Theta}
  }
\end{mathpar}

\subsection{Expressions}
\label{app:lowering:expressions}

The \IR{} expression grammar mirrors the source subset, so lowering is near-identity.
\rname{L-Compose} lowers a \genfn{} call's prompt argument written as a list literal $[m_0, \dots, m_n]$ of one or more members to the composition literal $\scopekw(\Theta_0,\allowbreak \dots,\allowbreak \Theta_n)$ (a sequence of spans, \cref{app:syntax}).
A list literal anywhere else has no rule.
A nested list literal is rejected (build the inner composition by $+$ and bind it to a variable first, which the composition then flattens through).
A $+$ between spans or scopes is the same composition, lowered structurally by \rname{L-BinOp}, which is how a program that builds its prompt by $\mathtt{+}$ or $\mathtt{+}\mathtt{=}$ reaches it.

\rname{L-BoolOp} right-folds Python's $n$-ary $\andkw$/$\orkw$ into the binary \IR{} operators, and \rname{L-Eq} is the only comparison, on the \contentf{} of spans or scopes.

\IR's integer comparison $a < a$ has no lowering rule because no source program contains one: it is introduced by the constructive optimizer, which guards a $\freeop$ over a partial \defterm{index domain} with it (\cref{sec:optimizers}).
The builtins \allkw{} and \anykw{} have no expression rule; they are admitted only as the right-hand side of an assignment (\Cref{app:lowering:statements}).

\begin{mathpar}
  \inferrule*[right=\rname{L-Var}]{
    \
  }{
    \lowers{\mathtt{Name}(x)}{x}
  }
  \and
  \inferrule*[right=\rname{L-Num}]{
    n\ \text{an \texttt{int} literal}
  }{
    \lowers{\mathtt{Constant}(n)}{n}
  }
  \and
  \inferrule*[right=\rname{L-Bool}]{
    b \in \{\mathtt{True}, \mathtt{False}\}
  }{
    \lowers{\mathtt{Constant}(b)}{b}
  }
\end{mathpar}

\begin{mathpar}
  \inferrule*[right=\rname{L-BinOp}]{
    \lowers{e_1}{\Theta_1} \\
    \lowers{e_2}{\Theta_2} \\
    \mathit{op} \in \{+, -, *\}
  }{
    \lowers{\mathtt{BinOp}(e_1, \mathit{op}, e_2)}{\Theta_1 \mathbin{\mathit{op}} \Theta_2}
  }
  \and
  \inferrule*[right=\rname{L-Compose}]{
    \lowers{e_i}{\Theta_i}\ \text{(each } i,\ n \geq 0\text{)} \\
    \text{no } e_i\ \text{a list literal} \\
    \text{the list literal is a \genfn{} call's prompt argument}
  }{
    \lowers{\mathtt{List}([e_0, \dots, e_n])}{\scopekw(\Theta_0, \dots, \Theta_n)}
  }
  \and
  \inferrule*[right=\rname{L-Not}]{
    \lowers{e}{\Theta}
  }{
    \lowers{\mathtt{UnaryOp}(\mathtt{Not}, e)}{\notkw\ \Theta}
  }
\end{mathpar}

\begin{mathpar}
  \inferrule*[right=\rname{L-BoolOp}]{
    \lowers{e_i}{\Theta_i}\ \text{(each } i\text{)} \\
    \mathit{op} \in \{\andkw, \orkw\}
  }{
    \lowers{\mathtt{BoolOp}(\mathit{op}, [e_0, \dots, e_n])}{\Theta_0\ \mathit{op}\ (\dots\ \mathit{op}\ \Theta_n)}
  }
  \and
  \inferrule*[right=\rname{L-Eq}]{
    \lowers{e_1}{\Theta_1} \\
    \lowers{e_2}{\Theta_2}
  }{
    \lowers{\mathtt{Compare}(e_1, [\mathtt{Eq}], [e_2])}{\Theta_1.\contentf \mathbin{{=}{=}} \Theta_2.\contentf}
  }
\end{mathpar}

\begin{mathpar}
  \inferrule*[right=\rname{L-Index}]{
    \lowers{e_l}{\Theta_l} \\
    \lowers{e_a}{\Theta_a}
  }{
    \lowers{\mathtt{Subscript}(e_l, e_a)}{\Theta_l[\Theta_a]}
  }
  \and
  \inferrule*[right=\rname{L-Tuple}]{
    \lowers{e_i}{\Theta_i}\ \text{(each } i,\ n \geq 0\text{)}
  }{
    \lowers{\mathtt{Tuple}([e_0, \dots, e_n])}{(\Theta_0, \dots, \Theta_n)}
  }
\end{mathpar}

\begin{mathpar}
  \inferrule*[right=\rname{L-Len}]{
    \lowers{e}{\Theta}
  }{
    \lowers{\mathtt{Call}(\mathtt{Name}(\mathtt{len}), [e])}{\lenkw(\Theta)}
  }
  \and
  \inferrule*[right=\rname{L-Detach}]{
    \lowers{e}{\Theta}
  }{
    \lowers{\mathtt{Call}(\mathtt{Name}(\mathtt{detach}), [e])}{\detachop(\Theta)}
  }
\end{mathpar}

\subsection{Statements}
\label{app:lowering:statements}

Statements lower with block lowering (\rname{L-Seq}).
The type-lowering helper $\tau{\downarrow}$, reused by \rname{L-Prog} (\Cref{app:lowering:program}), maps a source annotation to its \IR{} type, dropping the homogeneous-tuple spelling's \texttt{...}; $\Model$ and $\AsyncModel$ have no $\tau{\downarrow}$ (each appears only at a parameter, and \rname{L-Prog} drops that parameter):
\[
  \mathtt{int}{\downarrow} = \tyint \qquad
  \mathtt{bool}{\downarrow} = \tybool \qquad
  \mathtt{str}{\downarrow} = \tyspan \qquad
  (\mathtt{tuple}[\tau, \dots]){\downarrow} = (\mathtt{list}[\tau]){\downarrow} = \tytuple{\tau{\downarrow}}
\]

A block lowers into a right-nested sequence; an absent \texttt{else} ($\mathit{orelse} = [\,]$) lowers by \rname{L-Seq-Nil} to $\skipkw$.

\begin{mathpar}
  \inferrule*[right=\rname{L-Seq-Nil}]{
    \
  }{
    \lowers{[\,]}{\skipkw}
  }
  \and
  \inferrule*[right=\rname{L-Seq}]{
    \lowers{S_i}{\pi_i}\ \text{(each } i,\ n \geq 0\text{)}
  }{
    \lowers{[S_0, \dots, S_n]}{\pi_0 \mathbin{;} \dots \mathbin{;} \pi_n}
  }
\end{mathpar}

\begin{mathpar}
  \inferrule*[right=\rname{L-Pass}]{
    \
  }{
    \lowers{\mathtt{Pass}}{\skipkw}
  }
  \and
  \inferrule*[right=\rname{L-Doc}]{
    c\ \text{a \texttt{str} literal}
  }{
    \lowers{\mathtt{Expr}(\mathtt{Constant}(c))}{\skipkw}
  }
\end{mathpar}

\begin{mathpar}
  \inferrule*[right=\rname{L-Assign}]{
    \lowers{e}{\Theta}
  }{
    \lowers{\mathtt{Assign}([\mathtt{Name}(x)], e)}{x = \Theta}
  }
  \and
  \inferrule*[right=\rname{L-AnnAssign}]{
    \lowers{e}{\Theta}
  }{
    \lowers{\mathtt{AnnAssign}(\mathtt{Name}(x), \tau, e)}{x = \Theta}
  }
\end{mathpar}

\begin{mathpar}
  \inferrule*[right=\rname{L-EmptyTuple}]{
    \
  }{
    \lowers{\mathtt{AnnAssign}(\mathtt{Name}(x), \mathtt{tuple}[\tau, \dots], \mathtt{Tuple}([\,]))}{x = \tytuple{\tau{\downarrow}}()}
  }
\end{mathpar}

\rname{L-GenAssign} lowers a \genfn{} call to a single generation binding, seed-first: the prompt lowers to $P$, and the explicit seed $Q$ is threaded through unchanged.
A call that passes \texttt{seed=None} instead gets the fresh seed $Q = \mathsf{fresh}_{\mathit{site}}(i_1, \dots, i_m)$ of \cref{app:syntax}.
The call's $\mathtt{output\_cap}$ lowers to the generation's output cap, a positive integer literal to itself and $\mathtt{None}$ to its absence, $x = \genop(Q, P')$, and the keyword is required, so no site is silently capped or uncapped (\cref{sec:cm-residency-model}).
A call may also pass \texttt{output\_schema=}$\psi$, a string literal holding an output schema, and it then lowers to $x = \genop_{\psi}(Q, P')$, or to $x = \genop_{\psi}(Q, P', N)$ when its output cap is $N$.
\rname{L-GenAssign} reads a call that omits the \texttt{output\_schema=} keyword as passing \texttt{output\_schema=None}, the surface's default, which declares no schema.
\rname{L-GenAssign} writes an absent $N$ or $\psi$ by dropping it from the $\genop$ term.

The generation's scope $P'$ is $P$ itself when $P$ is a composition literal (\rname{L-Compose}) or a chain of $+$ (\rname{L-BinOp}, \rname{L-FString}), and otherwise the one-member composition $\scopekw(P)$, since a prompt is a scope. That $P'$ types as $\Scope$ is enforced by \rname{T-Gen} or \rname{T-GenFresh} (\cref{app:typing}), not gated here.
A \genfn{} call is admitted only as the right-hand side of an assignment, and is disjoint from \rname{L-Assign} (\genfn{} has no expression rule).
When the main program (\cref{app:lowering:program}) is an \texttt{AsyncFunctionDef}, its model parameter is typed $\AsyncModel$, whose \genfn{} returns a coroutine. There the right-hand side is the awaited call, and \rname{L-GenAssign} drops the $\mathtt{Await}$.

\begin{mathpar}
  \inferrule*[right=\rname{L-GenAssign}]{
    \lowers{e_p}{P} \\
    Q = \mathsf{fresh}_{\mathit{site}}(i_1, \dots, i_m)\ \text{if}\ e_q = \mathtt{Constant}(\mathtt{None})\text{, else}\ \lowers{e_q}{Q} \\
    m\ \text{the model parameter} \\
    {\begin{array}[t]{@{}l@{}}
      c = \mathtt{Call}(\mathtt{Attribute}(\mathtt{Name}(m), \mathtt{generate}), \\
      \qquad [e_p], \mathtt{seed}{=}e_q, \mathtt{output\_cap}{=}e_n, \mathtt{output\_schema}{=}e_s)
    \end{array}} \\
    e = c\ \text{if}\ m : \Model\text{, else}\ e = \mathtt{Await}(c) \\
    e_n\ \text{a positive integer literal}\ N\text{, or}\ e_n = \mathtt{Constant}(\mathtt{None})\ \text{and}\ N\ \text{absent} \\
    e_s\ \text{a string literal holding}\ \psi\text{, or}\ e_s = \mathtt{Constant}(\mathtt{None})\ \text{and}\ \psi\ \text{absent} \\
    P' = P\ \text{if}\ P\ \text{is a composition literal or a chain of}\ {+}\text{, else}\ \scopekw(P)
  }{
    \lowers{\mathtt{Assign}([\mathtt{Name}(x)], e)}{x = \genop_{\psi}(Q, P', N)}
  }
\end{mathpar}

\rname{L-ForRange} keeps a \texttt{range} loop; \rname{L-ForEach} expands an element loop to the core \texttt{range(}\allowbreak\texttt{len(\dots))} form, snapshotting the sequence once so $\lenkw$ is taken over a fixed sequence and binding $x$ at the top of each iteration.
The fresh $\mathit{xs}$, $i$ avoid clashing with source variables.

\begin{mathpar}
  \inferrule*[right=\rname{L-ForRange}]{
    \lowers{e}{\Theta_a} \\
    \lowers{B}{\pi} \\
    \text{(orelse empty)}
  }{
    \lowersbreak{\mathtt{For}(\mathtt{Name}(x), \mathtt{Call}(\mathtt{Name}(\mathtt{range}), [e]), B)}{\kw{for}\ x\ \kw{in}\ \rangekw(\Theta_a)\colon \pi}
  }
\end{mathpar}

A two-argument $\mathtt{range}(e_1, e_2)$ lowers to an offset loop over $[0, e_2 - e_1)$ with the source index shifted back by $e_1$, so the core keeps its single-argument $\rangekw$.
The start is bound to a fresh name before the loop, because Python evaluates both arguments of $\mathtt{range}$ once, and the body may assign a variable $e_1$ reads.

\begin{mathpar}
  \inferrule*[right=\rname{L-ForRange2}]{
    \lowers{e_1}{\Theta_1} \\
    \lowers{e_2}{\Theta_2} \\
    \lowers{B}{\pi} \\
    \text{(orelse empty)} \\
    j, k\ \text{fresh}
  }{
    \lowersbreak{\mathtt{For}(\mathtt{Name}(x), \mathtt{Call}(\mathtt{Name}(\mathtt{range}), [e_1, e_2]), B)}{k = \Theta_1 \mathbin{;} \kw{for}\ j\ \kw{in}\ \rangekw(\Theta_2 - k)\colon (x = j + k \mathbin{;} \pi)}
  }
\end{mathpar}

\begin{mathpar}
  \inferrule*[right=\rname{L-ForEach}]{
    \lowers{e_l}{l} \\
    \lowers{B}{\pi} \\
    e_l\ \text{not a}\ \mathtt{range}(\dots)\ \text{call} \\
    \text{(orelse empty)} \\
    \mathit{xs}, i\ \text{fresh}
  }{
    {\begin{array}[t]{@{}l@{}}
      \vdash \mathtt{For}(\mathtt{Name}(x), e_l, B) \\[2pt]
      \quad\leadsto\ \mathit{xs} = l \mathbin{;} \\[2pt]
      \qquad\ \ \kw{for}\ i\ \kw{in}\ \rangekw(\lenkw(\mathit{xs}))\colon (x = \mathit{xs}[i] \mathbin{;} \pi)
    \end{array}}
  }
\end{mathpar}

\rname{L-AllAssign} and \rname{L-AnyAssign} expand $\allkw$/$\anykw$ (admitted only as a full assignment right-hand side) to the core accumulator loop over the snapshotted sequence.

\begin{mathpar}
  \inferrule*[right=\rname{L-AllAssign}]{
    \lowers{e}{\Theta} \\
    \mathit{xs}, k\ \text{fresh}
  }{
    \lowersbreak{\mathtt{Assign}([\mathtt{Name}(x)], \mathtt{Call}(\mathtt{Name}(\mathtt{all}), [e]))}{%
      \begin{array}[t]{@{}l@{}}
        \mathit{xs} = \Theta \mathbin{;} x = \truekw \mathbin{;} {} \\
        \kw{for}\ k\ \kw{in}\ \rangekw(\lenkw(\mathit{xs}))\colon\ \kw{if}\ \notkw\ \mathit{xs}[k]\colon\ x = \falsekw\ \kw{else}\colon \skipkw
      \end{array}}
  }
\end{mathpar}

\begin{mathpar}
  \inferrule*[right=\rname{L-AnyAssign}]{
    \lowers{e}{\Theta} \\
    \mathit{xs}, k\ \text{fresh}
  }{
    \lowersbreak{\mathtt{Assign}([\mathtt{Name}(x)], \mathtt{Call}(\mathtt{Name}(\mathtt{any}), [e]))}{%
      \begin{array}[t]{@{}l@{}}
        \mathit{xs} = \Theta \mathbin{;} x = \falsekw \mathbin{;} {} \\
        \kw{for}\ k\ \kw{in}\ \rangekw(\lenkw(\mathit{xs}))\colon\ \kw{if}\ \mathit{xs}[k]\colon\ x = \truekw\ \kw{else}\colon \skipkw
      \end{array}}
  }
\end{mathpar}

\rname{L-FFIAssign} lowers a call whose head is a declared foreign name $f$ (a name in $\Delta_{\mathsf{foreign}}$) to the \IR{} foreign call; a foreign call is admitted in exactly one place, a full assignment right-hand side.

\begin{mathpar}
  \inferrule*[right=\rname{L-FFIAssign}]{
    f \in \Delta_{\mathsf{foreign}} \\
    \lowers{e_i}{\Theta_i}\ \text{(each } i\text{)}
  }{
    \lowersbreak{\mathtt{Assign}([\mathtt{Name}(x)], \mathtt{Call}(\mathtt{Name}(f), [e_1, \dots, e_n]))}{x = \mathsf{FFI}(f, (\Theta_1, \dots, \Theta_n))}
  }
\end{mathpar}

\begin{mathpar}
  \inferrule*[right=\rname{L-If}]{
    \lowers{e}{\varphi} \\
    \lowers{B_1}{\pi_1} \\
    \lowers{B_2}{\pi_2}
  }{
    \lowers{\mathtt{If}(e, B_1, B_2)}{\kw{if}\ \varphi\colon \pi_1\ \kw{else}\colon \pi_2}
  }
\end{mathpar}

\rname{L-Return} and \rname{L-ReturnTuple} are selected by the return annotation: a scalar return observes the value once, a $\tytuple{\cdot}$ return observes one element per answer (reusing the \rname{L-ForEach} snapshot-and-loop shape), and $\mathtt{return}\ \mathtt{None}$ observes nothing, which is how the stream records that the program produced no answer.
Each ends in $\stopkw$.

\begin{mathpar}
  \inferrule*[right=\rname{L-Return}]{
    \lowers{e}{\Theta} \\
    \mathsf{return\_ann}\ \text{is not a tuple or list type}\ (\text{modulo } {\mid}\, \mathtt{None})
  }{
    \lowers{\mathtt{Return}(e)}{\obskw(\Theta) \mathbin{;} \stopkw}
  }
  \and
  \inferrule*[right=\rname{L-ReturnFail}]{
    \
  }{
    \lowers{\mathtt{Return}(\mathtt{Constant}(\mathtt{None}))}{\obskw() \mathbin{;} \stopkw}
  }
\end{mathpar}

\begin{mathpar}
  \inferrule*[right=\rname{L-ReturnTuple}]{
    \lowers{e}{\Theta} \\
    \mathsf{return\_ann}{\downarrow} = \tytuple{\tau}\ (\text{modulo } {\mid}\, \mathtt{None}) \\
    \mathit{xs}, k\ \text{fresh}
  }{
    \lowersbreak{\mathtt{Return}(e)}{(\mathit{xs} = \Theta \mathbin{;} \kw{for}\ k\ \kw{in}\ \rangekw(\lenkw(\mathit{xs}))\colon \obskw(\mathit{xs}[k])) \mathbin{;} \stopkw}
  }
\end{mathpar}

\rname{L-GatherRange} and \rname{L-GatherEach} lower the one source form of concurrency, an awaited $\mathtt{asyncio.gather}$ over a comprehension, to a $\gatherkw$.
Write $\mathsf{gathered}(e_c, v, e_l)$ for the node
\[
  \mathtt{Await}(\mathtt{Call}(\mathtt{Attribute}(\mathtt{Name}(\mathtt{asyncio}), \mathtt{gather}), [\mathtt{Starred}(\mathtt{ListComp}(e_c, \mathtt{Name}(v), e_l))])).
\]
The range form keeps its bound as \rname{L-ForRange} does and the sequence form snapshots as \rname{L-ForEach} does.

An arm binds its element to a fresh name before collecting it, rather than collecting the element itself, because well-formedness admits a $\genop$ only as a whole right-hand side (\cref{app:syntax}): $\collectkw\ \genop(Q, P)$ is not a \IR\ term while $r = \genop(Q, P) \mathbin{;} \collectkw\ r$ is.
So the element lowers through the assignment judgment, applied to $\mathtt{Assign}([\mathtt{Name}(r)], \mathtt{Await}(e_c))$ because $\mathtt{asyncio.gather}$ collects the awaited value of each element. Both rules require \rname{L-GenAssign} to derive that assignment, so each element is a \genfn{} call.

A comprehension filter, a tuple clause target, a second $\mathtt{range}$ argument and a keyword on the call each have no rule, since a $\gatherkw$ is a total map over one bound and its arity cannot depend on the data.

\begin{mathpar}
  \inferrule*[right=\rname{L-GatherRange}]{
    \lowers{e}{\Theta_a} \\
    \lowers{\mathtt{Assign}([\mathtt{Name}(r)], \mathtt{Await}(e_c))}{\pi}\ \text{by}\ \rname{L-GenAssign} \\
    \text{(no filter, no keyword)} \\
    r\ \text{fresh}
  }{
    \lowersbreak{\mathtt{Assign}([\mathtt{Name}(x)], \mathsf{gathered}(e_c, v, \mathtt{Call}(\mathtt{Name}(\mathtt{range}), [e])))}{x = \gatherkw\ v\ \kw{in}\ \rangekw(\Theta_a)\colon (\pi \mathbin{;} \collectkw\ r)}
  }
\end{mathpar}

\begin{mathpar}
  \inferrule*[right=\rname{L-GatherEach}]{
    \lowers{e_l}{l} \\
    \lowers{\mathtt{Assign}([\mathtt{Name}(r)], \mathtt{Await}(e_c))}{\pi}\ \text{by}\ \rname{L-GenAssign} \\
    e_l\ \text{not a}\ \mathtt{range}(\dots)\ \text{call} \\
    \text{(no filter, no keyword)} \\
    \mathit{xs}, i, r\ \text{fresh}
  }{
    {\begin{array}[t]{@{}l@{}}
      \vdash \mathtt{Assign}([\mathtt{Name}(x)], \mathsf{gathered}(e_c, v, e_l)) \\[2pt]
      \quad\leadsto\ \mathit{xs} = l \mathbin{;} \\[2pt]
      \qquad\ \ x = \gatherkw\ i\ \kw{in}\ \rangekw(\lenkw(\mathit{xs}))\colon (v = \mathit{xs}[i] \mathbin{;} \pi \mathbin{;} \collectkw\ r)
    \end{array}}
  }
\end{mathpar}

Both are dispatched in statement position, so an awaited $\mathtt{asyncio.gather}$ in a $\mathtt{Return}$ is not admitted.

A concurrent block has no lowering rule: the optimizer introduces it (\cref{sec:optimizers}).

\subsection{Program}
\label{app:lowering:program}

\rname{L-Prog} is the top rule: a module is the \texttt{@uninterpreted}-decorated foreign declarations followed by exactly one undecorated \texttt{FunctionDef} or \texttt{AsyncFunctionDef} (the main program).
Lowering is two-pass: the first pass collects the foreign declarations into $\Delta_{\mathsf{foreign}}$, the second lowers the main body $B$ against it.
The model parameter $x_k$ is dropped from the signature, since every generation in a program uses the same model (\cref{sec:pm-grammar}), and $\tau{\downarrow}$ lowers the remaining parameter types.
A body that may change in place a \texttt{list} that a parameter is or holds is rejected, since $\tau{\downarrow}$ gives that parameter an immutable tuple type.
The output is a self-contained \defterm{bundle} assembled by five helpers.
$\mathsf{signatures}(\mathit{decls})$ collects one foreign signature per declaration into $\Delta_{\mathsf{foreign}}$ (\cref{app:typing}), and $\mathsf{bodies}(\mathit{decls})$ collects their bodies.
$\mathsf{header}(\Delta_{\mathsf{foreign}})$ emits the $\kw{uninterpreted}$ headers, and $\mathsf{trailer}(\cdot)$ emits those bodies as the runtime's foreign definitions.
$\mathsf{bundle}\langle\cdot\rangle$ concatenates header, main program, and trailer into one module.

\begin{mathpar}
  \inferrule*[right=\rname{L-Prog}]{
    \mathit{decls} = \text{the \texttt{@uninterpreted}-decorated defs} \\
    \Delta_{\mathsf{foreign}} = \mathsf{signatures}(\mathit{decls}) \\
    \lowers{B}{\pi}\ \text{(against } \Delta_{\mathsf{foreign}}\text{)} \\
    D \in \{\mathtt{FunctionDef}, \mathtt{AsyncFunctionDef}\} \\
    \text{exactly one param is } x_k : \Model\ \text{if}\ D = \mathtt{FunctionDef}\text{, else}\ x_k : \AsyncModel \\
    x_j\ \text{the remaining params} \\
    B\ \text{changes in place no \texttt{list} that an } x_j\ \text{is or holds}
  }{
    \lowersbreak{\mathtt{Module}(\mathit{decls} \mathbin{{+}{+}} [D(f, [x_0{:}\tau_0, \dots, x_n{:}\tau_n], B, \mathsf{return\_ann})])}{%
      \begin{array}[t]{@{}l@{}}
        \mathsf{bundle}\langle\, \mathsf{header}(\Delta_{\mathsf{foreign}}),\ \\
        \qquad \kw{def}\ f(\dots, x_j : \tau_j{\downarrow}, \dots)\colon \pi,\ \\
        \qquad \mathsf{trailer}(\mathsf{bodies}(\mathit{decls})) \,\rangle
      \end{array}}
  }
\end{mathpar}

\section{Typing rules}
\label{app:typing}
\subsection{Expressions \texorpdfstring{$\hastype{\Gamma}{e}{\tau}$}{Gamma |- e : tau}}

Here $e$ ranges over span, scope, arithmetic, boolean, and tuple expressions; $+$ is three-way, resolved by operand sort into $\rname{T-\{Addition,\dots\}}$ ($\tyint$), $\rname{T-Concat}$ ($\tytuple{\tau}$) and $\rname{T-SpanCompose}$ ($\Scope$).
Each rule below that is stated on the composition literal $\scopekw(C_0, \dots, C_n)$ gives the binary form too, since $C_1 + C_2$ with operands of type $\tyspan$ or $\Scope$ is the two-member literal $\scopekw(C_1, C_2)$ and flattening makes the literal the normal form of a chain (\cref{app:syntax}).

\begin{mathpar}
	\inferrule*[right=\rname{T-Var}]{
		\Gamma(x) = \tau
	}{
		\hastype{\Gamma}{x}{\tau}
	}
	\and
	\inferrule*[right=\rname{T-Index}]{
		\hastype{\Gamma}{t}{\tytuple{\tau}} \\
		\hastype{\Gamma}{a}{\tyint}
	}{
		\hastype{\Gamma}{t[a]}{\tau}
	}
	\and
	\inferrule*[right=\rname{T-Root}]{
		\
	}{
		\hastype{\Gamma}{\rootkw(c)}{\tyspan}
	}
	\and
	\inferrule*[right=\rname{T-Gen}]{
		\hastype{\Gamma}{q}{\tytuple{\tyint}} \quad
		\hastype{\Gamma}{C}{\Scope}
	}{
		\hastype{\Gamma}{\genop(q, C, N)}{\tyspan}
	}
	\and
	\inferrule*[right=\rname{T-GenFresh}]{
		\hastype{\Gamma}{e_j}{\tyint}\ (j = 1 .. m) \quad
		\hastype{\Gamma}{C}{\Scope}
	}{
		\hastype{\Gamma}{\genop(\mathsf{fresh}_{\mathit{site}}(e_1, \dots, e_m), C, N)}{\tyspan}
	}
	\and
	\inferrule*[right=\rname{T-SpanCompose}]{
		\hastype{\Gamma}{C_1}{\tau_1} \quad \hastype{\Gamma}{C_2}{\tau_2} \quad \tau_1, \tau_2 \in \{\tyspan, \Scope\}
	}{
		\hastype{\Gamma}{C_1 + C_2}{\Scope}
	}
	\and
	\inferrule*[right=\rname{T-OrderedScope}]{
		\hastype{\Gamma}{C_i}{\tau_i} \quad \tau_i \in \{\tyspan, \Scope\} \quad (\text{for each } i,\ n \geq 0)
	}{
		\hastype{\Gamma}{\scopekw(C_0, \dots, C_n)}{\Scope}
	}
	\and
	\inferrule*[right=\rname{T-Detach}]{
		\hastype{\Gamma}{s}{\tau} \quad \tau \in \{\tyspan, \Scope\}
	}{
		\hastype{\Gamma}{\detachop(s)}{\tyspan}
	}
	\and
	\inferrule*[right=\rname{T-Num}]{
		\
	}{
		\hastype{\Gamma}{n}{\tyint}
	}
	\and
	\inferrule*[right=\rname{T-\{Addition, Subtraction, Product\}}]{
		\hastype{\Gamma}{a_1}{\tyint} \\
		\hastype{\Gamma}{a_2}{\tyint} \\
		\mathit{op} \in \{+, -, *\}
	}{
		\hastype{\Gamma}{a_1 \mathbin{\mathit{op}} a_2}{\tyint}
	}
	\and
	\inferrule*[right=\rname{T-Len}]{
		\hastype{\Gamma}{t}{\tytuple{\tau}}
	}{
		\hastype{\Gamma}{\lenkw(t)}{\tyint}
	}
	\and
	\inferrule*[right=\rname{T-\{True, False\}}]{
		b \in \{\truekw, \falsekw\}
	}{
		\hastype{\Gamma}{b}{\tybool}
	}
	\and
	\inferrule*[right=\rname{T-Not}]{
		\hastype{\Gamma}{b}{\tybool}
	}{
		\hastype{\Gamma}{\notkw\ b}{\tybool}
	}
	\and
	\inferrule*[right=\rname{T-\{And, Or\}}]{
		\hastype{\Gamma}{b_1}{\tybool} \\
		\hastype{\Gamma}{b_2}{\tybool} \\
		\mathit{op} \in \{\andkw, \orkw\}
	}{
		\hastype{\Gamma}{b_1 \mathbin{\mathit{op}} b_2}{\tybool}
	}
	\and
	\inferrule*[right=\rname{T-ContentEq}]{
		\hastype{\Gamma}{s_1}{\tau_1} \\
		\hastype{\Gamma}{s_2}{\tau_2} \\
		\tau_1, \tau_2 \in \{\tyspan, \Scope\}
	}{
		\hastype{\Gamma}{s_1.\contentf == s_2.\contentf}{\tybool}
	}
	\and
	\inferrule*[right=\rname{T-Less}]{
		\hastype{\Gamma}{a_1}{\tyint} \\
		\hastype{\Gamma}{a_2}{\tyint}
	}{
		\hastype{\Gamma}{a_1 < a_2}{\tybool}
	}
	\and
	\inferrule*[right=\rname{T-EmptyTuple}]{
		\
	}{
		\hastype{\Gamma}{\tytuple{\tau}()}{\tytuple{\tau}}
	}
	\and
	\inferrule*[right=\rname{T-TupleDisplay}]{
		\hastype{\Gamma}{e_i}{\tau} \quad (\text{for each } i,\ n \geq 0)
	}{
		\hastype{\Gamma}{(e_0, \dots, e_n)}{\tytuple{\tau}}
	}
	\and
	\inferrule*[right=\rname{T-Concat}]{
		\hastype{\Gamma}{t_1}{\tytuple{\tau}} \\
		\hastype{\Gamma}{t_2}{\tytuple{\tau}}
	}{
		\hastype{\Gamma}{t_1 + t_2}{\tytuple{\tau}}
	}
\end{mathpar}

\subsection{Statements \texorpdfstring{$P \mid \Gamma \vdash \pi \dashv \Gamma'$}{P | Gamma |- pi -| Gamma'}}

Statements carry no type.
The judgment $\stmttr{P}{\Gamma}{\pi}{\Gamma'}$ reads: with the variables in $P$ \defterm{pinned}, statement $\pi$ is well formed in $\Gamma$ and yields $\Gamma'$.
A pinned variable is one that $\pi$ may neither rebind nor retype.
Pinning is empty at the top level and turns on inside a loop body and inside a $\gatherkw$ body, where the loop pins its counter and the $\gatherkw$ its index.

Threading $\Gamma$ out of a statement is also what scopes a binding over the rest of its block, so there is no separate declaration category and no side condition distinguishing one.

The foreign table $\Delta_{\mathrm{foreign}}$ (built by $\rname{T-Prog}$) is read as an ambient constant by \rname{T-FFI}.
An observation reads a span, a scope or a boolean at each position, which is what fixes how the semantics appends it (\rname{E-Observe}), and a marker reading nothing types in any context.
Generation is an expression (\rname{T-Gen} above), so it is not a statement here; $\freeop$ and an observation take a span or a scope argument.
A gather body is a statement ending in $\collectkw\ e$, and $e$ is typed in the context the body yields.

The notation on contexts is as follows.
$\Gamma, x{:}\tau$ is $\Gamma$ with $x$ at $\tau$, overriding any earlier binding of $x$; the override is what lets a loop body reassign an accumulator.
$\Gamma \setminus x$ is $\Gamma$ without $x$.
$\Gamma'' \subseteq \Gamma'$ holds when every binding of $\Gamma''$ is one of $\Gamma'$.
$\agreeon{\Gamma''}{\Gamma'}{P}$ holds when the two give every name in $P$ the same type, a name unbound in both counting as agreement.

A \emph{value} has a type by the obvious reading of \cref{fig:core-grammar}: an integer, a boolean, a span, a scope, or a tuple of values of one type; a span has type $\tyspan$ and a scope has type $\Scope$.
An environment $\rho$ \emph{matches} $\Gamma$ when every variable $\Gamma$ types is bound in $\rho$ to a value of that type.
A configuration $\conf{\pi, \rho, \omega}$ is \emph{well-typed} when $\stmttr{\emptyset}{\Gamma}{\pi}{\Gamma'}$ for some $\Gamma, \Gamma'$ with $\rho$ matching $\Gamma$; the emitted stream $\omega$ is unconstrained.

\begin{mathpar}
	\inferrule*[right=\rname{T-Skip}]{ }{
		\stmttr{P}{\Gamma}{\skipkw}{\Gamma}
	}
	\and
	\inferrule*[right=\rname{T-Free}]{
		\hastype{\Gamma}{u}{\tau} \quad \tau \in \{\tyspan, \Scope\}
	}{
		\stmttr{P}{\Gamma}{\freeop(u)}{\Gamma}
	}
	\and
	\inferrule*[right=\rname{T-Bind}]{
		\hastype{\Gamma}{e}{\tau} \\
		x \notin P
	}{
		\stmttr{P}{\Gamma}{x = e}{\Gamma, x{:}\tau}
	}
	\and
	\inferrule*[right=\rname{T-Seq}]{
		\stmttr{P}{\Gamma}{\pi_1}{\Gamma_1} \\
		\stmttr{P}{\Gamma_1}{\pi_2}{\Gamma_2}
	}{
		\stmttr{P}{\Gamma}{\pi_1 \mathbin{;} \pi_2}{\Gamma_2}
	}
	\and
	\inferrule*[right=\rname{T-For}]{
		\hastype{\Gamma}{a}{\tyint} \\
		x \notin P \\
		\stmttr{P \cup \{x\}}{\Gamma, x{:}\tyint}{\pi}{\Gamma, x{:}\tyint}
	}{
		\stmttr{P}{\Gamma}{\kw{for}\ x\ \kw{in}\ \rangekw(a){:}\ \pi}{\Gamma \setminus x}
	}
	\and
	\inferrule*[right=\rname{T-Gather}]{
		\hastype{\Gamma}{a}{\tyint} \\
		x, x' \notin P \\
		\stmttr{P \cup \{x'\}}{\Gamma, x'{:}\tyint}{\pi'}{\Gamma_{\pi'}} \\
		\hastype{\Gamma_{\pi'}}{e}{\tau}
	}{
		\stmttr{P}{\Gamma}{x = \gatherkw\ x'\ \kw{in}\ \rangekw(a){:}\ (\pi' \mathbin{;} \collectkw\ e)}{\Gamma, x{:}\tytuple{\tau}}
	}
	\and
	\inferrule*[right=\rname{T-FFI}]{
		f \in \Delta_{\mathrm{foreign}} \\
		\mathrm{argsorts}(f) = (\tau_1, \dots, \tau_n) \\
		\hastype{\Gamma}{\mathit{arg}_i}{\tau_i} \ (\text{each } i) \\
		x \notin P
	}{
		\stmttr{P}{\Gamma}{x = \kw{FFI}(f, (\mathit{arg}_1, \dots, \mathit{arg}_n))}{\Gamma, x{:}\mathrm{return}(f)}
	}
	\and
	\inferrule*[right=\rname{T-If}]{
		\hastype{\Gamma}{\varphi}{\tybool} \\
		\stmttr{P}{\Gamma}{\pi_1}{\Gamma'} \\
		\stmttr{P}{\Gamma}{\pi_2}{\Gamma'}
	}{
		\stmttr{P}{\Gamma}{\kw{if}\ \varphi{:}\ \pi_1\ \kw{else}{:}\ \pi_2}{\Gamma'}
	}
	\and
	\inferrule*[right=\rname{T-Block}]{
		{\begin{array}{l}\pi_i\ \text{neither reads or assigns a variable}\ \pi_j\ \text{assigns} \\ \quad (\text{each}\ i \ne j,\ \text{neither ordered after the other})\end{array}} \\
		\stmttr{P}{\Gamma_{i-1}}{\pi_i}{\Gamma_i}\ (i = 1, \ldots, n)
	}{
		\stmttr{P}{\Gamma_0}{\blockkw_O[\pi_1, \ldots, \pi_n]}{\Gamma_n}
	}
	\and
	\inferrule*[right=\rname{T-Observe}]{
		\hastype{\Gamma}{e_i}{\tau_i}\ (\tau_i \in \{\tyspan, \Scope, \tybool\},\ \text{each } i)
	}{
		\stmttr{P}{\Gamma}{\obskw(e_1, \ldots, e_n)}{\Gamma}
	}
	\and
	\inferrule*[right=\rname{T-Stop}]{
		\agreeon{\Gamma'}{\Gamma}{P}
	}{
		\stmttr{P}{\Gamma}{\stopkw}{\Gamma'}
	}
	\and
	\inferrule*[right=\rname{T-Copy}]{
		x \in \dom(\Gamma)\ (x \in \theta.\mathsf{reads}) \\
		\theta.\mathsf{given}\ \text{binds each name to an}\ \tyint\ \text{literal} \\
		\theta.\mathsf{writes} \cap P = \emptyset \\
		\theta\ \text{transfers control on some executions or on none}
	}{
		\stmttr{P}{\Gamma}{\copykw(\mathit{src}, \theta)}{\Gamma \oplus \theta.\mathsf{writes}}
	}
	\and
	\inferrule*[right=\rname{T-Copy-Halt}]{
		x \in \dom(\Gamma)\ (x \in \theta.\mathsf{reads}) \\
		\theta.\mathsf{given}\ \text{binds each name to an}\ \tyint\ \text{literal} \\
		\theta.\mathsf{writes} \cap P = \emptyset \\
		\theta\ \text{transfers control on every execution} \\
		\agreeon{\Gamma'}{\Gamma}{P}
	}{
		\stmttr{P}{\Gamma}{\copykw(\mathit{src}, \theta)}{\Gamma'}
	}
	\and
	\inferrule*[right=\rname{T-Subsume}]{
		\stmttr{P}{\Gamma}{\pi}{\Gamma'} \\
		\Gamma'' \subseteq \Gamma' \\
		\agreeon{\Gamma''}{\Gamma'}{P}
	}{
		\stmttr{P}{\Gamma}{\pi}{\Gamma''}
	}
\end{mathpar}

\noindent A concurrent block is \defterm{well-ordered} when every two of its statements, neither ordered after the other, meet three conditions.
Neither reads or assigns a variable the other assigns.
Neither can stop the program.
At most one of them emits output or can end the program.

A statement \emph{emits output} when it holds, anywhere inside it, an observation or a visible copied statement.
A copied statement is \emph{declared total} when its effect summary records that no execution of it raises an exception.
A statement \emph{can end the program} when it holds, anywhere inside it, a $\stopkw$, a copied statement that transfers control on every execution or on some, a copied statement not declared total, a call of a foreign function not declared $\kw{total}$, or a tuple read whose index can be out of range.
A statement \emph{can stop the program} when it holds, anywhere inside it, a $\stopkw$ or a copied statement that transfers control on every execution or on some.
A tuple read's index \emph{can be out of range} unless the program is recognized (\cref{app:recognized}) and the tuple has type $\tytuple{\tyspan}$.

\noindent Write $e_0$ for $\genop((0,), \scopekw(\rootkw(\kw{"summarize:"}),\ d))$.
The three-statement program $\pi_0 = (x = e_0 \mathbin{;} \freeop(d) \mathbin{;} \obskw(x))$ types as follows, in a context $\Gamma_0 = d{:}\tyspan$ binding the one input.
Its generation is an expression, typed first:
\begin{mathpar}
\inferrule*[right=\rname{T-Gen}]{
  \hastype{\Gamma_0}{(0,)}{\tytuple{\tyint}} \\
  \inferrule*[right=\rname{T-OrderedScope}]{
    \hastype{\Gamma_0}{\rootkw(\kw{"summarize:"})}{\tyspan} \\
    \hastype{\Gamma_0}{d}{\tyspan}
  }{
    \hastype{\Gamma_0}{\scopekw(\rootkw(\kw{"summarize:"}),\ d)}{\Scope}
  }
}{
  \hastype{\Gamma_0}{e_0}{\tyspan}
}
\end{mathpar}

\noindent The three statements then thread the context, with $\Gamma_1 = \Gamma_0, x{:}\tyspan$:
\begin{mathpar}
\inferrule*[right=\rname{T-Bind}]{
  \hastype{\Gamma_0}{e_0}{\tyspan} \\ x \notin P
}{
  \stmttr{P}{\Gamma_0}{x = e_0}{\Gamma_1}
}
\and
\inferrule*[right=\rname{T-Free}]{
  \hastype{\Gamma_1}{d}{\tyspan}
}{
  \stmttr{P}{\Gamma_1}{\freeop(d)}{\Gamma_1}
}
\and
\inferrule*[right=\rname{T-Observe}]{
  \hastype{\Gamma_1}{x}{\tyspan}
}{
  \stmttr{P}{\Gamma_1}{\obskw(x)}{\Gamma_1}
}
\end{mathpar}

\noindent and \rname{T-Seq} composes the three, giving $\stmttr{P}{\Gamma_0}{\pi_0}{\Gamma_1}$.

\noindent \rname{T-Copy} is the one rule that types a statement the compiler does not model, so it rests entirely on the statement's summary (\cref{sec:pm-grammar}).
It asks that every name in $\theta.\mathsf{reads}$ is bound, and it hands back the context updated at the names the statement may assign, where $\Gamma \oplus \theta.\mathsf{writes}$ rebinds each such name $\theta$ gives a type at that type and drops each one $\theta$ gives none, since an execution may leave that name unbound.
$\theta.\mathsf{reads}$ holds every name the copied statement assigns on some executions and not on others as well as every name it reads, since a name the statement does not assign keeps its value on entry.

In every outcome of the oracle, each name $\theta$ gives a type is required to hold a value of that type, whether the statement assigns the name or not.

$\theta.\mathsf{given}$ asks for no binding, since its names carry their values already; the premise bounds those values instead, and an integer literal is all a substitution ever supplies, because the only names delivered that way are a loop counter and a $\gatherkw$ index.

Neither rule lets $\theta.\mathsf{writes}$ name a pinned variable, which is \rname{T-Bind}'s $x \notin P$ asked of a summary.

\rname{T-Copy-Halt} is \rname{T-Stop}'s shape for the same reason \rname{E-Copy-Halt} is \rname{E-Stop}'s: a copy whose control leaves it on every execution ends the block, so it may yield any context agreeing on the pinned names.
A copy that transfers control on some executions takes \rname{T-Copy}: an execution that continues yields $\Gamma \oplus \theta.\mathsf{writes}$, and an execution that halts reaches $\stopkw$, which \rname{T-Stop} types at that same context.
Together they are why \cref{thm:type-soundness} speaks about every program rather than only copy-free ones, which matters because \appref{thm:analysis-total} gives every program a classification by copying every statement.

\noindent \rname{T-Stop} and \rname{T-Subsume} are what let the two arms of a conditional meet at one out-context: a $\stopkw$ leaves whatever the other arm leaves, and an arm that binds more forgets down to what both bind.
Neither may disturb a pinned variable.

\subsection{Statements under reduction}

Three forms arise under reduction, and they are typed because preservation is stated over configurations (\cref{thm:type-soundness}).
\rname{T-ForCounter} types the loop after \rname{E-For} has evaluated its bound, so it is \rname{T-For} without the bound premise.
\rname{T-GatherPool} types the pool \rname{E-Gather-Fork} creates: each running thread is typed from its own context, which its own environment matches and whose out-context is its own, and the pool extends the context at the $\gatherkw$'s target.
A gather pool's running slots each type their collected expression at the element type in that slot's own out-context, and its finished slots hold values of that type.
A slot whose statement is $\stopkw$ or $\kw{raise}$ needs no collected expression.
\rname{T-Raise} types the $\kw{raise}$ statement reduction produces as \rname{T-Stop} types $\stopkw$.

\begin{mathpar}
	\inferrule*[right=\rname{T-ForCounter}]{
		x \notin P \\
		\stmttr{P \cup \{x\}}{\Gamma, x{:}\tyint}{\pi}{\Gamma, x{:}\tyint}
	}{
		\stmttr{P}{\Gamma}{\kw{for}\ x = i \dotsc n{:}\ \pi}{\Gamma \setminus x}
	}
	\and
	\inferrule*[right=\rname{T-GatherPool}]{
		x \notin P \\
		\stmttr{P}{\Gamma_j}{\pi_j}{\Gamma_j'} \ (\text{each running slot}) \\
		\rho_j \text{ matches } \Gamma_j \\
		\hastype{\Gamma_j'}{e_j}{\tau} \\
		v_j : \tau \ (\text{each collected slot})
	}{
		\stmttr{P}{\Gamma}{\mathsf{join}_x[\dots]}{\Gamma, x{:}\tytuple{\tau}}
	}
	\and
	\inferrule*[right=\rname{T-Raise}]{
		\agreeon{\Gamma'}{\Gamma}{P}
	}{
		\stmttr{P}{\Gamma}{\kw{raise}}{\Gamma'}
	}
\end{mathpar}

\noindent A running thread's context is unrelated to the pool's: it is whatever its own environment matches, which is why each premise carries its own $\Gamma_j$.
The counter form is reachable in a source program as well as under reduction, so \rname{T-Prog} admits it.

\subsection{Programs \texorpdfstring{$\vdash P\ \mathsf{ok}$}{|- PROG ok}}

A program is well-formed when its foreign declarations have distinct names, each foreign function has a size bound exactly when it returns a $\tyspan$ or a $\tytuple{\tyspan}$, no parameter sort mentions $\tyhost$ or $\Scope$, its body $\pi$ type-checks under the context seeded by the typed parameters, and every concurrent block in $\pi$ is well-ordered.
The parameter restriction has two reasons. A $\tyhost$ value is produced only by a foreign call, so a host-sorted parameter would ask an input to supply a value the semantics has no way to build. A scope says what a generation attends, which the program decides: an input supplies spans, alone or in a tuple, and the program composes them into the scopes it attends.
$\mathrm{signatures}(\mathit{DECL}^*)$ builds the ambient $\Delta_{\mathrm{foreign}}$ read by \rname{T-FFI}.

\begin{mathpar}
	\inferrule*[right=\rname{T-Prog}]{
		\mathrm{names}(\mathit{DECL}^*) \text{ distinct} \\
		\forall f \in \mathrm{names}(\mathit{DECL}^*).\ (\mathrm{return}(f) \in \{\tyspan, \tytuple{\tyspan}\} \iff \mathrm{max\_size}(f) \text{ defined}) \\
		\Delta_{\mathrm{foreign}} = \mathrm{signatures}(\mathit{DECL}^*) \\
		x_0, \dots, x_n \text{ distinct} \\
		\text{neither } \tyhost \text{ nor } \Scope \text{ occurs in any } \tau_i \\
		\stmttr{\emptyset}{x_0{:}\tau_0, \dots, x_n{:}\tau_n}{\pi}{\Gamma'} \text{ for some } \Gamma' \\
		\text{every concurrent block in } \pi \text{ is well-ordered}
	}{
		\vdash (\ \mathit{DECL}^*\ \kw{def}\ \mathit{Name}(x_0{:}\tau_0, \dots, x_n{:}\tau_n){:}\ \pi\ )\ \mathsf{ok}
	}
\end{mathpar}

\section{Dynamic semantics}
\label{app:dynamic}
\subsection{Configuration}

A reduction step transforms a \emph{configuration} $\conf{\pi, \rho, \omega}$: the statement $\pi$ still to run, the variable environment $\rho$, and the output stream $\omega$.
There is no store and no residency state: a span's content is fixed when the span is built and never changes, so the configuration carries values directly.
A \emph{value} $v$ is what a pure expression produces under $\bigstep$ when it does not raise (\cref{app:dynamic:exceptions}).

\[
\begin{array}{@{}r@{\;\;}c@{\;\;}l@{\qquad}l@{}}
  v & ::= & \spanv{c}{C}              & \text{span (content $c \in \Tok^{*}$, scope $C$)}\\
    & \mid & [\, v, \dots, v \,]               & \text{scope (a finite sequence of spans, in order)}\\
    & \mid & n                                & \text{integer}\\
    & \mid & \truekw \mid \falsekw            & \text{boolean}\\
    & \mid & (v, \dots)                       & \text{tuple}
\end{array}
\]
\[
\begin{array}{@{}l@{\;\;:\;\;}l@{\qquad}l@{}}
  \rho   & \Var \pmap \Val         & \text{variable environment}\\[2pt]
  \omega & \Obs^{*},\ \Obs = (\Tok^{*} \uplus \mathbb{B})^{*} & \text{output stream of observations}
\end{array}
\]
Beside observations, the stream holds the interactions of visible copied statements (\cref{sec:pm-grammar}).

{\emergencystretch=2em
Two metafunctions read a span or a scope.
$\mathsf{members}(v)$ is the sequence of spans it denotes: $\mathsf{members}(\spanv{c}{C}) = [\,\spanv{c}{C}\,]$, and $\mathsf{members}([\,v_0, \dots, v_n\,])$ is $\mathsf{members}(v_0)$ through $\mathsf{members}(v_n)$ in order, which is what flattens a nested composition.
$\contentf(v)$ is its content, $\contentf(\spanv{c}{C}) = c$ and a scope's the contents of its spans joined in that order, so $\contentf$ is total on spans and scopes since every span carries content.\par}

Evaluation never touches $\omega$ and threads no store, so it is a pure function of the expression and $\rho$; reduction is the only judgment that writes $\rho$ or $\omega$.

The rules are given for well-typed programs (\cref{app:typing}), and evaluation is sort-preserving: a subexpression of sort $\tau$ evaluates to a value of that sort.
We name a value by its sort, $c$ for content, $C$ or $V$ for a scope, the sequence a prompt denotes, $n$ for an integer, $b$ for a boolean, and match a span result as $\spanv{c}{C}$.
The premises below make the sort explicit at every point a rule applies a partial operation (generation, composition, content, indexing).

\subsection{Evaluation: spans and compositions}

A string literal is a root span; a composition is the scope listing its members' spans in order; a generation runs the model once and pairs the decoded content with its scope; $\detachop$ re-roots, keeping content and emptying scope.
None of these allocate or mutate: they compute values.

\begin{mathpar}
\inferrule*[right=\rname{E-Var}]{
  \rho(x) = v
}{
  \conf{x, \rho} \bigstep v
}
\and
\inferrule*[right=\rname{E-Root}]{ }{
  \conf{\rootkw(c), \rho} \bigstep \spanv{c}{[\,]}
}
\and
\inferrule*[right=\rname{E-Detach}]{
  \conf{s, \rho} \bigstep v \\ v\ \text{a span or a scope}
}{
  \conf{\detachop(s), \rho} \bigstep \spanv{\contentf(v)}{[\,]}
}
\end{mathpar}

\begin{mathpar}
\inferrule*[right=\rname{E-Compose}]{
  \conf{C_i, \rho} \bigstep v_i \\ v_i\ \text{a span or a scope} \quad (i = 0 .. n) \\ n \ge 0
}{
  \conf{\scopekw(C_0, \dots, C_n), \rho} \bigstep \mathsf{members}(v_0) \concat \cdots \concat \mathsf{members}(v_n)
}
\end{mathpar}
\rname{E-Compose} lists the spans its members contribute, in order: a member that is a span contributes itself, and a member that is a scope contributes its spans (\cref{sec:pm-grammar}).

\begin{mathpar}
\inferrule*[right=\rname{E-Gen}]{
  \conf{q, \rho} \bigstep k \\ k \in \tytuple{\tyint} \\
  \conf{C, \rho} \bigstep V \\ V \in \Scope \\
  \gensem(k, V) = c
}{
  \conf{\genop(q, C, N), \rho} \bigstep \spanv{\mathsf{take}_N(c)}{V}
}
\end{mathpar}

\rname{E-Gen} evaluates the seed to $k$ and the prompt to the scope $V$, then generates.
Its last premise is the generation function of \cref{sec:semantic-model}, which decodes reading only the caches of the spans in $V$ (one-level attention, \cref{def:gen}) and yields the span whose scope is $V$ and whose content is the decoded tokens, halted at the site's cap, if it has one.
$\mathsf{take}_N(c)$ is all of $c$ where the model ends the sequence first or the generation has no output cap (\cref{app:syntax}).
Generation is one atomic function (\cref{def:gen}), so no per-token rule appears.

\begin{mathpar}
\inferrule*[right=\rname{E-GenFresh}]{
  \conf{e_j, \rho} \bigstep n_j \quad (j = 1 .. m) \\
  \conf{C, \rho} \bigstep V \\ V \in \Scope \\
  \gensem(\mathsf{fresh}_{\mathit{site}}(n_1, \dots, n_m), V) = c
}{
  \conf{\genop(\mathsf{fresh}_{\mathit{site}}(e_1, \dots, e_m), C, N), \rho} \bigstep \spanv{\mathsf{take}_N(c)}{V}
}
\end{mathpar}
\rname{E-GenFresh} generates as \rname{E-Gen} does, at the seed $\mathsf{fresh}_{\mathit{site}}(n_1, \dots, n_m) \in \Seed$, which equals no tuple of integers and no fresh seed with another site or other components.

\subsection{Pure scalar, boolean, and tuple expressions}

The remaining pure forms evaluate over $\rho$ alone.

\begin{mathpar}
\inferrule*[right=\rname{E-Index}]{
  \conf{t, \rho} \bigstep (v_0, \dots, v_{n-1}) \\
  \conf{a, \rho} \bigstep i \\
  -n \le i < n
}{
  \conf{t[a], \rho} \bigstep v_{i \bmod n}
}
\and
\inferrule*[right=\rname{E-Num}]{ }{
  \conf{n, \rho} \bigstep n
}
\and
\inferrule*[right=\rname{E-Len}]{
  \conf{t, \rho} \bigstep (v_0, \dots, v_{n-1})
}{
  \conf{\lenkw(t), \rho} \bigstep n
}
\end{mathpar}

\begin{mathpar}
\inferrule*[right=\rname{E-\{Add, Sub, Mul\}}]{
  \conf{a_1, \rho} \bigstep n_1 \\
  \conf{a_2, \rho} \bigstep n_2 \\
  op \in \{+, -, *\} \\
  n = n_1 \mathbin{op} n_2
}{
  \conf{a_1 \mathbin{op} a_2, \rho} \bigstep n
}
\and
\inferrule*[right=\rname{E-Less}]{
  \conf{a_1, \rho} \bigstep i_1 \\
  \conf{a_2, \rho} \bigstep i_2
}{
  \conf{a_1 < a_2, \rho} \bigstep i_1 < i_2
}
\end{mathpar}

\begin{mathpar}
\inferrule*[right=\rname{E-\{True, False\}}]{
  b \in \{\truekw, \falsekw\}
}{
  \conf{b, \rho} \bigstep b
}
\and
\inferrule*[right=\rname{E-Not}]{
  \conf{b, \rho} \bigstep v
}{
  \conf{\notkw\ b, \rho} \bigstep \lnot v
}
\and
\inferrule*[right=\rname{E-ContentEq}]{
  \conf{s_1, \rho} \bigstep v_1 \\
  \conf{s_2, \rho} \bigstep v_2 \\ v_1, v_2\ \text{spans or scopes}
}{
  \conf{s_1.\contentf == s_2.\contentf, \rho} \bigstep \contentf(v_1) = \contentf(v_2)
}
\end{mathpar}

Short-circuiting skips an operand when the result is already determined.

\begin{mathpar}
\inferrule*[right=\rname{E-And-Short}]{
  \conf{b_1, \rho} \bigstep \falsekw
}{
  \conf{b_1\ \andkw\ b_2, \rho} \bigstep \falsekw
}
\and
\inferrule*[right=\rname{E-And}]{
  \conf{b_1, \rho} \bigstep \truekw \\
  \conf{b_2, \rho} \bigstep v
}{
  \conf{b_1\ \andkw\ b_2, \rho} \bigstep v
}
\and
\inferrule*[right=\rname{E-Or-Short}]{
  \conf{b_1, \rho} \bigstep \truekw
}{
  \conf{b_1\ \orkw\ b_2, \rho} \bigstep \truekw
}
\and
\inferrule*[right=\rname{E-Or}]{
  \conf{b_1, \rho} \bigstep \falsekw \\
  \conf{b_2, \rho} \bigstep v
}{
  \conf{b_1\ \orkw\ b_2, \rho} \bigstep v
}
\end{mathpar}

\begin{mathpar}
\inferrule*[right=\rname{E-EmptyTuple}]{ }{
  \conf{\tytuple{\tau}(), \rho} \bigstep ()
}
\and
\inferrule*[right=\rname{E-TupleDisplay}]{
  \conf{e_i, \rho} \bigstep v_i \quad (i = 0 .. n)
}{
  \conf{(e_0, \dots, e_n), \rho} \bigstep (v_0, \dots, v_n)
}
\and
\inferrule*[right=\rname{E-Concat}]{
  \conf{t_1, \rho} \bigstep (v_0, \dots, v_p) \\
  \conf{t_2, \rho} \bigstep (w_0, \dots, w_q)
}{
  \conf{t_1 + t_2, \rho} \bigstep (v_0, \dots, v_p, w_0, \dots, w_q)
}
\end{mathpar}

\subsection{Exceptions}
\label{app:dynamic:exceptions}

A tuple read at a negative index $i \ge -n$ reads element $n + i$, as the same read does in Python (\rname{E-Index}).
A tuple read whose index lies outside the tuple raises \texttt{IndexError}, the exception Python raises for the same read, and it is the only expression form that raises.
Evaluation therefore yields a value or $\mathsf{raise}$.

\begin{mathpar}
\inferrule*[right=\rname{E-Index-Raise}]{
  \conf{t, \rho} \bigstep (v_0, \dots, v_{n-1}) \\
  \conf{a, \rho} \bigstep i \\
  i < -n \ \text{or}\ n \le i
}{
  \conf{t[a], \rho} \bigstep \mathsf{raise}
}
\end{mathpar}

Raising propagates outward: every evaluation rule has, for each premise that evaluates a subexpression, a companion rule in which that premise yields $\mathsf{raise}$, the premises listed before it yield values, and the whole expression yields $\mathsf{raise}$.

\subsection{Sequential statements}

Reduction $\stepto$ steps a configuration.
A configuration is \emph{final} when its statement is $\skipkw$ (the execution completes), $\stopkw$ (it stops) or $\kw{raise}$ (it raises), and no final configuration steps.
$\kw{raise}$ is a statement only reduction produces.
An execution of a program runs from $\conf{\pi, \rho_\iota, \eps}$, with $\pi$ the program's body and $\rho_\iota$ the environment that binds its parameters to the input's values, and its outcome is the stream of its final configuration paired with how it ended (\cref{sec:pm-dynamic-semantics}).

\begin{mathpar}
\inferrule*[right=\rname{E-Assign}]{
  \conf{e, \rho} \bigstep v
}{
  \conf{x = e, \rho, \omega} \stepto \conf{\skipkw, \rho[x \dmap v], \omega}
}
\and
\inferrule*[right=\rname{E-Seq}]{
  \conf{\pi_1, \rho, \omega} \stepto \conf{\pi_1', \rho', \omega'}
}{
  \conf{\pi_1 \,;\, \pi_2, \rho, \omega} \stepto \conf{\pi_1' \,;\, \pi_2, \rho', \omega'}
}
\end{mathpar}

$\skipkw$/$\stopkw$ are final; \rname{E-Seq-Stop} is what makes $\stopkw$ abort the whole program, discarding every enclosing continuation.

\begin{mathpar}
\inferrule*[right=\rname{E-Seq-Skip}]{ }{
  \conf{\skipkw \,;\, \pi_2, \rho, \omega} \stepto \conf{\pi_2, \rho, \omega}
}
\and
\inferrule*[right=\rname{E-Seq-Stop}]{ }{
  \conf{\stopkw \,;\, \pi_2, \rho, \omega} \stepto \conf{\stopkw, \rho, \omega}
}
\end{mathpar}

A statement raises when an expression its rule evaluates does.
\rname{E-Raise} is the companion of every statement rule at its first premise that yields $\mathsf{raise}$.
\rname{E-Seq-Raise} discards the continuation, as \rname{E-Seq-Stop} does.

\begin{mathpar}
\inferrule*[right=\rname{E-Raise}]{
  \text{the rule for}\ \pi\ \text{evaluates}\ e\ \text{in a premise} \\
  \conf{e, \rho} \bigstep \mathsf{raise}
}{
  \conf{\pi, \rho, \omega} \stepto \conf{\kw{raise}, \rho, \omega}
}
\and
\inferrule*[right=\rname{E-Seq-Raise}]{ }{
  \conf{\kw{raise} \,;\, \pi_2, \rho, \omega} \stepto \conf{\kw{raise}, \rho, \omega}
}
\end{mathpar}

The residency directive is inert here: it steps to $\skipkw$ leaving $\rho$ and $\omega$ untouched, so it cannot change the meaning.
Its effect on memory is the runtime's (\cref{app:runtime}); the cost semantics prices it.

\begin{mathpar}
\inferrule*[right=\rname{E-Free}]{ }{
  \conf{\freeop(u), \rho, \omega} \stepto \conf{\skipkw, \rho, \omega}
}
\end{mathpar}

\begin{mathpar}
\inferrule*[right=\rname{E-If-True}]{
  \conf{\varphi, \rho} \bigstep \truekw
}{
  \conf{\kw{if}\ \varphi: \pi_1\ \kw{else}: \pi_2, \rho, \omega} \stepto \conf{\pi_1, \rho, \omega}
}
\and
\inferrule*[right=\rname{E-If-False}]{
  \conf{\varphi, \rho} \bigstep \falsekw
}{
  \conf{\kw{if}\ \varphi: \pi_1\ \kw{else}: \pi_2, \rho, \omega} \stepto \conf{\pi_2, \rho, \omega}
}
\end{mathpar}

The bound evaluates once at entry; iteration $i$ substitutes the index literal into the body via $\pi[x := i]$ (so a body seed such as $(i,)$ evaluates against it).
A $\stopkw$ in the body propagates out through \rname{E-Seq-Stop}.

\begin{mathpar}
\inferrule*[right=\rname{E-For}]{
  \conf{a, \rho} \bigstep n
}{
  \conf{\kw{for}\ x\ \kw{in}\ \rangekw(a): \pi, \rho, \omega} \stepto \conf{\kw{for}\ x = 0 \mathbin{..} n: \pi, \rho, \omega}
}
\and
\inferrule*[right=\rname{E-For-Done}]{
  i \ge n
}{
  \conf{\kw{for}\ x = i \mathbin{..} n: \pi, \rho, \omega} \stepto \conf{\skipkw, \rho, \omega}
}
\end{mathpar}

\begin{mathpar}
\inferrule*[right=\rname{E-For-Step}]{
  i < n
}{
  \conf{\kw{for}\ x = i \mathbin{..} n: \pi, \rho, \omega} \stepto \conf{\pi[x := i] \,;\, \kw{for}\ x = (i{+}1) \mathbin{..} n: \pi, \rho, \omega}
}
\end{mathpar}

An \emph{observation} is the finite sequence of values one marker observed; $\omega$ is their stream.
A span or a scope is observed as its content and a boolean as itself, so $\obskw$ appends one element to $\omega$ whatever its arity, and a marker naming nothing appends the empty sequence.

\begin{mathpar}
\inferrule*[right=\rname{E-Observe}]{
  \conf{e_i, \rho} \bigstep v_i\ (\text{each } i) \\
  w_i = \contentf(v_i)\ \text{if}\ v_i\ \text{is a span or a scope},\ \text{else}\ v_i
}{
  \conf{\obskw(e_1, \ldots, e_n), \rho, \omega} \stepto \conf{\skipkw, \rho, \omega \concat [w_1, \ldots, w_n]}
}
\end{mathpar}

\subsubsection*{Foreign calls}

$x = \kw{FFI}(f, \mathit{args})$ runs the declared foreign function $f$ on $\mathit{args}$ and binds the result.
A foreign function returns one of three sorts, a $\tyspan$, a collection of spans $\tytuple{\tyspan}$, or a $\tybool$, and one rule serves each.

All three evaluate $\mathit{args}$ to a tuple $\vec{v}$, marshal each element with $\contentf^{*}$, and apply the foreign oracle $\mathit{ffi}_f$, written $\mathit{ffi}_f(\bar a) \rightsquigarrow v$ for the oracle returning value $v$ on marshalled arguments $\bar a$; all three are instantaneous (no $\omega$ effect).
The marshalling metafunction $\contentf^{*}$ replaces each span or scope by its content and recurses through tuples:
\[
\begin{array}{@{}l@{\;=\;}l@{\qquad}l@{}}
  \contentf^{*}(v)                        & \contentf(v)                                     & v\text{ a span or a scope}\\
  \contentf^{*}(n)                        & n                                                & n\text{ an int}\\
  \contentf^{*}(b)                        & b                                                & b\text{ a bool}\\
  \contentf^{*}(d)                        & d                                                & d\text{ a host datum, opaque}\\
  \contentf^{*}((w_1, \dots, w_m))        & (\contentf^{*}(w_1), \dots, \contentf^{*}(w_m))  & \text{a tuple; recurse}
\end{array}
\]
A $\tyspan$ result lifts the returned content to a \emph{root} span $\spanv{c}{[\,]}$, a collection result lifts each returned content to a root and binds the tuple of them, and a $\tybool$ result binds directly.
The foreign function chooses how many members it returns, and the declared cap $\mathsf{max\_size}(f)$ bounds their total length rather than any one of them.
The three rules together are \rname{E-FFIAssign}.

\begin{mathpar}
\inferrule*[right=\rname{E-FFIAssign-Span}]{
  \conf{\mathit{args}, \rho} \bigstep \vec{v} \\
  \mathit{ffi}_f(\contentf^{*}(v_1), \dots, \contentf^{*}(v_n)) \rightsquigarrow c \\
  \mathit{return}(f) = \tyspan
}{
  \conf{x = \kw{FFI}(f, \mathit{args}), \rho, \omega} \stepto \conf{\skipkw, \rho[x \dmap \spanv{c}{[\,]}], \omega}
}
\and
\inferrule*[right=\rname{E-FFIAssign-Collection}]{
  \conf{\mathit{args}, \rho} \bigstep \vec{v} \\
  \mathit{ffi}_f(\contentf^{*}(v_1), \dots, \contentf^{*}(v_n)) \rightsquigarrow (c_1, \dots, c_m) \\
  \mathit{return}(f) = \tytuple{\tyspan}
}{
  {\begin{array}[t]{@{}l@{}}
    \conf{x = \kw{FFI}(f, \mathit{args}), \rho, \omega} \stepto {} \\
    \quad \conf{\skipkw, \rho[x \dmap (\spanv{c_1}{[\,]}, \dots, \spanv{c_m}{[\,]})], \omega}
  \end{array}}
}
\and
\inferrule*[right=\rname{E-FFIAssign-Value}]{
  \conf{\mathit{args}, \rho} \bigstep \vec{v} \\
  \mathit{ffi}_f(\contentf^{*}(v_1), \dots, \contentf^{*}(v_n)) \rightsquigarrow v \\
  \mathit{return}(f) = \tybool
}{
  \conf{x = \kw{FFI}(f, \mathit{args}), \rho, \omega} \stepto \conf{\skipkw, \rho[x \dmap v], \omega}
}
\end{mathpar}

A function not declared $\kw{total}$ may raise instead of returning (\cref{sec:pm-grammar}): its oracle then yields $\mathsf{raise}\ w$, with $w$ the exception.

\begin{mathpar}
\inferrule*[right=\rname{E-FFIAssign-Raise}]{
  \conf{\mathit{args}, \rho} \bigstep \vec{v} \\
  \mathit{ffi}_f(\contentf^{*}(v_1), \dots, \contentf^{*}(v_n)) \rightsquigarrow \mathsf{raise}\ w
}{
  \conf{x = \kw{FFI}(f, \mathit{args}), \rho, \omega} \stepto \conf{\kw{raise}, \rho, \omega}
}
\end{mathpar}

\subsubsection*{Copied statements}

$\copykw(\mathit{src}, \theta)$ runs text the compiler did not model, so the step is stated over the interface the statement is held to: $\theta$ names every variable an execution of it may assign, and the step rebinds exactly those.
An execution on which control leaves the statement ends there: it stops where the text returns and raises where the text raises.

Write $\mathit{run}_\theta(\rho) \rightsquigarrow \langle \rho', \bar w, \mathit{exit} \rangle$ for the statement's effect, an oracle as $\mathit{ffi}_f$ is.
The environment $\rho'$ agrees with $\rho$ off $\theta$'s names.
The sequence $\bar w$ lists the statement's interactions with the world outside the program, and is empty unless $\theta$ marks the statement visible (\cref{sec:pm-grammar}).
The exit says how control left the statement: $\mathsf{next}$ at its end, $\mathsf{stop}$ where the text returned, and $\mathsf{raise}$ where it raised.
The oracle's results keep $\theta$'s declaration of control: the exit is never $\mathsf{next}$ in a result of a $\theta$ that transfers control on every execution, and never $\mathsf{stop}$ in a result of one that transfers it on none.
The exit is also never $\mathsf{raise}$ in a result of a $\theta$ whose statement is declared total (\cref{app:typing}).
The oracle reads $\rho$ only at $\theta.\mathsf{reads}$, and otherwise only $\theta.\mathsf{given}$; nothing else in the configuration bears on which results it allows, which is locality and not determinism.
A name the statement assigns on some executions and not on others is one of $\theta.\mathsf{reads}$ (\cref{sec:pm-grammar}), because a copied statement may hold control flow of its own, and a name the statement does not assign keeps its value on entry.

\begin{mathpar}
\inferrule*[right=\rname{E-Copy}]{
  \mathit{run}_\theta(\rho) \rightsquigarrow \langle \rho', \bar w, \mathsf{next} \rangle
}{
  \conf{\copykw(\mathit{src}, \theta), \rho, \omega} \stepto \conf{\skipkw, \rho', \omega \concat \bar w}
}
\and
\inferrule*[right=\rname{E-Copy-Halt}]{
  \mathit{run}_\theta(\rho) \rightsquigarrow \langle \rho', \bar w, \mathsf{stop} \rangle
}{
  \conf{\copykw(\mathit{src}, \theta), \rho, \omega} \stepto \conf{\stopkw, \rho', \omega \concat \bar w}
}
\and
\inferrule*[right=\rname{E-Copy-Raise}]{
  \mathit{run}_\theta(\rho) \rightsquigarrow \langle \rho', \bar w, \mathsf{raise} \rangle
}{
  \conf{\copykw(\mathit{src}, \theta), \rho, \omega} \stepto \conf{\kw{raise}, \rho', \omega \concat \bar w}
}
\end{mathpar}

The oracle is a relation, so the three rules are nondeterministic on a program holding a copied statement, and copied-text determinism (\cref{sec:pm-grammar}) is the condition under which they are a function.

\noindent \textbf{Substitution reaches into the summary.}
A loop hands its body the counter by substituting the index literal, $\pi[x := i]$ in \rname{E-For-Step}, and binds it in no environment, so a copied statement in a loop body reads a name $\rho$ does not hold.
Substitution therefore acts on the summary: $\copykw(\mathit{src}, \theta)[x := i]$ is $\copykw(\mathit{src}, \theta[x := i])$, where $\theta[x := i]$ drops $x$ from $\theta.\mathsf{reads}$ and adds $x \dmap i$ to $\theta.\mathsf{given}$ when $x \in \theta.\mathsf{reads}$, and is $\theta$ otherwise.
The other parts are untouched, since substituting a value changes nothing about which names the statement assigns, whether control leaves it, or whether it is declared total.
A $\gatherkw$ delivers its index the same way and takes the same clause.

\subsection{Concurrency}

A $\gatherkw$ runs several \emph{threads} that share $\omega$ but keep private $\rho$.
A thread is $\langle \pi, \rho\rangle$.
The runtime-only pool term $\mathsf{join}_x[s_0, \dots, s_{n-1}]$ holds a $\gatherkw$'s threads (slots are running threads or already-collected values).
$E[\,\cdot\,]$ is a one-slot context over the pool.
Reduction \emph{interleaves}: any running thread takes an ordinary sequential step against the shared $\omega$ and its own $\rho$.

\begin{mathpar}
\inferrule*[right=\rname{E-Pool-Step}]{
  \conf{\pi_j, \rho_j, \omega} \stepto \conf{\pi_j', \rho_j', \omega'}
}{
  \conf{E[\langle \pi_j, \rho_j\rangle], \rho, \omega} \stepto \conf{E[\langle \pi_j', \rho_j'\rangle], \rho, \omega'}
}
\end{mathpar}

A concurrent block runs each of its statements once every statement it is ordered after has completed.
Its statements share $\rho$ as well as $\omega$.
A statement that has completed has stepped to $\skipkw$.

\begin{mathpar}
\inferrule*[right=\rname{E-Block-Step}]{
  \pi_k = \skipkw\ \text{for each}\ \pi_k\ \text{that}\ \pi_i\ \text{is ordered after} \\
  \conf{\pi_i, \rho, \omega} \stepto \conf{\pi_i', \rho', \omega'}
}{
  \conf{\blockkw_O[\pi_1, \ldots, \pi_i, \ldots, \pi_n], \rho, \omega} \stepto \conf{\blockkw_O[\pi_1, \ldots, \pi_i', \ldots, \pi_n], \rho', \omega'}
}
\and
\inferrule*[right=\rname{E-Block-Done}]{ }{
  \conf{\blockkw_O[\skipkw, \ldots, \skipkw], \rho, \omega} \stepto \conf{\skipkw, \rho, \omega}
}
\and
\inferrule*[right=\rname{E-Block-End}]{
  \pi_k = \skipkw\ \text{for each}\ \pi_k\ \text{that}\ \pi_i\ \text{is ordered after} \\
  \pi_i\ \text{is}\ \stopkw\ \text{or}\ \kw{raise}
}{
  \conf{\blockkw_O[\pi_1, \ldots, \pi_n], \rho, \omega} \stepto \conf{\pi_i, \rho, \omega}
}
\end{mathpar}

$\gatherkw$ forks a copy of $\rho$ into each iteration and substitutes the iteration index $x' := i$ into its body; an iteration runs until its tail $\collectkw\ e$, which evaluates (pure $\bigstep$, under the iteration's $\rho_i$) to that iteration's value.
When all iterations have collected, the index-ordered tuple binds $x$.

\begin{mathpar}
\inferrule*[right=\rname{E-Gather-Fork}]{
  \conf{a, \rho} \bigstep n \\
  t_i = \langle \kappa[x' := i], \rho\rangle
}{
  \conf{x = \gatherkw\ x'\ \kw{in}\ \rangekw(a): \kappa, \rho, \omega} \stepto \conf{\mathsf{join}_x[t_0, \dots, t_{n-1}], \rho, \omega}
}
\and
\inferrule*[right=\rname{E-Collect}]{
  \conf{e, \rho_i} \bigstep v
}{
  \conf{\mathsf{join}_x[\dots, \langle \collectkw\ e, \rho_i\rangle, \dots], \rho, \omega} \stepto \conf{\mathsf{join}_x[\dots, v, \dots], \rho, \omega}
}
\end{mathpar}

\begin{mathpar}
\inferrule*[right=\rname{E-Gather-Join}]{ }{
  \conf{\mathsf{join}_x[v_0, \dots, v_{n-1}], \rho, \omega} \stepto \conf{\skipkw, \rho[x \dmap (v_0, \dots, v_{n-1})], \omega}
}
\and
\inferrule*[right=\rname{E-Gather-Stop}]{
  \text{some slot is } \langle \stopkw, \cdot\rangle
}{
  \conf{\mathsf{join}_x[\dots], \rho, \omega} \stepto \conf{\stopkw, \rho, \omega}
}
\and
\inferrule*[right=\rname{E-Gather-Raise}]{
  \text{some slot is } \langle \kw{raise}, \cdot\rangle
}{
  \conf{\mathsf{join}_x[\dots], \rho, \omega} \stepto \conf{\kw{raise}, \rho, \omega}
}
\end{mathpar}

A $\gatherkw_w$ forks into a pool $\mathsf{join}^w_x$.
Slot $j$ of that pool is \emph{started} when every slot of each earlier group holds a value.
\rname{E-Pool-Step}, \rname{E-Collect}, \rname{E-Gather-Stop} and \rname{E-Gather-Raise} apply to $\mathsf{join}^w_x$ only at a started slot.

\section{Runtime}
\label{app:runtime}
The runtime is where \SpanLM's KV cache becomes a physical resource.
\SpanLM\ (\cref{sec:semantic-model}) supplies the two operations the runtime drives: \emph{prefill}, the cache $\operatorname{KV}$ that maps a span's content and scope to $\operatorname{KV}(\spanv{c}{C})$ (\cref{def:kv}), and \emph{decode}, the generation $\gensem$ that maps a seed and the caches $\operatorname{KV}[C]$ of a scope's direct members to a generated content.
A span's cache is fixed by the span alone (\cref{def:kv}), so the runtime never stores it: it stores only the content-and-scope cell $\mu(\ell) = (c, C)$ and tracks, in the resident set $\Rset$, which caches are \emph{materialized} in device memory at the configuration.

\subsection{Configuration}

The runtime steps a configuration $\conf{\pi, \rho, \mu, \Rset, \omega}$: the reference configuration extended with a store $\mu$ and a \emph{resident set} $\Rset$.
A \defterm{runtime value} $w \in \RVal$ replaces a span by its location and a scope by the sequence of its spans' locations; the grammar below defines $\RVal$.
$\mathsf{members}$ reads a runtime value of type $\tyspan$ or $\Scope$ as that sequence, exactly as it reads a value of the reference semantics (\cref{app:dynamic}).

\[
\begin{array}{@{}r@{\;\;}c@{\;\;}l@{\qquad}l@{}}
  w & ::= & \ell               & \text{span location (into $\mu$)}\\
    & \mid & C                  & \text{scope: a finite sequence of locations}\\
    & \mid & n \mid \truekw \mid \falsekw \mid (w, \dots) & \text{scalar / tuple}
\end{array}
\]
\[
\begin{array}{@{}l@{\;\;:\;\;}l@{\qquad}l@{}}
  \mu    & \Loc \pmap \Tok^{*} \times \Loc^{*} & \text{store; $c \in \Tok^{*}$, $C \in \Loc^{*}$; \emph{immutable}}\\[2pt]
  \Rset  & \subseteq \Loc                 & \text{resident set: the locations whose KV cache is materialized in memory}\\[2pt]
  \rho   & \Var \pmap \RVal              & \text{variable environment}\\[2pt]
  \omega & \Obs^{*}                               & \text{output stream}
\end{array}
\]

A cell $\mu(\ell) = (c, C)$ is a span's content and its scope as a sequence of member locations, so $\mu$ is a directed acyclic graph over $\Loc$ (a span attends only spans built before it, \cref{def:span}).
The store is \emph{immutable}: a rule may allocate a fresh $\ell \notin \dom(\mu)$ but never rewrites an existing cell, since content is fixed at construction.
All mutation is in $\Rset$.
$\Loc$ is countably infinite; allocation picks a fresh $\ell$.

\subsection{Metafunctions}
\label{app:runtime-metafunctions}

The \emph{erasure} $\erase{\cdot}_\mu$ unfolds a location into the span value its cell denotes, $\erase{\ell}_\mu = \spanv{c}{\erase{C}_\mu}$ for $\mu(\ell) = (c, C)$ and $\erase{[\, \ell_1, \dots, \ell_n \,]}_\mu = [\, \erase{\ell_1}_\mu, \dots, \erase{\ell_n}_\mu \,]$, acting componentwise on scalars and tuples and pointwise on environments, $\erase{\rho}_\mu(x) = \erase{\rho(x)}_\mu$.
The DAG shape of $\mu$ makes the unfolding well-founded, and because the store only grows and never rewrites a cell, a location's erasure is stable across the execution, so we drop the subscript where the store is clear.

The cache $\operatorname{KV}$ gives location $\ell$ the cache $\cachef(\mu, \ell) = \operatorname{KV}(\erase{\ell}_\mu)$, a function of its cell alone (\cref{def:kv}), which the runtime recomputes on demand rather than storing.
Materializing that cache is a \emph{prefill}, and the prefill of $\ell$ attends the caches $\operatorname{KV}[C]$ of $\ell$'s direct members (\cref{def:kv}), so those must be materialized first: $\prefillf$ makes $\ell$'s cache resident by recursing into its scope and halting at any member already materialized, whose cache it reuses in place, recomputing nothing.
Reading finished content never needs a cache, so $\contentf$ and $\sizekv$ read the cell directly; all four metafunctions are defined on $\dom(\mu)$, and the runtime maintains $\Rset \subseteq \dom(\mu)$, prefilling or reading only locations it has allocated, so every use below is well-defined.

{\small
\[
\begin{array}{@{}l@{\;=\;}l@{\qquad}l@{}}
  \cachef(\mu, \ell)   & \operatorname{KV}(\erase{\ell}_\mu)  & \text{the KV cache at $\ell$: $\operatorname{KV}$ read on the cell (\cref{def:kv})}\\
  \contentf(\mu, \ell) & c                                  & \text{if } \mu(\ell) = (c, C) \quad\text{(total on } \dom(\mu))\\
  \sizekv(\mu, \ell)    & \lvert c \rvert                    & \text{materialized cache size: one KV entry per content token}\\[4pt]
  \prefillf(\mu, \Rset, \ell) & \Rset                       & \text{if } \ell \in \Rset \quad\text{(cache already materialized, reused)}\\
                          & \prefillf^{*}(\mu, \Rset, C) \cup \{\ell\} & \text{if } \ell \notin \Rset,\ \mu(\ell) = (c, C)\\[2pt]
  \prefillf^{*}(\mu, \Rset, C) & \multicolumn{2}{@{}l}{\text{fold } \prefillf \text{ over each } \ell \text{ of } C \text{, in order, cascading}}
\end{array}
\]
}

A read that attends scope $C$ reuses for free the members whose cache is already in $\Rset$ and re-materializes the rest, $\prefillf^{*}(\mu, \Rset, C) \setminus \Rset$; their total size is the $\redprefill$ that read pays.

\subsection{Evaluation: spans and compositions}

Evaluation $\conf{e, \rho, \mu, \Rset} \bigstep \conf{w, \mu', \Rset'}$ threads the store and the resident set.
Building a span allocates a fresh cell but materializes no cache: a cell's cache becomes resident only when a generation reads it.
So only $\genop$ grows $\Rset$, re-prefilling the members of the prompt it reads before decoding.
The scalar, boolean, and tuple rules are exactly those of \cref{app:dynamic}, threading $(\mu, \Rset)$ unchanged and adding no residency effect, and are not repeated.

\begin{mathpar}
\inferrule*[right=\rname{RT-Var}]{
  \rho(x) = w
}{
  \conf{x, \rho, \mu, \Rset} \bigstep \conf{w, \mu, \Rset}
}
\and
\inferrule*[right=\rname{RT-Root}]{
  \ell \notin \dom(\mu)
}{
  \conf{\rootkw(c), \rho, \mu, \Rset} \bigstep \conf{\ell, \mu[\ell \dmap (c, [\,])], \Rset}
}
\end{mathpar}

\begin{mathpar}
\inferrule*[right=\rname{RT-Compose}]{
  \mu_0 = \mu \quad \Rset_0 = \Rset \quad n \ge 0 \\
  \conf{s_i, \rho, \mu_i, \Rset_i} \bigstep \conf{w_i, \mu_{i+1}, \Rset_{i+1}} \quad (i = 0 .. n)
}{
  \conf{\scopekw(s_0, \dots, s_n), \rho, \mu, \Rset} \bigstep \conf{\mathsf{members}(w_0) \cdots \mathsf{members}(w_n), \mu_{n+1}, \Rset_{n+1}}
}
\end{mathpar}

A composition is a sequence of locations and is not stored: it allocates no cell of its own, since it has no cache of its own, and names the cells a generation attends.
Composing threads the store left to right and flattens through $\mathsf{members}$, so a member that is itself a composition contributes its own locations in order.

$\detachop$ reads the finished content of $s$ (no cache needed) and allocates a fresh root cell, independently scoped and unmaterialized, leaving $s$ untouched.
Its cache $\operatorname{KV}(\spanv{c}{[\,]})$ need not equal $s$'s, and it occupies a fresh location in any case, so it is a genuinely new root, and like any root it is prefilled at the first generation that attends it, or never.

\begin{mathpar}
\inferrule*[right=\rname{RT-Detach}]{
  \conf{s, \rho, \mu, \Rset} \bigstep \conf{w, \mu', \Rset'} \\
  \contentf(\erase{w}_{\mu'}) = c \\
  \ell' \notin \dom(\mu')
}{
  \conf{\detachop(s), \rho, \mu, \Rset} \bigstep \conf{\ell', \mu'[\ell' \dmap (c, [\,])], \Rset'}
}
\end{mathpar}

\subsection{Reduction}

Reduction $\conf{\pi, \rho, \mu, \Rset, \omega} \stepto \conf{\pi', \rho', \mu', \Rset', \omega'}$ adds $(\mu, \Rset)$ to the reference's statement reduction.
Each rule of \cref{app:dynamic} lifts to it by replacing every pure evaluation premise $\conf{e, \rho} \bigstep v$ with the runtime's evaluation judgment $\conf{e, \rho, \mu, \Rset} \bigstep \conf{w, \mu', \Rset'}$, threading $(\mu, \Rset)$ left to right across the premises, the conclusion carrying the last $(\mu', \Rset')$; a rule with no expression premise, such as \rname{E-Seq} or \rname{E-Seq-Stop}, threads them unchanged.
Two statements are not reached by that recipe.
A copied statement's premise is an oracle rather than an expression, so the lift would thread $(\mu, \Rset)$ unchanged through it and the copied text would construct nothing.
\rname{RT-Copy} below states it instead.
A generation's bind is the other.
A model call takes two steps, its start and its end (\cref{sec:cm-residency}), so the runtime gives $\genop$ no evaluation rule and gives its bind the two rules below.
Between the two steps the bind is the runtime-only statement $\mathsf{call}_x(c, V)$, which holds the call's decoded content $c$ and the locations $V$ of the scope it attends.
A model call is in flight at a configuration exactly when its $\mathsf{call}_x(c, V)$ occurs in the configuration's statement.

Because the semantic-model $\gensem$ takes span \emph{values}, we write $\erase{V}_{\mu}$ for the span values the store $\mu$ holds at the locations in a runtime scope $V$ (\S\ref{app:runtime-metafunctions}).
\rname{RT-Gen-Start} evaluates the seed and scope, materializes the scope's caches with $\prefillf^{*}$, runs \SpanLM's decode against them and halts it at the site's cap, if the site has one.
So a generated span holds at most $\min(N, L_{\max})$ tokens, the size \cref{sec:cm-residency-model} gives it.
\rname{RT-Gen-End} allocates the fresh generated cell \emph{unmaterialized} and binds $x$ to it.
The decode's own cache is held from the call's start, which is what the peak counts at a generation's construction (\cref{app:cost-peak}), and is dropped at the call's end.
It was computed in the scope's context at the positions after it, so it is not the span's cache, which the span's first attend builds, recursing into the scope as any prefill does.

\begin{mathpar}
\inferrule*[right=\rname{RT-Gen-Start}]{
  \conf{q, \rho, \mu, \Rset} \bigstep \conf{k, \mu_1, \Rset_1} \\
  \conf{C, \rho, \mu_1, \Rset_1} \bigstep \conf{w, \mu_2, \Rset_2} \\
  V = \mathsf{members}(w) \\
  \Rset_3 = \prefillf^{*}(\mu_2, \Rset_2, V) \\
  \gensem(k, \erase{V}_{\mu_2}) = c
}{
  \conf{x = \genop(q, C, N), \rho, \mu, \Rset, \omega} \stepto \conf{\mathsf{call}_x(\mathsf{take}_N(c), V), \rho, \mu_2, \Rset_3, \omega}
}
\and
\inferrule*[right=\rname{RT-Gen-End}]{
  \ell \notin \dom(\mu)
}{
  \conf{\mathsf{call}_x(c, V), \rho, \mu, \Rset, \omega} \stepto \conf{\skipkw, \rho[x \dmap \ell], \mu[\ell \dmap (c, V)], \Rset, \omega}
}
\end{mathpar}

\noindent By one-level attention (\cref{sec:semantic-model}) the decode $\gensem$ reads exactly $\operatorname{KV}[\erase{V}_{\mu_2}] = (\cachef(\mu_2, \ell_1),\allowbreak \dots,\allowbreak \cachef(\mu_2, \ell_n))$ for $V = [\, \ell_1, \dots, \ell_n \,]$, the caches of the scope's direct members, which $\prefillf^{*}$ has just made resident.
The decode yields content $c$. The fresh span's cache is $\operatorname{KV}(\spanv{\mathsf{take}_N(c)}{\erase{V}_{\mu_2}})$ (\cref{def:kv}), and it is built at the span's first attend.

\begin{mathpar}
\inferrule*[right=\rname{RT-GenFresh-Start}]{
  \mu^{0} = \mu \quad \Rset^{0} = \Rset \\
  \conf{e_j, \rho, \mu^{j-1}, \Rset^{j-1}} \bigstep \conf{n_j, \mu^{j}, \Rset^{j}} \quad (j = 1 .. m) \\
  \conf{C, \rho, \mu^{m}, \Rset^{m}} \bigstep \conf{w, \mu_2, \Rset_2} \\
  V = \mathsf{members}(w) \\
  \Rset_3 = \prefillf^{*}(\mu_2, \Rset_2, V) \\
  \gensem(\mathsf{fresh}_{\mathit{site}}(n_1, \dots, n_m), \erase{V}_{\mu_2}) = c
}{
  \conf{x = \genop(\mathsf{fresh}_{\mathit{site}}(e_1, \dots, e_m), C, N), \rho, \mu, \Rset, \omega} \\ \stepto\ \conf{\mathsf{call}_x(\mathsf{take}_N(c), V), \rho, \mu_2, \Rset_3, \omega}
}
\end{mathpar}
\rname{RT-GenFresh-Start} is \rname{RT-Gen-Start} at the fresh seed $k = \mathsf{fresh}_{\mathit{site}}(n_1, \dots, n_m)$ of \rname{E-GenFresh}, \rname{RT-Gen-End} ends the call, and each later mention of an \rname{RT-Gen-Start} step also covers an \rname{RT-GenFresh-Start} step.

Only \rname{RT-Root}, \rname{RT-Detach}, \rname{RT-Gen-End}, and a foreign $\tyspan$ or collection result extend $\mu$: a $\tyspan$ result allocates a fresh unmaterialized root cell exactly as \rname{RT-Root} does, and a collection result one such cell per member, in order, binding the tuple of their locations.
Every one of them allocates its cell \emph{unmaterialized}, so $\Rset$ grows only at a $\prefillf^{*}$ and shrinks only at a $\freeop$.

A directive's operand is a \emph{reference} $u$, a variable or a tuple element (\cref{app:syntax}), which \rname{RT-Var} and the inherited tuple-index rule evaluate by lookup: it allocates no cell and materializes no cache, so $(\mu, \Rset)$ reach the premise unchanged and a directive constructs nothing.
It leaves $\omega$ untouched, so it stays inert on the output stream as in the reference (\rname{E-Free}).

Two lifted rules are worth writing out.
The bind is the only statement whose right-hand side may construct a span, and so the only one that grows $\mu$ or $\Rset$.
The interleaving step fixes what the reference leaves open once memory exists: concurrent threads share the store and the resident set, and a $\gatherkw$'s threads keep private environments.
Without it $\peakkv$ (\cref{app:cost}) would have no meaning on an execution with a $\gatherkw$ or a concurrent block, and a gather's members would not be co-resident.

\begin{mathpar}
\inferrule*[right=\rname{RT-Assign}]{
  \conf{e, \rho, \mu, \Rset} \bigstep \conf{w, \mu', \Rset'}
}{
  \conf{x = e, \rho, \mu, \Rset, \omega} \stepto \conf{\skipkw, \rho[x \dmap w], \mu', \Rset', \omega}
}
\and
\inferrule*[right=\rname{RT-Pool-Step}]{
  \conf{\pi_j, \rho_j, \mu, \Rset, \omega} \stepto \conf{\pi_j', \rho_j', \mu', \Rset', \omega'}
}{
  \conf{E[\langle \pi_j, \rho_j\rangle], \rho, \mu, \Rset, \omega} \stepto
  \conf{E[\langle \pi_j', \rho_j'\rangle], \rho, \mu', \Rset', \omega'}
}
\end{mathpar}

\begin{mathpar}
\inferrule*[right=\rname{RT-Free}]{
  \conf{u, \rho, \mu, \Rset} \bigstep \conf{w, \mu, \Rset}
}{
  \conf{\freeop(u), \rho, \mu, \Rset, \omega} \stepto \conf{\skipkw, \rho, \mu, \Rset \setminus \mathsf{members}(w), \omega}
}
\and
\inferrule*[right=\rname{RT-Free-Miss}]{
  \text{no } w \text{ has } \conf{u, \rho, \mu, \Rset} \bigstep \conf{w, \mu, \Rset}
}{
  \conf{\freeop(u), \rho, \mu, \Rset, \omega} \stepto \conf{\skipkw, \rho, \mu, \Rset, \omega}
}
\end{mathpar}

\noindent A $\freeop$ of a composition releases every member it names at once, which is what the optimizer emits once each member is dead.
A $\freeop$ whose index is out of range evicts nothing (\rname{RT-Free-Miss}): a $\freeop$ is a memory directive, so it never raises, and every execution of the runtime has an outcome the reference admits.
An explicit $\freeop$ is unconditional: it evicts the cache whether or not a later generation attends the span, and that generation re-prefills it (\rname{RT-Gen-Start}).
This runtime performs no \emph{automatic} eviction, the least-recently-used spilling a memory-budgeted execution would do to stay within a cap $M$, so $\Rset$ shrinks only where the program says.
That is what lets \cref{app:cost} derive $\peakkvhat$ and $\redprefillhat$ statically, as functions of the input shape, $L_{\max}$, the symbols of the statements that have their own $\CopySite$ item and the freed set, without running the program.

\Cref{cor:resource-guarantee} compares this runtime with the \defterm{runtime under a budget} of $M$ tokens, which does evict automatically.
Before each generation starts, it chooses a set of resident caches to evict.
The set is empty when the generation fits in $M$, that is, when the device holds at most $M$ tokens after the generation starts, counting the resident caches, the caches the calls in flight attend, and the decode and framing of each call in flight.
Otherwise it is any set whose eviction makes the generation fit, and if no set does, the execution has no step: the device is out of memory.
Every other rule is this runtime's.
The rule leaves the choice of set open, so it covers every eviction policy, least-recently-used among them.
Under an unbounded budget nothing is evicted, and the two runtimes have the same executions.

An observation reads content, not the cache, so it needs no prefill and leaves $\Rset$ untouched, appending exactly the reference's event.
The rule below is the one-argument span instance; the rule for several arguments, and for a boolean read, is the lift of \rname{E-Observe}, which threads $(\mu, \Rset)$ across its argument premises left to right.

\begin{mathpar}
\inferrule*[right=\rname{RT-Observe}]{
  \conf{s, \rho, \mu, \Rset} \bigstep \conf{\ell, \mu', \Rset'}
}{
  \conf{\obskw(s), \rho, \mu, \Rset, \omega} \stepto \conf{\skipkw, \rho, \mu', \Rset', \omega \concat [\contentf(\mu', \ell)]}
}
\end{mathpar}

A copied statement runs: it generates, allocates and attends spans built before it (\cref{sec:pm-grammar}), so at the runtime the oracle is read at the whole configuration rather than at $\rho$ alone.
Which outcomes it allows still depends on $\rho$ only at $\theta.\mathsf{reads}$ and on $\theta.\mathsf{given}$, and $(\mu, \Rset)$ enter as the state those effects apply to: the oracle needs the store to allocate a fresh location in it, not to decide what to allocate.
An outcome's last component says, as the reference oracle's does, whether control left the statement on that execution.

\begin{mathpar}
\inferrule*[right=\rname{RT-Copy}]{
  \mathit{run}_\theta(\rho, \mu, \Rset) \rightsquigarrow \conf{\rho', \mu', \Rset', \falsekw}
}{
  \conf{\copykw(\mathit{src}, \theta), \rho, \mu, \Rset, \omega} \stepto \conf{\skipkw, \rho', \mu', \Rset', \omega}
}
\and
\inferrule*[right=\rname{RT-Copy-Halt}]{
  \mathit{run}_\theta(\rho, \mu, \Rset) \rightsquigarrow \conf{\rho', \mu', \Rset', \truekw}
}{
  \conf{\copykw(\mathit{src}, \theta), \rho, \mu, \Rset, \omega} \stepto \conf{\stopkw, \rho', \mu', \Rset', \omega}
}
\end{mathpar}

\noindent The three cost symbols a copied statement contributes (\cref{sec:cost-model}) are read off this rule: the tokens it allocates are $\mu'$'s new cells, and the work it spends is the decode costs of its generations and the prefill costs of its own execution.
A generation the oracle performs is one of the model's, so it holds at most $L_{\max}$ tokens like any other (\appref{app:cost}).

The oracle preserves the runtime's invariants like any other rule: it allocates fresh locations and rewrites no cell, and it leaves $\Rset \subseteq \dom(\mu)$.
Every location a value it writes names, and every location an event it performs names, an attended scope or a released cell, is one held by a name in $\theta.\mathsf{reads}$ or $\theta.\mathsf{writes}$, or one it allocated.

\noindent \textbf{There is one oracle, and it lives here.} $\rname{E-Copy}$ and $\rname{E-Copy-Halt}$ (\cref{app:dynamic}) are not a second relation to be related to this one by an assumption: the reference relation \emph{is} the erasure of this one.
A reference step $\conf{\copykw(\mathit{src}, \theta), \rho, \omega} \stepto \conf{\pi', \rho', \omega}$ exists exactly when a runtime step exists from some $\conf{\copykw(\mathit{src}, \theta), \rho, \mu, \Rset, \omega}$ and lands on a configuration whose erasure is $\conf{\pi', \rho', \omega}$.

\subsection{Cost}
\label{app:runtime-cost}

Each cost below is read off an execution.
At a configuration the KV held in memory is the materialized caches $\{\cachef(\mu, \ell) : \ell \in \Rset\}$ together with what the model calls in flight hold.
Write $\mathsf{att}(\pi)$ for the locations in the scope $V$ of each $\mathsf{call}_x(c, V)$ that occurs in $\pi$.
The device holds their caches until every call in flight that attends them ends, even after an eviction removes them from $\Rset$.
Write $\mathsf{inflight}(\pi)$ for the sum, over each $\mathsf{call}_x(c, V)$ that occurs in $\pi$, of its decode, $|c|$ tokens, and its declared $\mathsf{framing}$ (\cref{sec:cm-residency}).
That framing is the chat template a backend wraps the prompt in, held while the call runs and dropped when it returns.
The \emph{peak KV} is the maximum over the execution of the KV held:
\[
  \peakkv \;=\; \max_{\conf{\pi, \rho, \mu, \Rset, \omega}\ \text{in the execution}} \Bigl(\sum_{\ell \in \Rset \cup \mathsf{att}(\pi)} \sizekv(\mu, \ell) \;+\; \mathsf{inflight}(\pi)\Bigr)
\]

First prefill and redundant prefill are sums over the execution's prefills, not maxima over its configurations.
Each \rname{RT-Gen-Start} materializes the locations $\prefillf^{*}(\mu, \Rset, V) \setminus \Rset$, and for each such $\ell'$ with cell $\mu(\ell') = (c', C')$ it pays $\prefillcharge(c', \operatorname{KV}[\erase{C'}_{\mu}])$, the cost of computing that cell's cache.
Whether a payment is redundant turns on the execution so far rather than on the configuration: a location's \emph{first} materialization charges $\firstprefill$ (\cref{sec:cost-model}) and every later one charges $\redprefill$, a location being materialized twice exactly when a $\freeop$ evicted it in between.
A generated span's first attend charges $\firstprefill$, since its decode leaves no cache that attend can use.
Each \rname{RT-Gen-Start} also charges $\firstprefill$ its call's declared framing, which a backend builds from scratch per call and no location holds, so the execution pays $\mathsf{framing}$ once per generation.
Each \rname{RT-Gen-Start} adds to the generation decodes the cost $\decodecharge(k, K, t)$ of emitting its tokens $t$ from its seed $k$ against the caches $K$ it attends.
The execution's \emph{work} sums $\firstprefill$ with the generation decodes and the redundant prefill (\cref{sec:cost-model}).

Its \emph{latency} is $\chaindecodes + \roundratio \cdot \promptrounds + \prefillratio \cdot (\firstprefill + \redprefill)$.
Two generations of an execution are \emph{unordered} when they run in different iterations of one $\gatherkw$, or in two statements of one concurrent block neither of which is ordered after the other, and \emph{ordered} otherwise; a chain is a sequence of pairwise ordered generations.
$\chaindecodes$ and $\promptrounds$ are taken on one chain, a chain that maximizes the sum of its decode costs and $\roundratio$ times its number of \rname{RT-Gen-Start} steps. $\chaindecodes$ is that chain's total of decode costs, $\decodecharge(k, \operatorname{KV}[\erase{V}_{\mu_2}], \mathsf{take}_N(c))$ summed over its \rname{RT-Gen-Start} steps, and $\promptrounds$ is the number of those steps.
$\firstprefill$ and $\redprefill$ are taken over the whole execution, as for work.

\section{The recognized fragment}
\label{app:recognized}
The \defterm{recognized fragment} is the set of programs the judgment below admits: those the symbolic execution can summarize one statement at a time.
The predicate $\mathsf{recognized}(P)$ is a transfer judgment $\Delta \vdash \pi \dashv \Delta'$ threading a context $\Delta = \langle V, m, G, B\rangle$ through a statement $\pi$, mirroring the symbolic execution's transfer rules, so that every recognized program is summarizable.
The programs the analysis models contain the fragment (\cref{thm:fragment-output}).

The context components are: $V$, a set of atoms (an integer variable $x$, a length $\lenkw(x)$, or a fact $\mathsf{nonempty}(x)$ that the tuple $x$ has an element), initially the input-shape atoms and extended with each loop and gather index inside its body; and the \defterm{mode} $m$, one of three.

At $\mathsf{emitting}$ (the top level and top-level branches) an observation, a $\stopkw$, and a \defterm{closing pass} $\kw{for}\ k\ \kw{in}\ \rangekw(\lenkw(a)){:}\ \obskw(a[k])$ (\rname{R-Close}) are permitted.
At $\mathsf{quiet}$, the mode of a loop body outside a $\gatherkw$, an observation is permitted and a $\stopkw$ only in an \defterm{early exit}, an observation immediately followed by $\stopkw$.
At $\mathsf{concurrent}$, the mode of a $\gatherkw$ body, neither is permitted.

The remaining two components are $G$, the set of variables the context binds to a \emph{composition} (a composition literal $[s, \dots, s]$ or a chain of $+$), and $B$, mapping each enclosing loop index to its bound, which is what $\mathsf{wf}$ checks an index read against.
The foreign table $\Delta_{\mathsf{foreign}}$ (\cref{app:typing}), which \rname{R-FFI} consults, is a separate ambient environment, not a component of $\Delta$.
Metavariables are those of \cref{app:syntax}.

\subsection{The affine-bound judgment}

For $P = \kw{def}\ \mathit{Name}(x_0{:}\tau_0, \dots, x_n{:}\tau_n){:}\ \pi_P$, the \emph{shape atoms} are the integer parameters and the lengths of the collection parameters:
\[
  V_0 = \{\, x_i \mid \tau_i = \tyint \,\} \cup \{\, \lenkw(x_j) \mid \tau_j = \tytuple{\tau} \,\}.
\]
Symbolic execution leaves each a free parameter of the input shape.
Over a set $V$ of atoms, an arithmetic expression $a$ is \emph{affine over $V$}, written $V \vdash a\ \mathsf{affine}$, by the rules below.

\begin{mathpar}
  \inferrule*[right=\rname{Aff-Const}]{ }{
    V \vdash n\ \mathsf{affine}
  }
  \and
  \inferrule*[right=\rname{Aff-Atom}]{
    \alpha \in V
  }{
    V \vdash \alpha\ \mathsf{affine}
  }
  \and
  \inferrule*[right=\rname{Aff-Sum}]{
    V \vdash a_1\ \mathsf{affine} \\ V \vdash a_2\ \mathsf{affine} \\ \mathit{op} \in \{+, -\}
  }{
    V \vdash a_1\ \mathit{op}\ a_2\ \mathsf{affine}
  }
  \and
  \inferrule*[right=\rname{Aff-Scale}]{
    V \vdash a\ \mathsf{affine} \\ n \in \mathit{Num}
  }{
    V \vdash n * a\ \mathsf{affine} \quad\text{and}\quad V \vdash a * n\ \mathsf{affine}
  }
\end{mathpar}

Here $\alpha$ is an atom that is an integer variable $x$ or a length term $\lenkw(x)$, and $n$ a numeric literal (or the constant arity of a tuple display).
There is no rule for a product $a_1 * a_2$ of two non-constant operands: it is nonlinear and unrecognized, so a product of two inputs can arise only from loop nesting.

\subsection{The recognized predicate}

The judgment $\Delta \vdash \pi \dashv \Delta'$ reads: in context $\Delta$, statement $\pi$ is recognized and yields context $\Delta'$; each rule yields $\Delta$ unchanged unless it updates the context.
\rname{R-Seq}'s $\pi_2$ ranges over statements and gather-body tails $\kappa$ alike, so a multi-statement gather body recurses, bottoming at $\collectkw\ e$ via \rname{R-Collect}.
Generation is an expression, so a binding $x = \genop(q, C, N)$ is recognized by \rname{R-Assign} (its well-formedness gates $q$ and the prompt $C$, while the cap is syntactic); there is no gen statement rule.

\paragraph{Side conditions.}
$\text{no-fold}(k, \mathit{body})$: every loop-carried variable (assigned in $\mathit{body}$, already in scope before the loop) is updated only by an unconditional append $a = a + (e,)$ with $a \notin \mathit{FV}(e)$, or, where it holds a scope, by an unconditional composition in which it occurs exactly once as a whole member and no other member reads it.
Such a variable is never read otherwise.
$\text{simple-build}(a)$, read on the denotation $\hat{\rho}(a)$ so that an alias resolves to its source's build (\rname{S-Asgn}, \cref{app:symbolic}): the only assignments producing $\hat{\rho}(a)$ are one unconditional initializer $a = \tytuple{\tau}()$ and one unconditional append $a = a + (e,)$ inside one affine-bound loop nest (neither under an $\kw{if}$/$\kw{else}$ branch), and $a$ is not read before the closing pass.
$\text{no-dead-code}(\mathit{body})$: no statement of $\mathit{body}$ follows a statement that halts on every path, counting as such a $\stopkw$, an early exit, and a conditional both of whose branches do.
$\mathsf{mod}(\pi)$: the variables $\pi$ assigns, written $\mathsf{mod}(\pi_1, \pi_2)$ for the union over two statements.
$\text{fixed-arity}(\mathit{xs})$: $\hat{\rho}(\mathit{xs})$ is statically sized, a display, a concat of displays, or a build all of whose loop bounds are constants.
Every other $\tytuple{\tyspan}$ has a symbolic length, and the restriction on reading it falls on the index rather than on its shape.

\paragraph{Auxiliary judgments and context updates.}
$\Delta \vdash e\ \mathsf{wf}$ (well-formedness) holds when $e$ meets four conditions.
Every tuple index, every comparison operand, and every product in $e$ is affine over $\Delta.V$.
Every span, boolean, and tuple subterm is built from variables in scope.
Every composition subterm (a literal $\scopekw(s_0, \dots, s_n)$ or a chain $C_1 + C_2$) is checked through its member spans.
Every span subterm $\mathit{xs}[a]$ denotes a member of $\mathit{xs}$.
With $\text{fixed-arity}(\mathit{xs})$, whose arity is a known integer, $a$ may be any affine form over the constant-bound enclosing loop indices, and every value it sweeps must be nonnegative and below that arity.
Every premise here is checked through the terms the names hold at the read, not through their spelling.

Where $\mathit{xs}$ has a symbolic length, $a$'s term must be carried by an enclosing counter, and that counter's bound must leave room for the offset it is read at.
A read whose term is $k + c$, for $k$ sweeping $[0, \lenkw(\mathit{ys}) - d)$ with $\mathit{ys}$ holding $\mathit{xs}$'s term and $0 \le c \le d$, is admitted.
Nothing is asked of $\mathit{xs}$'s own shape, so a chained build or a concatenation is read by its counter like any other.
There are two exceptions to the counter requirement, each a case where every execution that reaches the read has $\lenkw(\mathit{xs}) \ge 1$.
One is $\mathit{xs}[0]$ under such a loop, whose body runs only when $\mathit{xs}$ is nonempty.
The other is $\mathit{xs}[0]$ or $\mathit{xs}[\lenkw(\mathit{xs}) - 1]$ after \rname{R-RequireNonempty}, the check every execution on which $\mathit{xs}$ is empty halts at; the fact it records lasts until $\mathit{xs}$ is rebound.

A root literal and a $\detachop(s)$ each allocate a cell when they are evaluated, so well-formedness asks that neither occurs under the right operand of $\andkw$ or $\orkw$.
That operand is evaluated only when the left one leaves the connective undecided, so a site inside it allocates on some executions and not on others, and the summary would record a root the execution may never allocate.
The condition falls on the part of the expression whose roots the summary records: a generation's prompt $C$, and otherwise the whole expression.
A generation's seed $q$ is exempt, since its cells are allocated but never recorded as roots, so whether evaluation reaches them changes no root the summary names.
An expression carrying such a site elsewhere is bounded rather than modeled (\cref{def:analysis}), which prices it and gives up its summary.

$\mathsf{extend}(\Delta, x, e)$ grows $V$ by the atom $x$ when $e{:}\tyint$ is affine, or by $\lenkw(x)$ when $e{:}\tytuple{\tau}$ has an affine length, and adds no atom otherwise (an assignment rebinds $x$, so any stale atom for $x$ is first removed).
It grows $G$ by $x$ when $e$ is a composition (a composition literal or a $+$ chain), recording that $x$ is composition-bound, and drops $x$ from $G$ otherwise, since the assignment rebinds it.

\begin{mathpar}
  \inferrule*[right=\rname{R-Seq}]{
    \Delta \vdash \pi_1 \dashv \Delta_1 \\ \Delta_1 \vdash \pi_2 \dashv \Delta_2
  }{
    \Delta \vdash \pi_1 ; \pi_2 \dashv \Delta_2
  }
  \and
  \inferrule*[right=\rname{R-Skip}]{ }{
    \Delta \vdash \skipkw \dashv \Delta
  }
  \and
  \inferrule*[right=\rname{R-Stop}]{
    \Delta.m = \mathsf{emitting}
  }{
    \Delta \vdash \stopkw \dashv \Delta
  }
  \and
  \inferrule*[right=\rname{R-RequireNonempty}]{
    \Delta.m = \mathsf{emitting} \\ \lenkw(\mathit{xs}) \in \Delta.V \\ \mathit{xs}{:}\tytuple{\tau}
  }{
    \Delta \vdash \kw{if}\ \lenkw(\mathit{xs}) < 1{:}\ \stopkw\ \kw{else}{:}\ \skipkw
    \dashv \langle \Delta.V \cup \{\mathsf{nonempty}(\mathit{xs})\}, \Delta.m, \Delta.G, \Delta.B \rangle
  }
  \and
  \inferrule*[right=\rname{R-Collect}]{
    \Delta \vdash e\ \mathsf{wf}
  }{
    \Delta \vdash \collectkw\ e \dashv \Delta
  }
  \and
  \inferrule*[right=\rname{R-Assign}]{
    \Delta \vdash e\ \mathsf{wf}
  }{
    \Delta \vdash x = e \dashv \mathsf{extend}(\Delta, x, e)
  }
  \and
  \inferrule*[right=\rname{R-FFI}]{
    f \in \Delta_{\mathsf{foreign}} \\ \mathsf{argsorts}(f) = (\tau_1, \dots, \tau_n) \\
    \Delta \vdash \mathit{arg}_i\ \mathsf{wf}\ (\text{each }i)
  }{
    \Delta \vdash x = \mathsf{FFI}(f, (\mathit{arg}_1, \dots, \mathit{arg}_n)) \dashv \mathsf{extend}(\Delta, x, \mathsf{FFI}(f, (\mathit{arg}_1, \dots, \mathit{arg}_n)))
  }
\end{mathpar}

\begin{mathpar}
  \inferrule*[right=\rname{R-Observe}]{
    \Delta.m \ne \mathsf{concurrent} \\ \Delta \vdash e_i\ \mathsf{wf}\ (\text{each } i)
  }{
    \Delta \vdash \obskw(e_1, \ldots, e_n) \dashv \Delta
  }
  \and
  \inferrule*[right=\rname{R-Copy}]{
    \theta\ \text{transfers control on every execution or on some} \Rightarrow \Delta.m = \mathsf{emitting} \\
    \theta\ \text{marks the statement visible} \Rightarrow \Delta.m \ne \mathsf{concurrent}
  }{
    \Delta \vdash \copykw(\mathit{src}, \theta) \dashv \mathsf{havoc}(\Delta, \theta)
  }
  \and
  \inferrule*[right=\rname{R-Free}]{
    \Delta \vdash u\ \mathsf{wf}
  }{
    \Delta \vdash \freeop(u) \dashv \Delta
  }
\end{mathpar}

\rname{R-Exit} is how an early exit fires inside a loop body, where $\stopkw$ alone cannot:

\begin{mathpar}
  \inferrule*[right=\rname{R-Exit}]{
    \Delta \vdash o \dashv \Delta\ \text{by}\ \rname{R-Observe} \\ \Delta.m = \mathsf{quiet}
  }{
    \Delta \vdash o \mathbin{;} \stopkw \dashv \Delta
  }
\end{mathpar}

At $\mathsf{emitting}$ the pair already derives by \rname{R-Seq}, so \rname{R-Exit} is asked only at $\mathsf{quiet}$; at $\mathsf{concurrent}$ no rule admits either half, which is the gather body's silence.
\rname{R-Copy}'s premises are the ones a copied statement can fail on beyond typing: a copy that can stop the program may halt an execution, so it is admitted only where a $\stopkw$ is.
A visible copied statement emits output, so it is admitted only where an observation is.
That every name in $\theta.\mathsf{reads}$ is bound on every path reaching it is already required by \rname{T-Copy}.
$\mathsf{havoc}(\Delta, \theta)$ drops every atom whose variable $\theta$ may write.
Because $\mathord{;}$ is right-associative, $o \mathbin{;} \stopkw$ matches only a pair that ends its block.

The four control constructs take the same transfer form.
\rname{R-If} merges the branches by dropping the atoms a branch reassigns; \rname{R-Loop} threads the body sub-context at mode $\mathsf{inner}(\Delta.m)$, which is $\mathsf{concurrent}$ when $\Delta.m$ is and $\mathsf{quiet}$ otherwise; \rname{R-Close} consumes a build in the top-level closing pass; \rname{R-Gather} runs a silent parallel map.

\begin{mathpar}
  \inferrule*[right=\rname{R-If}]{
    \Delta \vdash \pi_1 \dashv \Delta_1 \\ \Delta \vdash \pi_2 \dashv \Delta_2 \\
    \Delta \vdash \phi\ \mathsf{wf}
  }{
    \Delta \vdash \kw{if}\ \phi{:}\ \pi_1\ \kw{else}{:}\ \pi_2 \dashv \Delta'
  }
\end{mathpar}
where
\[
  \Delta' = \langle\, \Delta.V \setminus \mathsf{mod}(\pi_1, \pi_2),\ \Delta.m,\ \Delta_1.G \cap \Delta_2.G,\ \Delta.B \,\rangle.
\]
\rname{R-If} applies only when every variable composition-bound in either branch is bound to the same composition in $\Delta_1$ and $\Delta_2$.
One bound to disagreeing values across the branches is out of the fragment, since the symbolic execution's merge cannot $\mathsf{ite}$ two compositions (\cref{app:symbolic}).
$\Delta.V \setminus \mathsf{mod}(\pi_1, \pi_2)$ is $\Delta.V$ without every atom $x$, $\lenkw(x)$ or $\mathsf{nonempty}(x)$ whose variable $x$ is in $\mathsf{mod}(\pi_1, \pi_2)$.

\begin{mathpar}
  \inferrule*[right=\rname{R-Loop}]{
    \Delta.V \vdash b\ \mathsf{affine} \\
    \langle \Delta.V \cup \{k\}, \mathsf{inner}(\Delta.m), \Delta.G, \Delta.B[k \dmap b] \rangle \vdash \mathit{body} \dashv \Delta_{\mathsf{body}} \\
    \text{no-fold}(k, \mathit{body}) \\ \text{no-dead-code}(\mathit{body}) \\
    \mathit{body}\ \text{is not}\ \obskw(a[k])\ \text{with}\ b = \lenkw(a)
  }{
    \Delta \vdash \kw{for}\ k\ \kw{in}\ \rangekw(b){:}\ \mathit{body} \dashv \Delta
  }
  \and
  \inferrule*[right=\rname{R-Close}]{
    \Delta.m = \mathsf{emitting} \\ \text{simple-build}(a) \\
    b = \lenkw(a) \\ \Delta.V \vdash b\ \mathsf{affine}
  }{
    \Delta \vdash \kw{for}\ k\ \kw{in}\ \rangekw(b){:}\ \obskw(a[k]) \dashv \Delta
  }
  \and
  \inferrule*[right=\rname{R-Gather}]{
    \Delta.V \vdash b\ \mathsf{affine} \\
    \mathit{FV}(b) \cap \mathsf{mod}(\kappa) = \emptyset \\
    \langle \Delta.V \cup \{x'\}, \mathsf{concurrent}, \Delta.G, \Delta.B[x' \dmap b] \rangle \vdash \kappa \dashv \Delta_\kappa \\
    \kappa\ \text{ends in}\ \collectkw\ e
  }{
    \Delta \vdash x = \gatherkw\ x'\ \kw{in}\ \rangekw(b){:}\ \kappa \dashv \Delta'
  }
  \and
  \inferrule*[right=\rname{R-Block}]{
    \Delta_{i-1} \vdash \pi_i \dashv \Delta_i\ (i = 1, \ldots, n)
  }{
    \Delta_0 \vdash \blockkw_O[\pi_1, \ldots, \pi_n] \dashv \Delta_n
  }
\end{mathpar}
In \rname{R-Gather}, $\Delta'$ is $\Delta$ with every atom $x$, $\lenkw(x)$ or $\mathsf{nonempty}(x)$ removed from $V$, then $\lenkw(x)$ recorded in $V$, and $x$ dropped from $G$.
The program itself is recognized when its body derives from the initial context:

\begin{mathpar}
  \inferrule*[right=\rname{recognized}]{
    V_0\ \text{the shape atoms of }P \\
    \langle V_0, \mathsf{emitting}, \emptyset, \emptyset \rangle \vdash \pi_P \dashv \Delta_{\mathsf{final}}
  }{
    \mathsf{recognized}(P)
  }
\end{mathpar}
$\Delta_{\mathsf{final}}$ is internal, and $\mathsf{recognized}(P)$ holds iff a derivation exists.

\subsection{The four clauses and the boundary}

The rules enforce four restrictions.
\emph{Control} (\rname{R-Loop}, \rname{R-Gather}, the affine judgment): every loop and $\gatherkw$ ranges over $[0, b)$ with $b$ affine in the input shape and the enclosing loop indices, carving a parametric polytope.
\emph{Effects} (\rname{R-Observe}, \rname{R-Stop}, \rname{R-Close}): an observation fires wherever the iterations that reach it are ordered, possibly guarded, and a bare $\stopkw$ only at the top level.
One form halts under a loop: an early exit \rname{R-Exit}, taken either unconditionally or in a branch.
An early exit carries no code after it.
\emph{Concurrency} (\rname{R-Gather}, \rname{R-Block}): a $\gatherkw$ is admitted only silent, as an order-preserving parallel map, and a concurrent block is recognized as its sequential form.
\emph{Data} ($\text{no-fold}$): a loop-carried array grows only by tuple-append and a loop-carried prompt only by composing one member per iteration, never by a fold.
A statement lies \emph{outside} the fragment when it matches no rule.
That covers a non-affine bound or index, a bare $\stopkw$ inside a loop body, a loop body carrying code after a statement that halts on every path, an observation or a $\stopkw$ anywhere under a $\gatherkw$, a folding loop body, a composition bound to disagreeing values across a conditional's branches, and a symbolic-length $\tytuple{\tyspan}$ foreign argument.
Such a program is not refused: the statement holding the offending one is bounded or copied (\cref{def:analysis}), and only the constructive optimizer is confined to the modeled statements.
Because nothing that emits output or can stop the program is reachable under a $\gatherkw$, $\mathsf{recognized}(P)$ implies the output stream is schedule-independent.

\section{Symbolic execution}
\label{app:symbolic}
The symbolic execution runs a recognized-fragment program \emph{without the model}: each input is a free parameter, each span a term, each generation uninterpreted, and each loop unrolled or summarized.
Its output is the program's \emph{execution summary} \trace, a finite record parametric in the input shape that the residency analysis and the observation projection (\cref{app:symbolic:emit}) each read.

\subsection{Symbolic terms and equality}
\label{app:symbolic:terms}

Every value a program computes is a \emph{term}, and terms are compared modulo the term theory $E$ (\cref{app:symbolic:theory}).
A \defterm{span term} $s$ denotes a span; the remaining categories are seeds $q$, prompts $C$, scalars $a$, contents $\mathit{ct}$, guards $g$, and tuples $t$.

\[
\begin{array}{r@{\;}c@{\;}l@{\hspace{6pt}}l}
	s & ::= & x & \text{span input: a root, opaque} \\
	  & \mid & \mathsf{Lit}(c) & \text{string literal: a root, one per string} \\
	  & \mid & \genop(q, C) & \text{generated: seed } q \text{, prompt } C \\
	  & \mid & \genop(q, C, N) & \text{generated: seed } q \text{, prompt } C \text{, cap } N \\
	  & \mid & \mathsf{ffi\_span}_f(a_1, \dots, a_n) & \text{FFI-result root; content } \mathsf{ffi}_f(\bar a) \\
	  & \mid & \mathsf{ffi\_span}_f(a_1, \dots, a_n)[a] & \text{FFI collection span; congruent in } a \\
	  & \mid & \detachop(s) & \text{re-root: } s\text{'s content at } [\,] \\
	  & \mid & \mathit{xs}[a] & \text{input element; congruent in } a \\
	  & \mid & \mathsf{ite}(g, s_1, s_2) & \text{branch merge: } s_1 \text{ if } g \text{, else } s_2 \\[4pt]

	C & ::= & [\, s, \dots, s \,] \mid C + C & \text{prompt: a non-empty sequence of spans} \\
	  &     &                                  & \text{($+$ appends, flattening)} \\[4pt]

	q & ::= & ( a_1, \dots, a_m ) \mid \mathsf{fresh}_{\mathit{site}}(a_1, \dots, a_m) & \text{seed: an integer-scalar tuple,} \\
	  &     &                                                                     & \text{or a fresh seed} \\[4pt]

	a & ::= & x \mid n \mid a + a \mid a - a \mid a * a \mid \lenkw(l) \mid \mathsf{ite}(g, a_1, a_2) & \\
	  &     &                                                                                          & \text{scalar, } l \text{ a tuple; } a * a \text{ nonlinear} \\[4pt]

	\mathit{ct} & ::= & \contentf(s) \mid \mathsf{ffi}_f(a_1, \dots, a_n) & \text{content: an emitted value} \\[4pt]

	g & ::= & \truekw \mid \falsekw \mid \neg g \mid g \wedge g \mid g \vee g \mid \mathsf{ite}(g_0, g_1, g_2) & \text{guard (boolean)} \\
	  & \mid & a < a \mid \contentf(s_1) \mathrel{==} \contentf(s_2) & \\
	  & \mid & \mathsf{ffi}_f(a_1, \dots, a_n) & \\[4pt]

	t & ::= & ( t_1, \dots, t_k ) \mid \mathsf{index}(t, i) \mid \mathsf{ite}(g, t_1, t_2) & \text{tuple; } \mathsf{index} \text{ at concrete } i
\end{array}
\]

$\mathsf{ite}$ is a member of every value sort but $C$, since $\mathsf{merge}$ selects at whatever sort the two branches disagree; \rname{S-If} gives its branches the same sort by construction.
A composition has no $\mathsf{ite}$ because its members flatten into the prompt of whatever attends it, so there is no one span for a selection to name; the fragment requires the two branches to agree on a composition-bound variable (\cref{app:recognized}).

The only \emph{uninterpreted} symbols are $\genop$, $\contentf$, each foreign $\mathsf{ffi}_f$ (a content when $f$ returns a span, a bool when it returns a bool), each canonical FFI-result root $\mathsf{ffi\_span}_f$ (its content asserted equal to $\mathsf{ffi}_f$ when $f$ returns a span), and a $\tytuple{\tyspan}$ input $\mathit{xs}$ or FFI-result collection $\mathsf{ffi\_span}_f(\bar a)$ (an uninterpreted $\tyint \to \tyspan$ map, congruent in its index); everything else is structure the symbolic execution reasons about.
Residency is dropped, and a generation is its output at its cap, $\genop(q, C, N)$, or its whole output, $\genop(q, C)$ (\cref{def:gen}).

Provable equality modulo $E$, written ${\equiv_E}$, is congruence on the uninterpreted symbols with two scopes equal exactly when they are the same sequence (the axioms are \cref{app:symbolic:theory}).
Hence a generated span is fixed by its seed, its scope, and its cap and output schema, if any, so $\genop(q, [s_1, s_2], N) \equiv_E \genop(q, [s_1, s_2], N)$ and $\mathit{xs}[a] \equiv_E \mathit{xs}[a']$ whenever $a = a'$, while $\genop(q, [s_2, s_1], N)$ is a different term and $\detachop$ (empty scope) changes the term.
$\contentf(s)$ drops the scope, so two spans of equal content but different scope are equal as content yet distinct as spans.
Each scope member also carries a \defterm{producer-reference} $\mathit{producers}$ (a set of $\mathsf{FamilyId}$s, each identifying one span family, one per generation, FFI-result, or root construction site, read by residency); ${\equiv_E}$, $\contentf$, and every term-level read take the term-projection $(\mathit{term}, \mathit{producers}) \mapsto \mathit{term}$, so $\mathit{producers}$ is invisible to the output stream.

A root $\rootkw(c)$ materializes its literal root term, one per distinct string:

\begin{mathpar}
	\inferrule*[right=\rname{E-SLit}]{
		c \text{ a string}
	}{
		\sem{\rootkw(c)} = \mathsf{Lit}(c)
	}
\end{mathpar}

\noindent $\sem{e}$ is the term of expression $e$ under the current environment (\cref{app:symbolic:rules}).
Each such construction site is an independent runtime location, so it also emits a per-site \RootConstruct entry (\cref{app:symbolic:rules,app:symbolic:trace}); the content-keyed term $\mathsf{Lit}(c)$ is unchanged, so provable equality modulo $E$ is unaffected.

\subsection{The term theory \texorpdfstring{$E$}{E}}
\label{app:symbolic:theory}

$E$ is the equational theory of the term language: congruence on $\genop$, $\contentf$, and the foreign symbols, with span equality decomposed into content and scope and scope-equality decided by a theory of finite sequences.
Its axioms are:
\begin{itemize}
  \item \textbf{Congruence.}
  Each of $\genop$, $\contentf$, every foreign symbol $\mathsf{ffi}_f$, and every canonical FFI-result root $\mathsf{ffi\_span}_f$ is a congruence: equal arguments give equal results (the sole law assumed of an uninterpreted function).
  \item \textbf{Span equality is content and scope.}
  A span is a pair of a content and a scope (\cref{sec:semantic-model}), so two spans are equal exactly when they have the same content and the same scope.
  A span's content alone fixes its cache only when it is a root (empty scope).
  \item \textbf{Scope is a finite sequence.}
  A $\genop$'s scope is a sequence of spans (built by $+$, which appends), and scope-equality is equality of sequences: equal length and equal members position by position.
  \item \textbf{Seed is an ordered sequence.}
  A seed $q$ is an ordered tuple in $(\kw{Seq}\ \tyint)$ (a free monoid), equal to another tuple iff equal component-wise, or a fresh seed, equal only to a fresh seed with the same site and equal components.
  Two draws at different seeds are therefore different terms, and ${\equiv_E}$ never proves them equal.
  \item \textbf{FFI-result root link.}
  For each $\tyspan$-returning foreign $f$,
    \[
      \contentf(\mathsf{ffi\_span}_f(\contentf^{*}(\mathit{args})))
        = \mathsf{ffi}_f(\contentf^{*}(\mathit{args}));
    \]
    a root's identity is its content, so two calls with equal-content arguments share the root.
\end{itemize}

\subsection{The symbolic state}
\label{app:symbolic:state}

The symbolic execution is flow-sensitive: it threads the symbolic state $(\hat\rho, g, h)$ of \cref{sec:se-semantics} through the program, binding each variable to the \defterm{occurrence} that produced its value, an event that spends tokens, a span's construction or one read of it; a $\freeop$ is an event and not an occurrence, so the bounds count no tokens for it.

\[
	\hat\rho : \Var \rightharpoonup \mathit{occurrence},
	\qquad
	\lguard \;=\; g \wedge \neg h .
\]

\noindent $\hat\rho$ binds each in-scope variable to what it denotes: a span \emph{occurrence} $(\mathit{term}, \mathit{producers})$ for a span, or a collection of occurrences, a guard, or a seed/scalar term otherwise, with term-level reads projecting to $.\mathit{term}$.
The two booleans are the \emph{path condition} $g$ (the condition under which the branches taken reach this point, initially $\truekw$) and the \emph{halt guard} $h$ (the condition under which a $\stopkw$ has already fired, initially $\falsekw$); their combination is the \emph{live guard} $\lguard = g \wedge \neg h$ (reached, and not already halted).

\subsection{Symbolic-execution rules}
\label{app:symbolic:rules}

Symbolic execution is the judgment $\conf{\pi,\ \hat\rho,\ g,\ h} \bigstep \conf{\hat\rho',\ g',\ h',\ \trace}$, reading: executing statement $\pi$ in state $(\hat\rho, g, h)$ yields the updated state $(\hat\rho', g', h')$ and the guarded summary \trace\ it produces.
The shorthands are $\sem{e}$ (the term of $e$ under $\hat\rho$), $[\,]$ (the empty summary), $\concat$ (summary concatenation), and $\lguard = g \wedge \neg h$.
A whole program runs as
\[
	\conf{\pi_P,\ \hat\rho_0,\ \truekw,\ \falsekw}
	\ \bigstep\
	\conf{\_,\ \_,\ \_,\ T},
\]
with $\hat\rho_0$ binding each parameter to a fresh input symbol; $T_P$ is $T$ prefixed with one $\RootConstruct(\truekw, x_i)$ per $\tyspan$-typed parameter $x_i$.
A $\tytuple{\tyspan}$ parameter $\mathit{xs}$ that the body reads by index, never rebinds, and mentions in no copied statement is instead prefixed with
\[
	\Loopitem(k, [0, \operatorname{len}(\mathit{xs})), [\, \RootConstruct(\truekw, \mathit{xs}[k]) \,]),
\]
so its elements are the members of one family and each read $\mathit{xs}[a]$ attends member $a$.
Any other $\tytuple{\tyspan}$ parameter is counted per element at its $\mathit{xs}[a]$ read sites, each read materializing a fresh root.
A parameter the body never reads is dropped, since a span nothing attends is never materialized (\S\ref{app:cost-metrics}).

\emph{Sequencing} threads the state and concatenates summaries, and a sequence whose first statement halts on every path (\appref{app:recognized}) steps as that statement alone, since no execution reaches the rest, so \rname{S-Seq} asks that its first statement \emph{complete on some path}, the complement; \emph{assignment / span construction} binds $\hat\rho$ and appends one \RootConstruct per newly materialized root: a literal, an input element, or a $\detachop$.

\begin{mathpar}
	\inferrule*[right=\rname{S-Seq}]{
		\pi_1 \text{ completes on some path} \\
		\conf{\pi_1,\ \hat\rho,\ g,\ h} \bigstep \conf{\hat\rho_1,\ g_1,\ h_1,\ T_1} \\
		\conf{\pi_2,\ \hat\rho_1,\ g_1,\ h_1} \bigstep \conf{\hat\rho_2,\ g_2,\ h_2,\ T_2}
	}{
		\conf{\pi_1 \mathbin{;} \pi_2,\ \hat\rho,\ g,\ h} \bigstep \conf{\hat\rho_2,\ g_2,\ h_2,\ T_1 \concat T_2}
	}
	\and
	\inferrule*[right=\rname{S-Asgn} / \rname{S-Cons}]{
		e\ \text{contains no generation (\cref{app:syntax})}
	}{
		\conf{x = e,\ \hat\rho,\ g,\ h} \bigstep \conf{\hat\rho[x \dmap \sem{e}],\ g,\ h,\ [\, \RootConstruct(\lguard, r) \mid r \in \mathsf{roots}(e) \,]}
	}
\end{mathpar}

\noindent $\mathsf{roots}(e)$ lists the subexpressions of $e$ that build a root, in the order written: each $\rootkw(c)$, each $\detachop(e')$, and each read $\mathit{xs}[a]$ of a parameter that is counted at its reads (above).
A variable builds none, and every other form, the operand of a $\detachop$ included, builds what its operands build, so each root is recorded once, at its construction site.
A $\detachop$ result is a root like any other: it carries content and an empty scope, so its cache is a function of that content alone, and a re-prefill of it rebuilds nothing above it.

\emph{Generation} materializes the prompt's roots ($\mathsf{roots}(C)$ above, so an inline literal or input in the prompt is counted) and then appends the generation entry $\Generation(\lguard, s)$.
The foreign call binds $x$ to the declared foreign function's result with no forward pass, marshalling each argument by $\contentf^{*}$ (a span becomes its content, a scalar passes through, and a $\tytuple{\tyspan}$ argument recurses element-wise) and splitting on $f$'s return sort.

\begin{mathpar}
	\inferrule*[right=\rname{S-Gen}]{
		s = \genop(\sem{q}, \sem{C}, N) \\
		\trace = [\, \RootConstruct(\lguard, r) \mid r \in \mathsf{roots}(C) \,] \concat [\, \Generation(\lguard, s) \,]
	}{
		\conf{x = \genop(q, C, N),\ \hat\rho,\ g,\ h} \bigstep \conf{\hat\rho[x \dmap s],\ g,\ h,\ \trace}
	}
\end{mathpar}
\noindent The term of a fresh seed is $\sem{\mathsf{fresh}_{\mathit{site}}(e_1, \dots, e_m)} = \mathsf{fresh}_{\mathit{site}}(\sem{e_1}, \dots, \sem{e_m})$.

\begin{mathpar}
	\inferrule*[right=\rname{S-FFIAssign}]{
		\sem{\mathit{args}} = (s_1, \dots, s_n) \qquad a_i = \contentf^{*}(s_i) \\
		\mathsf{return}(f) = \tybool :\quad v = \mathsf{ffi}_f(a_1, \dots, a_n) \qquad \trace = [\,] \\
		\mathsf{return}(f) \neq \tybool :\quad v = \mathsf{ffi\_span}_f(a_1, \dots, a_n) \qquad \trace = [\, \FFIResult(\lguard, v) \,]
	}{
		\conf{x = \kw{FFI}(f, \mathit{args}),\ \hat\rho,\ g,\ h} \bigstep \conf{\hat\rho[x \dmap v],\ g,\ h,\ \trace}
	}
\end{mathpar}

\noindent A foreign function returns a $\tyspan$, a collection of spans $\tytuple{\tyspan}$, or a $\tybool$, so the second premise covers the $\tyspan$ and the collection alike.
An execution in the reference semantics binds a collection to the tuple of its members' roots (\cref{app:dynamic}); the analysis summarizes that whole tuple as one term. A read $x[a]$ of that collection is the term $\mathsf{ffi\_span}_f(a_1, \dots, a_n)[a]$, which carries the collection's $\mathit{producers}$, so it reads the member of the call that bound $x$ (\S\ref{app:cost-residency}).
The term $\mathsf{ffi\_span}_f(a_1, \dots, a_n)$ is one per distinct $(f, \mathit{args})$, so ${\equiv_E}$-equal calls share it; the $\FFIResult$ item is per site and decode-free (a foreign call is instantaneous).

The cells allocated by evaluating $\mathit{args}$ are bound to no name, so no scope can name them and no generation can attend them; an unattended span is never materialized and costs nothing (\S\ref{app:cost-metrics}), exactly as for an observation's operand.

\emph{Observe} appends one event and leaves the state unchanged.
The event carries what the $\obskw$ statement observed, in order: $\contentf(\sem{e_i})$ for a span read and $\sem{e_i}$ itself for a boolean.
An $\obskw$ statement reading nothing appends an event observing nothing, so the event's arity is where the stream records that the program produced no answer.

\begin{mathpar}
	\inferrule*[right=\rname{S-Observe}]{
		w_i = \contentf(\sem{e_i})\ \text{if}\ \sem{e_i}\ \text{is a span term},\ \text{else}\ \sem{e_i}
	}{
		\conf{\obskw(e_1, \ldots, e_n),\ \hat\rho,\ g,\ h} \bigstep \conf{\hat\rho,\ g,\ h,\ [\, \Emititem(\lguard, [w_1, \ldots, w_n]) \,]}
	}
\end{mathpar}

\emph{Conditional} runs both branches on copies of $\hat\rho$ under split guards, then merges them, taking the completing branch's environment whole where the other branch halts on every path.
The path condition resets to $g$ and the halt guards combine.
The rule then appends an $\Armsitem$ item that records, for each branch, $\mathsf{built}(T)$, the span-producing items of that branch's summary $T$ at any loop or gather depth.
The cost analysis reads it to charge only one branch's spans at a time (\S\ref{app:cost-branch}).

\begin{mathpar}
	\inferrule*[right=\rname{S-If}]{
		\conf{\pi_1,\ \hat\rho,\ g \wedge \sem{\varphi},\ h} \bigstep \conf{\hat\rho_1,\ \_,\ h_1,\ T_1} \\
		\conf{\pi_2,\ \hat\rho,\ g \wedge \neg\sem{\varphi},\ h} \bigstep \conf{\hat\rho_2,\ \_,\ h_2,\ T_2}
	}{
		{\begin{array}{@{}l@{}}
			\conf{\kw{if}\ \varphi : \pi_1\ \kw{else} : \pi_2,\ \hat\rho,\ g,\ h} \bigstep {} \\
			\qquad \conf{\mathsf{merge}(\hat\rho_1, \hat\rho_2, \sem{\varphi}),\ g,\ h_1 \vee h_2,\ T_1 \concat T_2 \concat [\,\Armsitem(\mathsf{built}(T_1), \mathsf{built}(T_2))\,]}
		\end{array}}
	}
\end{mathpar}

\[
	\mathsf{merge}(\hat\rho_1, \hat\rho_2, \varphi)(x) =
	\begin{cases}
		\hat\rho_1(x) & \text{if } \hat\rho_1(x) \equiv_E \hat\rho_2(x), \\
		\mathsf{ite}(\varphi, \hat\rho_1(x), \hat\rho_2(x)) & \text{otherwise,}
	\end{cases}
\]
\[
	\mathit{producers}(x) = \hat\rho_1(x).\mathit{producers} \cup \hat\rho_2(x).\mathit{producers}.
\]
Both range over $\dom(\hat\rho_1) \cap \dom(\hat\rho_2)$, the variables live before the branch: typing scopes a branch-local binding to its own arm (\cref{app:typing}), so no variable bound in one arm alone is read after the merge.

\emph{Loop} $\kw{for}\ k\ \kw{in}\ \rangekw(b) : \mathit{body}$ ($b$ affine over the input shape and enclosing indices) has two cases.
A bound $b$ is \emph{concrete} when $\sem{b}_{\hat\rho}$ is a numeral, and \emph{symbolic} otherwise.
A concrete $b$ unrolls to the $b$-fold sequencing of the body; a symbolic $b$ summarizes to a $\Loopitem$ item over $[0, b)$: a \emph{build} loop appends to its accumulators $W$, and a closing pass reads a finished array out.

\begin{mathpar}
	\inferrule*[right=\rname{S-For-unroll}]{
		b \text{ concrete} \\
		\text{if } b \le 0,\ \mathit{body} \text{ also derives at a symbolic index, as } \rname{S-Build} \text{ asks} \\
		\conf{\mathit{body}[k{:=}0] \mathbin{;} \cdots \mathbin{;} \mathit{body}[k{:=}b{-}1],\ \hat\rho,\ g,\ h} \bigstep \conf{\hat\rho',\ g',\ h',\ \trace}
	}{
		\conf{\kw{for}\ k\ \kw{in}\ \rangekw(b) : \mathit{body},\ \hat\rho,\ g,\ h} \bigstep \conf{\hat\rho',\ g',\ h',\ \trace}
	}
\end{mathpar}

\begin{mathpar}
	\inferrule*[right=\rname{S-Build}]{
		b \text{ symbolic} \\
		k \text{ the loop's index, a symbol} \\
		\carried = \text{the loop's carried names (below)} \\
		W \subseteq \carried = \text{the accumulators of } \carried \\
		\mathsf{summarizable}(\mathit{body}) \\
		\hat\rho_{\carried} = \hat\rho[\, k \dmap k,\ c \dmap \underline{c}\ \text{for } c \in \carried \,],\ \text{each } \underline{c} \text{ a fresh symbol} \\
		\sigma_n = [\, \underline{c} \dmap \carryof{c}{n},\ \text{for } c \in \carried \,] \\
		\carryof{c}{0} = \hat\rho(c) \\
		\carryof{c}{n{+}1} = \hat\rho_n(c)\sigma_n \\
		h_0 = h,\ \text{and } h_{k+1} \text{ is the halt guard the judgment below produces} \\
		\conf{\mathit{body},\ \hat\rho_{\carried},\ g,\ h_k} \bigstep \conf{\hat\rho_k,\ g,\ h_{k+1},\ \traceof{\mathit{body}}{k}}
	}{
		{\begin{array}[t]{@{}l@{}}
			\conf{\kw{for}\ k\ \kw{in}\ \rangekw(b) : \mathit{body},\ \hat\rho,\ g,\ h} \ \bigstep {} \\[3pt]
			\quad \big\langle\, \hat\rho\big[\, c \dmap \carryof{c}{b},\ \text{for } c \in \carried \,\big], \\[3pt]
			\qquad\qquad g,\ h_b,\ [\, \Loopitem(k, [0, b), \traceof{\mathit{body}}{k}) \,] \,\big\rangle
		\end{array}}
	}
\end{mathpar}

The body of a build loop runs at the \emph{running} halt guard $h_k$, which grows with each iteration that halts, rather than at the halt guard $h$ the loop was entered with.
Only \rname{S-Stop}, \rname{S-Copy-Halt} and \rname{S-Copy-May-Halt} grow a halt guard, the first two by $h \vee g$ and the third by $h \vee (g \wedge \eta)$ for the symbol $\eta$ that rule names, so the step from $h_k$ to $h_{k+1}$ is the identity on a body holding none of them.

$\mathit{body}$ \emph{writes} a name when some statement in it may assign that name.
A name is in $\carried$ exactly when $\mathit{body}$ writes it and either $\mathit{body}$ reads it, on some path, with no write to it before the read, which is what makes its value at an iteration depend on the earlier ones, or the code after the loop may read it before writing it, which is what makes its value after the loop depend on the iterations.
The loop's index is not in $\carried$, since the body never writes it, and neither is a name the body only reads, whose value no iteration changes.
A name $w \in \carried$ is an \emph{accumulator}, a member of $W$, when every occurrence of $w$ in $\mathit{body}$ lies in an append $w = w + (e,)$ with $w \notin \mathit{fv}(e)$, the free variables of $e$, each append reached through sequences and loops alone, and no copied statement in $\mathit{body}$ declares $w$ read or written.
A name in $\carried$ that $\mathit{body}$ also reads, as $\mathit{ys}$ in $\kw{if}\ 0 < k{:}\ y = \genop(q, \scopekw(\mathit{ys}[0]), N)$, is not an accumulator: it is carried whole, so a read of it at iteration $k$ may reach every member built at an earlier iteration.

$\mathsf{summarizable}(\mathit{body})$ is the conjunction of two conditions on the loop in its program.
Every name in $\carried$ is bound entering the loop, and one that a copied or demoted statement writes either is read by $\mathit{body}$, on every path, only after a write to it, or is written and read in $\mathit{body}$ only inside copied or demoted statements.
And $\mathit{body}$ is not a closing pass $\obskw(w[k])$, which $\rname{S-For-emit}$ treats separately.

$W$'s members are collections (\S\ref{app:symbolic:state}), so a name holding a $\tyspan$ is not in $W$ however the body writes it.
A body that reads such a name before writing it carries a span from one iteration to the next, as $x = x + \mathit{xs}[k]$ does, so that name is in $\carried$ but not in $W$, and the rule derives its value with $\carryof{c}{n}$ rather than demoting the loop.

$\carryof{c}{n}$ is the value $c$ holds after $n$ iterations.
In the item and in $h_{k+1}$, $\underline{c}$ stands for $\carryof{c}{k}$, the value $c$ holds when iteration $k$ starts.
The body runs with each $c \in \carried$ left as a symbol, so it leaves at $c$ a value in terms of those symbols, and $\carryof{c}{n{+}1}$ instantiates that value at index $n$ under $\sigma_n$.
The substitution is simultaneous because a body may append one carried name to another, so no one of them can be instantiated without the rest.

For an accumulator the recurrence unfolds to a concatenation, which is the form the cost semantics reads.
Its only writes are unconditional appends, so $\hat\rho_n(w)$ is $w$'s own symbol followed by the members the iteration appends, $\hat\rho_n(w) = \hat\rho_{\carried}(w) \mathbin{+\!+} d$. We write $\contribof{w}{\mathit{body}}$ for that $d$, and $\carryof{w}{n{+}1}$ is therefore $\carryof{w}{n} \mathbin{+\!+} \contribof{w}{\mathit{body}}\sigma_n$.
Unfolding from $\carryof{w}{0} = \hat\rho(w)$ gives
\[
	\accof{w}{n} \;=\; \hat\rho(w) \;\mathbin{+\!+}\; \big\langle\, k \dmap \contribof{w}{\mathit{body}}\sigma_k \;\big|\; 0 \le k < n \,\big\rangle,
\]
the value accumulator $w$ holds after $n$ iterations, and what the rule carries out at $n = b$.
This is a consequence of the recurrence rather than a second definition of it.

The condition on $W$'s names is what gives $\hat\rho_n(w)$ that form, and so what makes the unfolding hold. Under it $w$ occurs only in appends reached through sequences and loops: an append adds the one member its expression evaluates to where the append stands, a sequence adds its parts' members in program order, and an inner loop adds the family its own rule carries out. Without it, $\hat\rho_n(w)$ is either not of that form or not the value the execution leaves at $w$: so it is after a copied statement declaring a write to $w$, after a demoted statement that writes $w$, and after an append reached through a branch or a $\gatherkw$.
Where the condition fails the rule does not apply, and the statement is demoted to bounded or copied (\cref{sec:classification}), a classification the summary can be faithful about.

\begin{mathpar}
	\inferrule*[right={\rname{S-For-emit}\ (closing pass, $b$ symbolic)}]{ }{
		{\begin{array}[t]{@{}l@{}}
			\conf{\kw{for}\ k\ \kw{in}\ \rangekw(b) : \obskw(w[k]),\ \hat\rho,\ g,\ h} \ \bigstep {} \\[3pt]
			\quad \conf{\hat\rho,\ g,\ h,\ [\, \Loopitem(k, [0, b), [\, \Emititem(\lguard, [\contentf(w[k])]) \,]) \,]}
		\end{array}}
	}
\end{mathpar}

\emph{Concurrency.}
An observation-free $\gatherkw$ runs its body at a symbolic index $i$ and collects the index-ordered tuple of results, wrapping the body's summary in a $\Gatheritem$ item so residency counts them co-resident.

\begin{mathpar}
	\inferrule*[right=\rname{S-Gather}]{
		\conf{\kappa_{\mathit{body}},\ \hat\rho[i \dmap i],\ g,\ h} \bigstep \conf{\hat\rho_i,\ g,\ h,\ \traceof{\mathit{body}}{i}} \\
		\traceof{e}{i} = [\, \RootConstruct(\lguard, \sem{r}_{\hat\rho_i}) \mid r \in \mathsf{roots}(e) \,]
	}{
		{\begin{array}[t]{@{}l@{}}
			\conf{x = \gatherkw\ i\ \kw{in}\ \rangekw(n) : \kappa_{\mathit{body}} \mathbin{;} \collectkw\ e,\ \hat\rho,\ g,\ h} \ \bigstep {} \\[3pt]
			\quad \big\langle\, \hat\rho\big[ x \dmap \langle i \dmap \sem{e}_{\hat\rho_i} \mid 0 \le i < n \rangle \big],\ g,\ h, \\[3pt]
			\qquad\qquad [\, \Gatheritem(i, [0, n), \traceof{\mathit{body}}{i} \concat \traceof{e}{i}) \,] \,\big\rangle
		\end{array}}
	}
\end{mathpar}

The collected expression's own construction events are part of the item.
A collected \emph{generation} needs no case here: a $\genop$ occurs only as an assignment's whole right-hand side (\appref{app:syntax}), so $\collectkw\ \genop(q, C, N)$ is not a \IR\ program.
A gather body binds the generation first, as $z = \genop(q, C, N) \mathbin{;} \collectkw\ z$, where $\rname{S-Gen}$ records it and $\mathsf{roots}(z) = \emptyset$.

A concurrent block runs its statements in written order, threading the state as \rname{S-Seq} does.
Its summary keeps each statement's summary and the execution ordering in one $\Blockitem$ item.

\begin{mathpar}
	\inferrule*[right=\rname{S-Block}]{
		\hat\rho_0 = \hat\rho \qquad g_0 = g \qquad h_0 = h \\
		\conf{\pi_i,\ \hat\rho_{i-1},\ g_{i-1},\ h_{i-1}} \bigstep \conf{\hat\rho_i,\ g_i,\ h_i,\ T_i}\ (i = 1, \ldots, n)
	}{
		\conf{\blockkw_O[\pi_1, \ldots, \pi_n],\ \hat\rho,\ g,\ h} \bigstep \conf{\hat\rho_n,\ g_n,\ h_n,\ [\, \Blockitem(O, [T_1, \ldots, T_n]) \,]}
	}
\end{mathpar}

\emph{Control.}
The remaining rules are immediate: the residency directive contributes an item carrying the point at which it runs and nothing observed, $\stopkw$ extends the halt guard, and $\skipkw$ does nothing.

\begin{mathpar}
	\inferrule*[right=\rname{S-Free}]{ }{
		\conf{\freeop(u),\ \hat\rho,\ g,\ h} \bigstep \conf{\hat\rho,\ g,\ h,\ [\, \Directiveitem(\lguard, \freeop(u)) \,]}
	}
	\and
	\inferrule*[right=\rname{S-Copy}]{
		\mathit{site}\ \text{the copied statement's site} \\
		\theta\ \text{transfers control on no execution} \\
		\hat\rho' = \hat\rho\bigl[x \dmap \mathsf{copy}_{\mathit{site},\,x}\bigl(\hat\rho(\theta.\mathsf{reads}), \theta.\mathsf{given}\bigr)\bigr]_{x \in \theta.\mathsf{writes}}
	}{
		\conf{\copykw(\mathit{src}, \theta),\ \hat\rho,\ g,\ h} \bigstep \conf{\hat\rho',\ g,\ h,\ [\, \CopySite(\lguard, \theta) \,]}
	}
	\and
	\inferrule*[right=\rname{S-Copy-Halt}]{
		\mathit{site}\ \text{the copied statement's site} \\
		\theta\ \text{transfers control on every execution} \\
		\hat\rho' = \hat\rho\bigl[x \dmap \mathsf{copy}_{\mathit{site},\,x}\bigl(\hat\rho(\theta.\mathsf{reads}), \theta.\mathsf{given}\bigr)\bigr]_{x \in \theta.\mathsf{writes}}
	}{
		\conf{\copykw(\mathit{src}, \theta),\ \hat\rho,\ g,\ h} \bigstep \conf{\hat\rho',\ g,\ h \vee g,\ [\, \CopySite(\lguard, \theta) \,]}
	}
	\and
	\inferrule*[right=\rname{S-Copy-May-Halt}]{
		\mathit{site}\ \text{the copied statement's site} \\
		\theta\ \text{transfers control on some executions} \\
		\hat\rho' = \hat\rho\bigl[x \dmap \mathsf{copy}_{\mathit{site},\,x}\bigl(\hat\rho(\theta.\mathsf{reads}), \theta.\mathsf{given}\bigr)\bigr]_{x \in \theta.\mathsf{writes}} \\
		\eta = \mathsf{copy}_{\mathit{site},\,\mathsf{halt}}\bigl(\hat\rho(\theta.\mathsf{reads}), \theta.\mathsf{given}\bigr)
	}{
		\conf{\copykw(\mathit{src}, \theta),\ \hat\rho,\ g,\ h} \bigstep \conf{\hat\rho',\ g,\ h \vee (g \wedge \eta),\ [\, \CopySite(\lguard, \theta) \,]}
	}
	\and
	\inferrule*[right=\rname{S-Stop}]{ }{
		\conf{\stopkw,\ \hat\rho,\ g,\ h} \bigstep \conf{\hat\rho,\ g,\ h \vee g,\ [\,]}
	}
	\and
	\inferrule*[right=\rname{S-Skip}]{ }{
		\conf{\skipkw,\ \hat\rho,\ g,\ h} \bigstep \conf{\hat\rho,\ g,\ h,\ [\,]}
	}
\end{mathpar}

\noindent The three copy rules are a \emph{pass-through}: the symbolic execution does not read the copied text, so it cannot say what the copied statement computes, only that it assigned the names its summary names.
Each written name is rebound to $\mathsf{copy}$ at the key $(\mathit{site}, x)$, the statement's site paired with that name, applied to the terms at $\theta.\mathsf{reads}$, which records the one fact the analysis can rely on: two executions agreeing on those terms write equal values, which is copied-text determinism (\cref{sec:pm-grammar}).
A key names its site, so two copies of the same text at different sites are not conflated, and the iterations \rname{S-For-unroll} derives from one site share their keys.
The single $\CopySite$ item is where \cref{sec:cost-model} reads the statement's three cost symbols, and \rname{S-Copy-Halt} grows the halt guard exactly as \rname{S-Stop} does.
\rname{S-Copy-May-Halt} grows it by $g \wedge \eta$ instead, where $\eta$ is $\mathsf{copy}$ at the key $(\mathit{site}, \mathsf{halt})$, which no written name's key equals, applied to the same terms: a boolean holding on exactly the executions on which the text returned, so the halt guard after the copy holds on exactly the executions that stopped there.
The term carries $\theta.\mathsf{given}$ because the oracle reads it (\appref{app:dynamic}): two copies of one statement that received different indices are two different values.
The same three rules execute a statement that is not modeled (\cref{def:analysis}), at the effect summary its $\CopySite$ item carries (\cref{sec:classification}).

\paragraph{Producer-references.}
Where a rule binds $\hat\rho[x \dmap s]$ it binds $\hat\rho[x \dmap (s, \mathit{producers})]$, and every term read takes $.\mathit{term}$.
$\rname{S-Gen}$ and a $\tyspan$- or collection-returning $\rname{S-FFIAssign}$ construct a family, so $\mathit{producers} = \{F\}$ (the rule's own family); a $\tybool$-returning $\rname{S-FFIAssign}$ binds a guard, not a span.
$\rname{S-Build}$ and $\rname{S-Gather}$ create no family; each appended or collected element carries its own $\mathit{producers}$.
$\rname{S-If}$'s $\mathsf{merge}$ sets $\mathit{producers}(x) = \hat\rho_1(x).\mathit{producers} \cup \hat\rho_2(x).\mathit{producers}$, even when the ${\equiv_E}$ term-collapse fires.
A literal, an input, or a $\detachop$ forms a per-site root family (one per construction site / input-binding identity), so $\mathit{producers} = \{\text{that root family}\}$.
$\rname{S-Asgn}$ / $\rname{S-Cons}$ dispatch on $\sem{e}$'s form: a construction sets its $\mathit{producers}$ as above; an alias, $\mathsf{index}(x, k)$, tuple construction, or projection copies the operand's.

A construct with no rule (a generation- or branch-varying loop bound, a nonlinear or data-dependent index, or an observation inside a $\gatherkw$ body), or one the recognizer refuses, such as a bare $\stopkw$ in a loop body that is not an early exit ($\rname{R-Stop}$, $\rname{R-Exit}$, \appref{app:recognized}), is outside the recognized fragment.
The statement holding it is bounded or copied (\cref{def:analysis}), priced by its bounds or by a symbol rather than refused.

\subsection{The execution summary}
\label{app:symbolic:trace}

Applying \cref{app:symbolic:rules} to every statement of $P$ yields its whole-program execution summary $T_P$: a finite, ordered, \emph{tree}-structured record (loops, $\gatherkw$ bodies and concurrent blocks nest), the single artifact both analyses read.

\[
\begin{array}{r@{\;}c@{\;}l@{\hspace{6pt}}l}
	\mathsf{Summary} & = & \text{ordered } [\,\mathsf{Item}\,] & \\[2pt]
	\mathsf{Item}  & = & \Generation(\lguard, s) & \text{a generated span built under } \lguard \\
	               & \mid & \FFIResult(\lguard, s) & \text{an FFI-result root span (decode-free)} \\
	               & \mid & \RootConstruct(\lguard, s) & \text{a literal, input, or } \detachop \text{ root (materialize-only)} \\
	               & \mid & \Emititem(\lguard, \mathit{observed}) & \text{an observation event} \\
	               & \mid & \CopySite(\lguard, \theta) & \text{a copied statement's site (span-free)} \\
	               & \mid & \Directiveitem(\lguard, \freeop(u)) & \text{a } \freeop \text{ at the point it runs} \\
	               & \mid & \Armsitem(S_{\mathsf{then}}, S_{\mathsf{else}}) & \text{which span-producing items each arm built} \\
	               & \mid & \Loopitem(k, [0, b), \mathsf{Summary}) & \text{summarized loop over } [0, b) \\
	               & \mid & \Gatheritem(k, [0, b), \mathsf{Summary}) & \text{concurrent map over } [0, b) \\
	               & \mid & \multicolumn{2}{@{\;}l}{\Blockitem(O, [\mathsf{Summary}, \ldots, \mathsf{Summary}]) \hspace{6pt} \text{a concurrent block's statements, with } O}
\end{array}
\]

\noindent Here $s$ is a span term (\cref{app:symbolic:terms}), $\mathit{observed}$ the sequence of values an $\obskw$ statement observed (\rname{S-Observe}), and $\lguard = g \wedge \neg h$ the live guard, a boolean term of the guard grammar $g$ (\cref{app:symbolic:terms}).
A bound $b$ is an affine form $\sum c_i \cdot p_i + c_0$ over the input-shape parameters \emph{and} the enclosing indices, so nested $\Loopitem$ / $\Gatheritem$ carve a general \emph{parametric polytope} (e.g. a triangular $\rangekw(i)$), not only a box; a concrete constant bound is never a $\Loopitem$ ($\rname{S-For-unroll}$ inlines it), so every $\Loopitem$ bound is symbolic.
An $\FFIResult$ and a $\RootConstruct$ share the $(\lguard, s)$ shape of a $\Generation$ but are distinct, decode-free constructors, and like $\Generation$ take their loop/gather context from nesting.

\paragraph{Instantiation.}
To \emph{instantiate} a summary at an input $\iota$ against a \SpanLM\ $M$ is to iterate its items in order, under a valuation $\nu$ of the summary's symbols that starts as $\iota$.
An item whose live guard is false under $\nu$ is skipped.
Otherwise:
\begin{itemize}
	\item A $\Generation$ item gives its term the span $M$ generates for it.
	\item An $\Emititem$ item appends the values of its observed terms to the output.
	\item A $\CopySite$ item runs its statement against $M$ (\cref{app:dynamic}) from the values of the variables $\theta$ declares read, and appends the run's output.
	Each $\mathsf{copy}$ term of that site then has the value the run left at its variable.
	If the run ends the program, the instantiation ends there, with the run's ending.
	\item A $\Loopitem(k, [0, b), S)$ item instantiates $S$ once for each $k$ from $0$ below the value of $b$, in order.
	A $\Gatheritem$ item does the same, and the outputs of its iterations may interleave in any way that keeps each iteration's own order.
	A $\Blockitem$ item instantiates its summaries in the order listed.
	\item Every other item leaves the output unchanged.
\end{itemize}
The outcome is the output, ended by a stop where the summary's halt guard holds under $\nu$, and completed otherwise.

Three points fix how the consumers read $T_P$.
\begin{itemize}
	\item \textbf{Events, not spans.}
	An entry is a program \emph{point}, not a unique span: families are formed \emph{per site} (one per $\Generation$, $\FFIResult$, or $\RootConstruct$), so two distinct sites are distinct families even when ${\equiv_E}$-equal (literal and input roots included), since the runtime allocates a fresh location per construction (\cref{app:runtime}).
	One span may still have several use-sites.
	\item \textbf{Branches flatten into guards.}
	A conditional contributes no event of its own: $\rname{S-If}$ concatenates both branches, each entry carrying its branch in $\lguard$ ($g \wedge \varphi$ versus $g \wedge \neg\varphi$), and appends one $\Armsitem$ item, which is not an event.
	A $\stopkw$ is just the $\neg h$ part of $\lguard$.
	What the arms exclude each other on is recorded rather than re-derived: $\Armsitem$ names the span-producing items each arm built, the residency data structure carries the families they become, and the costs maximize over a conditional's arms rather than summing them (\S\ref{app:cost-branch}), without intersecting the per-family count with the branch guard.
	\item \textbf{$\Loopitem$ and $\Gatheritem$ are structurally identical and differ in residency cost.}
	A $\Loopitem$ is sequential, so its peak is the $\max$ over its domain; a $\Gatheritem$ runs its iterations co-resident, so its peak is the $\mathrm{sum}$.
\end{itemize}

The summary is \emph{neutral}; each analysis keeps one projection.
\begin{itemize}
	\item The \textbf{observation projection} keeps the emit entries in order, a $\Blockitem$ item's in the written order of its statements, giving the guarded observation sequence $\gem{P}$ (\cref{app:symbolic:emit}); the compiler checks refinement on $\gem{P}$ rather than on an execution.
	\item The \textbf{residency analysis} keeps the span families (generations with their scopes, FFI-results, and \RootConstruct{}s), the dependency graph (an edge from each span to each member of its scope), the $\CopySite$ items, whose symbols the cost figures carry (\S\ref{app:cost-metrics}), the $\Directiveitem$ items, whose timestamps credit the gaps (\S\ref{app:cost-runpos}), and thence the spans that must be held at once (\S\ref{app:cost-workingset}), lifetimes, and sizes.
\end{itemize}

\subsection{The emit sequence}
\label{app:symbolic:emit}

The \defterm{guarded observation sequence} $\gem{P}$ is the summary's observation projection: its observation-bearing entries kept in order, each carrying a \emph{live guard} $\lguard$ (the condition under which it fires).
An entry of $\gem{P}$ is one of two shapes:
\begin{itemize}
  \item a \defterm{single event} $(\lguard, \mathit{observed})$, one observation (summary item $\Emititem$).
  Its $\mathit{observed}$ is the sequence of values the $\obskw$ statement observed, each a content or a boolean, and empty where it read nothing.
  A straight-line observation has $\lguard = \truekw$; a conditional one, or one a $\stopkw$ can cut short, has a non-trivial guard.
  \item a \emph{family} $(\lguard, e(\cdot), D)$, a closing pass $\mathtt{for}\ k\ \mathtt{in}\ \rangekw(\lenkw(w))\!:\ \obskw(w[k])$ (summary item $\Loopitem$), the readout of a finished array.
  $D$ is the array's index domain: for a single-loop build the interval $\{k : 0 \le k < b\}$ with $b$ an input-shape length; for a nested build the parametric polytope of the index tuples $x = (x_1, \dots, x_d)$ of the build's loop nest, outermost first (\cref{app:recognized}).
  It stands for the events observing $e(x)$ for $x \in D$ in lexicographic order of $x$; the whole family fires under the one guard $\lguard$.
\end{itemize}
The \defterm{realized stream} $\realized{\gem{P}}$ on a given input is the events whose guard holds, in order: a single event contributes its $\mathit{observed}$; a family contributes $[e(x)]$ for each $x \in D$ in lexicographic order of $x$, one flat sequence, however the entries chunk it.

\section{Cost semantics and resource bounds}
\label{app:cost}
The two metrics are the runtime's $\peakkv$ and $\redprefill$ (\cref{app:runtime}), which the runtime defines over an actual execution. This section computes the bounds $\peakkvhat$ and $\redprefillhat$ on them statically from the summary.

\subsection{The residency data structure}
\label{app:cost-residency}

The keep-or-free decision is made per gap.
A \defterm{token-action} (a prefill or a decode) is the only operation that runs the LM and, by the cost-accounting assumption, the sole unit of cost; every other operation is instantaneous and free.

The analysis first forms the \emph{families} from the summary.
Each $\Generation$ site gives a family $F$: its context is the enclosing $\kw{loop}$/$\gatherkw$ path (each level's index, affine bound, and $\kw{concurrent}$ flag), its domain $\dom(F)$ the polytope those bounds carve, narrowed by its guard as below, its members the one span location $F_k$ decoded at each index tuple $k \in \dom(F)$, its guard $\lguard$, and its size by span kind (\S\ref{app:cost-sizes}).
One decode is counted per member.
An FFI site returning a $\tyspan$ or a collection of spans, a literal, and an input binding each likewise form a family keyed \emph{per site}; these are decode-free (decode length $L(F, k) = 0$), sized by span kind (\S\ref{app:cost-sizes}), and merged with no other site.
A collection-returning site's family has one member per call, which stands for the whole collection and is sized at $\mathsf{max\_size}(f)$, the bound on the collection's total length: a read of any of its spans reads that member, and a $\freeop$ of one of its spans cuts a gap of that member but is credited no release (\S\ref{app:cost-peak}), since the collection's other spans may stay resident.

\subsubsection{A parametric timestamp}
\label{app:cost-runpos}

Every fact quantifies over the execution's occurrences (\S\ref{app:symbolic:state}).
The execution is symbolic-length, so the occurrences are ordered not by a scalar clock but by their timestamps (\cref{sec:cm-residency-model}).
Walk the summary tree, and give the occurrence $(F, k)$ the tuple interleaving, down its root-to-leaf path, the textual rank $r_j$ (a constant, fixed by program text) and the enclosing loop index $k_j$ at each of its $m$ levels,
\[
  \mathsf{pos}(F, k) \;=\; (r_0,\, k_1,\, r_1,\, \dots,\, k_m,\, r_m),
\]
occurrences ordered lexicographically by $\mathsf{pos}$, written $<_{\mathrm{lex}}$.
This order is the sequential execution order: statements in textual order, each loop iterated $k = 0, 1, \dots$, nested bodies recursed.
Comparing two timestamps takes the first component at which they differ, a constant-rank comparison or an index comparison $k_j < k_j'$, so ``$A$ precedes $B$'' expands to a lexicographic disjunction of affine conditions, never a nonlinear $i \cdot N + j$.
The \defterm{timeline} is the set of all occurrence timestamps, totally ordered by $<_{\mathrm{lex}}$ and never materialized:
\[
  \mathrm{timeline} \;=\; \{\, \mathsf{pos}(F, k) \;:\; F \in \mathrm{families},\ k \in \dom(F) \,\}.
\]

A residency directive is not an occurrence, so $\mathsf{pos}$ does not reach it; it is a $\Directiveitem$ item of the summary (\cref{fig:trace}), so the same walk assigns it the timestamp $\mathsf{timepos}(\freeop)$ from the ranks and indices on its own root-to-leaf path, ordered by the same $\le_{\mathrm{lex}}$.

\subsubsection{The dependency graph}
\label{app:cost-depgraph}

The graph records which later spans attend which earlier ones; both last uses (\S\ref{app:cost-liveness}) and the peak (\S\ref{app:cost-peak}) read it off.
A node is a family $F$; a directed edge $F' \to F$ records that a member of $F'$'s scope was produced by $F$.
Each scope member carries a producer-reference $\mathsf{producers}$, a set of $\mathrm{FamilyId}$s; the analysis emits one edge $F' \to G$ per $G \in \mathsf{producers}$, labeled by the affine map $\alpha$ ($\mathsf{DepEdge.map}$) from $F'$'s index tuple $k'$ to the attended $G$-member's index.
A member with $\mathsf{producers} = \varnothing$ contributes no edge; a root carries $\mathsf{producers} = \{\text{its root family}\}$.
Over spans the attend relation is acyclic, a scope holding only earlier-built spans, and roots have no out-edges (edge sinks).
Over families it may have cycles: a self-edge where a generation attends an earlier member of its own family, and a longer cycle where the generations of one loop body attend one another's members.
A generation inside a loop whose scope holds the span the previous iteration built mints one family and attends it, so the analysis emits $F \to F$.
Such an edge records that a member of $F$ attends an earlier member of $F$, never that a span attends itself.

A read of a loop-carried name \emph{after} its loop attends one member, the one the last iteration built, so its edge carries the constant map to that index and not the whole family.
Four premises license that map.
The attended member must be the carried value itself rather than a term derived from it.
The family must be minted once per iteration of that loop's own index, which is serial.
The family's span must be the per-iteration carried value, so that at the end of iteration $k$ the name holds member $k$.
The loop's bound must be exactly the trip count, one affine form.
Where any premise fails the edge is map-free and reads every member.
A loop whose trip count may be zero leaves the pre-loop value bound, which the reader attends on that path, so such a read carries a second edge to the pre-loop value's families.

The map $\alpha$ is affine because the recognized fragment indexes scopes by affine expressions only.
(Running example: $V_{i,j}$ attends $C_i$ and $C_j$, two edges $V \to C$ with $\alpha = (i, j) \mapsto i$ and $(i, j) \mapsto j$.)

\subsubsection{Lifetimes and gaps}
\label{app:cost-liveness}

A member $F_k$'s \emph{lifetime} is $[\mathsf{first}(F_k),\ \text{program-end}]$, from the timestamp at which it first occupies memory to the last timestamp of the execution.
For a generation that is its construction, the timestamp of the family's construction token-action.
A foreign-call result allocates unmaterialized exactly as a root does (\cref{app:runtime}), so it takes the root case below.
A root has no construction token-action: the runtime prefills it lazily, at its first attend (\rname{RT-Root}, \cref{app:runtime}), so its \emph{first} is the lex-min over the timestamps that read it.

Materializing a span recurses into its scope and halts at what is resident (\cref{app:runtime}), so a generated span, which is allocated unmaterialized and built at its first attend, reads its own scope at its construction, where the decode attends it, and again wherever that first attend may fall.
The \defterm{read occurrence}s of $F$, the timestamps at which a member is attended, carry the map that says which member each one reads:
\begin{align*}
  \operatorname{reads}(F) \;=\;& \{\, (F', k', \alpha, \mathsf{pos}(F', k')) \;:\; E \,\} \\
  \cup\;& \{\, (F', k', \alpha, p) \;:\; E,\ F' \text{ generated},\ p \in \mathsf{mayfirst}(F'_{k'}) \,\} \\
  \cup\;& \{\, (\chi, k', \alpha, \mathsf{pos}(\chi, k')) \;:\; \chi \text{ a } \CopySite \text{ item},\ k' \in \dom(\chi),\ \alpha \in \mathsf{maps}_{\chi}(F) \,\} \\
  \cup\;& \{\, (F', k', \alpha, p) \;:\; E,\ p \in R^{F'}_{k'} \cap \mathcal{C} \,\},
\end{align*}
writing $E$ for the condition $(F' \to F, \alpha) \in \operatorname{in\text{-}edges}(F)$ and $k' \in \dom(F')$ on the first, second and fourth sets. Each $\CopySite$ item $\chi$ has a domain $\dom(\chi)$ and timestamps $\mathsf{pos}(\chi, k')$, formed as a family's are, and $\mathcal{C}$ is the set of those timestamps over all such items. $\mathsf{maps}_{\chi}(F)$ holds the maps of the edges to $F$ that the analysis would emit (\S\ref{app:cost-depgraph}) for a generation at $\chi$ whose scope held the spans of the names $\chi$'s effect summary declares read. The third set reads, at each $\CopySite$ item's timestamp, the members its names may hold, and the fourth set reads, at each timestamp in $\mathcal{C}$, the scope of every member read there (\S\ref{app:cost-recompute}).
The timestamps that read member $F_k$ are then
\[
  R^{F}_{k} \;=\; \{\, p \;:\; (F', k', \alpha, p) \in \operatorname{reads}(F),\ \alpha(k') = k \,\}, \qquad \mathsf{firstattend}(F_k) \;=\; \operatorname*{lex\text{-}min}\ R^{F}_{k},
\]
\[
  \mathsf{mayfirst}(F_k) \;=\; \{\, p \in R^{F}_{k} \;:\; \text{no read of } F_k \text{ is certain at } p \,\}.
\]
Here $\operatorname*{lex\text{-}min} \emptyset = +\infty$, so a generated family nothing attends is never built and contributes no second occurrence.
The tuples of $\operatorname{reads}(F)$ at timestamps in $\mathcal{C}$ are the least ones satisfying these equations.

A read $r$ of $F_k$ is \emph{certain at} a timestamp $p$ when $r <_{\mathrm{lex}} p$, every loop enclosing $r$ encloses $p$, every arm enclosing $r$, of a conditional or of a $\gatherkw$, encloses $p$ at the same iteration of each loop around that arm, and the name $r$ reads carries $F$ as its sole producer ($\mathit{producers} = \{F\}$, \cref{app:symbolic:rules}), so $r$ runs on every execution that reaches $p$ and reads $F_k$ on every such execution.
A read whose timestamp is in $\mathcal{C}$ is certain at no timestamp.

A $\gatherkw$'s arms are in the arm condition because $<_{\mathrm{lex}}$ is not execution order across them: the arms run unordered, so a read in one arm need not precede a read in a later-numbered one in time.
Were an earlier arm's read certain at a later arm's timestamp, a $\freeop$ placed in the earlier arm after that read would evict the member before the later arm's read ran, and that read would re-prefill a span the definition had just read as covered.

The first attend may fall at any read no earlier read is certain at, which on unconditional code at one loop depth with no $\CopySite$ item is the lex-least read alone, recovering $\mathsf{firstattend}$.

A $\Generation$ item's later attend of a span already built needs no occurrence of its own.

A member's \emph{last use} is the last read of its KV, a lex-max over its read occurrences, and $\mathsf{first}$ a lex-min over the same:
\begin{align*}
  \mathsf{first}(F_k) &\;:=\;
    \begin{cases}
      \mathsf{firstattend}(F_k) & F \text{ a root or foreign result},\\
      \mathsf{pos}(F, k) & \text{otherwise},
    \end{cases} \\
  \mathsf{lastuse}(F_k) &\;:=\;
    \begin{cases}
      \operatorname*{lex\text{-}max}\ R^{F}_{k} & R^{F}_{k} \neq \emptyset,\\
      \mathsf{first}(F_k) & R^{F}_{k} = \emptyset.
    \end{cases}
\end{align*}
We adjoin $+\infty$ above every timestamp in $\le_{\mathrm{lex}}$.
A root or foreign result nothing ever reads therefore has $\mathsf{first} = \mathsf{lastuse} = +\infty$, an empty lifetime and no gaps: the execution never materializes it and it carries no decision.
A generated family nothing reads still enters at its construction, where the decode occupies its tokens, so its lifetime is the single timestamp $\mathsf{pos}(F, k)$ followed by one gap to program-end, which the optimizer may free at once.

$\dom(F)$ is the polytope its enclosing bounds carve, narrowed by the family's guard $\lguard$, and the index tuples at which a read or a $\freeop$ directive of $F$ runs are narrowed alike by that read's or directive's own guard. Once its negations are pushed inward, a guard narrows a domain only through its top-level conjuncts that combine comparisons of affine expressions by $\neg$, $\wedge$ and $\vee$. Such a conjunct removes only index tuples at which it is false, so a domain is a finite union of polytopes.

Within a lifetime the decision is made over \emph{gaps}, not timestamps.
$F$'s use-sites (its construction site and the site of each read occurrence, $O(\text{program-size})$ of them, shape-free) cut the lifetime in timestamp order into the intervals between consecutive uses.
A gap is one of: between two distinct use-sites; a loop back-edge (one use-site revisited each iteration); or the \defterm{final gap}, from the last use to program-end.

Freeing a final gap forces no re-prefill through $F$'s own read occurrences, $\mathsf{reprefill} = 0$, in a serial execution: none of them lies at the gap's end, program-end.
Inside a \defterm{parallel occurrence} it may force one.
A parallel occurrence is a $\gatherkw$ or a concurrent block at one iteration of each loop or $\gatherkw$ enclosing it.
Its arms are the $\gatherkw$'s iterations or the block's statements, and two of them are \emph{unordered} when they are distinct iterations, or statements neither of which is ordered after the other (\cref{app:syntax}).
A free in one of two unordered arms may precede a read of the same span in the other, which re-prefills it.
A free inside an arm need not sit in a gap at all: where it precedes the member's first use in template order it sits in none, so nothing would be cut or charged, although a sibling arm's read may run before it and be evicted by it.

So a contested member's in-arm free is attributed to the gap from its last use in or before the \emph{outermost} parallel occurrence that holds the free in an arm and contests the member, running to the member's next use after that occurrence.
That gap is the one any arm's read may find evicted, and the free is attributed to that gap rather than to whichever one it syntactically sits in.
Reading that occurrence as the innermost one would under-count where two nested occurrences both contest the member: a read in a sibling arm of the enclosing occurrence lies neither in an arm of the inner one nor at the inner gap's end, so the rebuild it forces would be charged nowhere.
Once contested, the gap is charged $\mathsf{rebuilt}$ per read occurrence in any arm (\S\ref{app:cost-recompute}), which is sound because at worst every such read finds the span evicted by a sibling.

Each gap is $(\mathsf{frm}, \mathsf{to})$, $\mathsf{frm}$ just after a use and $\mathsf{to}$ the next use (program-end for the final gap), both timestamps parametric in the enclosing index.
The gaps are the optimizer's decision space: one binary per $(\text{family}, \text{structural gap})$, uniform across the iterations a gap spans, re-prefilling at $\mathsf{to}$ if freed.

\subsubsection{Working sets}
\label{app:cost-workingset}

A token-action reads its scope and writes its output, all of which must be resident at that instant; freeing any of them there forces an immediate re-prefill, so they are the step's \defterm{working set}, which no schedule may evict.
At a generation occurrence $(F, k)$ the working set $\mathrm{ws}(F, k)$ is the scope members plus the output:
\begin{align*}
  \mathrm{ws}(F, k) &= \mathrm{scope}(F, k) \cup \{\, \mathrm{output}(F, k) \,\}, \\
  \mathrm{scope}(F, k) &= \{\, (G, \alpha(k)) \;:\; (F \to G, \alpha) \in \operatorname{out\text{-}edges}(F) \,\}, \\
  \mathrm{output}(F, k) &= F_k,
\end{align*}
of size the sum of the distinct members' sizes, $\mathsf{size}(\mathrm{ws}(F, k)) = \sum_{m \in \mathrm{ws}(F, k)} \mathsf{size}(m)$.
A root or FFI-result family has empty scope, so its working set is its output alone, $\mathrm{ws}(F, k) = \{\, F_k \,\}$.

\subsubsection{Span sizes}
\label{app:cost-sizes}

Each span's size, its length in KV tokens, is read off its kind:
\[
  \mathsf{size}(F, k) \;=\;
  \begin{cases}
    \text{a constant string length} & F \text{ a literal,} \\[2pt]
    \operatorname{len}(\operatorname{tokenize}(\mathit{content})) & F \text{ an input,} \\[2pt]
    \min(\mathsf{cap}(F, k),\ L_{\max}) & F \text{ generated}, \\[2pt]
    \mathsf{max\_size}(f) & F \text{ an FFI-result}, \\[2pt]
    \mathsf{size}(s) & F \text{ a } \detachop(s) \text{ or a member read of } s, \\[2pt]
    \mathsf{size}(s_1) + \mathsf{size}(s_2) & F \text{ a composition } s_1 + s_2, \\[2pt]
    \max(\mathsf{size}(s_1), \mathsf{size}(s_2)) & F \text{ a branch merge}, \\[2pt]
    \mathsf{assigned}_r & \begin{tabular}[t]{@{}l@{}}$F$ a value a bounded or copied\\ statement $r$ assigns to a name.\end{tabular}
  \end{cases}
\]
Write $L(F, k)$ for the generated case, the decode length of member $k$.
A branch merge takes the larger arm (\S\ref{app:symbolic} gives the $\mathsf{ite}$ term).

A value a bounded or copied statement assigns to a name has no size the analysis can compute, no rule of the symbolic semantics having summarized how that statement built it, so it is sized at an unknown of its own, $\mathsf{assigned}_r$, the token length of the longest span the statement assigns to a name, read at the values the execution determines.
$\mathsf{assigned}_r$ is a new symbol of the bound, as a copied statement's unknowns are (\cref{sec:cost-model}), so the case never under-counts.
A closure over the spans the statement's summary admits it may reach would not serve, since the statement may compose a reached span into a longer whole: a copied statement whose text is $x = a + a$ allocates nothing, while a $\detachop$ of $x$ re-roots twice the tokens of $a$.

An input span's length is left symbolic, one \defterm{size parameter} ($\mathrm{ShapeParam}$) per span.
It is the token count $\operatorname{len}(\operatorname{tokenize}(\mathit{content}))$ of the span's content under the model's tokenizer $\operatorname{tokenize}$.
An input collection carries one such symbol, valued at the length of its longest span and shared by every span it holds, so its bulk is that symbol times the number of spans it holds, which for a collection of spans is its element count; spans of unequal length are not distinguished.
A collection whose elements are themselves collections of spans bounds that number by its element count times $\operatorname{len}(\mathit{xs}[*])$, the length of its longest element, which the shape records because a single element's length has no finite description in it.
Both resolve to concrete counts at evaluation ($\mathsf{eval}$) from the \defterm{input-size profile}, the concrete element counts and content lengths of a given input.

A generated span's length is not known statically, so it is sized at the most tokens it can hold: the runtime stops a decode at its generation's output cap, if it has one (\rname{RT-Gen-Start}, \S\ref{app:runtime}), and the model emits at most $L_{\max}$ tokens at a call.
$\mathsf{cap}(F, k)$ is the output cap the generating $\genop$ carries, $+\infty$ where it carries none, so a generation without one is sized by $L_{\max}$ alone.
An output cap above $L_{\max}$ buys nothing, hence the $\min$.
The cap is one constant per site, so $\mathsf{cap}(F, k)$ does not vary with the shape or with $k$.
An FFI-result's length is the declared foreign cap $\mathsf{max\_size}(f)$, which for a collection result bounds the total length of its spans.
A literal's or input's decode length is $L(F, k) = 0$, so a root weights $\peakkvhat$ and the working sets but never the generation-decode count.

\subsection{The cost metrics}
\label{app:cost-metrics}

$\peakkvhat$ and $\redprefillhat$ are built from counts of index tuples, sizes and terms for each bounded or copied statement, combined by sums, products and maxima.
At the shape observed at JIT time, every shape parameter has a value, so the analysis counts each domain's index tuples there.

A re-prefill of $F$ rebuilds not only $F$ but any freed scope span, recursing up the dependency graph and halting at the first resident span (a held KV is reused as-is).
Write $\mathsf{closure}(F)$ for what one re-prefill of $F$ rebuilds: $F$ together with the spans in $\mathit{cut}$ reachable up its scope, a value a bounded or copied statement $r$ assigned to a name among them at $\mathsf{assigned}_r$, cut at that resident frontier.

Two further $\mathrm{Cost}$ fields are constant in the freed set, the generation decodes and the one-time first prefill.
The first is $\gendecodeshat = \sum_F \sum_{k \in \dom(F)} L(F, k) + \sum_r \mathsf{decodes}_r$.
The second, $\firstprefillhat$, is the summed size of every novel span read at least once, prefilled once at its first attend, a generated span included, since its decode leaves no cache that attend can use, plus $\mathsf{framing}$ once per model call, since a backend prefills each call's framing from scratch, plus $\sum_r \mathsf{alloc}_r$ over the bounded and copied statements, since its own execution prefills what such a statement allocates.
Reading that allocation here charges one prefill for each token the statement builds, its own calls' framing among them (\S\ref{app:cost-peak}), while the spans it reads from around it are novel spans read at least once already (\S\ref{app:cost-recompute}); what it rebuilds inside itself is $\mathsf{refill}_r$, so no rebuild is counted here as well.
The \emph{work} of \cref{sec:cost-model} is their sum with the redundant prefill: $\workmhat = \firstprefillhat + \gendecodeshat + \redprefillhat$, the forward-pass total.

The \emph{latency} of \cref{sec:cost-model} reads the same decode count along the longest chain rather than over the whole execution, $\latencyhat = \chaindecodeshat + \roundratio \cdot \promptroundshat + \prefillratio \cdot (\firstprefillhat + \redprefillhat)$.
$\chaindecodeshat$ is $\gendecodeshat$ taken over a restricted index domain: a $\kw{for}$ level keeps all of its iterations, since the program orders them, while a $\gatherkw$ level keeps one of them, since it orders none of them.
A $\gatherkw$ level whose index a nested bound reads keeps all of its iterations instead, because its arms then run different generation counts and no one arm stands for the longest.
A bounded or copied statement enters at the whole $\mathsf{decodes}_r$ it enters $\gendecodeshat$ at.
$\promptroundshat$ is $\chaindecodeshat$ taken with every generation at length one, since a generation issues one forward ahead of its decode steps and concurrent generations share it, as they share a decode step.
The two prefill counts enter whole rather than along the chain, because concurrent prefills are packed into one forward: that forward costs a round whatever it holds, which $\roundratio$ charges, and a little more for the tokens it holds, which $\prefillratio$ charges.

Here $r$ ranges over the bounded and copied statements (\cref{def:analysis}) and $\mathsf{decodes}_r$ is the generation decodes $r$ performs, summed over its index domain as $\mathsf{alloc}_r$ is (\S\ref{app:cost-peak}).
For a bounded statement it is $L_{\max}$ times the bound on its generations, since its class bounds how many generations it performs but not how long each one is.
For a copied statement it is a symbol.
The sum over families omits them, since such a statement mints no family.

\subsubsection{The peak ($\peakkvhat$)}
\label{app:cost-peak}

\emph{The most KV the device holds at any one timestamp of the execution.}
At a timestamp $p$, a family $F$ contributes its members resident at $p$, the set $\mathsf{res}_F(p)$, and it contributes the tokens they hold:
\begin{align*}
  \mathrm{RKV}(p) &\;=\; \sum_{F} \mathsf{tokens}_F(\mathsf{res}_F(p) \cap \mathsf{shared}_F) \;+\; \sum_{b} E_b(p)
    \;+\; \sum_{r\,:\,\mathsf{pos}(r)\, \le_{\mathrm{lex}}\, p} \mathsf{alloc}_r, \\
  \mathsf{tokens}_F(X) &\;=\; \sum_{k\, \in\, X} \mathsf{size}(F, k), \\
  \mathsf{res}_F(p) &\;=\; \{\, k \in \mathsf{begun}_F(p) \;:\; \mathsf{present}_{F,k}(p) = 1 \,\}, \\
  \mathsf{begun}_F(p) &\;=\; \{\, k \in \dom(F) \;:\; \mathsf{first}(F_k) \le_{\mathrm{lex}} p \,\}.
\end{align*}
Here $\mathsf{shared}_F$ is the set of members of $F$ private to no arm of any conditional occurrence.
$E_b$ is the branch maximum of \S\ref{app:cost-branch} over conditional occurrence $b$'s arms, which is where a member private to one arm is counted (both are written down in that section).
$\mathsf{alloc}_r$ counts the tokens a bounded or copied statement $r$ allocates (\cref{def:analysis}) together with the framing its own model calls hold, which stand from its timestamp to program-end because no release credits them.
That count is a total over the statement's own execution and not a peak.
For a bounded statement those tokens are the bound on its root tokens plus $L_{\max}$ for each generation its class allows, since the root-token bound covers its roots alone and the class does not bound how long each generation is.
Such a statement under enclosing loops or $\gatherkw$ indices runs once per index tuple of its index domain, and $\mathsf{alloc}_r$ sums over that domain exactly as $\mathsf{begun}_F$ is counted, since nothing releases what one iteration allocated before the next allocates again.
The framing in it is one per call.

Where a family's members share one size the inner sum is that size times the \defterm{member count} $\mathsf{count}_F(p) = \lvert \mathsf{res}_F(p) \cap \mathsf{shared}_F \rvert$, which is the common case.

$\mathrm{RKV}$ rises only at an \emph{entry}, where the analysis places a span's entry into the resident set (its construction for a generation, an over-count by \S\ref{app:cost-liveness}; its first attend for a root or a foreign-call result; or a re-prefill that re-materializes an earlier-freed span), and falls only where a span leaves; between two consecutive entries it only falls.
So the maximum of $\mathrm{RKV}$ over the timeline is reached at an entry.
Write $\mathcal{E}$ for the set of entries: each generated member's construction timestamp $\mathsf{pos}(F, k)$, $k \in \dom(F)$, each gap's re-prefill timestamp $g.\mathsf{to}$, and each timestamp $\mathsf{pos}(\chi, k)$ in $\mathcal{C}$ (\S\ref{app:cost-liveness}), which for the item $\chi$ of a bounded or copied statement $r$ is $\mathsf{pos}(r)$.
A root or foreign-result family has no construction token-action, so it needs no entry of its own: it becomes resident at its first attend, already an entry.
A bounded or copied statement's timestamp (\cref{def:analysis}) is an entry too: the spans it reads become resident there (\S\ref{app:cost-recompute}) and its $\mathsf{alloc}_r$ stands from there on, so a body whose one statement is bounded or copied has that entry and no other.

A directive \emph{credits} a gap $g$ with a release when it frees $g$'s span at a timestamp inside $g$ and no execution can reach $g$ without executing it.
No directive inside an arm of a parallel occurrence credits a gap the arms \emph{contest} against it.
The arms contest a gap against a directive in one of them when an arm unordered with that one \emph{touches} the gap's span in the same occurrence, a read and a $\freeop$ counting alike as a touch, since the two arms run unordered and either touch may come last.
A gap is \emph{contested} when the arms of a parallel occurrence contest it against a directive that cuts it.
Crediting governs the release timestamp alone.
Write $\mathit{cut}$ for the gaps the program's directives cut, credited or not, and $\mathit{freed} \subseteq \mathit{cut}$ for the credited ones.
Every gap in $\mathit{cut}$ is charged its re-prefill (\S\ref{app:cost-recompute}) whether or not it earns a release, while the peak's gate reads $\mathit{freed}$ alone, so a gap in $\mathit{cut} \setminus \mathit{freed}$ counts its span resident to program-end.

A freed gap $g$ releases its span at $\max(g.\mathsf{frm}, \mathsf{timepos}(\freeop_g))$ for a non-final and a final gap alike.
Here $\freeop_g$ is the earliest directive that credits $g$, and $\mathsf{timepos}$ its timestamp (\S\ref{app:cost-runpos}).

A directive releases the members its name denotes where it runs, and for a loop-carried name those are not the whole family, so the release timestamp is per member, $\mathsf{release}(g, k)$.
Where the directive's timestamp is parameterized by $F$'s own index, a per-iteration $\freeop(x)$ or a sweep $\freeop(\mathit{xs}[i])$, it runs once per member and releases each at its own timestamp.
Where that timestamp is constant across $F$'s members, a $\freeop(x)$ placed outside the loop that bound $x$, it runs once and touches every member the name may then denote, the pre-loop value's families among them where the loop's trip count may be zero, as a read after the loop does (\S\ref{app:cost-depgraph}); it is credited a release only of a member it definitely denotes, and every other member keeps $\mathsf{release}(g, k) = \text{program-end}$.

A gap no directive credits takes $\mathsf{release}(g, k) = g.\mathsf{frm}$.
A $\freeop$ the execution may skip is credited no release at all where an execution can reach $g$ without executing $g$'s directive.
That is the case where the directive's guard is not implied by the iterations $g$ spans, or where it sits inside a loop whose trip count may be zero.
The optimizer's own guard is the affine condition for exactly the iterations $g$ spans, which is implied, so its output keeps every credit.

Call $F$ a \defterm{re-prefiller} when some gap $g$ of $F$ in $\mathit{cut}$ may be rebuilt, which is either a non-final gap, where the execution rebuilds $F$ at $g.\mathsf{to}$, or a contested gap, final or not, where an arm's read may find the span a sibling arm freed.
Write $\mathsf{rb}(g)$ for where that rebuild may fall, $g.\mathsf{to}$ in the first case and the first read of $F$ in any arm of the occurrence in the second, where a cascade rebuilds $H$ too when $H \in \mathsf{closure}(F)$ for such a gap of some re-prefiller $F$, which may be $H$ itself where the gap is that of another member.
A contested gap belongs here because it is already a rebuild on the work axis, where even a final one takes $\mathsf{reprefill}$'s second case below, and a rebuild charged in work must be charged in residency too.
The re-prefill rebuilds $H$ there, and under an unbounded budget nothing evicts it again, so $H$ is resident at \emph{every} entry at or after $g.\mathsf{to}$, whichever gap of $H$ covers that entry and whether or not the program freed it.
For a member $H_k$ and a timestamp $p$ in its lifetime, write $g_{H,k}(p)$ for the gap of $H_k$ that contains $p$; there is none where $p$ is a use of $H_k$.
The member is \emph{present} at $p$ when the \defterm{residency gate} $\mathsf{present}_{H,k}(p)$ is $1$, where
\begin{align*}
  \mathsf{present}_{H,k}(p) \;=\; \max\Bigl(\,&[\,g_{H,k}(p) \text{ is none or} \notin \mathit{freed}\,],\quad [\,p <_{\mathrm{lex}} \mathsf{release}(g_{H,k}(p), k)\,],\\
  &\max_{g'}\ [\,g' \in \mathit{cut}\,] \cdot [\,H \in \mathsf{closure}(F_{g'})\,]\,\Bigr).
\end{align*}
The inner maximum is over the gaps $g'$ of members other than $H_k$ that are rebuilt at or before $p$, $\mathsf{rb}(g') \le_{\mathrm{lex}} p$, and $\max \emptyset = 0$; where $g_{H,k}(p)$ is none, the second indicator is $1$, as the first is.

The peak is the largest resident total over the entries, taken against the bound $A_o$ of each $\gatherkw$ occurrence $o$ (\S\ref{app:cost-gather}) and the bound $A_c$ of each phase occurrence $c$ of a concurrent block (\S\ref{app:cost-block}):
\[
  \peakkvhat \;=\; \max\Bigl(\,\max_{o}\ A_o,\ \ \max_{c}\ A_c,\ \ \max_{p\, \in\, \mathcal{E}}\ \bigl[\,\mathrm{RKV}(p) \;+\; \mathsf{framing} \cdot \mathsf{calls}(p)\,\bigr]\Bigr).
\]
Here $\mathsf{calls}(p)$ is the number of model calls in flight at $p$, each holding one framing for its own duration.
Concurrent indices collapse onto one instant exactly as the member counts do, so calls that run at once are summed.
It counts the calls the summary has in flight, so a bounded or copied statement's own calls are not among them: such a statement is one item, and what its calls hold is part of its contribution rather than of $\mathsf{calls}$ at its timestamp.
All three maxima take $\max \emptyset = 0$, so a program with no entry and no $\gatherkw$ has peak $0$, and such a program holds no bounded or copied statement either.

\subsubsection{The recompute cost ($\redprefillhat$)}
\label{app:cost-recompute}

\emph{The total tokens re-prefilled to re-acquire spans freed across their gaps, including the cascade.}
Holding a span across a gap recomputes nothing, so a gap no directive cuts contributes zero; freeing one pays to rebuild its whole closure.
For a gap $g$ of family $F$, $\mathsf{reprefill}[g]$ counts the read occurrences (\S\ref{app:cost-liveness}) freeing $g$ forces, one per occurrence that lands at the gap's end.
Write $r.p$ for the timestamp of an occurrence $r$.
Let $\mathit{end}(g) = \{\, r \in \operatorname{reads}(F) : r.p = g.\mathsf{to} \,\}$.
Let $\mathit{arm}(g)$ be the set of the $r \in \operatorname{reads}(F)$ whose $r.p$ lies in an arm of the outermost parallel occurrence holding $g.\mathsf{frm}$ in an arm:
\[
  \mathsf{reprefill}[g] \;=\;
    \begin{cases}
      \#\,\mathit{end}(g) & \text{outside every arm},\\
      \#\bigl(\mathit{arm}(g) \cup \mathit{end}(g)\bigr) & \text{in an arm, contested},\\
      0 & \text{in an arm, final, uncontested},\\
      \#\,\mathit{end}(g) & \text{in an arm, otherwise},
    \end{cases}
\]
Counting occurrences rather than members is what makes a back-edge gap cost one re-prefill per later read rather than one in total.
Each condition tests where $g.\mathsf{frm}$ sits, not $g.\mathsf{to}$, so a \emph{final} gap whose free sits inside an arm and which the arms contest takes the second case even though it runs to program-end, which is the case \S\ref{app:cost-liveness} requires of it; an uncontested one takes the third, $\mathsf{reprefill}[g] = 0$, as a serial execution would.

The count $\#\bigl(\mathit{arm}(g) \cup \mathit{end}(g)\bigr)$ is fixed by the shape, since a $\gatherkw$'s arms are an index polytope and a concurrent block's are its statements, which the program text fixes.

Each such re-prefill rebuilds $\mathsf{closure}(F)$, so $\redprefillhat$ sums, over the gaps the program's directives cut, the re-prefill count times the closure size, and adds what each bounded or copied statement re-prefills inside itself:
\begin{align*}
  \redprefillhat &\;=\; \sum_{g\, \in\, \mathit{cut}} \mathsf{reprefill}[g] \cdot \mathsf{rebuilt}(g) \;+\; \sum_{r} \mathsf{refill}_r, \\
  \mathsf{rebuilt}(g) &\;=\; \sum_{H\, \in\, \mathsf{closure}(F_g)} \mathsf{tokens}_H(\mathsf{reach}_H(g)),
\end{align*}
Here $F_g$ is the family of $g$.
$\mathsf{reach}_H(g)$ is the set of $H$'s members one re-prefill at $g$ rebuilds, each attend-edge's map $\alpha$ evaluated at the re-prefilled member's index.
$\mathsf{refill}_r$ is what a bounded or copied statement re-prefills inside itself, summed over its index domain: for a bounded statement one rebuild of every span it may attend and of every span those attend, transitively, per generation it performs (\cref{def:analysis}), and for a copied statement a symbol.
A re-prefill rebuilds member instances and not families, and one of them can reach several members of one freed family: a verdict over $\mathit{cs}[i]$ and $\mathit{cs}[j]$ rebuilds two members of $\mathit{cs}$, so $\mathsf{reach}_{\mathit{cs}}$ holds both there and charging the family's size once would understate the work.
Reachability is a property of the graph and the frees, while $\mathsf{reach}_H$ is fixed by the attend edges and the shape, since a decision is uniform across the iterations a gap spans (\S\ref{app:cost-peak}); so $\mathsf{tokens}_H(\mathsf{reach}_H(g))$ is a constant of the program and $\redprefillhat$ stays linear in the free-decisions for each fixed closure.
Because $\mathsf{closure}(F)$ depends on which of $F$'s scope gaps are freed, $\redprefillhat$ is \emph{multilinear} in the free-decisions, not a per-gap independent sum; the coupling is captured exactly by the ILP.

A bounded or copied statement (\cref{def:analysis}) can free a span in text the compiler does not model, so $\mathit{cut}$ carries a gap for it: one per member or value a bounded or copied statement assigns to a name that the statement may reach, the values it assigns itself included, from its timestamp to that member's or value's next read, charged exactly as a contested gap is, its re-prefill counted and no release credited.
Such a statement also \emph{reads}: at its timestamp it reads every span its summary admits, the spans its names may hold and every span those attend, transitively, which makes that timestamp a read occurrence of each such span (\S\ref{app:cost-liveness}) and each such span a novel span read at least once in $\firstprefillhat$, so a free of such a span in a gap that ends there is charged the rebuild the statement forces.

A $\freeop$ in the program, or a bounded or copied statement that may reach it, can release a value such a statement assigns to a name, so $\mathit{cut}$ carries a gap for that release too: from whichever statement may release it to the value's next read, charged as the gaps $\mathit{cut}$ already holds are, its re-prefill counted and no release credited.
Its rebuild is $\mathsf{assigned}_r$ (\S\ref{app:cost-sizes}), the length of the value itself, so $\mathsf{rebuilt}$ adds nothing above it.

A bounded statement's generations enter $\redprefillhat$ as well: each of them is charged a rebuild of every span the statement may attend and of every span those attend, transitively (\cref{def:analysis}), the spans it generates itself included, since its class says neither which of its attends find a span resident nor whether a $\freeop$ it holds released one before its next generation read it.
Each also holds a framing as any model call does, so a bounded statement carries one framing per generation its class allows, and a copied statement's three symbols carry what its own execution holds, decodes and re-prefills, framing included.

Copied text inside a modeled statement (\cref{def:analysis}) carries the same three charges at its own site, because the enclosing statement's class says nothing about text the compiler did not model: it reads every span its summary admits, it carries a gap for each member it may reach, and what it allocates and spends is its own contribution. A value it assigns to a name is sized at its own $\mathsf{assigned}_r$ for the same reason (\S\ref{app:cost-sizes}).

\subsubsection{Exclusivity: the branch max}
\label{app:cost-branch}

\emph{The resident total across the arms of a conditional, of which one runs.}
The partition is the $\gatherkw$'s, taken per member and not per family: for a conditional occurrence $b$ with arm set $J_b$ and a valuation $k \in \dom(b)$ of $b$'s enclosing indices, where $\dom(b)$ is the set of those valuations, a member is \defterm{private to} arm $j$ at $k$ when every occurrence that constructs or reads that member lies in arm $j$ at $k$, and \defterm{shared at} $b$ otherwise.
Privacy is a property of a member because a family's members need not sit under $b$'s indices at all, so a rule quantified over the members at $k$ would place a member carrying the empty index in no arm's total and charge it nowhere.
A member's private arms form one nested chain, which is what makes the decomposition of \S\ref{app:cost-peak} a partition.
A member is private exactly to the arms on the longest common prefix of the arm chains of the occurrences that touch it.
Two conditionals neither of which encloses the other share no prefix past their common ancestor, so a member touched inside both is private to an arm of neither.
The aggregation is the opposite one.
A $\gatherkw$'s arms run together, so their private totals are summed; a conditional's arms exclude each other, so their private totals are maximized.

Exclusion holds per iteration of the loops enclosing $b$, not once for the whole conditional, and taking the maximum at family granularity would be unsound.
Write $\mathsf{priv}_F(b, j, k)$ for $F$'s members private to arm $j$ of $b$ at $k$, and $\mathsf{shared}_F$ for its members private to no arm of any occurrence.
So the maximum is taken inside the enclosing index and the sum outside it:
\begin{align*}
  E_b(p) &\;=\; \sum_{k\, \in\, \dom(b)}\ \max_{j\, \in\, J_b}\ P_{b,j,k}(p), \\
  P_{b,j,k}(p) &\;=\; \sum_{F} \mathsf{tokens}_F\bigl(\mathsf{res}_F(p) \cap \mathsf{priv}_F(b, j, k)\bigr).
\end{align*}
For a nested conditional the inner occurrence's own $E$ replaces the private total over its body.

All four coordinates aggregate a conditional this way: each sums over the members shared at $b$ and takes $E_b$ over its arms.
$\peakkvhat$ reads $E_b$ at a timestamp; $\gendecodeshat$, $\firstprefillhat$ and $\redprefillhat$ read it over the whole execution, since the token actions of an arm that does not run do not happen.
A work coordinate's unit is an event and not a member, so its privacy is the event's.
A decode is private to the arm holding its timestamp.
A first prefill is private to that arm only where every read of the member it materializes lies in the arm as well, and shared otherwise.
A gap's re-prefill is private to the arms holding both of its endpoints, the longest common prefix of their arm chains as for a member above.

\subsubsection{Concurrency: the gather sum}
\label{app:cost-gather}

\emph{The resident total at an observation-free $\gatherkw$, whose iterations run concurrently.}
\S\ref{app:cost-peak} counts $\mathsf{begun}_F(p)$ at a single timestamp $p$, which is right while the execution is serial.
An observation-free $\gatherkw$ admits its iterations concurrently, so members from different iterations are co-resident though their timestamps differ.
The gather's index is flagged $\kw{concurrent}$ in $\mathsf{Family.context}$.
For a family $F$ nested under it, the resident total \emph{sums} over that index $g$ the tokens of the members whose lifetime has begun in each iteration, writing $\mathsf{begun}_{F,g}$ for those in iteration $g$, the \defterm{gather sum}:
\[
  \sum_g \mathsf{tokens}_F(\mathsf{begun}_{F,g}).
\]
The sum is a sound upper bound.
At most all iterations are resident at once, so their total is never exceeded, and it is at least the serial $\max$ of running the iterations one at a time (the memory price of admitting concurrency, $\rname{R-Gather}$).
$\peakkvhat$ (\S\ref{app:cost-peak}) consumes this sum wherever a family sits under a $\kw{concurrent}$ index.

The sum at a single timestamp reads the arms in lockstep.
They do not run that way.
The lockstep sum evaluates every arm at one timestamp, while a schedule may place each arm at the timestamp of its own maximum, and the two differ whenever the arms' maxima fall at different timestamps of the body.
The lockstep total therefore bounds a $\gatherkw$ occurrence only together with the \defterm{per-arm bound} $A_o$, defined next.
Write $J_o$ for the arm index set of an occurrence $o$, an index polytope the shape fixes, $B_o$ for the entries inside $o$'s body, and $\mathsf{calls}_o = \mathsf{fl}(o)$ for a bound on the model calls the summary has in flight at once inside $o$.
Here $\mathsf{fl}$ of a $\gatherkw$ occurrence sums $\mathsf{fl}$ over its arms, and $\mathsf{fl}$ of a phase occurrence (\S\ref{app:cost-block}) sums it over its statements.
The bound $\mathsf{fl}$ of an arm or a statement is the largest of $\mathsf{fl}$ of each $\gatherkw$ or phase occurrence nested in it and of $1$ where the summary has a model call in it outside all of them, with $\max \emptyset = 0$.
Privacy is as in \S\ref{app:cost-branch}, with the $\gatherkw$'s own arms in place of the conditional's and no $k$, since here the arm is itself an index: $\mathsf{priv}_F(o, j)$ is $F$'s members private to arm $j \in J_o$.
Put
\begin{align*}
  S_o &\;=\; \sum_{F} \mathsf{tokens}_F\Bigl(\bigl(\textstyle\bigcup_{e\, \in\, B_o} \mathsf{begun}_F(e)\bigr) \cap \mathsf{shared}_F\Bigr), \\
  P_{o,j}(e) &\;=\; \sum_{F} \mathsf{tokens}_F(\mathsf{begun}_F(e) \cap \mathsf{priv}_F(o, j)),
    \qquad P_{o,j} \;=\; \max_{e\, \in\, B_o} P_{o,j}(e), \\
  U_o &\;=\; \sum_{r\,:\,\mathsf{pos}(r)\, \le_{\mathrm{lex}}\, \max B_o} \mathsf{alloc}_r, \\
  A_o &\;=\; S_o + \sum_{j\, \in\, J_o} P_{o,j} + \mathsf{framing} \cdot \mathsf{calls}_o + U_o,
\end{align*}
each $\max$ taking $\max \emptyset = 0$.
It takes each arm at its own maximum, since the arms run unordered and no schedule synchronizes them.
It needs no second argument against the resident total at a body entry, which it already dominates: a member of $\mathsf{begun}_F$ at such an entry is either shared, hence counted in $S_o$, or private to one arm $j$, hence counted in $P_{o,j}$ at the timestamp where the lifetimes of all of that arm's privates have begun.
Its framing term counts the calls in flight and not the arms that call, because an arm holding a nested $\gatherkw$ holds one call per calling iteration of it, so a framing per calling arm would charge one where the body holds several.
Its shared term ranges over every member resident at the occurrence and not over the body's own members alone, because a span built before the $\gatherkw$ and read after it is resident throughout it and private to no arm, so a bound scoped to the body would count it in neither term.
Its allocation term $U_o$ carries the bounded and copied statements, which no other term holds: such a statement mints no family, so $S_o$ and every $P_{o,j}$ pass over it, and its own model calls are not among $\mathsf{calls}_o$ (\S\ref{app:cost-peak}).
$U_o$ is read at the body's lex-greatest entry, so it holds what the arms allocate together with what stands from before the occurrence, an allocation standing from its timestamp to program-end.

$\mathsf{begun}_F$ is monotone in the timestamp, so the union over $B_o$ is $\mathsf{begun}_F$ at the body's lex-greatest entry.
Neither $S_o$ nor any $P_{o,j}(e)$ reads the residency gate, as the gather sum above does not either, so a span a $\freeop$ evicts inside an arm is still charged.
Not gating them is also what spares the bound a rebuild term: a member released inside an arm and rebuilt later is resident again from its rebuild, which its ungated charge already covers, while a gated term would drop it at the $\freeop$ and charge nothing for that residency.
A nested $\gatherkw$ is an occurrence of its own, so its $A$ enters the maximum over occurrences (\S\ref{app:cost-peak}) directly.
The work counts are per event and independent of the arms' order, so the lockstep total stands for them unchanged.

Separately, no figure credits a contested in-arm free with a release.
Were a contested free credited, the analysis would drop a span at the timestamp the free occupies while a sibling iteration still held it, and iterations that are not in lockstep could then exceed the figure.

\subsubsection{Concurrency: the block phases}
\label{app:cost-block}

\emph{The resident total in a phase of a concurrent block, whose statements may interleave.}
A \emph{series cut} of a concurrent block is a point between two consecutive statements at which every later statement is ordered after every earlier one (\cref{app:syntax}).
A \emph{phase} is a maximal run of consecutive statements that no series cut splits, and a \emph{phase occurrence} is a phase at one iteration of each loop or $\gatherkw$ enclosing it.
A block runs its phases one after another.
The statements of one phase may interleave, while $\mathrm{RKV}$ reads them in written order.
Only a phase occurrence $c$ of two or more statements with an entry inside them takes the bound $A_c$, which counts every member resident at some point of $c$ as resident throughout $c$.
Write $B_c$ for the entries inside $c$'s statements and $e_c$ for the lex-greatest of them.
Put
\begin{align*}
  \mathsf{res}^c_F &\;=\; \{\, k \in \mathsf{begun}_F(e_c) \;:\; \mathsf{present}_{F,k}(e_c) = 1,\ \text{or}\ g_{F,k}(e_c) \in \mathit{freed} \text{ and } \freeop_{g_{F,k}(e_c)} \text{ lies in } c \,\}, \\
  \mathsf{calls}_c &\;=\; \mathsf{fl}(c), \\
  A_c &\;=\; \mathrm{RKV}_c \;+\; \mathsf{framing} \cdot \mathsf{calls}_c,
\end{align*}
where $\mathrm{RKV}_c$ is $\mathrm{RKV}(e_c)$ (\S\ref{app:cost-peak}) with $\mathsf{res}^c_F$ in place of $\mathsf{res}_F(e_c)$, in its first sum and in every $E_b$, each $\max$ takes $\max \emptyset = 0$, and $A_c = 0$ where $c$ holds one statement or $B_c$ is empty.

\subsubsection{Soundness}
\label{app:cost-soundness}

\begin{corollary}[Resource guarantee]\label[corollary]{cor:resource-guarantee}
	Let $P'$ be a \IR\ program, $\sigma$ a shape, $M$ a device budget in tokens, and the model as in \cref{thm:cost-soundness}.
	If the analysis predicts $\peakkvhat(P', \sigma, L_{\max}) \le M$, then every complete execution of $P'$ on an input of shape $\sigma$ under a budget of $M$ (\cref{app:runtime}) evicts nothing, so it coincides with an execution in the runtime without a budget and \cref{thm:cost-soundness} bounds it.
\end{corollary}

\noindent A prediction is a number, so a bound still carrying a symbol of a statement that has its own $\CopySite$ item (\cref{sec:classification}) predicts nothing to compare with $M$.

\section{The residency integer program}
\label{app:ilp}
Write $\mathcal{G}$ for the set of realizable $(\text{family}, \text{gap})$ pairs: a family bound to a program variable, at a gap that starts where the span is already resident and where a $\freeop$ of it type-checks, and that the arms of no parallel occurrence contest against a $\freeop$ placed at its start.
The pass walks the frontier one solve at a time: it solves first with no memory budget, then repeats with the budget set just below the peak the previous solve reached, until no placement fits, so each solve returns one point of the frontier (\cref{sec:opt-residency}).
Each \texttt{solve\_ilp} of that walk is the integer program
\[
\begin{array}{r@{\quad}l}
\displaystyle\min_{x,\, z,\, s,\, a,\, t} & \bigl(\redprefillhat(x, z),\ t\bigr) \ \text{ lexicographically} \\[6pt]
\text{s.t.} & t\ \ge\ T_e(x, z, s) \qquad \text{for each entry } e \\[2pt]
& a_{o,j}\ \ge\ P_{o,j}(e) \quad \text{for each } o,\ j \in J_o,\ e \in B_o \\[2pt]
& t\ \ge\ S_o + \textstyle\sum_{j \in J_o} a_{o,j} + \mathsf{framing} \cdot \mathsf{calls}_o + U_o \quad \text{for each occurrence } o \\[2pt]
& t\ \ge\ T_c(x, z, s) + \mathsf{framing} \cdot \mathsf{calls}_c \quad \text{for each phase occurrence } c \text{ that takes } A_c \\[2pt]
& t\ \le\ \mathit{budget} \\[2pt]
& z_{g,F}\ \ge\ 1 - x_g \\[2pt]
& z_{g,G}\ \ge\ z_{g,H} - x_{g_G} \qquad \text{for each edge } H \to G \\[2pt]
& s_{e,H}\ \ge\ x_{g_H(e)} \\[2pt]
& s_{e,H}\ \ge\ z_{g,H} \quad \text{for each non-final } g \text{ of a family} \neq H \text{ with } g.\mathsf{to} \le_{\mathrm{lex}} e \\[2pt]
& s_{e,H}\ \ge\ [\, e <_{\mathrm{lex}} \mathsf{release}(g_H(e)) \,],
\end{array}
\]
The variables range over $x \in \{0,1\}^{\mathcal{G}}$, $z \in [0,1]^{\mathcal{G} \times \mathcal{F}}$, $s \in [0,1]^{\mathcal{E} \times \mathcal{F}}$, $a \in \mathbb{R}^{\mathcal{O}}$ and $t \in \mathbb{R}$, and every $T_e$, $T_c$, $S_o$ and $P_{o,j}(e)$ is read as a function of $(x, z, s)$.
The pass places each $\freeop$ at the start of the gap it credits, and a lowered input program carries no $\freeop$ of its own (\appref{app:lowering}), so the release timestamp of \S\ref{app:cost-peak} is $g.\mathsf{frm}$ throughout this program and the residency gate is $x_g$ with no position of its own.
Here $x_g = 0$ inserts a $\freeop$ at gap $g$ and $x_g = 1$ keeps the span resident, so the cut set of \S\ref{app:cost-peak} is $\mathit{cut}(x) = \{\, g \in \mathcal{G} : x_g = 0 \,\}$, and $\mathit{freed}(x)$ its credited part.
That part is all of $\mathit{cut}(x)$ on this program, since $\mathcal{G}$ holds no contested gap.
$F$ is the family of $g$, and $H \to G$ ranges over the dependency graph's edges (\cref{sec:cm-residency-model}).
$g_G$ is $G$'s gap spanning $g$'s re-prefill, with $x_{g_G} = 1$ where $G$ has none.
$\mathcal{E}$ is the entry set of \S\ref{app:cost-peak}, and $\mathcal{O}$ indexes the pairs $(o, j)$ of a $\gatherkw$ occurrence and one of its arms.
$g_H(e)$ is $H$'s gap covering entry $e$, with $x_{g_H(e)} = 1$ where $H$ has no gap there, so $s_{e,H}$ is then pinned at $1$ and the gate is vacuous.

The $T_e$ are the per-entry resident totals of \S\ref{app:cost-peak}, and $S_o$, $P_{o,j}(e)$, the framing term and $U_o$ the terms of the per-arm bound of \S\ref{app:cost-gather}.
A phase occurrence has a line only where it takes $A_c$ (\S\ref{app:cost-block}), since its $A_c$ is $0$ elsewhere.
$T_c$ is the $\mathrm{RKV}_c$ of \S\ref{app:cost-block}, which reads a member's gate as $s_{e_c,H}$, or as $1$ where the $\freeop$ the pass places for $g_H(e_c)$ lies in $c$.
Each is affine in $(x, z, s)$ by the same construction, the framing because the shape fixes how many calls the body holds at once and so contributes a constant.
So the four $t$ lines are linear and together say $\peakkvhat(x, z, s) \le \mathit{budget}$.
The epigraph variables are what make the peak objective linear: $\peakkvhat$ is a \emph{maximum} over entries, $\gatherkw$ occurrences and phase occurrences, so minimizing it directly would not be, while $t \ge T_e$ at every entry, $t \ge A_o$ at every occurrence and $t \ge A_c$ at every phase occurrence, with $t$ minimized, gives $t = \peakkvhat(x, z, s)$ at the optimum.
The inner $a_{o,j}$ carry the per-arm maxima, since $P_{o,j}$ is itself a maximum over the body's entries and a maximum is not affine; one variable per arm, bounded below at each entry of the body and minimized with $t$, sits at $P_{o,j}$ at the optimum.
Without the occurrence and phase lines $t$ would bound $\max_e T_e$ alone, which \S\ref{app:cost-gather} shows a schedule can exceed, so the budget test would pass on a value of $t$ below the peak.
These carry no integrality of their own, since every $T_e$, $T_c$, $S_o$ and $P_{o,j}$ is integer-valued wherever $x$, $z$ and $s$ are.

The variables $s_{e,H}$ are the peak's stuck gate, and they are the reason a $\max$ appears there at all.
A family a cascade rebuilds is resident at every entry after the rebuild, whichever gap of its own covers that entry (\S\ref{app:cost-peak}), so an entry total must read it as resident on either ground, which is a maximum of $x_{g_H(e)}$ and the earlier $z_{g,H}$, not an affine function of them.
The two constraint families are that maximum's lower bounds.
The third is a constant, since $\mathsf{release}$ is fixed by the program text rather than by $x$, and by the placement noted above $\mathsf{release}(g) = g.\mathsf{frm}$.
Its indicator is therefore $0$ at every entry a gap of $H$ covers and $1$ at the entries where $H$ has none, which are exactly the entries $x_{g_H(e)}$ already pins at $1$.
Either way the first two constraints are the whole gate here.
Since $T_e$ and $T_c$ are non-decreasing in $s$ and $t$ bounds every $T_e$ and $T_c$ from above while being minimized, an optimum exists with each $s_{e,H}$ at its lower bounds, and $t$ is correct at that optimum.

The two costs are linear in $z$.
The auxiliary $z_{g,H} \in [0,1]$, one per possible re-read, stands for whether re-prefilling the freed span at gap $g$ rebuilds span $H$, which is exactly membership of $H$ in $\mathsf{closure}(F)$.
So the rebuilt total of \S\ref{app:cost-recompute} becomes $\sum_H z_{g,H}\, \mathsf{tokens}_H(\mathsf{reach}_H(g))$, with $\mathsf{tokens}_H(\mathsf{reach}_H(g))$ a constant of the program, and
\[
  \redprefillhat(x, z) \;=\; \sum_{g \in \mathcal{G}} \mathsf{reprefill}[g] \cdot \sum_{H \in \mathcal{F}} z_{g,H}\, \mathsf{tokens}_H(\mathsf{reach}_H(g)) \;+\; \sum_{r} \mathsf{refill}_r.
\]
A kept gap contributes nothing, since $z_{g,F} \ge 1 - x_g$ leaves every $z_{g,\cdot}$ free to sit at $0$ when $x_g = 1$.
So this sum over $\mathcal{G}$ is the bound's sum over $\mathit{cut}(x)$.

The solve reports $x$, which is binary by declaration, and the pass re-derives the cost over $\mathit{freed}(x)$ from the cost semantics (\appref{app:code-frontier}), so the auxiliaries $z$ and $s$ bear only on which $x$ a solve finds and never on a reported cost.

\section{Pseudocode}
\label{app:optimizer-code}
\subsection{The compiler}
\label{app:code-compile}

The pipeline of \cref{sec:compiler}: return a program that, given an input, lowers the source for that input, type-checks the result, optimizes it for the input's shape and runs it.

\begin{lstlisting}
def compile(source, objective) -> RunnableProgram:
    def run(input):                           # the JIT step
        P = lower(source, input)              # Python subset  ->  span IR, specialized to the input
        check_program(P)                      # reject ill-typed P
        solve = constructive_optimize(P)      # correct by construction; rewrites the
                                              # recognized statements, leaves the rest as written
        optimized = solve(shape(input), objective)   # least-cost program at the objective
        return execute(optimized, input)             # run the optimized program
    return run
\end{lstlisting}

\subsection{The frontier walk}
\label{app:code-frontier}

The residency pass's per-shape work (\cref{sec:opt-residency}): a sequence of ILP solves that steps the memory budget below each frontier point's peak until no placement fits.
Each \texttt{solve\_ilp} is the integer program of \cref{app:ilp}, and \texttt{cost} computes the bounds of \cref{app:cost} on the residency data structure \texttt{rdm} at a placement's cut and freed sets.

\begin{lstlisting}
def compute_frontier(rdm, shape, max_generation_length=L_max) -> Frontier:   # highest peak first
    frontier = []
    budget = None                          # first solve: no memory budget
    while True:
        x = solve_ilp(rdm, shape, max_generation_length, budget)   # min redundant_prefill, then peak_kv, s.t. peak_kv <= budget
        if x is None: break                    # no placement fits the budget
        c = cost(rdm, cut(x), freed(x), shape, max_generation_length)   # the peak reads freed, redundant_prefill reads cut
        frontier.append(c)
        budget = c.peak_kv - 1                 # jump below this point's peak
    return frontier
\end{lstlisting}

\section{Metatheory}
\label{app:metatheory}
This section states the results the body's four statements rest on: the semantic model's consequences, the reference semantics, the constructive rewrites \cref{thm:constructive-sound} composes, and the invariants the analysis reads off the execution summary.
Each one's Lean name is listed in the mechanization table that follows.

Throughout, the results hold for every \SpanLM\ (\cref{def:spanlm}) and every choice of its decodes $f^{\psi}_{\text{LM}}$ under the output schemas the result's programs pass (\cref{app:syntax}); we leave those quantifiers implicit.
A program's foreign functions are program data, fixed by the program, not quantified over.
A \defterm{parallel region} is the body of a $\gatherkw$, and its \emph{arms} are the $\gatherkw$'s iterations (\cref{app:dynamic}).
\rname{E-Copy} steps by an oracle relation, so a program holding a copied statement can have more than one outcome unless its copied text is deterministic, and no condition on parallel regions removes that.
Every statement below that concludes a single outcome therefore assumes copied-text determinism (\cref{sec:pm-grammar}) of $P$'s copied statements, and the two that rest on it say so in their own hypotheses.

For a program $P$ and an input $\iota$ (a well-typed binding of exactly $P$'s parameters), $\IRrefof{P}$ is the set of outcomes of $P$'s executions on $\iota$ (\cref{sec:pm-dynamic-semantics}).
On the \emph{deterministic fragment}\label{def:deterministic-fragment} (inside a parallel region, nothing that emits output or can stop the program), and where its copied text is deterministic, this set holds at most one outcome (\cref{thm:determinism}).
Where $P$'s execution on $\iota$ is not stuck we write $\omega(P, \iota)$ for its one element.
A program is \emph{stuck on no input} when, on every input, none of its executions is stuck.
Refinement is outcome containment on every input, $P' \refines P$ iff $\IRrefof{P'} \subseteq \IRrefof{P}$.

The \emph{recognized fragment} (\cref{app:recognized}, $\mathsf{recognized}(P)$), on which the guarded observation sequence $\gem{P}$ is finite, is contained in the deterministic fragment.

Every result assumes $P$ is well-typed ($\progok{P}$); a compared pair $P, P'$ shares one parameter signature; and each foreign function terminates and is deterministic, side-effect-free, well-sorted, and within its declared size bound, and raises no exception if it is declared $\kw{total}$ (\cref{sec:pm-grammar}).

\subsection{Semantic model}

The two consequences of \cref{def:kv} and \cref{def:gen} that the compiler reads.

\begin{lemma}[Cache reuse]\label[lemma]{lem:reuse}
Let $s$ and $s'$ be spans with the same content and the same scope.
They have the same cache:
\[
  \operatorname{KV}(s) \;=\; \operatorname{KV}(s').
\]
\end{lemma}

\begin{lemma}[Generation determinism]\label[lemma]{lem:gen-det}
Let $q$ and $q'$ be seeds and $C$ and $C'$ scopes.
Generation is a function of the two, so equal seeds and equal scopes give equal content:
\[
  \gensem(q, C) \;=\; \gensem(q', C')
  \qquad\text{whenever } q = q' \text{ and } C = C'.
\]
\end{lemma}

\noindent Common-subexpression elimination (\cref{sec:optimizers}) rests on this lemma, which lets it treat $\gensem$ as uninterpreted in $(q, C)$.

\subsection{Reference semantics}

\begin{theorem}[Termination]\label{thm:termination}
	Let $P$ be a program, $\iota$ an input to $P$, and fix a model.
	Every execution of $P$ on $\iota$ is finite, under every schedule.
\end{theorem}

\begin{theorem}[Determinism yields a singleton meaning]\label{thm:determinism}
	Let $P$ be in the deterministic fragment, meaning that a parallel region holds nothing that emits output or can stop the program, let $P$'s copied statements satisfy copied-text determinism (\cref{sec:pm-grammar}), and let $\iota$ be an input to $P$.
	No schedule changes the outcome and no copied statement has a choice, so the meaning holds at most one:
	\[
	  \lvert \IRrefof{P} \rvert \;\le\; 1.
	\]
\end{theorem}

\begin{corollary}[Refinement is output equality]\label[corollary]{cor:refinement-eq}
	Let $P$ and $P'$ be in the deterministic fragment with copied-text determinism, and stuck on no input.
	Refinement collapses to observational equality:
	\[
	  P' \refines P
	  \quad\text{iff}\quad
	  \omega(P', \iota) = \omega(P, \iota) \text{ for every input } \iota.
	\]
\end{corollary}

\begin{theorem}[Type soundness]\label{thm:type-soundness}
	Let $P$ be a program with $\progok{P}$.
	Reduction preserves typing, and every well-typed configuration that is not final can step.
\end{theorem}

\noindent An out-of-range read is not stuck: it raises (\rname{E-Index-Raise}).

\begin{corollary}[A recognized execution is total]\label[corollary]{cor:recognized-total}
	Let $P$ be a recognized program (\appref{app:recognized}) with $\progok{P}$, and let $\iota$ be an input matching $P$'s parameter types.
	Some execution of $P$ on $\iota$ reaches a final configuration, and if $P$'s copied statements satisfy copied-text determinism (\cref{sec:pm-grammar}), every execution of $P$ on $\iota$ that can take no further step is in a final configuration.
\end{corollary}

\subsection{Constructive rewrites}

The lemmas below are the rewrites \cref{thm:constructive-sound} composes: deduplication's own loop-invariant case builds a class once before its loops, and the mid-body hoist the optimizer performs is a composition of two of them (\cref{cor:later-hoist}).
Each is stated on the meaning $\IRrefof{\cdot}$ and so holds of every program, a parallel region that emits included, resting on the semantic model \emph{by construction} rather than on a per-compile refinement check.
Each holds at any statement of a program, an arm of a parallel region included where that region holds nothing that emits output or can stop the program, before and after the rewrite.
The optimizer discards every program it builds that does not type-check, whether by a rewrite or by placing $\freeop$ directives, and the integer program of \cref{app:ilp} ranges only over placements that keep the program well-typed.

\begin{lemma}[Sound reordering]\label[lemma]{lem:reordering}
	Let $P$ be a well-typed \IR\ program with two adjacent statements, where neither reads or assigns a variable the other assigns, neither can stop the program, and at most one of them emits output or can end the program.
	Swapping them yields a $P'$ with the same meaning:
	\[
	  \IRrefof{P'} = \IRrefof{P}.
	\]
\end{lemma}

\begin{lemma}[Statement-level parallelization]\label[lemma]{lem:blockify}
	Let $P$ be a well-typed \IR\ program with consecutive statements $\pi_1 \mathbin{;} \cdots \mathbin{;} \pi_n$, and let $O$ be an execution ordering under which $\blockkw_O[\pi_1, \ldots, \pi_n]$ is well-ordered.
	Replacing the statements by that block yields a $P'$ with the same meaning:
	\[
	  \IRrefof{P'} = \IRrefof{P}.
	\]
\end{lemma}

\begin{corollary}[Residency placement is output-transparent]\label[corollary]{cor:residency}
	Let $P$ be a program and $P'$ the program obtained by inserting any well-formed set of $\freeop$ directives into it.
	The directives change no outcome, under no fragment restriction:
	\[
	  \IRrefof{P'} = \IRrefof{P}.
	\]
\end{corollary}

\noindent For a well-typed $P'$ every execution in the runtime that acts on the directives has one of those outcomes (\cref{thm:residency-transparency}).

A set of directives is \emph{well-formed} when every guard the execution reaches evaluates to a boolean, a condition \cref{cor:residency} needs and the type system of \appref{app:typing} supplies only in part.
Placing a directive under a guard inserts that guard as well, and a guard that raises can give $P'$ an outcome $P$ does not have, so the equality would fail.
The optimizer's own guards compare loop counters and lengths, which evaluate wherever the program's own indices are in range.

\begin{theorem}[Residency transparency]\label{thm:residency-transparency}
	Let $P$ be a well-typed program and $\iota$ an input to $P$.
	Every execution of $P$ on $\iota$ in the runtime, under every schedule, has an outcome in $\IRrefof{P}$.
	Where $P$'s $\freeop$ directives are well-formed and some execution in the reference semantics completes, an execution in the runtime exists.
\end{theorem}

\begin{theorem}[Improvement]\label{thm:improvement}
	Let $P$ be a \IR\ program, $\sigma$ an input shape, $w$ the declared weights, and $P'$ the program the optimizer emits from $P$ at $\sigma$, $L_{\max}$ and $w$.
	The emitted program is predicted to cost no more than $P$:
	\[
	  \objective_w(P', \sigma, L_{\max}) \;\le\; \objective_w(P, \sigma, L_{\max}),
	\]
	where $\objective_w(Q, \sigma, L_{\max}) = w_{\mathrm{lat}}\,\latencyhat(Q, \sigma, L_{\max}) + w_{\mathrm{peak}}\,\peakkvhat(Q, \sigma, L_{\max})$ is the objective of \cref{sec:optimizers}.
\end{theorem}

\begin{lemma}[Common-subexpression elimination preserves the output]\label[lemma]{lem:dedup}
	Let $P$ be a \IR\ program and let two of its generations share one seed expression, either have equal output caps or both have none, either have equal output schemas or both have none, and have prompts that list the same members in the same order, however $+$ groups them, where two statements of one sequence bind the first generation and then the second, the statements between them write neither the first result nor any name the second generation reads, and the second generation does not read the first result.
	Replacing the second generation by the first result yields a $P'$ with the same meaning:
	\[
	  \IRrefof{P'} = \IRrefof{P}.
	\]
\end{lemma}

\begin{lemma}[Loop-invariant code motion preserves the output]\label[lemma]{lem:hoist}
	Let $P$ be a \IR\ program with a loop $\kw{for}\ i\ \kw{in}\ \rangekw(a){:}\ (y = G \mathbin{;} \pi)$ whose body writes no name the expression $G$ reads, and where $G$ does not mention the counter $i$.
	Hoisting $G$ out under a guard, with $z$ \emph{fresh}, bound nowhere in $P$ and read nowhere in it, yields a $P'$ with the same meaning:
	\[
	  \kw{if}\ 0 < a{:}\ (z = G \mathbin{;} \kw{for}\ i\ \kw{in}\ \rangekw(a){:}\ (y = z \mathbin{;} \pi)),
	  \qquad \IRrefof{P'} = \IRrefof{P}.
	\]
\end{lemma}

\noindent Out of a $\gatherkw$'s arm, $x = \gatherkw\ i\ \kw{in}\ \rangekw(a){:}\ (y = G \mathbin{;} \pi \mathbin{;} \collectkw\ v)$, under the same premises on the arm, the hoist takes no guard where $G$ is \emph{total}, evaluating at every store its typing admits: $z = G \mathbin{;} x = \gatherkw\ i\ \kw{in}\ \rangekw(a){:}\ (y = z \mathbin{;} \pi \mathbin{;} \collectkw\ v)$ has $P$'s meaning.
The corollary below asks instead for a positive trip count, which the optimizer establishes by a \emph{positivity analysis} of the count's form.
A positive literal is positive, a sum is positive where one summand is positive and the other non-negative, and a product of two positive factors is positive.
A length, a non-negative literal, a positive expression, and a sum or product of non-negative expressions are non-negative.

\begin{corollary}[A mid-body hoist]\label[corollary]{cor:later-hoist}
	Let $P$ hold $\kw{for}\ i\ \kw{in}\ \rangekw(n){:}\ (\pi \mathbin{;} (y = e \mathbin{;} \pi'))$, where $e$ reads neither $i$ nor any name the body writes, $\pi$ neither emits output nor can end the program nor writes a name $e$ reads nor reads or writes $y$, $\pi'$ does not write $y$, $n$ reads no $y$, and the positivity analysis proves $n$ positive.
	Hoisting the binding out of the loop yields a $P'$ with the same meaning:
	\[
	  y = e \mathbin{;} \kw{for}\ i\ \kw{in}\ \rangekw(n){:}\ (\pi \mathbin{;} \pi'),
	  \qquad \IRrefof{P'} = \IRrefof{P}.
	\]
\end{corollary}

\noindent It composes \cref{lem:reordering} and \cref{lem:hoist}, then drops the guard the hoist inserts and binds the generation to $y$ itself rather than through an alias, both of which the positive trip count licenses: at a trip count of zero the hoisted program would bind $y$ where the source does not assign it.
The conditions the pass checks are these premises, the seed among them, since a generation's free names include its seed.

\begin{lemma}[Serializing a gather preserves the output]\label[lemma]{lem:serialize}
	Let $P$ be a \IR\ program with a statement $x = \gatherkw\ i\ \kw{in}\ \rangekw(n){:}\ (\pi \mathbin{;} \collectkw\ v)$ in which $x$ is not $i$, none of $n$, $\pi$ and $v$ reads $x$, $\pi$ writes neither $x$ nor any name the code around the $\gatherkw$ reads, $\pi$ assigns no name in scope before the $\gatherkw$, and $\pi$ lies in the deterministic fragment.
	The $\gatherkw$ gives $x$ the type $\tytuple{\tau}$ (\rname{T-Gather}).
	Serializing it yields a $P'$ that refines it, with equality where $\pi$ neither emits nor stops:
	\[
	  x = \tytuple{\tau}() \mathbin{;} \kw{for}\ i\ \kw{in}\ \rangekw(n){:}\ (\pi \mathbin{;} x = x + (v,)),
	  \qquad \IRrefof{P'} \subseteq \IRrefof{P}.
	\]
\end{lemma}

\noindent The loop rebuilds the gather's own tuple in index order, so a consumer of $x$ sees the value it saw before, whatever its algebra; the remaining premises are what make the one environment the loop threads agree with the private copy each arm ran on.
The read condition covers $n$ and $v$ and not only $\pi$ because the rewrite moves where $x$ is written: the loop assigns $x = \tytuple{\tau}()$ before it evaluates $n$, so a bound that reads $x$ would read the emptied tuple.
Serializing narrows rather than preserves where the arms emit: the $\gatherkw$ admits every interleaving of their events and the loop admits one, so the rewrite is a refinement and not an equality there.
Where $\pi$ neither emits nor stops the two coincide, which is every program the compiler reaches: recognition admits a $\gatherkw$ body only in the concurrent mode, where nothing that emits output or can stop the program is admissible (\cref{app:recognized}).

\begin{lemma}[Parallelizing a loop preserves the output]\label[lemma]{lem:parallelize}
	Let $P$ hold the loop \cref{lem:serialize} serializes a $\gatherkw$ into, under that lemma's premises, with $\pi$ neither emitting nor stopping.
	Replacing it by that $\gatherkw$ yields a $P'$ with the same meaning:
	\[
	  x = \gatherkw\ i\ \kw{in}\ \rangekw(n){:}\ (\pi \mathbin{;} \collectkw\ v),
	  \qquad \IRrefof{P'} = \IRrefof{P}.
	\]
\end{lemma}

\noindent It is \cref{lem:serialize} read backwards at the premise that makes that lemma an equality, which the pass checks: an arm that neither emits nor stops contributes no event to the stream, so the one order the loop fixes and the many the $\gatherkw$ admits agree.

\begin{lemma}[Loop fission preserves the output]\label[lemma]{lem:fission}
	Let $P$ hold a loop $\kw{for}\ i\ \kw{in}\ \rangekw(b){:}\ (\pi \mathbin{;} n = U \mathbin{;} \pi')$ whose body neither stops nor writes $i$, where $U$ is a generation or a $\gatherkw$ whose arm only binds, no arm of the $\gatherkw$ that binds $c$ (below) reaches $\kw{raise}$, every name $U$ or $\pi$ reads is written by no statement of $\pi$ before the read, or is bound on every path to the read by the last statement of $\pi$ to write it before the read, which emits nothing and holds no copied statement, and $c$ and the names the split introduces are fresh.
	The recurrence of each carried name the arm replays emits nothing, holds neither $U$ nor a copied statement, and of the names the body writes reads only that carried name and names the recurrence binds before the read.
	Gathering $U$ over the loop's range and letting the loop read the gathered value yields a $P'$ with the same meaning:
	\[
	  \begin{gathered}
	    c = \gatherkw\ i\ \kw{in}\ \rangekw(b){:}\ (\pi_U \mathbin{;} n = U \mathbin{;} \collectkw\ n) \mathbin{;} \\
	    \kw{for}\ i\ \kw{in}\ \rangekw(b){:}\ (\pi \mathbin{;} n = c[i] \mathbin{;} \pi'),
	    \qquad \IRrefof{P'} = \IRrefof{P}.
	  \end{gathered}
	\]
\end{lemma}

\noindent $\pi_U$ is the arm's \emph{slice}: the bindings of $\pi$ whose values $U$ reads, directly or through one another, in body order, each name the arm binds respelled but a $\gatherkw$'s own index, preceded by a replay of every carried name the slice or $U$ reads, on some path, before $\pi$ writes it, which binds that name's value from before the loop and reruns its recurrence over the iterations before $i$.

\begin{lemma}[Strip mining refines the program]\label[lemma]{lem:width}
	Let $P$ be a \IR\ program with a statement $x = \gatherkw\ i\ \kw{in}\ \rangekw(n){:}\ \kappa$, and let $w$ be a positive numeral.
	Giving the $\gatherkw$ the group size $w$ yields a $P'$ that refines $P$:
	\[
	  x = \gatherkw_w\ i\ \kw{in}\ \rangekw(n){:}\ \kappa,
	  \qquad \IRrefof{P'} \subseteq \IRrefof{P}.
	\]
\end{lemma}

\subsection{Emission}

\begin{definition}[Span-identical emission]\label[definition]{def:span-identity}
	Emission is \emph{span-identical} when each span of the \IR\ program is one span of the emitted execution, allocated, attended and freed where the \IR\ allocates, attends and frees it, the emitted program creates no other span, and the emitted execution's latency is at most the \IR\ execution's.
\end{definition}

\begin{sloppypar}
\noindent A span-identical emission meets the condition \cref{def:preserving-translations} puts on emission (\texttt{Pipeline.SpanIdentical.dominated}, and \texttt{Pipeline.SpanIdenticalSchedule.dominated} where the \IR\ execution is taken on any schedule).
\end{sloppypar}

\subsection{Symbolic execution}

\begin{theorem}[Totality]\label{thm:analysis-total}
	Every program has a classification in the sense of \cref{def:analysis}.
\end{theorem}

\begin{theorem}[The recognized fragment is an output]\label{thm:fragment-output}
	Let $P$ be a recognized program.
	Then $P$ has an \emph{all-modeled} classification, one whose every statement is modeled.
	A modeled statement may hold copied text, whose allocation the bound names by a symbol.
\end{theorem}

\begin{lemma}[Iteration-order invariant]\label[lemma]{lem:iter-order}
	Let $P$ be in the recognized fragment.
	The emit order of a nested build's members in $\gem{P}$ is a function of its index domain alone, namely lexicographic order on the outer-first index tuple, and so is independent of which source loops or variable names produced the coordinates.
\end{lemma}

\subsection{Scope}

The runtime these results concern is the one of \cref{sec:cm-residency}: it reuses and evicts KV under the directives a program carries, and \cref{thm:residency-transparency} is about it.

\section{Mechanization}
\label{app:mechanization}
Every theorem, lemma and corollary of this paper is mechanized in Lean~4, with the premises as printed.
For \cref{thm:cost-soundness} and \cref{cor:resource-guarantee} the mechanized conclusion bounds an execution by the figures the analysis constructs over the program's execution summary rather than by the formulas of \appref{app:cost-metrics}.
The development declares no axiom of its own and contains no incomplete proof, and no result below depends on any axiom beyond Lean's own three: propositional extensionality, the axiom of choice, and the soundness of quotients.
That is checked by \texttt{HeadlineAxioms.lean} at the development's root, which prints each result's axiom dependencies and is run with a single command after building the library.

The model is a parameter rather than an assumption: results are stated for every $\SpanLM$ (\cref{def:spanlm}), whose two functions take the caches of a scope's spans as a sequence.
A scope is a sequence here and a \texttt{List} there, so no result assumes a model is blind to the order in which a scope is attended.
That parameter is where three properties of \cref{def:spanlm}'s \SpanLM\ sit, each a feature of the types and definitions rather than a proposition \cref{sec:semantic-model} states.
Determinism is the function arrow in the types of \texttt{prefill} and \texttt{generate}, which are its $f_{\kvf}$ and $f_{\text{LM}}$.
Position independence is the absence of a position argument from both and from \texttt{KV}, which neither \cref{def:spanlm} nor \cref{def:kv} carries.
One-level attention is \texttt{KV}'s defining equation, \cref{def:kv}, which hands \texttt{prefill} the caches of a scope's members and nothing else.
No result carries one as a hypothesis, and none could.

The two propositions \cref{sec:semantic-model} does state, \cref{ax:cache-size,ax:tokens-spent}, are of the other kind: each constrains a measure rather than a type, so each is mechanized as a field of the structure \texttt{SpanCost}, which carries the three measures they are stated over, and a result resting on them takes that structure by name as \texttt{classificationCostSoundness} takes \texttt{CappedBy}.
The premise of \cref{thm:cost-soundness} that the model emits at most $L_{\max}$ tokens at every call is the structure \texttt{CappedBy}.
The printed condition on the spans a bounded statement may attend (\cref{def:analysis}) is the predicate \texttt{RegionsAttend}, which the bounded class of a classification carries, so no premise of the mechanized theorem states it.
The development bundles the foreign and the copied-text oracle with the model, so a result stated for every model holds in particular at the oracles a program declares.

The mechanized copy rule rebinds a written name at any family of distinct keys, and the pair $(\mathit{site}, x)$ that \appref{app:symbolic} prints is the family a recognized program uses, so the printed rule is an instance of the mechanized one.
Two details of how the composition is mechanized make its match with \appref{app:syntax} exact.
Its symbolic terms are the one-member prompt and $+$, an $n$-ary literal denoting a sequence of them and an empty one a term only an ill-typed program reaches; a prompt's equality is the equality of the member sequences it denotes, so that sequence and the printed $n$-ary form are the same prompt.
And its conditional merges at a composition too, where \appref{app:symbolic} prints $\mathsf{ite}$ at every other sort.

Composing \cref{def:preserving-translations}, whose emission clause puts an emitted execution's peak KV, work and latency each at or below the matched \IR\ execution's, with \cref{thm:cost-soundness} concludes that an emitted execution's peak, work and latency all lie within the figures predicted for the optimized program.
That composition is mechanized as \texttt{emittedCostSoundness} and \texttt{pipelineCost}; that span identity discharges the emission hypothesis is \texttt{Pipeline.SpanIdentical.dominated}.

\Cref{thm:constructive-sound}'s mechanization derives the rewrite closure's loop-counter side conditions from the source's typing rather than carrying them as premises: $\rname{T-For}$ pins the counter and $\rname{T-Bind}$ refuses a pinned name.
The rewrite lemmas derive those conditions the same way, each stated at a statement of a well-typed program, and \texttt{RewriteAt.toStep} is that derivation for them, \texttt{RewriteAt.zRewrites} for \cref{cor:later-hoist}'s chain, so the only names a lemma asks about are ones it introduces itself: \cref{lem:hoist}'s fresh $z$ and \cref{lem:fission}'s fresh $c$ and split names.
The strip-mining lemma (\cref{lem:width}) is proved through a step relation, \texttt{StepWidth}, that matches \texttt{Step} rule for rule and adds the started-slot condition (\cref{app:dynamic}) to the $\gatherkw$ rules.
\texttt{ReducesWidth.toReduces} shows that every execution of \texttt{StepWidth} is an execution of \texttt{Step}, so every result above that holds of all executions also holds of a program with group sizes.
\Cref{thm:residency-transparency} and \cref{cor:residency} are mechanized over a runtime that interleaves a parallel region's arms arbitrarily as well, as \texttt{residencyTransparencyTotalSchedule} and \texttt{runtimeResidencyTotalSchedule}, wherever a $\stopkw$ occurs.

What the compiler takes as a declared condition, and no proof discharges, is collected in \cref{app:declared}, after \cref{tab:mechanization}.

\begin{table}[ht]
\centering\footnotesize\setlength{\tabcolsep}{4pt}
\begin{tabular}{@{}l l l@{}}
\toprule
Result & Lean name & Module \\
\midrule
\cref{thm:type-soundness} & \texttt{progress}, \texttt{preservation} & \texttt{Soundness} \\
\cref{cor:recognized-total} & \texttt{recognizedTotal}, \texttt{recognizedEveryRun} & \texttt{RecognizedTotal}, \texttt{RecognizedEveryRun} \\
\cref{thm:termination} & \texttt{termination} & \texttt{AllRunsFinite} \\
\cref{thm:determinism} & \texttt{meaningSubsingleton} & \texttt{Meaning} \\
\cref{cor:refinement-eq} & \texttt{refinementIsOutputEquality} & \texttt{Meaning} \\
\cref{lem:reuse} & \texttt{KV\_reuse} & \texttt{SemanticModel} \\
\cref{lem:gen-det} & \texttt{gen\_det} & \texttt{SemanticModel} \\
\cref{thm:analysis-total} & \texttt{classification\_total} & \texttt{ClassificationTheorems} \\
\cref{thm:fragment-output} & \texttt{recognized\_classifiedModeled} & \texttt{ClassificationTheorems} \\
\cref{thm:adequacy} & \texttt{adequacyExact} & \texttt{AdequacyExact} \\
\cref{lem:iter-order} & \texttt{gemIterationOrder}, \texttt{iterationOrderDomainAlone} & \texttt{IterationOrderProgram} \\
\cref{sec:cm-residency} & \texttt{countersAreMeasures} & \texttt{SpanCost} \\
\cref{thm:residency-transparency} & \texttt{residencyTransparencyTotalSchedule} & \texttt{RuntimeTotalSchedule} \\
\cref{cor:residency} & \texttt{residencyMeaning}, \texttt{runtimeResidencyTotalSchedule} & \texttt{ResidencyMeaning}, \texttt{RuntimeTotalSchedule} \\
\cref{thm:cost-soundness} & \texttt{classificationCostSoundness} & \texttt{ClassificationTheorems} \\
\cref{cor:resource-guarantee} & \texttt{classificationResourceGuarantee} & \texttt{ClassificationTheorems} \\
\cref{thm:constructive-sound} & \texttt{semanticPreservationTyped\_subset\_hoistReach} & \texttt{GatherHoist.Restated} \\
\cref{thm:improvement} & \texttt{improvement} & \texttt{Improvement} \\
\cref{lem:reordering} & \texttt{reorderingMeaning} & \texttt{RewriteLemmas} \\
\cref{lem:dedup} & \texttt{dedupMeaning} & \texttt{RewriteLemmas} \\
\cref{lem:hoist} & \texttt{hoistMeaning}, \texttt{gatherHoistMeaning} & \texttt{RewriteLemmas}, \texttt{GatherHoist.Meaning} \\
\cref{cor:later-hoist} & \texttt{laterHoistFoldedTyped} & \texttt{LaterHoistTyped} \\
\cref{lem:serialize} & \texttt{serializeContains}, \texttt{serializeMeaning} & \texttt{SerializeContains}, \texttt{RewriteLemmas} \\
\cref{lem:parallelize} & \texttt{parallelizeMeaning} & \texttt{RewriteLemmas} \\
\cref{lem:fission} & \texttt{fissionMeaning\_printed} & \texttt{FissionExists.Corollary} \\
\cref{lem:width} & \texttt{widthMeaning} & \texttt{Width.Meaning} \\
\cref{thm:pipeline} & \texttt{pipelineComposition\_typed\_hoistReach} & \texttt{GatherHoist.Restated} \\
\bottomrule
\end{tabular}
\caption{Each result of this paper and the Lean declaration that proves it.
Where a result has two halves, both names are given in order; \cref{thm:cost-soundness}'s declaration is stated of every execution in the runtime, over a runtime that interleaves a parallel region's arms arbitrarily.}
\label{tab:mechanization}
\Description{A three-column table listing, for each numbered result of the paper, the Lean declaration that proves it and the module the declaration lives in. A result proved in two halves carries both declaration names in the same row.}
\end{table}

\subsection{The declared conditions}
\label{app:declared}

Three conditions each claim that real code is a model of the symbol the semantics interprets it as, and they divide by whose code it is.
Two are about code the compiler does not model, and the program declares them.

A declared foreign function is interpreted as a function of its arguments, so equal arguments must give equal results, which is what lets two calls with equal arguments be merged.
A copied statement is interpreted as a function of the values at $\theta.\mathsf{reads}$, which is \cref{thm:adequacy}'s copied-text determinism here.

The runtime checks the first on every call and aborts on a breach, so a violated declaration stops the execution instead of corrupting a result; the second is not checked.
It is a hypothesis rather than a lemma only because a copied statement is source text the compiler does not model: were the copied statement itself \IR, determinism of executions would give it, and the mechanization proves exactly that case.
The third is our own: lowering is interpreted as the rules of \cref{app:lowering}, which is the assertion \cref{sec:compiler} makes for lowering and emission.

A copied statement carries two promises of a different kind, which constrain the oracle rather than claim that real code models a symbol.
In every outcome of the oracle, each name $\theta$ gives a type holds a value of that type, whether the statement assigns that name or not (\appref{app:typing}), and it allows an outcome at every configuration in which the statement is reached.
Without the first a summary could promise a type the execution does not deliver; without the second a copied statement would be a source of stuckness (\cref{thm:type-soundness}).

Running a $\gatherkw$'s iterations in sequence asks for no further promise (\appref[the serialization lemma]{lem:serialize}).

\section{Experimental material}
\label{app:experimental-material}

\subsection{Experimental setup}
\label{app:experimental-setup}

\paragraph{Corpus provenance}
Each program of the external corpus is the upstream example as its own authors wrote it, read from a pinned commit of its system: SGLang at \texttt{754524d8}, DSPy at \texttt{099982b3} (release 3.4.0), Parrot at \texttt{2e1825ee}, FastChat at \texttt{587d5cfa}, and \texttt{mellea} at \texttt{ab754718}.
We translate that original into the span model rather than reimplementing it, and the translation records every edit it makes, including each keyword argument the span model does not carry.
A program with no single upstream original, whose corpus entry would therefore be a composition of our own, is excluded rather than translated.

\paragraph{Dataset batches}
Five programs read a batch of dataset questions rather than one input, and each runs \BatchN{boolq} questions for \texttt{boolq} (\BatchScope{boolq}), \BatchN{gsm8k} for \texttt{gsm8k} (\BatchScope{gsm8k}), \BatchN{hellaswag} for \texttt{hellaswag} (\BatchScope{hellaswag}), \BatchN{ceval} for \texttt{ceval} (\BatchScope{ceval}) and \BatchN{mmlu} for \texttt{mmlu} (\BatchScope{mmlu}).
A program whose driver offers more than this is read as a prefix of that driver's set, and the count above says which.

\paragraph{Hardware}
Every run is on one workstation with an AMD EPYC 7763 CPU, 1\,TB of RAM and four NVIDIA RTX 6000 Ada GPUs (48\,GB each), two of which the experiment uses.

\paragraph{Substrates}
EPIC needs no training and runs on \texttt{Qwen3-4B-Instruct-2507}; Block-Attention and KVLink each run on the checkpoint their own authors fine-tuned for the method, \texttt{Tulu3-Block-FT} and \texttt{Llama3B-KVLink5}.
The APC baseline runs once per checkpoint, and every ratio we report is formed between programs measured on one checkpoint, so each comparison holds the model fixed and varies only what it names.
The saving is a difference in how many tokens are prefilled, not in how fast a prefill runs, so it does not depend on which model is used.
Spans are sized by the model's own tokenizer.
Every forward that reads no stored KV uses PyTorch's fused SDPA kernel, which is the kernel each of these systems' own reference implementation runs, and every forward that reads stored KV uses the segment kernel; the decoder runs compiled, on CUDA graphs.
One kernel and one forward mode hold for every variant, so no variant runs a faster forward than another, and no paged-attention server such as vLLM's or SGLang's takes part.

\paragraph{Memory runtime}
Every run is under one memory-aware runtime, so residency, not just reuse, is exercised.
Given a budget $M$ in tokens, which every corpus run leaves unbounded and which the depth catalogue's least-peak end sets, it caps resident KV at $M$ (\cref{sec:optimizers}) and, when a step would exceed $M$, evicts idle spans, those not in the current working set, least-recently-used first; an evicted span keeps its content and is re-prefilled under its own scope when next used, so eviction changes residency and redundant prefill but never a program's output (\cref{app:runtime}).
Plain LRU is reactive and has no lookahead, so the compiler's residency directive ($\freeop$, \cref{sec:pm-grammar}) sits on top, freeing spans ahead of memory pressure; the runtime honors it and falls back to LRU in the room it leaves.
Under \cref{cor:resource-guarantee}'s hypothesis the budget is never reached, so LRU never fires and the figures of \cref{sec:cost-model} apply unchanged.
The no-rewrites baseline adds two behaviors to this runtime. It can reuse a cache the execution has already computed for a span with the same content, and it keeps the cache of a span the program no longer holds until eviction.

\paragraph{Span attention}
A span runtime reuses a span's KV at non-prefix positions, evicting per the compiler's residency plan.
Realizing this \SpanLM\ semantics on an off-the-shelf model requires re-indexing each reused span's rotary position embedding to its logical position and stitching the reused KV into the cache.
Position-independent caching is established (\cref{sec:semantic-model}); the three span runtimes differ in how they compensate for the approximation this introduces (\cref{sec:experiments}).
These techniques are orthogonal to our contribution, and we claim no novelty on the substrate itself.

\paragraph{Prefix caching}
The APC baseline is the standard-LLM baseline: it reuses only shared-prefix KV and re-prefills the rest, evicting LRU within the memory budget.
It reuses exactly what prefix caching reuses, so the only reuse it cannot serve is the non-prefix recurrence, which is exactly what a span runtime adds.
The APC baseline computes each prompt's cache as an ordinary LM does, so the outputs its run records are the outputs the oracle of \cref{sec:rq-idealized} gives.
The idealized experiment therefore runs no model, and answers each generation with the output that the APC baseline's run on \texttt{Qwen3-4B-Instruct-2507} recorded for the same prompt, seed, output cap and output schema.

\paragraph{The cost axes}
The analysis bounds three costs, memory, work and latency (\cref{sec:cost-model}), of which the optimizer minimizes the memory and the latency.
We report peak KV memory $\peakkv$ (\cref{sec:cost-model}), the most KV a program holds resident at any single position, for the memory axis.
For work, whose forward-pass total is generation decodes plus prefill, we report total prefill, the one-time prefill of every novel span plus the redundant prefill $\redprefill$ eviction forces.
It is the axis residency placement moves; generation decodes move only where a merge removes a generation, which is a separate axis.
Both of these costs are in tokens; a per-token constant, fixed by the model and cache precision, converts a token count into bytes.

\paragraph{The measured figures}
A measured figure is a device quantity rather than one of the two cost axes above.
Measured memory is the largest total of live tensor bytes an execution holds on the card, minus the total it holds immediately before the execution, taken once the weights were resident and the memory blocks the runtime had cached were released.
The weights stand in both totals and so leave the figure, and what remains is what the execution itself puts on the card: the KV it holds and the forward pass's transient allocations.
Measured time is wall time, one execution from end to end: its prompt processing, its decoding and its host time, taken with the device synchronized and excluding the model's load.
\Cref{fig:depth-frontier} draws prefill time alone, the prompt processing part of that total.

\paragraph{Compile time}
Measured time excludes compilation, which happens before the program runs.
Compiling one program at one input shape for one model takes a median of \CompileMedianSecondsNum~s, and under \CompilePercentileSecondsNum~s for \CompilePercentileNum\% of compilations, with \CompilePoolProcessesNum\ compilations sharing the machine.

\paragraph{Quality judge}
The judge sees the program's task, its input, and the two outputs in a seeded random order.
It rates each output on its own as correct, plausible but wrong, or egregious, and says whether the two mean the same.
Quality is preserved when the two mean the same or the compiled output is rated no lower.
Before use, the judge must agree with pairs whose verdict is known by construction: a reformatted reference must count as preserved, and a scrambled reference or another program's output must not.
We did not measure agreement with human graders.

\section{The porting rubric}
\label{app:porting-rubric}

A ported program is its pinned upstream function plus a series of declared patches, and this rubric states what a patch may do.
Four terms fix what a patch applies to.
The \emph{pin} is the commit each suite is recorded at, which we never edit.
The \emph{lift} is the upstream file's entry function and the module-level statements it names, copied character for character; it is the text the first patch applies to.
A \emph{site} is one construct of the lifted text that a translation rule must rewrite, named by its rule and its line in the upstream file, and enumerated from the upstream alone.
The \emph{trace check} is a comparison of call traces: the lift runs in its own framework and the ported program runs as plain Python over our model handle, both answering every prompt with the same function of that prompt, and the two must send the same prompts and surface the same values.

\subsection{The five tiers}
\label{app:rubric-tiers}

A patch sits in one of five tiers, which apply in the order below, and each tier states the check that licenses its patches.
A \emph{fixes} patch repairs a defect the upstream has, with a reproduction that needs no model, and fails on the lift and passes after it.
A \emph{translation} patch applies one rule of \cref{app:rubric-rules} at one site, and the tier as a whole is checked by the trace check.
A \emph{typing} patch adds or narrows a type, and a narrowing must hold for every producer the upstream can reach, which the patch's message lists.
An \emph{annotations} patch adds a declaration that is the identity at run time, and is checked by the verdict or the bound that changes when it alone is removed.
A \emph{reuse} patch exposes reuse the program already performs, and is checked by its measured difference with the unpatched program kept beside it.

Every tier leaves the program sending the upstream's own prompts, which the trace check confirms on the whole series.
A rewrite that restructures correct upstream code to suit the compiler is in no tier, and a skeleton check fails a ported function whose loops, branches, returns or calls differ from its upstream's, except where a rule below says how.

\subsection{The translation rules}
\label{app:rubric-rules}

Each rule rewrites what our frontend cannot read, which is the framework's hidden generation site, and nothing else.
Text no rule names is carried unchanged, including concatenation, runtime string methods and module-level constants.

\begin{description}
\item[F1, the handle.] The framework's program becomes a function of one model parameter, so a model the framework held in a global or in a setting arrives as an argument. The framework's import is removed once nothing reads it.
\item[F2, a generation.] A framework call that generates becomes a call on the model handle with the prompt the framework would have sent. A generation the patch writes passes \texttt{seed=None}, so lowering gives it a fresh seed (\cref{app:syntax}).
\item[F4, concurrent calls.] A set of calls the framework runs at once becomes one generation per call gathered together, never a loop, and each call passes \texttt{seed=None} or a tuple of integers that ends in its index.
\item[F5, a non-LLM step.] A non-LLM step that consumes a generated value becomes one uninterpreted function at the same call site.
\item[F6, an input.] Data the program reads but does not compute arrives as a parameter, in the form the upstream reads it.
\item[F8, a decoding control.] A decoding control the engine does not honour is removed: a stop sequence, a temperature, constrained decoding to anything other than a JSON schema fixed by the upstream's text. Such a schema stays on its call, and the engine decodes only output that satisfies it. The measurement runs the program at one temperature, the one most of its generations use upstream, or its first generation's on a tie. Where the upstream sets no temperature for a generation, the generation's upstream temperature is its framework's default, or else the default of the backend that serves its model. A token cap becomes the call's \texttt{output\_cap}, at the largest value it takes on any input, and a call without one takes the default its driver sets, or else the one its framework sets, if either sets one. The program runs at one $L_{\max}$, the largest of its calls' caps, or 512 tokens, Parrot's default, where no call has one. A chat-role marker becomes the plain text the trace check's declared template renders.
\item[F9, the deliverable.] The function returns what the upstream's driver reads off a run, in the order the upstream records.
\item[F10, the batch.] A driver's call that runs the program over a batch becomes the program's entry, calling the translated function on each item in the driver's order and returning each item's deliverable.
\end{description}

The rules apply construct by construct, and what each framework hides differs.
SGLang hides the prompt in a stream a program appends to, so F2 rewrites each append and each generation over that stream.
Parrot hides it in a semantic function's docstring, whose text between the output slots F2 writes out as the literal the framework would have sent.
DSPy hides it in an adapter that renders a signature and its inputs into chat messages, so F2 writes out that render and F5 stands in for the field parsing that reads a result.

\subsection{External services}
\label{app:rubric-services}

A service a program reaches but does not define, such as a retrieval model or an embedding retriever, is replaced on both sides by one declared stub, because the upstream builds each from input the trace check cannot reproduce and a measurement of one would measure the service rather than the program.
Each declaration names the service and the stub that answers it, both sides compute the stub's values from the same function of the query, and the stub on the ported side is an uninterpreted function.
A service the program reaches and the declaration omits therefore fails the upstream side, and a stub that answers anything but the declared values fails the trace check.

\subsection{The patch message}
\label{app:rubric-message}

Each patch's message states the upstream text, its translated form, the rule that licenses the change and the check that verifies it.
A translation patch's subject names its rule and its site, and every other subject names its tier, so each patch can be matched against the sites enumerated from the upstream alone.

\subsection{The depth catalogue}
\label{app:depth-catalogue}

Beside the programs we ported we write \DepthPrograms\ of our own, each aimed at the pattern that gives a program a frontier with more than one point: a span resident at the peak, not read there, and read again later.
Freeing such a span lowers the peak and pays a re-prefill, so a program without one meets every bound it can meet at once.
\Cref{fig:depth-frontier} reports them.

\begin{figure}[t]
\centering
\includegraphics[width=0.62\columnwidth]{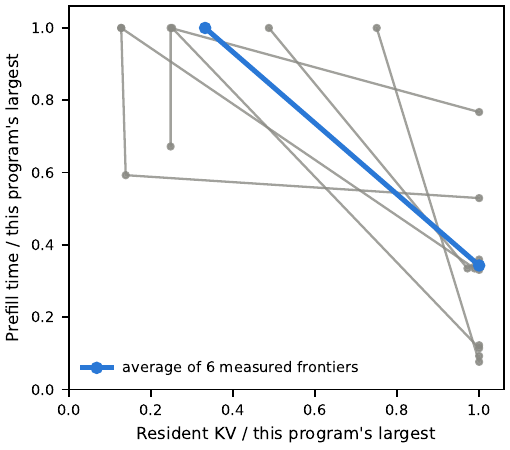}
\caption{What a memory budget buys on the device, over the depth catalogue's programs whose measured ends differ in both costs.
Both axes carry a measured cost against that program's own largest, so one pair of axes carries every program: a frontier runs from the end that holds the most resident cache and spends the least prefill time, on the right edge, to the end that holds the least and spends the most, on the top edge.
Each grey line is one program and the colored segment joins the average of each end.}
\label{fig:depth-frontier}
\Description{Two axes, each a measured cost as a fraction of that program's own largest: resident cache against prefill time. Each grey line joins the two ends of one program's frontier, running from the end that holds the most cache and spends the least prefill time to the end that holds the least and spends the most. One colored segment joins the average of each end.}
\end{figure}

\section{Every program's result}
\label{app:program-results}

The figure in the body carries no program names, so the same measurements are drawn here with every program named (\cref{fig:results-full}).

\begin{figure}[p]
	\centering
	{\footnotesize\ResultsLegendRow}\par\smallskip
	\includegraphics[width=0.84\linewidth]{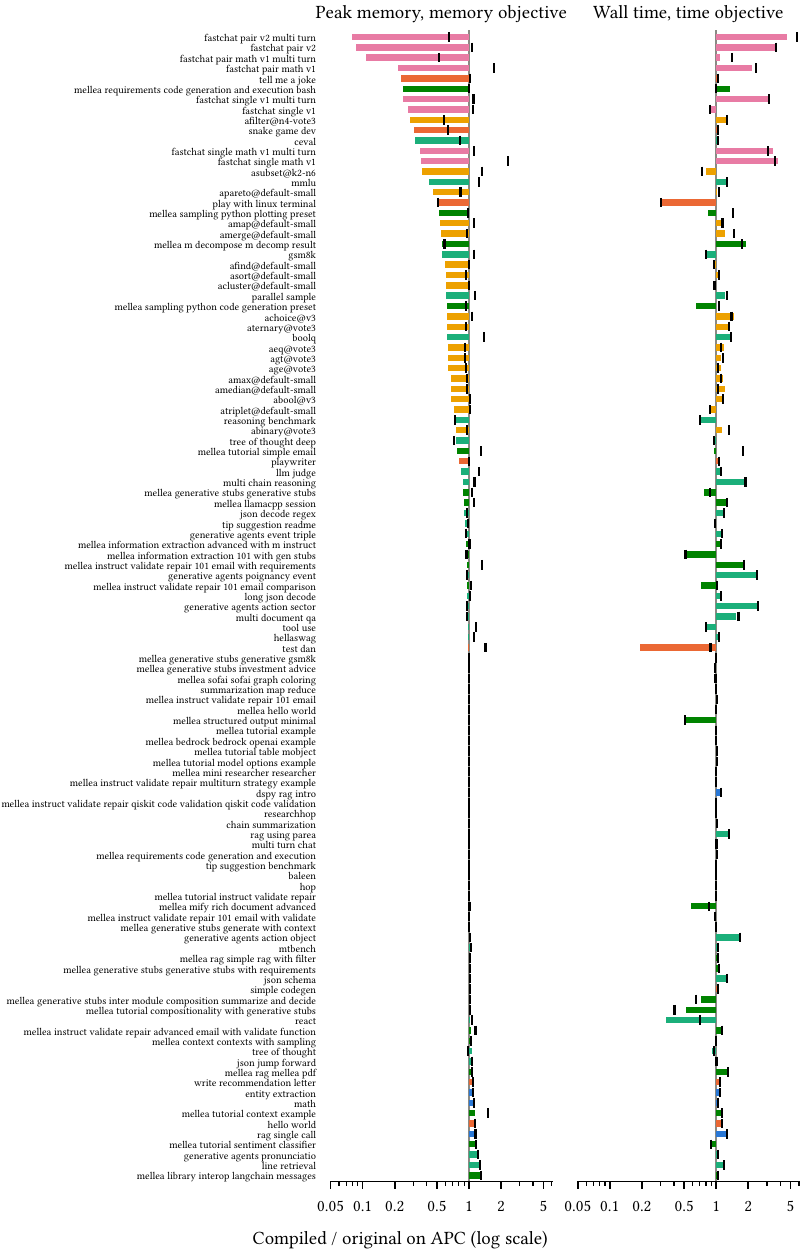}
	\caption{\Cref{fig:compiler-effect}, with every program named: a row a program, a panel a quantity.
	The bars, the colors and the order are the same measurements.}
	\label{fig:results-full}
	\Description{The two bar charts of \cref{fig:compiler-effect}, peak GPU memory and wall time, drawn side by side on a page of their own, with a horizontal bar per program and every row carrying its program's name.}
\end{figure}

\subsection{Each runtime's result}
\label{app:runtime-results}

The figures of \cref{sec:rq-existing} aggregate each program over its runtimes before averaging over programs.
\Cref{tab:runtime-results} keeps the runtimes apart: each entry is the geometric mean, over the programs a runtime measured, of the compiled program's cost divided by the baseline's.

\begin{table}[h]
	\centering
	\small
	\caption{Each span runtime's effect on its own (lower is better), against the program as written and against the original program on the baseline APC runtime.
	Each entry is a geometric mean over programs, \RuntimeBlockAttentionProgramsNum\ on Block-Attention, \RuntimeEpicProgramsNum\ on EPIC and \RuntimeKvlinkProgramsNum\ on KVLink.}
	\label{tab:runtime-results}
	\begin{tabular}{@{}lccccc@{}}
		\toprule
		& \multicolumn{3}{c}{Against the program as written} & \multicolumn{2}{c}{Against APC} \\
		\cmidrule(lr){2-4} \cmidrule(l){5-6}
		& Peak memory & Wall time & Wall time & Peak memory & Wall time \\
		Objective & memory & memory & time & memory & time \\
		\midrule
		Block-Attention & \RuntimeBlockAttentionMemoryNoRewritesRatio & \RuntimeBlockAttentionWallMemoryObjectiveNoRewritesRatio & \RuntimeBlockAttentionWallNoRewritesRatio & \RuntimeBlockAttentionMemoryRatio & \RuntimeBlockAttentionWallRatio \\
		EPIC & \RuntimeEpicMemoryNoRewritesRatio & \RuntimeEpicWallMemoryObjectiveNoRewritesRatio & \RuntimeEpicWallNoRewritesRatio & \RuntimeEpicMemoryRatio & \RuntimeEpicWallRatio \\
		KVLink & \RuntimeKvlinkMemoryNoRewritesRatio & \RuntimeKvlinkWallMemoryObjectiveNoRewritesRatio & \RuntimeKvlinkWallNoRewritesRatio & \RuntimeKvlinkMemoryRatio & \RuntimeKvlinkWallRatio \\
		\bottomrule
	\end{tabular}
\end{table}

\fi

\end{document}